\documentclass[11pt, a4paper]{article}
\usepackage{amsmath, bm, amssymb, mathrsfs}
\usepackage{amsthm}
\usepackage{dsfont}
\usepackage{cite}
\usepackage{braket}
\usepackage{bigints}
\usepackage{empheq}
\usepackage{slashed}
\usepackage{graphicx}
\usepackage{enumitem}
\usepackage{xcolor}
\definecolor{internationalorange}{rgb}{1.0, 0.31, 0.0}
\usepackage{extarrows}
\usepackage{setspace}
\usepackage{longtable, array, booktabs, pdflscape}
\usepackage{placeins}
\usepackage{needspace}

\usepackage[top=25mm, bottom=25mm, left=25mm, right=25mm]{geometry}
\usepackage{titlesec}
\titlespacing*{\section}{0pt}{1ex}{-0.1ex}
\titlespacing*{\subsection}{0pt}{1ex}{-0.1ex}
\titlespacing*{\subsubsection}{0pt}{0ex}{-0.2ex}

\usepackage[colorlinks=true, linkcolor=blue, urlcolor=blue, citecolor=blue]{hyperref}

\numberwithin{equation}{section}
\allowdisplaybreaks

\theoremstyle{definition}

\theoremstyle{remark}

\theoremstyle{plain}

\DeclareMathOperator{\Tr}{Tr}
\newcommand{\Sym}{\operatorname{Sym}}
\newcommand{\bT}{\mathbf{T}}
\newcommand{\bD}{\mathbf{D}}
\newcommand{\bQ}{\mathbf{Q}}
\newcommand{\bC}{\mathbf{C}}
\newcommand{\bF}{\mathbf{F}}
\newcommand{\bJ}{\mathbf{J}}
\newcommand{\bK}{\mathbf{K}}
\newcommand{\bW}{\mathbf{W}}
\newcommand{\cS}{\mathcal{S}}
\newcommand{\red}{{\rm red}}
\newcommand{\bQsym}{\bQ^{\rm sym}}

\newcommand\newcdot{\!\cdot\!}
\providecommand{\Lnote}[1]{\mathcal{L}_{(#1)}}
\providecommand{\Rnote}[1]{\mathcal{R}_{(#1)}}

\providecommand{\noteeq}[2]{(#2)}
\providecommand{\noteref}[2]{#2}
\providecommand{\paperref}[2]{#2}
\providecommand{\paperIeq}[2]{(#2)}
\providecommand{\ccteq}[2]{(#2)}

\begin{document}
\thispagestyle{empty}

\vskip 30pt
\begin{center}
{\LARGE\sffamily\bfseries Multiple Soft-Gluon Emission in QCD: Squared Triple- and Quadruple-Soft Currents\par}
\vskip 30pt

{\large\sc Aiwen Liu$^{\,\omega,\beta}$, Zhengwen Liu$^{\,\omega,\beta}$ and Jia Zhang$^{\,\omega}$}
\\
\vskip 10pt
{\it $^\omega$School of Physics and Shing-Tung Yau Center, Southeast University, Nanjing 210096, China}\\
{\it $^\beta$Chien-Shiung Wu College, Southeast University, Nanjing 211102, China}
\end{center}

\vskip 12mm
\begin{quote}
The pattern of soft radiation in QCD reflects correlations among the color charges of the hard partons. For a color-singlet pair, the connected tree-level correlations of up to three soft gluons scale with the quadratic Casimir of either parton. We derive the squared currents for three and four soft gluons at tree level and to leading power in the simultaneous soft limit. The results hold in $D$ dimensions for any number of massive or massless hard partons and arbitrary ratios of the soft-gluon energies. Retaining all contact terms from coincident hard labels, we express both squares as operators on the full hard color space. We prove that our compact expression for the connected three-gluon correlation agrees with the known result on this space. By subtracting symmetrized products of lower-multiplicity correlations, we isolate the connected four-gluon correlation for a general hard process. Two distinct color reductions yield identical kinematic coefficients for its dipole, quadrupole and quartic terms. On a two-parton singlet, the coefficient of the quartic Casimir quantifies the violation of Casimir scaling between quark--antiquark and gluon pairs at fixed momenta. Both complete squares agree with direct finite-field calculations at the kinematic points and in the color representations tested. These results provide the universal soft limits needed to construct infrared subtraction terms and compute soft functions for precision QCD predictions.

\vskip 15mm
\noindent{\sc\today}
\end{quote}

\newpage
\tableofcontents
\newpage

\section{Introduction}\label{sec-C1}

\label{C-sec-intro}

When several gluons become soft, the tree-level QCD amplitude factorizes at leading power into a soft current acting on the hard amplitude~\cite{Bassetto:1983mvz,Catani:1996jh,Catani:1996vz,Catani:1999ss}. Squaring and summing over soft colors and polarizations gives a matrix element of the {\it squared soft current} between hard amplitudes. This operator describes how soft radiation correlates the colors of the hard partons. Squared soft currents are universal ingredients of infrared subtraction schemes and of soft functions.

At next-to-next-to-leading order (NNLO), infrared subtraction requires integrals of the squared double-soft current over the two-parton phase space~\cite{Somogyi:2005xz,Gehrmann-DeRidder:2005btv,Somogyi:2006da,Czakon:2010td,DelDuca:2016csb,Magnea:2018hab,Bertolotti:2022aih,Braun-White:2023sgd,Devoto:2023rpv,Gehrmann:2023dxm,DelDuca:2024ovc,DelDuca:2025yph}. These integrals are known for both massless and massive emitters. In the massive case, they have also been evaluated as part of fully differential two-loop soft functions for heavy-quark final states~\cite{Boughezal:2015eha,Caola:2017dug,Caola:2018pxp,Bizon:2020tzr,Horstmann:2025hjp,Long:2025nvk,Liu:2024hfa,Liu:2025ldi,Agarwal:2026dnj}. Integrals of the square of the triple-soft current contribute to the triple-real parts of the N${}^3$LO soft functions, now known for the threshold production of color singlets, for transverse-momentum and energy-correlator observables, for zero-jettiness and for jet vetoes~\cite{Caola:2022ayt,Anastasiou:2013srw,Anastasiou:2014vaa,Li:2014afw,Zhu:2014fma,Li:2016ctv,Moult:2018jzp,Baranowski:2022khd,Moult:2022xzt,Duhr:2022cob,Baranowski:2024vxg,Baranowski:2024ysi,Abreu:2026oxj,Buonocore:2026tsu}. The double-real-virtual contributions require the one-loop double-soft current~\cite{Li:2014bfa,Chen:2022yre,Baranowski:2024ene}. Three-loop results are also available for soft functions with three hard directions and for those with a massive emitter~\cite{Liu:2020wmp,Bruser:2019yjk}. The squared four-gluon current contributes to the quadruple-real part of soft functions at N${}^4$LO, at which the soft corrections to Higgs boson production in gluon fusion are now being computed~\cite{Banik:2026zsf}.

\vskip 5pt
Tree-level squared currents are known through three soft gluons, including a separate calculation for two hard partons~\cite{Bassetto:1983mvz,Catani:1999ss,Czakon:2011ve,Catani:2019nqv,Colferai:2022ll,Baranowski:2024ysi,Colferai:2025nmg}. The corresponding soft currents are also known for a quark--antiquark pair accompanied by a gluon or by a second pair~\cite{DelDuca:2022noh,Catani:2022hkb,Chen:2024hvp,Cieri:2026sbo}. For four soft gluons emitted from a two-parton singlet, the color decomposition was inferred for arbitrary energy ratios. Its coefficients were calculated in two limits, with one gluon much harder than the other three and with all four energies strongly ordered~\cite{Catani:2019nqv}.

\vskip 5pt
We determine the complete tree-level squares $|\bJ_3|^2$ and $|\bJ_4|^2$ at arbitrary relative soft energies for any number of massive or massless hard partons in arbitrary color representations. We work at leading power in the simultaneous soft limit in $D$ dimensions. When hard labels coincide, reordering charges on the same line generates contact terms. We retain them when reducing each diagonal term and conjugate pair of interference terms to a basis of color operators~\cite{SoftGluons:II}. The resulting operator acts on the full hard color space, with no restriction to color singlets. Two partition formulas relate the current to its square. The first expresses exponentiation on the hard lines~\cite{SoftGluons:I},
\begin{align}\label{w1-J-exp}
\bJ(X)\,=\!\!{\sum_{\{B_1,\ldots,B_k\}\in\Pi(X)}\!\!\Sym\big(\bK(B_1),\ldots,\bK(B_k)\big)}\,,
\qquad
\bK(B)\,=\,\sum_i\bK_i(B)\,,
\end{align}
where each set partition $\{B_1,\ldots,B_k\}$ of a set $X$ of soft gluons contributes the symmetrized product of the kernels of its blocks $B$. The irreducible kernel $\bK_i(B)$ of a block on the hard line $i$ is linear in the color charge of that line (\S\,\ref{w1-sec-current}). The squared current has the same partition structure over {\it connected correlations} $\bW(B)$:
\begin{align}\label{eq-exponentiation}
|\bJ(X)|^2\,=\,\bW(X)\,+\!\!{\sum_{\substack{\{B_1,\ldots,B_k\}\in\Pi(X)\\ k>1}}\!\!\Sym\big(\bW(B_1),\ldots,\bW(B_k)\big)}\,.
\end{align}
Each product in the sum involves only correlations of lower multiplicity. Subtracting the sum from the {\it complete square} $|\bJ(X)|^2$ determines $\bW(X)$ recursively (\S\,\ref{w1-sec-exp}).

\vskip 5pt
Our main result is the connected correlation of four gluons for a general hard process:
\begin{align}\label{w1-intro-W}
\bW_4\,=\,C_A^3\sum_{i,k}\bD_{ik}\,\cS^{\rm D}_{4,ik}\,+\,C_A\!\!\sum_{i,k,l,m}\!\bQ_{iklm}\,\cS^{\rm Q}_{4,iklm}\,+\!\!\sum_{i,k,l,m}\!\bC_{iklm}\,\cS^{\rm C}_{4,iklm}\,.
\end{align}
The {\it color dipole} $\bD_{ik}=\bT_i\cdot\bT_k$ acts on lines $i$ and $k$. The {\it color quadrupole} $\bQ_{iklm}$ joins four charges through an open chain of two structure constants~\eqref{w1-Qnote}. The {\it quartic operator} $\bC_{iklm}=d_A^{abcd}\,\Sym(\bT_i^a,\bT_k^b,\bT_l^c,\bT_m^d)$ contracts four charges with the fully symmetrized adjoint trace~\eqref{w1-basis-C}. The sums include coincident labels. At fixed $D$, each coefficient depends only on the four soft momenta and the hard momenta indicated by its labels. The subtraction removes all products of lower correlations in this basis (\S\,\ref{sec-W4}). The dipole and quadrupole already occur in $\bW_3$~\eqref{eq-W3-note}. The quartic term first enters at four gluons and can correlate up to four hard lines (\S\,\ref{w4-sec-physics}).

\vskip 5pt
The coefficients are rational functions of the scalar products of the hard and soft momenta. They are polynomials of degree at most two in $D$, with denominators independent of $D$ (\S\,\ref{w1-sec-lorentz}). We express them in {\it compact forms} as rational combinations of orbit sums. Each orbit sum runs over the soft-gluon permutations of a monomial in the chain coefficients of the current. These forms are minimal within the class defined in \S\,\ref{w1-sec-seeds}, as proved in exact rational arithmetic in appendix~\ref{app-C-minimal}: $19$ dipole and $5$ quadrupole orbit sums for $\bW_3$,~\eqref{eq-W3-compact} and~\eqref{w2-SQ}, and $100$, $95$ and $30$ for the dipole, quadrupole and quartic functions of $\bW_4$ (table~\ref{w3-tab-compact} and appendix~\ref{app-C-compact}).

\vskip 5pt
The partition formula~\eqref{eq-exponentiation} gives $|\bJ_3|^2$ in terms of the first three connected correlations (\S\,\ref{sec-C3}). For $|\bJ_4|^2$ we add $\bW_4$ to the symmetrized products of these lower correlations (equations~\eqref{w1-Jsq-v2-exp} and~\eqref{new:S4}). We contract the reduced current with $-g^{\mu\nu}$ for each gluon. On color singlets this prescription reproduces the physical polarization sum. With physical projectors the Feynman-gauge and reduced currents give the same singlet matrix elements (\S\,\ref{w1-sec-square}). We prove that $\bW_3$ agrees with the known three-gluon correlation on the full color space. At two gluons the difference between our correlation and the known expression is proportional to the total color charge and vanishes on singlets~\cite{Catani:1999ss,Catani:2019nqv} (\S\,\ref{sec-C3}). The color reduction holds for every simple gauge group (\S\,\ref{w1-sec-conventions}).

\vskip 5pt
For two hard partons $B$ and $C$ in conjugate irreducible representations $R$ and $\bar R$, such as a quark--antiquark pair or a gluon pair, the color singlet $\ket{BC}$ is unique. On this state the quadrupole vanishes and the quartic operator reduces, up to a sign, to the {\it quartic Casimir} (equations~\eqref{w3-Q-BC} and~\eqref{w3-C-BC}). Only two kinematic functions enter $\bW_4$,
\begin{align}\label{w1-intro-twoparton}
\bW_4\ket{BC}\,=\,\ket{BC}\Big[\,C_RC_A^3\;w^{(4)[2]}_{BC}\,+\,2\,\frac{d_R^{abcd}d_A^{abcd}}{N_R}\;w^{(4)[4]}_{BC}\Big]\,,
\end{align}
where $C_R$ and $N_R$ are the quadratic Casimir and dimension of $R$, respectively, and $d_R^{abcd}$ is the symmetrized trace of four generators in $R$. We determine both functions at arbitrary relative soft energies in $D$ dimensions. Their minimal forms in the class of \S\,\ref{w1-sec-seeds} contain $110$ and $62$ orbit sums, respectively, including $B\leftrightarrow C$ (table~\ref{w3-tab-compact}). At each multiplicity through three gluons the connected correlation on the singlet is proportional to $C_R$ with a kinematic factor independent of $R$. The {\it color-monster function} $w^{(4)[4]}_{BC}$~\cite{Dokshitzer:1991wu,Catani:2019nqv} quantifies the violation of this scaling at four gluons. At fixed momenta in $\mathrm{SU}(3)$, replacing a quark--antiquark pair by a gluon pair multiplies the dipole term by $C_A/C_F=\tfrac94$ and the quartic term by $\tfrac{27}{4}$. For Higgs boson production by gluon fusion, the complete square on the singlet of the two incoming gluons,~\eqref{C1-twoparton-S}, gives the integrand of the tree-level four-gluon contribution to the threshold soft function up to the couplings and the phase-space measure. For a color-singlet pair of adjoint hard partons of arbitrary masses in $\mathrm{SU}(N_c)$, the strongly ordered limit of the four-gluon square is a planar dipole cascade with massive dipoles plus the color-monster term,~\eqref{w3-massive-so}. The correlation $\bW_4$ also fixes the fourth-order term in the tree-level exponent of the generating functional of squared currents~\cite{Catani:2019nqv} (equation~\eqref{w4-exponent-u4}).

\vskip 5pt
We extract $\bW_4$ from the same square in two ways, by applying the master identity to symmetrized charges (\S\,\ref{sec-W4}) and by reducing the color graphs individually and subtracting the lower correlations (\S\S\,\ref{sec-C4} and~\ref{C5-sec-subtraction}). In a common basis the two results agree coefficient by coefficient for general $N_c$ (\S\,\ref{C5-sec-compare}). In finite-field tests, the complete square built from $\bW_4$ and the lower correlations agrees with the {\it direct square}, obtained by explicit color-matrix multiplication, at the kinematic points and on the color spaces tested.

\vskip 5pt
At N${}^4$LO the tree-level four-gluon square is accompanied by loop corrections to soft currents of lower multiplicity~\cite{Bern:1998sc,Bern:1999ry,Catani:2000pi,Badger:2004uk,Bierenbaum:2011gg,Li:2013lsa,Duhr:2013msa,Li:2014bfa,Dixon:2019lnw,Zhu:2020ftr,Catani:2021kcy,Czakon:2022dwk,Chen:2023hmk,Herzog:2023sgb}. The single-gluon current is known through two loops for any number of massless hard partons, through three loops for two massless hard partons and also at one loop for massive hard partons. The double-soft current is known at one loop for massless hard partons. Squared currents of many soft gluons in the strongly ordered limit, which generate the leading non-global logarithms, have been evaluated at large $N_c$ and, at finite $N_c$, for two and three hard partons. In this limit the color monster appears in the emission of four gluons from a quark--antiquark pair~\cite{Bassetto:1983mvz,Dokshitzer:1991wu,Schwartz:2014wha,Delenda:2015tbo,AngelesMartinez:2018cfz,Catani:2019nqv,Benslama:2020wib,Khelifa-Kerfa:2020nlc,Becher:2023mtx}.

Quartic Casimir invariants break Casimir scaling in the cusp anomalous dimension at four loops, where a generalized Casimir scaling still holds, and enter the four-loop rapidity anomalous dimension~\cite{Moch:2017uml,Moch:2018wjh,Lee:2019zop,Henn:2019rmi,Becher:2019avh,Henn:2019swt,vonManteuffel:2020vjv,Duhr:2022yyp,Moult:2022xzt}. The soft anomalous dimension governs the infrared singularities of massless multi-leg amplitudes. Through two loops it is a sum over color dipoles. From three loops onward it also correlates three and four hard partons, subject to constraints at four loops~\cite{Catani:1998bh,Aybat:2006mz,Becher:2009cu,Gardi:2009qi,Becher:2009qa-doi,Dixon:2009ur,Almelid:2015jia,Almelid:2017qju,Becher:2019avh,Falcioni:2021buo,Agarwal:2021ais,Duhr:2025cye,Gardi:2026zxs}. For one massive and any number of massless partons, the complete three-loop result is known~\cite{Liu:2022elt,Gardi:2025lws}. The soft-gluon effective coupling, which measures the strength of soft radiation from a hard dipole with correlated emission included and equals the cusp anomalous dimension at the conformal point, is built from integrated squared soft currents~\cite{Banfi:2018mcq,Catani:2019rvy,Catani:2023kpw,Bason:2026hnu}.

\vskip 5pt
This is the third of three companion papers on multiple soft-gluon emission at tree level. The series develops the results summarized in the Letter~\cite{SoftGluons:L}. We use the reduced current and polarization sums derived in Paper~I (equations~\paperIeq{full-current-master}{3.17} and~\paperIeq{w1-polsum}{6.5} in~\cite{SoftGluons:I}). Paper~II supplies the master identity, the even-charge rule and the graph identities with their endpoint conditions, as well as the orthogonality relations for the primitive quartic tensor (theorems~\noteref{B3-master-theorem}{3.2} and~\noteref{B3-parity}{3.3}, table~\noteref{tab-quartic-networks}{3}, section~\noteref{sec-physical-endpoint-closures}{3.6} and equation~\noteeq{eq-quartic-primitive-orthogonality}{B.13} in~\cite{SoftGluons:II}). Here we combine these ingredients to determine the kinematic coefficients and assemble the complete squares.

\vskip 5pt
Section~\ref{sec-C2} sets up the calculation. Sections~\ref{sec-C3}--\ref{sec-W4-two-partons} give the results, including the singlet projections and the generating functional. Sections~\ref{sec-C4} and~\ref{sec-C5} present the two derivations and their comparison.

\section{The squared soft current}\label{sec-C2}

\label{sec-setup}

For a general hard process, we reduce the color operators in the square before specifying the hard color state. To perform the polarization sums, we use the strong Ward identity of the reduced current (theorem~\paperref{w1-thm-ward}{6.1} in~\cite{SoftGluons:I}). Between color singlets, this identity allows us to replace all physical polarization sums by $-g^{\mu\nu}$. The resulting contraction defines a Hermitian operator on the full hard color space.

\subsection{Conventions}
\label{w1-sec-conventions}

{\bf Momenta and polarizations.} We take all momenta as outgoing and describe incoming hard partons by crossing. The $n$ hard partons have momenta $p_i$ with $p_i^2=m_i^2$, where the masses may vanish. The $m$ soft gluons carry momenta $q_r$ with $q_r^2=0$, color indices $a_r$ and Lorentz indices $\mu_r$. We use the metric $(+,-,\ldots,-)$ in $D=4-2\epsilon$ dimensions, with $g^{\alpha}{}_{\alpha}=D$ and $D-2$ physical polarizations per gluon. The test vectors $e_r$ are arbitrary unless specified. For a physical outgoing gluon, $e_r=\varepsilon_r^*$ and $q_r\cdot e_r=0$.

We label hard lines by $i,j,k,l$ (also $m$ in $iklm$) and soft gluons by $r,s,u,v$ or $1,\ldots,4$. For a subset $B$ of the soft gluons we write $q_B=\sum_{r\in B}q_r$, $s_B=q_B^2$ and $x_{iB}=p_i\cdot q_B$ ($x_B$ on a fixed hard line). Thus $s_{rs}=2\,q_r\cdot q_s$, $x_{ir}=p_i\cdot q_r$ and $x_{i,rs}=x_{ir}+x_{is}$. For example, $x_{1,12}=p_1\cdot(q_1+q_2)$. In the simultaneous soft limit $q_r=\tau\,\widehat q_r$ with $\tau\to0$ at fixed $\widehat q_r$. We define $E_r=q_r^0$ in a fixed frame. A hierarchy such as $E_1\ll E_2$ refers to the relative scaling of the energies, which is preserved under fixed Lorentz boosts (equation~\paperIeq{hierarchy-scaling}{6.18} in~\cite{SoftGluons:I}).

\vskip 5pt
{\bf Color.} Bold upright symbols denote operators on the hard color space. We sum over repeated internal adjoint and Lorentz indices and leave the external soft indices free. Sums over hard lines are explicit and include coincident labels unless stated otherwise. The color charges obey $[\bT_i^a,\bT_j^b]=i\delta_{ij}f^{abc}\bT_i^c$. On a physical hard state $\ket{\mathcal{M}}$, color conservation gives $\sum_i\bT_i^a\ket{\mathcal{M}}=0$.

For an irreducible representation $R$ we write $\Tr_R\mathbf{1}=N_R$ and denote the quadratic Casimir by $C_R$, so $\bT_i^a\bT_i^a=C_i\,\mathbf{1}$ on line $i$. We normalize the fundamental generators by $\Tr_F(t^at^b)=\tfrac12\delta^{ab}$. The antiquark charge is $-(t^a)^T$ and the adjoint generators are $(F_A^a)_{bc}=-if^{abc}$. For $\mathrm{SU}(N_c)$, $N_A=N_c^2-1$, $C_A=N_c$ and $C_F=(N_c^2-1)/(2N_c)$. The subscript $A$ on group invariants, generators and traces denotes the adjoint representation.

We use $\mathrm{SU}(N_c)$ notation. The current requires only the commutation relations, and the color reduction holds for any simple gauge group. It also applies to finite-dimensional Lie algebras with a nondegenerate invariant symmetric bilinear form, a scalar adjoint Casimir and $N_A+2\neq0$ (section~\noteref{app-literature-diagrams}{7.5} in~\cite{SoftGluons:II}).

\vskip 5pt
{\bf Symmetrized products and partitions.} For operators $A_1,\ldots,A_k$,
\begin{align}\label{w1-Sym}
\Sym(A_1,\ldots,A_k)\,=\,\frac{1}{k!}\sum_{\sigma\in\mathfrak{S}_k}A_{\sigma(1)}\cdots A_{\sigma(k)}\,,
\qquad
\{A_1,\ldots,A_k\}\,=\,k!\,\Sym(A_1,\ldots,A_k)\,,
\end{align}
where the braces denote the unnormalized sum in~\noteeq{def-symmetrization}{2.6} in~\cite{SoftGluons:II}. For two factors this is the anticommutator. Repeated factors occupy distinct slots. For a set $X$ of soft gluons, we denote the set of all partitions by $\Pi(X)$ and those with $k$ blocks by $\Pi_k(X)$. The permutation groups of $X$ and of $\{1,\ldots,m\}$ are $\mathfrak{S}_X$ and $\mathfrak{S}_m$, respectively. We use $B$ for a block of a partition $\pi$ and $C$ for a subset of $X$. In two- and three-parton projections $B,C$ and $A$ instead label hard partons.

\vskip 5pt
{\bf Dipole, quadrupole and quartic operator.} The connected correlations are written in the basis of the dipole, the ordered quadrupole and the quartic operator built with the full symmetrized adjoint trace,
\begin{align}
\bD_{ik}\,&=\,\bT_i^a\bT_k^a\,,
\nonumber\\
\bQ_{iklm}\,&=\,\tfrac12\,f^{abe}f^{ecd}\,\big(\bT_l^a\{\bT_i^c,\bT_k^d\}\bT_m^b+\bT_m^b\{\bT_k^d,\bT_i^c\}\bT_l^a\big)\,,
\label{w1-Qnote}\\
\bC_{iklm}\,&=\,d_A^{abcd}\,\Sym(\bT_i^a,\bT_k^b,\bT_l^c,\bT_m^d)\,,
\qquad
d_A^{abcd}\,=\,\Tr_A\big(F_A^{(a}F_A^{b}F_A^{c}F_A^{d)}\big)\,,
\label{w1-basis-C}
\end{align}
where the parentheses denote the symmetrization of the four adjoint indices, normalized with the factor $1/4!$, and the trace is not divided by $N_A$. We also write $\bD_{ik}=\bT_i\cdot\bT_k$, with $\bD_{ii}=C_i$. The ordering in $\bQ_{iklm}$ retains the contact terms for coincident labels (equations~\noteeq{def-dipole}{2.7} and~\noteeq{def-quadrupole}{2.11} in~\cite{SoftGluons:II}). Section~\ref{w1-sec-exp} relates $d_A$ to the primitive quartic tensor $\widehat d_A$ and $\bQ_{iklm}$ to the fully symmetrized quadrupole. A superscript CCT identifies the conventions of Catani, Colferai and Torrini~\cite{Catani:2019nqv}.

\subsection{The current and its chain coefficients}
\label{w1-sec-current}

In the soft limit the tree-level amplitude factorizes as
\begin{align}\label{w1-fact}
\ket{\mathcal{M}_{n+m}(p_1,\ldots,p_n;q_1,\ldots,q_m)}
\,\simeq\,(\mu^\epsilon g_s)^m\,\bJ(q_1,\ldots,q_m;p_1,\ldots,p_n)\ket{\mathcal{M}_n(p_1,\ldots,p_n)}\,{.}
\end{align}
Here $\simeq$ retains the leading term of order $\tau^{-m}$ in the simultaneous soft limit~\paperIeq{soft-factorization-general}{2.7} in~\cite{SoftGluons:I}. We contract the polarization vectors $\varepsilon_r^*$ of the outgoing soft gluons with the current, which acts on the color space of the hard partons and as the identity on their spins.

\vskip 5pt
{\bf The reduced form.} The two currents differ by terms proportional to $q_r^{\mu_r}$, which vanish on physical polarizations. For $\bJ_\red$ we replace every cubic vertex, including internal ones, by the reduced vertex in equation~\paperIeq{vertex-g3-reduced}{2.18} in~\cite{SoftGluons:I},
\begin{align}\label{w1-V3red}
V_3^{{\rm red}\,\alpha\mu_1\mu_2}(q_1,q_2)\,=\,2g^{\mu_1\alpha}q_1^{\mu_2}-2g^{\mu_2\alpha}q_2^{\mu_1}-g^{\mu_1\mu_2}(q_1-q_2)^{\alpha}\,,
\end{align}
with the parent index $\alpha$ first, as in all vertex tensors in~\cite{SoftGluons:I}. At internal vertices the conservation of the Berends--Giele current~\cite{Berends:1987me} justifies the replacement, \paperIeq{reduction-licence}{3.2} in~\cite{SoftGluons:I}.

\vskip 5pt
In the exponential representation~\eqref{w1-J-exp}, $\bJ_m=\bJ(\{1,\ldots,m\})=\bJ(q_1,\ldots,q_m)$. The exponent is additive in the hard lines, and the commutation relations reduce each kernel $\bK_i(B)$ to a single charge on line $i$ (equations~\paperIeq{K-is-linear}{3.15}, \paperIeq{full-current-assign}{3.16} and~\paperIeq{full-current-master}{3.17} in~\cite{SoftGluons:I}). Products of kernels then allow emissions from the same or different lines, as in the first term of $\bJ(12)=\Sym(\bK(1),\bK(2))+\bK(12)$.

A {\it word} of $B$ is an ordering $w=w_1\cdots w_k$ of its labels, and ${\rm FF}(B)$ is the set of $(k-1)!$ {\it fixed-first} words, whose first letter is the smallest label of $B$. Following equation~\paperIeq{K-from-gamma}{3.43} in~\cite{SoftGluons:I}, we define the reduced open chain coefficients $\widehat\Gamma_i(w)$ by expanding the kernel of $\bJ_\red$ in left-nested commutators $[X_1,\ldots,X_k]=[[\ldots[X_1,X_2],\ldots],X_k]$,
\begin{align}
\bK_i(B)\,&=\!\!\sum_{w\in{\rm FF}(B)}\!\!\mathbf{c}_i(w)\;\widehat\Gamma_i(w)\,,
\nonumber\\*
\mathbf{c}_i(w)\,&=\,\big[\bT_i^{a_{w_1}},\bT_i^{a_{w_2}},\ldots,\bT_i^{a_{w_k}}\big]\,=\,i^{\,k-1}\,\varphi_w^{c}\;\bT_i^c\,,
\qquad k=|B|\,,
\label{w1-K-words}
\end{align}
where $\mathbf{c}_i(w)$ is the formal color chain of the word, with $\mathbf{c}_i(r)=\bT_i^{a_r}$, and
\begin{align}\label{w1-chain}
\varphi^{c}_{c_1c_2\cdots c_k}\,=\,f^{c_1c_2b_1}f^{b_1c_3b_2}\cdots f^{b_{k-2}c_kc}\,,
\qquad
\varphi^{c}_{c_1}\,\equiv\,\delta^{c_1c}\,,
\qquad
\varphi_w^{c}\,=\,\varphi^{c}_{a_{w_1}a_{w_2}\cdots a_{w_k}}\,,
\end{align}
is a real chain of structure constants. The phase $i^{k-1}$ comes from the $k-1$ commutators on a single line (equations~\paperIeq{f-chain}{2.5} and~\paperIeq{color-chain-collapse}{2.6} in~\cite{SoftGluons:I}). In the free Lie algebra the fixed-first chains form a basis for commutators in which each charge occurs once. This fixes the coefficients before any choice of representation, with no extra factorial (equation~\paperIeq{gamma-word}{3.41} in Paper~I).

\vskip 5pt
{\bf Open and contracted chain coefficients.} The Feynman-gauge form $\bJ_{\rm F}$ has the open chain coefficients $\Gamma_i(w)$, whose contractions with the test vectors are the fixed-first color-chain coefficients $\gamma_i(w;e)$, \paperIeq{K-from-gamma}{3.43} in~\cite{SoftGluons:I}. From the definitions following that equation,
\begin{align}\label{w1-chain-dict}
\gamma_i(w;e)\,=\,\Big(\prod_{r\in w}e_{r\mu_r}\Big)\,\Gamma_i^{\mu_{w_1}\cdots\mu_{w_k}}(w)\,,
\qquad
\Big(\prod_{r\in w}e_{r\mu_r}\Big)\,\widehat\Gamma_i^{\mu_{w_1}\cdots\mu_{w_k}}(w)\,=\,\gamma_i(w;e)\Big|_{q_r\cdot e_r\to0\ (r\in w)}\,,
\end{align}
so deleting all monomials containing $q_r^{\mu_r}$ for any $r$ gives the reduced coefficient $\widehat\Gamma_i(w)$. The same projection relates the kernels of the two currents (appendix~\paperref{w1-app-consequences}{E.5} in~\cite{SoftGluons:I}). The open tensors generally differ, but agree when contracted with physical polarizations. We henceforth write $\bJ$ for $\bJ_\red$ unless the distinction matters.

\vskip 5pt
The tensor $\widehat\Gamma_i^{\mu_{w_1}\cdots\mu_{w_k}}(w)$ is built from $p_i$, the soft momenta $q_r$ in $B$ and the metric. It is homogeneous of degree $-|B|$ in the soft momenta and degree $0$ in $p_i$. Its coefficients are real rational functions of scalar products with denominator factors $x_C$ and $s_C$ for nonempty $C\subseteq B$ ($|C|\ge2$ for $s_C$). For one gluon it is the eikonal vector, and for two gluons it is the kinematic function of Catani and Grazzini~\cite{Catani:1999ss},
\begin{equation}\label{w1-kernels12}
\begin{aligned}
&\widehat\Gamma_i^{\mu}(r)\,=\,\mathcal{S}_i^{\mu}(q_r)\,=\,\frac{p_i^{\mu}}{x_{ir}}\,,
\\[0.3em]
&\widehat\Gamma_i^{\mu_1\mu_2}(12)\,=\,\frac{1}{x_{i,12}}\bigg[\frac{p_i^{\mu_1}p_i^{\mu_2}}{2\,x_{i1}}+\frac{p_i^{\mu_1}q_1^{\mu_2}+\tfrac12g^{\mu_1\mu_2}\,x_{i2}}{q_1\newcdot q_2}\bigg]-(1\leftrightarrow2)\,.
\end{aligned}
\end{equation}
The one-gluon coefficient, written $\mathcal{S}_i(q_r)$ when its index is not shown, is the same in both forms. For two gluons, the Feynman-gauge coefficient contains two additional monomials in which a gluon carries its own momentum (\S\,\ref{w1-sec-square}). A block of three gluons has two chain coefficients, $\widehat\Gamma_i(123)$ and $\widehat\Gamma_i(132)$ for the block $\{1,2,3\}$. A block of four gluons has six, $\widehat\Gamma_i(1\sigma_2\sigma_3\sigma_4)$ with $\sigma\in\mathfrak{S}_{\{2,3,4\}}$. We use their closed forms in $D$ dimensions (section~\paperref{sec-explicit}{5} in~\cite{SoftGluons:I}). They contain no term proportional to $q_r^{\mu_r}$ and agree exactly with the reduced-vertex recursion. Appendix~\ref{app-cct} relates the two- and three-gluon coefficients to the CCT functions.

\vskip 5pt
{\bf Chain coefficients for arbitrary words.} By Bose symmetry of the current, the chain coefficient of a fixed-first word $w=w_1\cdots w_k$ is that of the canonical word $12\cdots k$ with the momenta $q_1,\ldots,q_k$ and the indices $\mu_1,\ldots,\mu_k$ replaced by $q_{w_1},\ldots,q_{w_k}$ and $\mu_{w_1},\ldots,\mu_{w_k}$. The same relabeling {\it defines} the chain coefficient $\widehat\Gamma_i(w')$ of a word $w'$ that is not fixed-first. Expanding the brackets of a relabeled basis in the fixed-first basis gives the Jacobi relations among the chain coefficients. For any word $u$ of $B$, $\widehat\Gamma_i(u)$ is the sum of the $\widehat\Gamma_i(w)$, $w\in{\rm FF}(B)$, each multiplied by the coefficient of $\bT_i^{a_{u_1}}\cdots\bT_i^{a_{u_k}}$ in the expansion of $\mathbf{c}_i(w)$ into products of charges treated as noncommuting variables. A fixed-first word occurs only in its own commutator, with coefficient one. For two and three gluons,
\begin{equation}\label{w1-gamma-rel}
\begin{aligned}
&\widehat\Gamma_i(sr)\,=\,-\widehat\Gamma_i(rs)\,,\qquad
\widehat\Gamma_i(321)\,=\,\widehat\Gamma_i(123)\,,\qquad
\widehat\Gamma_i(231)\,=\,\widehat\Gamma_i(132)\,,
\\
&\widehat\Gamma_i(213)\,=\,\widehat\Gamma_i(312)\,=\,-\widehat\Gamma_i(123)-\widehat\Gamma_i(132)\,,
\end{aligned}
\end{equation}
so the middle letter of a word determines its three-gluon chain coefficient. The three coefficients with middle letters $1$, $2$ and $3$ sum to zero. In general $\widehat\Gamma_i(\bar w)=(-1)^{|w|-1}\widehat\Gamma_i(w)$ for the reversed word $\bar w$. We can therefore permute soft labels directly in a product of chain coefficients. Returning to the fixed-first basis may generate several terms, as in $\widehat\Gamma_i(213)=-\widehat\Gamma_i(123)-\widehat\Gamma_i(132)$.

\vskip 5pt
{\bf Hermitian conjugation.} For real momenta the chain coefficients are real and the charges are Hermitian. Equation~\eqref{w1-K-words} then gives $\bK(B)^\dagger=(-1)^{|B|-1}\bK(B)$. The kernel is Hermitian for odd $|B|$ and anti-Hermitian for even $|B|$.

\subsection{Polarization sums and the strong Ward identity}
\label{w1-sec-square}

Summing over the colors and physical polarizations of the soft gluons gives
\begin{align}
|\bJ_m|^2_{\rm phys}\,&\equiv\,\big[\bJ^{a_1\cdots a_m}_{{\rm F},\mu_1\cdots\mu_m}\big]^\dagger\,\Big(\prod_{r=1}^{m}d_r^{\mu_r\nu_r}\Big)\,\bJ^{a_1\cdots a_m}_{{\rm F},\nu_1\cdots\nu_m}\,,
\label{w1-Jsq-def}\\*
d_r^{\mu\nu}\,&=\,d^{\mu\nu}(q_r,n_r)\,=\,-g^{\mu\nu}+\frac{q_r^\mu n_r^\nu+n_r^\mu q_r^\nu}{q_r\cdot n_r}-\frac{n_r^2\,q_r^\mu q_r^\nu}{(q_r\cdot n_r)^2}\,,
\nonumber
\end{align}
where the dagger denotes Hermitian conjugation in color space and complex conjugation of the Lorentz tensor. The projector $d_r^{\mu\nu}$ sums over the $D-2$ physical polarizations of gluon $r$ in axial gauge with reference vector $n_r$ satisfying $n_r\cdot q_r\neq0$. Since $q_{r\mu}d_r^{\mu\nu}=0$, we can replace $\bJ_{\rm F}$ by $\bJ_\red$ in the physical square. In the soft limit, $|\mathcal{M}_{n+m}|^2\simeq(\mu^{\epsilon}g_s)^{2m}\braket{\mathcal{M}_n|\,|\bJ_m|^2_{\rm phys}\,|\mathcal{M}_n}$.

\vskip 5pt
{\bf Replacing the projectors by the metric.} The weak Ward identity alone does not justify replacing all projectors by $-g^{\mu\nu}$ at once. Equation~\paperIeq{full-ward}{6.2} in~\cite{SoftGluons:I} guarantees that a contraction with $q_r$ vanishes on a color singlet when the remaining polarizations are transverse. The metric leaves those indices unrestricted. For the reduced tree-level current, equation~\paperIeq{eq-strong-ward}{6.4} in Paper~I establishes the stronger condition~\ccteq{curcons}{2.8} in~\cite{Catani:2019nqv} at arbitrary multiplicity. For all $m$ and $r=1,\ldots,m$, $q_{r\mu_r}\bJ_\red^{a_1\cdots a_m\,\mu_1\cdots\mu_m}(q_1,\ldots,q_m)\ket{\psi}=0$ with the other $m-1$ Lorentz indices free. The identity holds on every hard color singlet $\ket{\psi}$ satisfying $\sum_i\bT_i^a\ket{\psi}=0$. This includes the color vector of any spin component of the hard amplitude at any loop order. For nonzero on-shell hard momenta, massive or massless, the relation is a tensor identity in the soft variables in any dimension.

The singlet condition is essential. For one gluon the contraction gives $\sum_i\bT_i^{a_1}$, the total hard color charge. Between singlets the strong Ward identity makes each gauge term in~\eqref{w1-Jsq-def} vanish separately (equation~\paperIeq{w1-polsum}{6.5} in Paper~I). For real, nonsingular momenta and any admissible $n_r$, the two contractions agree,
\begin{align}
&\bigl\langle \mathcal{M}_n(p)\big|\,\big[\bJ_{\red\,\mu_1\cdots\mu_m}\big]^\dagger d_1^{\mu_1\nu_1}\cdots d_m^{\mu_m\nu_m}\bJ_{\red\,\nu_1\cdots\nu_m}\,\big|\mathcal{M}_n(p)\bigr\rangle 
\nonumber\\*
&\qquad=\,(-1)^m\bigl\langle \mathcal{M}_n(p)\big|\,\big[\bJ_{\red\,\mu_1\cdots\mu_m}\big]^\dagger g^{\mu_1\nu_1}\cdots g^{\mu_m\nu_m}\bJ_{\red\,\nu_1\cdots\nu_m}\,\big|\mathcal{M}_n(p)\bigr\rangle \,.
\label{C2-polsum}
\end{align}
Equation~\eqref{C2-polsum} also holds between distinct color singlets $\ket{\chi}$ and $\ket{\psi}$ at the same real hard momenta.

The Feynman-gauge current already violates the strong identity at two gluons. A longitudinal term in one index can survive contraction with the momentum of the other gluon, as shown in~\paperIeq{w1-feynman}{E.7}--\paperIeq{w1-feynman-m2}{E.8} in~\cite{SoftGluons:I}. At $m=2$, $\bJ_{\rm F}-\bJ_\red=if^{a_1a_2c}\sum_i\bT_i^c\,(p_i^{\mu_1}q_2^{\mu_2}-p_i^{\mu_2}q_1^{\mu_1})/(x_{i,12}\,s_{12})$. In the metric contraction, the interference of this difference with $\bJ_\red$ vanishes between singlets by equation~\paperIeq{eq-strong-ward}{6.4} in~\cite{SoftGluons:I}. Squaring the difference and using color conservation on both states gives
\begin{align}\label{C2-feynman-square}
(-1)^2\bra{\chi}\big[\bJ_{{\rm F}\,\mu_1\mu_2}\big]^\dagger g^{\mu_1\nu_1}g^{\mu_2\nu_2}\,\bJ_{{\rm F}\,\nu_1\nu_2}\ket{\psi}
-\bra{\chi}\,|\bJ_2|^2_{\rm phys}\ket{\psi}
\,=\,\frac{2\,C_A}{s_{12}^2}\sum_{i,k}\frac{x_{i1}\,x_{k1}}{x_{i,12}\,x_{k,12}}\bra{\chi}\bD_{ik}\ket{\psi}\,.
\end{align}
For $\ket{\chi}=\ket{\psi}$ the right-hand side is $2C_A/s_{12}^2$ times the squared norm of $\sum_i(x_{i1}/x_{i,12})\,\bT_i^c\ket{\psi}$, summed over $c$. The result is positive unless the vector vanishes for every $c$. For two hard partons it reduces to $2\,C_AC_1\big(x_{1,1}/x_{1,12}-x_{2,1}/x_{2,12}\big)^2\braket{\psi|\psi}/s_{12}^2$. The metric contraction of $\bJ_{\rm F}$ can therefore differ from the physical square even on a singlet.

\vskip 5pt
{\bf Definition of the squared current.} We replace $\bJ_{\rm F}$ by $\bJ_\red$ and every projector $d_r^{\mu_r\nu_r}$ in \eqref{w1-Jsq-def} by $-g^{\mu_r\nu_r}$, collecting the $m$ signs in $(-1)^m$:
\begin{align}
|\bJ_m(q_1,\ldots,q_m)|^2\,&\equiv\,(-1)^m\,\bJ_\red^\dagger\star\bJ_\red\,,
\label{eq-Jsq-g}\\*
\bJ_\red^\dagger\star\bJ_\red\,&=\,\big[\bJ^{a_1\cdots a_m}_{\red,\mu_1\cdots\mu_m}\big]^\dagger\,\Big(\prod_{r=1}^{m}g^{\mu_r\nu_r}\Big)\,\bJ^{a_1\cdots a_m}_{\red,\nu_1\cdots\nu_m}\,,
\nonumber
\end{align}
where $\star$ contracts the two factors gluon by gluon, pairing the external soft Lorentz indices with the metric and summing over the soft colors $a_1,\ldots,a_m$. It introduces no further sign or phase. For a set $X$ of soft gluons, $|\bJ(X)|^2$ is defined in the same way, with $|\bJ_m|^2=|\bJ(\{1,\ldots,m\})|^2$. The definition extends to the full hard color space. The physical square~\eqref{w1-Jsq-def} and the reduced-current contraction~\eqref{eq-Jsq-g} both commute with the total hard color charge because the soft color indices are contracted in pairs. They preserve the singlet subspace, where their matrix elements agree by~\eqref{C2-polsum}.

\vskip 5pt
{\bf The hard color density matrix.} For a specified hard process, the universal operator \eqref{eq-Jsq-g} gives a radiation factor through its action on the hard color state. For a nonzero hard amplitude, summing or averaging over hard spins gives the normalized color density matrix $\rho_{\rm H}=\sum_\lambda\ket{\mathcal{M}_n^{(\lambda)}}\bra{\mathcal{M}_n^{(\lambda)}}\big/\sum_\lambda\braket{\mathcal{M}_n^{(\lambda)}|\mathcal{M}_n^{(\lambda)}}$, where $\ket{\mathcal{M}_n^{(\lambda)}}$ are the color vectors for the spin components $\lambda$. The density matrix is Hermitian and positive semidefinite, with $\Tr_{\rm H}\rho_{\rm H}=1$. Its range lies in the color-singlet subspace. With $\langle\mathcal O\rangle_{\rm H}=\Tr_{\rm H}(\rho_{\rm H}\mathcal O)$, the radiation factor is
\begin{equation}
 \langle\lvert\bJ_m(q_1,\ldots,q_m)\rvert^2\rangle_{\rm H}
 =\Tr_{\rm H}\!\left(\rho_{\rm H}\lvert\bJ_m\rvert_{\rm phys}^2\right)
 =\Tr_{\rm H}\!\left(\rho_{\rm H}\lvert\bJ_m\rvert^2\right).
 \label{phys:hard-density}
\end{equation}
The second equality follows from \eqref{C2-polsum} for every $\ket{\mathcal{M}_n^{(\lambda)}}$. Multiplying by the squared hard amplitude and $(\mu^\epsilon g_s)^{2m}$ restores the normalization of the squared amplitude. We then integrate over the soft phase space with its identical-particle factor $1/m!$. At leading power the current acts trivially on the hard spins, so the process enters through the hard momenta, the color representations of the hard partons and $\rho_{\rm H}$. Color conservation does not in general reduce the radiation factor to a universal scalar. For example, $q\bar q q\bar q$ and three hard gluons in $\mathrm{SU}(N_c)$ with $N_c\ge3$ each admit several independent singlets. The hard process determines which linear combination or mixture contributes.

For real, nonsingular momenta in integer dimensions, the physical square is positive semidefinite because its expectation value is a sum of squared norms. Equation~\eqref{C2-polsum} extends this conclusion to $|\bJ_m|^2$ on singlets. The connected correlations obtained by subtraction need not be positive.
\subsection{Connected correlations and the color basis}
\label{w1-sec-exp}
\label{sec-W}
\label{sec-W-def}

For a nonempty set $X$ of soft gluons, the single-block term $\bW(X)$ in~\eqref{eq-exponentiation} isolates the correlation left after subtracting all symmetrized products of lower correlations. We write $\bW_m=\bW(\{1,\ldots,m\})$. Although~\eqref{eq-exponentiation} and~\eqref{w1-J-exp} have the same partition structure, $\bW(X)$ generally involves several hard lines. Squaring $\bK(X)$ alone would miss the interference between different partitions.

To invert the partition sum, we introduce a commuting nilpotent marker $\xi_r$ for each gluon, with $\xi_r^2=0$. Writing $\xi_B=\prod_{r\in B}\xi_r$, we can express~\eqref{eq-exponentiation} as
\begin{align}\label{W-exponentiation}
\mathcal{Z}(\xi)\,=\,\mathbf{1}+\!\!\sum_{\varnothing\neq B\subseteq X}\!\!|\bJ(B)|^2\,\xi_B\,=\,\exp\mathcal{W}(\xi)\,,
\qquad
\mathcal{W}(\xi)\,=\!\!\sum_{\varnothing\neq B\subseteq X}\!\!\bW(B)\,\xi_B\,,
\end{align}
where the exponential acts on the hard color space. In $\mathcal{W}^k/k!$ the $k!$ orderings of $k$ disjoint blocks produce the normalized symmetrized products in \eqref{eq-exponentiation}, so every set partition occurs once, with no further combinatorial factor. Taking the logarithm of~\eqref{W-exponentiation} gives a closed form for the recursive subtraction. Writing $\pi=\{B_1,\ldots,B_k\}$, $k=|\pi|$, we have
\begin{align}
\bW(X)\,&=\,|\bJ(X)|^2-\!\!\!\sum_{\pi\in\Pi(X),\,|\pi|\ge2}\!\!\!{\Sym\big(\bW(B_1),\ldots,\bW(B_k)\big)}\,,
\qquad
\bW(r)\,=\,|\bJ(r)|^2\,,
\nonumber\\*
\bW(X)\,&=\!\sum_{\pi\in\Pi(X)}\!(-1)^{|\pi|-1}\,(|\pi|-1)!\;{\Sym\big(|\bJ(B_1)|^2,\ldots,|\bJ(B_k)|^2\big)}\,{.}
\label{W-recursion}
\end{align}
In the abelian limit, all kernels with two or more gluons vanish by the color grading (equation~\paperIeq{color-grading}{3.32} in~\cite{SoftGluons:I}). The square then factorizes into single-emission squares, so $\bW(X)=0$ for $|X|\ge2$. The connected correlations thus measure the departure from independent emission. For $m=2,3,4$ the partition formula~\eqref{eq-exponentiation} gives
\begin{align}
|\bJ_2|^2\,=\;&\Sym\big(\bW(1),\bW(2)\big)+\bW(12)\,,
\nonumber\\
|\bJ_3|^2\,=\;&\Sym\big(\bW(1),\bW(2),\bW(3)\big)+\!\!\sum_{(rs|u)}\!\Sym\big(\bW(rs),\bW(u)\big)+\bW(123)\,,
\nonumber\\
|\bJ_4|^2\,=\;&\Sym\big(\bW(1),\ldots,\bW(4)\big)+\!\!\sum_{(rs|u|v)}\!\Sym\big(\bW(rs),\bW(u),\bW(v)\big)
\nonumber\\&
+\!\!\sum_{(rs|uv)}\!\Sym\big(\bW(rs),\bW(uv)\big)+\!\!\sum_{(rsu|v)}\!\Sym\big(\bW(rsu),\bW(v)\big)+\bW(1234)\,,
\label{w1-Jsq-v2-exp}
\end{align}
where the sums run over the $3$, $6$, $3$ and $4$ set partitions of the indicated shapes. On color singlets, the three expansions coincide with \ccteq{J2sq}{4.9}, \ccteq{J3sq}{5.1} and \ccteq{j24g}{7.13} in~\cite{Catani:2019nqv}.

\vskip 5pt
For one gluon, \eqref{eq-Jsq-g} gives
\begin{align}\label{w1-W1}
|\bJ(r)|^2\,=\,\bW_1(r)\,=\,-\sum_{i,k}\bD_{ik}\;s_{ik}(r)\,,
\qquad
s_{ik}(r)\,=\,\mathcal{S}_i(q_r)\newcdot\mathcal{S}_k(q_r)\,=\,\frac{p_i\newcdot p_k}{x_{ir}\,x_{kr}}\,,
\end{align}
where the terms with $i=k$ carry $\bD_{ii}=C_i$ and the mass term $s_{ii}(r)=m_i^2/x_{ir}^2$.

\vskip 5pt
{\bf The final color basis.} We write the connected correlations in the basis of $\bD_{ik}$, $\bQ_{iklm}$ and $\bC_{iklm}$,~\eqref{w1-Qnote}--\eqref{w1-basis-C}. By cyclicity, $d_A^{abcd}$ agrees with \noteeq{dA-def}{2.18} in~\cite{SoftGluons:II}. With the full trace, $\bC_{iklm}$ is, up to a sign, the quartic Casimir $d_R^{abcd}d_A^{abcd}/N_R$ on the singlet of two hard partons in the representations $R$ and $\bar R$,~\eqref{w3-C-BC}. In this convention the coefficients of $\bW_4$ contain no factor $1/(N_A+2)$. In this basis $\bW_3$ is a combination of $C_A^2\bD_{ik}$ and $\bQ_{iklm}$, and $\bW_4$ combines the three structures $C_A^3\bD_{ik}$, $C_A\bQ_{iklm}$ and $\bC_{iklm}$. We denote the corresponding functions by $\mathcal{S}^\Omega_{m,I}$, where $\Omega={\rm D},{\rm Q},{\rm C}$ specifies the operator and $I$ lists its hard-line labels. Products of lower correlations enter only the complete square through~\eqref{w1-Jsq-v2-exp}.

\vskip 5pt
{\bf Sign of the dipole terms.} We write the dipole part of $\bW_m$ with a minus sign for $m=1$,~\eqref{w1-W1}, but with a plus sign for $m=2,3,4$,~\eqref{W2}, \eqref{eq-W3-note} and \eqref{eq-W4-note}. The CCT convention uses a minus sign throughout~\cite{Catani:2019nqv}. The quadrupole terms and the two-parton functions~\eqref{w3-w-def} have the same sign in both conventions (appendix~\ref{w2-app-conventions}).

\vskip 5pt
{\bf The fully symmetrized quadrupole.} The master identity produces the fully symmetrized quadrupole $\bQsym_{iklm}=2f^{abe}f^{ecd}\,\Sym(\bT_i^a,\bT_k^b,\bT_l^c,\bT_m^d)$. It is related to the ordered quadrupole by \noteeq{Q-relation}{2.14} in~\cite{SoftGluons:II},
$\bQ_{iklm}=\bQsym_{iklm}+\tfrac{C_A^2}{4}(\delta_{il}\delta_{km}-\delta_{im}\delta_{kl})\bD_{ik}$. The contact term contributes only when the two pairs contain the same two distinct lines. Thus converting the result of the master identity (\S\,\ref{sec-W4}) to the basis~\eqref{w1-Qnote}--\eqref{w1-basis-C} shifts only the dipole coefficient. Denoting its value before conversion by $\mathcal{S}^{\rm D,sym}_{m,ik}$, we obtain at four gluons
\begin{align}\label{w3-SD-relation}
\mathcal{S}^{\rm D}_{4,ik}(1234) \,=\, \mathcal{S}^{\rm D,sym}_{4,ik}(1234)-\tfrac14\big[\mathcal{S}^{\rm Q}_{4,ikik}(1234)-\mathcal{S}^{\rm Q}_{4,ikki}(1234)\big]\,,
\end{align}
and the same relation holds for three gluons with $\mathcal{S}^{\rm Q}_3$.

\vskip 5pt
{\bf Full and traceless quartic tensors.} The color identities use the traceless part of $d_A$, the primitive quartic tensor \noteeq{eq-quartic-primitive-adjoint}{2.19} in~\cite{SoftGluons:II},
\begin{align}\label{w1-dAhat}
\widehat{d}_A^{abcd}\,=\,d_A^{abcd}-c_A\big(\delta^{ab}\delta^{cd}+\delta^{ac}\delta^{bd}+\delta^{ad}\delta^{bc}\big)\,,
\qquad
c_A\,=\,\frac{5C_A^2}{6(N_A+2)}\,,
\end{align}
where $c_A$ follows from $\delta^{ab}d_A^{abcd}=\tfrac56C_A^2\,\delta^{cd}$~\cite{vanRitbergen:1998pn}. For $\mathrm{SU}(2)$ and $\mathrm{SU}(3)$ the traceless tensor vanishes (section~\noteref{B6-primitive}{6.3} in~\cite{SoftGluons:II}). The full trace still contributes through the sum of the three $\delta\delta$ pairings with $c_A=\tfrac23$ and $\tfrac34$, respectively.

The graph reduction uses $\widehat d_A$ at an intermediate stage (equation~\eqref{w1-idroute-output} in \S\,\ref{sec-C4}). The identities also produce dipoles and dipole pairs with coefficients proportional to $1/(N_A+2)$. These terms combine with the traceless tensor to give the $\bC_{iklm}$ terms of $\bW_4$ with rational coefficients. To recover the full trace one must contract the $\delta\delta$ part of~\eqref{w1-dAhat} with the fully symmetrized product of four charges. For coincident lines this contraction need not reduce to a product of dipoles. With unnormalized braces, equation~\noteeq{eq-quartic-trace-dipoles}{A.10} in Paper~II gives
\begin{align}
\widehat d_A^{\,abcd}\big\{\bT_i^a,\bT_j^b,\bT_k^c,\bT_l^d\big\}\,=\;&24\,\bC_{ijkl}
\nonumber\\
&-12\,c_A\Big[\{\bD_{ij},\bD_{kl}\}+\{\bD_{ik},\bD_{jl}\}+\{\bD_{il},\bD_{jk}\}+C_A\,\Xi_{ijkl}\Big]\,,
\nonumber\\
\Xi_{ijkl}\,=\;&\delta_{ij}\delta_{kl}\,\bD_{ik}+\delta_{ik}\delta_{jl}\,\bD_{ij}+\delta_{il}\delta_{jk}\,\bD_{ij}
\nonumber\\
&-\delta_{ij}\delta_{ik}\,\bD_{il}-\delta_{ij}\delta_{il}\,\bD_{ik}-\delta_{ik}\delta_{il}\,\bD_{ij}-\delta_{jk}\delta_{jl}\,\bD_{ij}\,,
\label{C2-dAhat-contact}\\
\bC_{ijkl}\,=\;&\widehat d_A^{\,abcd}\,\Sym\big(\bT_i^a,\bT_j^b,\bT_k^c,\bT_l^d\big)
\nonumber\\
&+\frac{c_A}{2}\Big[\{\bD_{ij},\bD_{kl}\}+\{\bD_{ik},\bD_{jl}\}+\{\bD_{il},\bD_{jk}\}+C_A\,\Xi_{ijkl}\Big]\,,
\label{C2-C-contact}
\end{align}
for every assignment of the four lines, coincidences included. Equation~\eqref{C2-C-contact} gives the same relation solved for $\bC_{ijkl}$. The contact term $\Xi_{ijkl}$ vanishes unless the four labels take at most two distinct values. For two values $x\neq y$, it is $\bD_{xy}$ if each occurs twice and $-\bD_{xy}$ if one occurs three times. For four equal labels, $\Xi_{xxxx}=-\bD_{xx}=-C_x$. In $\mathrm{SU}(2)$ and $\mathrm{SU}(3)$ the operator $\bC_{ijkl}$ equals $\tfrac13$ and $\tfrac38$ times the bracket in~\eqref{C2-C-contact}, respectively. For four distinct lines the bracket reduces to dipole products,~\eqref{phys:su3-trace-dipoles}, whereas coincident lines require anticommutators and, for the patterns just listed, contact terms,~\eqref{C6-coincident}.

\subsection{Terms of the current and the double sum}
\label{w1-sec-terms}

Inserting \eqref{w1-J-exp} and $\bK(B)^\dagger=(-1)^{|B|-1}\bK(B)$ into \eqref{eq-Jsq-g} gives a double sum over set partitions $\pi=\{B_1,\ldots,B_k\}$ and $\pi'=\{B'_1,\ldots,B'_{k'}\}$ of the soft gluons,
\begin{align}\label{eq-double-sum}
|\bJ_m|^2\,=\!\sum_{\pi,\pi'\in\Pi(\{1,\ldots,m\})}\!(-1)^{|\pi|}\;{\Sym\big(\bK(B_1),\ldots,\bK(B_k)\big)\star\Sym\big(\bK(B'_1),\ldots,\bK(B'_{k'})\big)}\,,
\end{align}
where $(-1)^{|\pi|}$ combines the $(-1)^m$ in \eqref{eq-Jsq-g} with the $(-1)^{m-|\pi|}$ of the conjugate. Expanding each block by \eqref{w1-K-words} expresses the current as a sum of {\it terms}. Each term corresponds to a set partition $\pi$ and a choice of one fixed-first word $w^{(b)}$ per block $B_b$. Following section~\noteref{sec-quartic-networks}{3.5} in~\cite{SoftGluons:II}, we denote a term $t$ by the words of its blocks, $t=w^{(1)}|w^{(2)}|\cdots|w^{(|\pi|)}$. The block order is immaterial, but we list the blocks in decreasing order of size when naming terms. For example, $\bJ[234|1]$ is a term of the partition $1|234$. We write its pairing with $\bJ[243|1]$ as $1|234\times1|243$. Then
\begin{equation}\label{w1-J-terms}
\begin{aligned}
\bJ\,&=\,\sum_t\bJ[t]\,,
\\
\bJ[t]\,&=\,i^{\,m-|\pi|}\!\!\sum_{l_1,\ldots,l_{|\pi|}}\!\varphi_t^{c_1\cdots c_{|\pi|}}\;\Sym\big(\bT_{l_1}^{c_1},\ldots,\bT_{l_{|\pi|}}^{c_{|\pi|}}\big)\;\widehat\Gamma_{l_1}(w^{(1)})\cdots\widehat\Gamma_{l_{|\pi|}}(w^{(|\pi|)})\,,
\\
\varphi_t^{c_1\cdots c_{|\pi|}}\,&=\,\prod_{b=1}^{|\pi|}\varphi_{w^{(b)}}^{c_b}\,,
\end{aligned}
\end{equation}
where the chains of the words are real by \eqref{w1-chain}. Their product, the {\it color tensor} $\varphi_t$, carries the $m$ soft color indices and $|\pi|$ open indices, one per charge. The phase is $\prod_bi^{\,|B_b|-1}=i^{\,m-|\pi|}$. The line labels $l_b$ run over all hard lines independently. Charges on coincident lines need not commute. There are $\sum_\pi\prod_{B\in\pi}(|B|-1)!=m!$ terms, \noteeq{eq-quartic-networks-moebius}{5.1}--\noteeq{eq-quartic-networks-stanley}{5.2} in~\cite{SoftGluons:II}: six for three gluons and twenty-four for four. Since $\varphi_t$ and the chain coefficients are real and a symmetrized product of Hermitian charges is Hermitian, $\bJ[t]^\dagger=(-1)^{m-|\pi|}\bJ[t]$, and
\begin{align}\label{w1-Jsq-pairs}
|\bJ_m|^2\,=\,(-1)^m\sum_{t,t'}\bJ[t]^\dagger\star\bJ[t']\,=\sum_{t,t'}(-1)^{|\pi|}\,\bJ[t]\star\bJ[t']\,,
\end{align}
a sum over ordered pairs of terms ($36$ for three gluons and $576$ for four). Here $\pi$ is the partition of $t$. For a pair $(t,t')$, $\mathcal T_t=\Sym(\bT_{l_1}^{c_1},\ldots,\bT_{l_{|\pi|}}^{c_{|\pi|}})$ and $\mathcal T'_{t'}=\Sym(\bT_{l'_1}^{c'_1},\ldots,\bT_{l'_{|\pi'|}}^{c'_{|\pi'|}})$ denote the two symmetrized products of charges. Let $w^{(b)}$ and $l_b$ denote the words and lines of $t$, and let $w'^{(b)}$ and $l'_b$ denote those of $t'$. Then
\begin{align}\label{w1-monomial}
H_{tt'}\,=\,\Big\langle\,\prod_{b=1}^{|\pi|}\widehat\Gamma_{l_b}(w^{(b)})\,\Big|\,\prod_{b=1}^{|\pi'|}\widehat\Gamma_{l'_b}(w'^{(b)})\Big\rangle
\end{align}
is the {\it kinematic weight} of the pair. Each soft Lorentz index occurs once on each side of the square. The metric contracts the corresponding indices. We call this real, symmetric contraction a {\it monomial}. It includes neither the polarization sign $(-1)^m$ nor the color phases.
For $t\ne t'$ the two orderings $(t,t')$ and $(t',t)$ carry the same monomial after relabeling the summed lines. Their sum gives
\begin{align}\label{w1-hermitian}
&(-1)^m\big(\bJ[t]^\dagger\star\bJ[t']+\bJ[t']^\dagger\star\bJ[t]\big)
\nonumber\\
&\qquad=\,\sum_{\rm lines}H_{tt'}\,\varphi_t^{c}\varphi_{t'}^{c'}\times
\begin{cases}
(-1)^{m+(|\pi|-|\pi'|)/2}\;\big\{\mathcal T_t,\mathcal T'_{t'}\big\}\,, & |\pi|-|\pi'|\ \text{even}\,,\\[0.3em]
(-1)^{m+(|\pi|-|\pi'|-1)/2}\;i\big[\mathcal T_t,\mathcal T'_{t'}\big]\,, & |\pi|-|\pi'|\ \text{odd}\,,
\end{cases}
\end{align}
where the soft color indices are contracted between $\varphi_t$ and $\varphi_{t'}$ and the open indices $c$, $c'$ are contracted with the charges. For $t=t'$ the pair occurs only once. Exchanging the two independently summed tuples of hard labels leaves $H_{tt}$ invariant, so the diagonal contribution equals half the anticommutator expression. The difference $|\pi|-|\pi'|$ has the same parity as the number $2m-|\pi|-|\pi'|$ of structure constants. An even number of structure constants gives an anticommutator and an odd number gives $i$ times a commutator. For complex kinematic weights, as can occur for loop currents or fixed helicities, the more general interference formula~\noteeq{eq-lit-interference-phase}{3.19} in~\cite{SoftGluons:II} applies.

\subsubsection{Color factors of the terms}
\label{w1-sec-structures}
\label{w2-sec-current}

{\bf Three gluons.} The exponential form \eqref{w1-J-exp} of $\bJ_3$ has one summand for each of the five set partitions of $\{1,2,3\}$:
\begin{align}\label{w2-J3-partitions}
\bJ_3\,=\;&\operatorname{Sym}\big(\bK(1),\bK(2),\bK(3)\big)+\operatorname{Sym}\big(\bK(12),\bK(3)\big)+\operatorname{Sym}\big(\bK(13),\bK(2)\big)\nonumber\\*&+\operatorname{Sym}\big(\bK(23),\bK(1)\big)+\bK(123)\,.
\end{align}
The kernels $\bK(B)$ of one, two and three gluons are
\begin{align}\label{w2-K}
\bK(r)&=\sum_i\bT_i^{a_r}\,\mathcal S_i(q_r)\,,
\qquad
\bK(rs)=\sum_i\widehat\Gamma_i(rs)\,\big[\bT_i^{a_r},\bT_i^{a_s}\big]=i\sum_i f^{a_ra_se}\,\bT_i^e\,\widehat\Gamma_i(rs)\,,
\nonumber\\
\bK(123)&=\sum_i\Big(\widehat\Gamma_i(123)\big[\bT_i^{a_1},\bT_i^{a_2},\bT_i^{a_3}\big]+\widehat\Gamma_i(132)\big[\bT_i^{a_1},\bT_i^{a_3},\bT_i^{a_2}\big]\Big)
\nonumber\\
&=i^2\sum_i\Big(\varphi^e_{123}\,\widehat\Gamma_i(123)+\varphi^e_{132}\,\widehat\Gamma_i(132)\Big)\bT_i^e\,,
\end{align}
with the chains \eqref{w1-chain} of the two fixed-first words,
\begin{align}\label{w2-chains}
\varphi^e_{123}\,=\,f^{a_1a_2x}f^{xa_3e}\,,
\qquad
\varphi^e_{132}\,=\,f^{a_1a_3x}f^{xa_2e}\,.
\end{align}
Writing out the symmetrizations gives the six terms of $\bJ_3$, with the three color factors $\bT\bT\bT$, $f\bT\bT$ and $ff\bT$:
\begin{align}
\bJ_3\,=\;&\bJ[1|2|3]+\bJ[12|3]+\bJ[13|2]+\bJ[23|1]+\bJ[123]+\bJ[132]\,,
\nonumber\\
\bJ[1|2|3]\,=\;&\sum_{i,k,l}\Sym\big(\bT_i^{a_1},\bT_k^{a_2},\bT_l^{a_3}\big)\,\mathcal{S}_i(q_1)\,\mathcal{S}_k(q_2)\,\mathcal{S}_l(q_3)\,,
\nonumber\\
\bJ[rs|u]\,=\;&i\sum_{i,k}f^{a_ra_se}\,\Sym\big(\bT_i^{e},\bT_k^{a_u}\big)\,\widehat\Gamma_i(rs)\,\mathcal{S}_k(q_u)\,,
\qquad (rs|u)\in\{(12|3),(13|2),(23|1)\}\,,
\nonumber\\
\bJ[w]\,=\;&-\sum_i \varphi_w^{e}\,\bT_i^e\,\widehat\Gamma_i(w)\,,
\qquad w\in\{123,132\}\,.
\label{w1-J3}
\end{align}
By $\bJ[t]^\dagger=(-1)^{m-|\pi|}\bJ[t]$, $\bJ[1|2|3]$ and $\bJ[w]$ are Hermitian and the three $\bJ[rs|u]$ are anti-Hermitian. For the one-block terms $t=w$, namely $\bJ[123]$ and $\bJ[132]$, the color tensor is a single chain, $\varphi_t=\varphi_w$. The Lorentz index $\mu_r$ of gluon $r$ belongs to the chain coefficient with the label $r$. In the unnormalized braces defined in~\eqref{w1-Sym}, $\bJ[1|2|3]=\tfrac16\sum_{i,k,l}\{\bT_i^{a_1},\bT_k^{a_2},\bT_l^{a_3}\}\,\mathcal S_i(q_1)\,\mathcal S_k(q_2)\,\mathcal S_l(q_3)$ and $\bJ[rs|u]=\tfrac{i}{2}\sum_{i,k}f^{a_ra_se}\{\bT_i^{e},\bT_k^{a_u}\}\,\widehat\Gamma_i(rs)\,\mathcal S_k(q_u)$.

\vskip 5pt
{\bf Four gluons.} The fifteen set partitions of four gluons have five shapes, $1|2|3|4$, $1|2|34$ (six partitions), $12|34$ (three), $1|234$ (four) and $1234$ (one). Choosing a fixed-first word for each block gives the twenty-four terms of $\bJ_4$. The five color factors are $\bT\bT\bT\bT$, $f\bT\bT\bT$, $ff\bT\bT$ split, $ff\bT\bT$ chain and $fff\bT$, \noteeq{eq-quartic-color-structures}{4.12} in~\cite{SoftGluons:II}:
\begin{align}
\bJ[1|2|3|4]\,=\;&\sum_{i,j,k,l}\Sym\big(\bT_i^{a_1},\bT_j^{a_2},\bT_k^{a_3},\bT_l^{a_4}\big)\,\mathcal{S}_i(q_1)\,\mathcal{S}_j(q_2)\,\mathcal{S}_k(q_3)\,\mathcal{S}_l(q_4)\,,
\nonumber\\
\bJ[rs|u|v]\,=\;&i\sum_{i,k,l}f^{a_ra_se}\,\Sym\big(\bT_i^{e},\bT_k^{a_u},\bT_l^{a_v}\big)\,\widehat\Gamma_i(rs)\,\mathcal{S}_k(q_u)\,\mathcal{S}_l(q_v)\,,
\nonumber\\
\bJ[rs|uv]\,=\;&-\sum_{i,k}f^{a_ra_se}f^{a_ua_ve'}\,\Sym\big(\bT_i^{e},\bT_k^{e'}\big)\,\widehat\Gamma_i(rs)\,\widehat\Gamma_k(uv)\,,
\nonumber\\
\bJ[w|v]\,=\;&-\sum_{i,k}\varphi_w^{e}\,\Sym\big(\bT_i^{e},\bT_k^{a_v}\big)\,\widehat\Gamma_i(w)\,\mathcal{S}_k(q_v)\,,
\nonumber\\
\bJ[w]\,=\;&-i\sum_{i}\varphi_w^{e}\,\bT_i^{e}\,\widehat\Gamma_i(w)\,,
\label{w1-J4}
\end{align}
where the labels in each line run over the words listed in table~\ref{w1-tab-J4}. Every two-gluon block carries its single fixed-first word, $rs$ with $r<s$. In $\bJ[w|v]$ the three-gluon block $\{r,s,u\}$, $r<s<u$, carries either $rsu$ or $rus$, and $v$ is the remaining gluon. In $\bJ[w]$ the word $w$ is one of the six words of $\{1,2,3,4\}$ that start with $1$.

\begin{table}[ht]
\centering
\renewcommand{\arraystretch}{1.25}
\begin{tabular}{@{}lllccc@{}}
\toprule
shape & terms $t$ & \begin{tabular}[b]{@{}l@{}}color\\ factor\end{tabular} & $\sharp$ & phase & $\bJ[t]^\dagger$ \\
\midrule
$1|2|3|4$ & $1|2|3|4$ & $\bT\bT\bT\bT$ & 1 & $1$ & $+\bJ[t]$ \\
$1|2|34$ & $12|3|4$, $13|2|4$, $14|2|3$, $23|1|4$, $24|1|3$, $34|1|2$ & $f\bT\bT\bT$ & 6 & $i$ & $-\bJ[t]$ \\
$12|34$ & $12|34$, $13|24$, $14|23$ & $ff\bT\bT$ split & 3 & $-1$ & $+\bJ[t]$ \\
$1|234$ & $123|4$, $132|4$, $124|3$, $142|3$, $134|2$, $143|2$, $234|1$, $243|1$ & $ff\bT\bT$ chain & 8 & $-1$ & $+\bJ[t]$ \\
$1234$ & $1234$, $1243$, $1324$, $1342$, $1423$, $1432$ & $fff\bT$ & 6 & $-i$ & $-\bJ[t]$ \\
\bottomrule
\end{tabular}
\caption{The four-gluon current~\eqref{w1-J4} contains twenty-four terms in the word notation of \S\,\ref{w1-sec-terms}. A term with $|\pi|$ blocks carries the phase $i^{m-|\pi|}$.}
\label{w1-tab-J4}
\end{table}

\subsection{The master identity and the even-charge rule}
\label{C2-sec-master}

The two symmetrized products of charges in each pair need not commute when they share hard lines. The master identity (theorem~\noteref{B3-master-theorem}{3.2} in~\cite{SoftGluons:II}) evaluates these commutators and leaves fully symmetrized products. The even-charge rule then restricts which products can survive in the square.

\vskip 5pt
{\bf Phase of an ordered pair.} By \eqref{w1-J-terms} and $\bJ[t]^\dagger=(-1)^{m-|\pi|}\bJ[t]$, an ordered pair $(t,t')$ of terms with $|\pi|$ and $|\pi'|$ blocks contributes to \eqref{w1-Jsq-pairs}
\begin{align}\label{Jsq-term}
(-1)^m\,\bJ[t]^\dagger\star\bJ[t']\,=\,(-1)^m\,i^{\,|\pi|-|\pi'|}\!\!\sum_{l_1,\ldots,l_{|\pi|}}\,\sum_{l'_1,\ldots,l'_{|\pi'|}}\!\varphi_t^{c_1\cdots c_{|\pi|}}\,\varphi_{t'}^{c'_1\cdots c'_{|\pi'|}}\;\mathcal T_t\,\mathcal T'_{t'}\;H_{tt'}\,,
\end{align}
with $\mathcal T_t$, $\mathcal T'_{t'}$ and $H_{tt'}$ as in \S\,\ref{w1-sec-terms}. The soft color indices $a_1,\ldots,a_m$ are contracted between $\varphi_t$ and $\varphi_{t'}$, and the open indices $c_b$, $c'_b$ are contracted with the charges. To obtain the overall phase, we multiply the conjugate phase $i^{-(m-|\pi|)}$ of $t$ by the phase $i^{\,m-|\pi'|}$ of $t'$. The sign $(-1)^m$ comes from~\eqref{eq-Jsq-g}. We apply the color algebra to the product $\mathcal T_t\mathcal T'_{t'}$. For two gluons the terms are $1|2$ and $12$, with $\bK(12)^\dagger=-\bK(12)$, and the four ordered pairs give
\begin{align}\label{Jsq-2-operator}
|\bJ_2|^2 \,=\,& \Sym\big(\bK(1),\bK(2)\big)\star\Sym\big(\bK(1),\bK(2)\big)
+\Sym\big(\bK(1),\bK(2)\big)\star\bK(12)
\nonumber\\*
&-\bK(12)\star\Sym\big(\bK(1),\bK(2)\big)
-\bK(12)\star\bK(12)\,,
\end{align}
the expansion of $\big(\Sym(\bK(1),\bK(2))-\bK(12)\big)\star\big(\Sym(\bK(1),\bK(2))+\bK(12)\big)$, as \eqref{eq-double-sum} requires.

\vskip 5pt
{\bf The master identity.} Let $G_1,\ldots,G_g$ be groups of elements of an associative algebra over a field of characteristic zero. Each element occupies its own slot, even when several slots have the same value. In our application the elements are charges that may act on the same hard line. Write $\Sym(G_h)$ for the normalized symmetrized product \eqref{w1-Sym} of the elements of $G_h$. Then, by \noteeq{master-identity}{3.10} and \noteeq{thetabar-def}{3.11} in~\cite{SoftGluons:II},
\begin{align}\label{C2-master}
\Sym(G_1)\,\Sym(G_2)\cdots\Sym(G_g)\,=\!\sum_{P\ {\rm mixed}}\!{\Sym\big(\overline{E}(B_1),\ldots,\overline{E}(B_{|P|})\big)}\,,
\end{align}
where the sum runs over the {\it mixed} partitions $P=\{B_1,\ldots,B_{|P|}\}$ of the slots of all groups, in which every block of two or more slots meets at least two groups. For a block $B$ of $s$ slots, $s_h$ of which belong to $G_h$, list the elements in group order as $Z_1,\ldots,Z_s$. Let $U_B$ be the set of the $\prod_hs_h!$ permutations of $1,\ldots,s$ that reorder the elements within each group. Then
\begin{align}\label{C2-Ebar}
\overline{E}(B)\,=\,\frac{1}{\prod_hs_h!}\sum_{u\in U_B}E\big(Z_{u_1}Z_{u_2}\cdots Z_{u_s}\big)\,,
\qquad
\overline{E}(\{Z\})\,=\,Z\,,
\end{align}
where $E$ is the first Eulerian idempotent, which projects a word onto its Lie part (equation~\paperIeq{eulerian-idempotent}{3.19} in~\cite{SoftGluons:I}). For example, $E(Z_1Z_2)=\tfrac12[Z_1,Z_2]$, $E(Z_1Z_2Z_3)=\tfrac13[Z_1,Z_2,Z_3]-\tfrac16[Z_1,Z_3,Z_2]$. For two or more elements, the block factor $\overline{E}(B)$ is a linear combination of nested commutators. It is $\tfrac12[X,Y]$ for one element of each of two groups, and $\tfrac1{12}[X_1,X_2,Y]-\tfrac16[X_1,Y,X_2]$ for two elements $X_1$, $X_2$ of the first group and one element $Y$ of the second. Table~\paperref{tab-thetabar}{1} in~\cite{SoftGluons:II} lists the blocks of up to four elements. For two groups of one element each, \eqref{C2-master} is $XY=\Sym(X,Y)+\tfrac12[X,Y]${ (equation~\paperIeq{color-charge-decomp-2}{2.24} in Paper~I).} In general the identity reorganizes the Poincar\'e--Birkhoff--Witt (PBW) decomposition of each word on the left-hand side. Only mixed partitions occur because the Lie part of a symmetrized word vanishes for a block of two or more slots from a single group.

\vskip 5pt
{\bf Charges.} Apply \eqref{C2-master} with $g=2$ to the product $\mathcal T_t\mathcal T'_{t'}$ in \eqref{Jsq-term}, treating its $|\pi|+|\pi'|$ charges as the elements. A linear combination of nested commutators of $s\ge2$ charges vanishes unless all $s$ charges act on the same hard line. On a single line the result is linear in the charge. In particular, a left-nested commutator of $s$ charges on line $l$ is $i^{\,s-1}$ times a real chain of structure constants contracted with a single charge $\bT_l^e$, as in \eqref{w1-K-words}. Every pair $(t,t')$ therefore becomes a sum of terms with $n_T$ blocks, $1\le n_T\le |\pi|+|\pi'|$. Each term contains a fully symmetrized product $\Sym(\bT_{l_1}^{e_1},\ldots,\bT_{l_{n_T}}^{e_{n_T}})$, with independent sums over the lines, including coincidences. The charges contract with an invariant tensor built from $\varphi_t$, $\varphi_{t'}$ and the chains of the merged blocks. The remaining factors are a rational coefficient, the monomial $H_{tt'}$ evaluated with the line labels of the merged charges identified, and the phase
\begin{align}\label{C2-phase}
(-1)^m\,i^{\,|\pi|-|\pi'|}\,i^{\,|\pi|+|\pi'|-n_T}\,=\,(-1)^{m+|\pi|}\,i^{-n_T}\,,
\end{align}
\noteeq{eq-mixed-pbw-phase}{3.20} in~\cite{SoftGluons:II}, which is real for even $n_T$ and imaginary for odd $n_T$.

\vskip 5pt
{\bf The even-charge rule.} At real momenta away from poles the chain coefficients are real. The metric contraction and the sum over physical polarizations both give real symmetric tensors. Each fully symmetrized product of Hermitian charges is Hermitian, whereas the phase above is imaginary for odd $n_T$. Such terms must cancel in the Hermitian square. The reversal symmetry of the block factors pairs each contribution with that from the reversed ordering $(t',t)$ (theorem~\noteref{B3-parity}{3.3} and equation~\noteeq{parity}{3.21} in~\cite{SoftGluons:II}). Thus at arbitrary multiplicity the fully symmetrized expansion of the tree-level square contains only even numbers of charges. The rule excludes a single tripole $\bF_{ikl}=f^{abc}\Sym(\bT_i^a,\bT_k^b,\bT_l^c)$ but allows a pair of tripoles.

\subsection{Coefficient functions}
\label{sec-coefficient-functions}

We write a monomial~\eqref{w1-monomial} as a product of chain coefficients in which every gluon label occurs twice and the two indices with the same label are contracted: $\widehat\Gamma_i(12)\,\mathcal{S}_k(q_3)\;\widehat\Gamma_i(123)\equiv\widehat\Gamma_i^{\mu_1\mu_2}(12)\,\mathcal{S}_k^{\mu_3}(q_3)\,\widehat\Gamma_{i\,\mu_1\mu_2\mu_3}(123)$, and $\mathcal{S}_i(q_1)\,\mathcal{S}_i(q_1)=s_{ii}(1)$ is the mass term in~\eqref{w1-W1}.

\subsubsection{Lorentz contraction in \texorpdfstring{$D$}{D} dimensions}
\label{w1-sec-lorentz}

The color reduction determines rational coefficients of the monomials without expanding the chain tensors. We contract the Lorentz indices with FORM~\cite{Vermaseren:2000nd}, keeping the dimension symbolic, $g^{\alpha}{}_{\alpha}=D$. For four gluons we need $24$ such tensors, one per fixed-first word on each nonempty subset of the four labels. Relabeling the canonical word of each length supplies all of them. The soft momenta are light-like, $q_r^2=0$, and an explicit mass factor arises when the Lorentz contractions produce $p_i\cdot p_i=m_i^2$.

\vskip 5pt
{\bf Polynomial dependence on $D$.} The contracted monomial is a rational function of the scalar products $p_i\cdot p_k$, $p_i\cdot q_r$, $q_r\cdot q_s$ and a polynomial in $D$. The chain coefficients do not contain $D$, and a factor $D$ arises only from a closed loop of metric tensors, $g^{\mu_{r_1}\mu_{r_2}}g_{\mu_{r_2}\mu_{r_3}}\cdots g_{\mu_{r_n}\mu_{r_1}}=D$, with the metrics taken alternately from the two sides of the contraction. Each chain coefficient carries one index per gluon in its word, so a metric in that coefficient joins two distinct gluons in the block. Each loop thus uses at least two gluon labels. Different loops use disjoint sets of labels because each gluon index occurs only once on each side. A monomial of $m$ gluons thus has degree at most $\lfloor m/2\rfloor$ in $D$. This bound also holds for the coefficients of $|\bJ_m|^2$ and $\bW_m$. The color reduction is independent of $D$, and each product subtracted for a partition $\pi=\{B_1,\ldots,B_k\}$ has degree at most $\sum_{j=1}^k\lfloor|B_j|/2\rfloor\le\lfloor m/2\rfloor$.

Some color structures satisfy sharper bounds (appendix~\ref{app-degree-D}). The degrees in $D$ of $\mathcal{S}^{\rm D}_{4,ik}$, $\mathcal{S}^{\rm Q}_{4,iklm}$ and $\mathcal{S}^{\rm C}_{4,iklm}$ are at most $2$, $1$ and $1$, respectively. The corresponding bounds for the two-parton functions $w^{(4)[2]}_{BC}$ and $w^{(4)[4]}_{BC}$ of \S\,\ref{sec-two-partons} are $2$ and $1$, respectively. At three gluons the dipole function is at most linear in $D$ and the quadrupole function is independent of $D$. All these bounds are saturated for general hard masses.

\vskip 5pt
{\bf Scaling.} A chain coefficient of a block $B$ is homogeneous of degree $-|B|$ in the soft momenta and of degree zero in its hard momentum (\S\,\ref{w1-sec-current}). Each side of a monomial contains every gluon label once, and the color reduction and the subtraction of the lower correlations combine only monomials involving the same gluons. Every coefficient function $\mathcal{S}^\Omega_{m,I}$ of $\bW_m$ is therefore homogeneous of degree $-2m$ in the soft momenta and of degree zero in each hard momentum separately,
\begin{equation}\label{C2-scaling}
\mathcal{S}^\Omega_{m,I}(\tau q_1,\ldots,\tau q_m;\,\zeta_1p_1,\ldots,\zeta_np_n;\,D)\,=\,\tau^{-2m}\,\mathcal{S}^\Omega_{m,I}(q_1,\ldots,q_m;\,p_1,\ldots,p_n;\,D)\,,
\end{equation}
for all nonzero $\tau$ and $\zeta_i$, where the masses $m_i^2=p_i^2$ are rescaled with the momenta.

\vskip 5pt
{\bf Polarization counting.} The explicit factors of $D$ arise from traces of the metric used in the polarization sums. Conventional dimensional regularization gives $D-2=2-2\epsilon$ physical polarizations per gluon. For the tree-level soft currents in dimensional reduction or the four-dimensional helicity scheme, one sets $D=4$ in these explicit factors, retaining the dimensionally regulated phase space~\cite{Catani:2019nqv}. Sections~\ref{w2-sec-scalar} and~\ref{w3-sec-ddim} describe the reduction to scalar products for three and four gluons, respectively.

\subsubsection{Reduction by Bose symmetry}
\label{w1-sec-seeds}

Let $\mathcal{S}$ be one of the coefficient functions $\mathcal{S}^\Omega_{m,I}$ of $\bW_m$ in the basis \eqref{w1-Qnote}--\eqref{w1-basis-C}, with its labels suppressed. It is a sum $\sum c\,M$ of monomials $M=\prod\widehat\Gamma_{l}(w)$, in which every gluon label occurs in two words, one on each side of the square. A permutation $\sigma$ of the soft gluons acts on $M$ by relabeling the letters of its words (\S\,\ref{w1-sec-current}). Let ${\rm canon}(M)$ be a fixed representative of the $\mathfrak{S}_m$ orbit of $M$, the same for all monomials of the orbit, and define the {\it seed}
\begin{align}\label{w1-seed}
\mathcal{S}_{\rm seed}\,=\,\frac{1}{m!}\sum c\;{\rm canon}(M)\,,
\qquad\text{so that}\qquad
\sum_{\sigma\in\mathfrak{S}_m}\sigma\big(\mathcal{S}_{\rm seed}\big)\,=\,\frac1{m!}\sum_{\sigma\in\mathfrak{S}_m}\sigma(\mathcal{S})\,,
\end{align}
with one monomial per $\mathfrak{S}_m$ orbit. We sum the coefficients within each orbit and omit orbits for which the sum vanishes. Bose symmetry of the squared current implies, by the recursion~\eqref{W-recursion}, that $\bW_m$ is symmetric in the gluon momenta. Since the color operators are independent of these momenta, we may replace each coefficient by its average $\frac1{m!}\sum_\sigma\sigma(\mathcal S)=\sum_\sigma\sigma(\mathcal S_{\rm seed})$. The individual coefficients can change under this replacement, but their projections onto formally independent color operators, which we call their {\it operator content}, remain unchanged.

\vskip 5pt
{\bf Uniqueness of the operator content.} Neither the operators nor the monomials in~\eqref{eq-W4-note} are linearly independent. The chain coefficients obey the Jacobi relations of \S\,\ref{w1-sec-current} (written out for two and three gluons in~\eqref{w1-gamma-rel}) and the reversal relation $\widehat\Gamma_x(\bar w)=(-1)^{|w|-1}\widehat\Gamma_x(w)$ for the reversed word $\bar w$. The dipole is symmetric, $\bD_{ik}=\bD_{ki}$. The quadrupole obeys the symmetries and the Jacobi relation~\noteeq{eq-quadrupole-symmetries}{2.12}--\noteeq{eq-quadrupole-jacobi}{2.13} in~\cite{SoftGluons:II} even when its labels coincide. The quartic operator $\bC_{iklm}$ is totally symmetric. Despite these relations, the operator content is unique. For four hard lines there are $65$ formally independent operators: the $10$ dipoles $\bD_{ik}$ with $i\le k$, the $20$ quadrupoles that remain independent modulo the symmetries and the Jacobi relation (coincidences included), and the $35$ quartic operators labeled by the multisets of four lines. Agreement in all these formal coefficients suffices for operator equality, even if additional relations hold in a particular representation. For the two-parton projections of \S\,\ref{sec-two-partons} we compare scalar functions directly.

\vskip 5pt
To construct the seeds we identify monomials related by permutations of soft labels, keeping the hard-line slots fixed. Sections~\ref{w2-sec-ddim} ($m=3$) and~\ref{w3-sec-compact} ($m=4$) give the monomial counts before and after this step. The compact forms in \S\S\,\ref{w2-sec-compact} and~\ref{w3-sec-compact} and appendix~\ref{app-compact4} also exploit the Jacobi relations~\eqref{w1-gamma-rel}.

\vskip 5pt
{\bf Orbit-sum form.} Since every $\bW_m$ is symmetric under permutations of the gluon labels, we express the results as orbit sums,
\begin{align}\label{orbit-form}
\bW_m \,=\, \sum_{\rm reps}\ c_{\rm rep}\!\!\sum_{\sigma\in\mathfrak{S}_m}\!\sigma\big[\,\text{rep}\,\big]\,,
\end{align}
in which each representative term, an operator of the basis \eqref{w1-Qnote}--\eqref{w1-basis-C} times a monomial, is summed over all $m!$ permutations $\sigma$ of the gluon labels. The permutation acts on the gluon labels inside the monomial (\S\,\ref{w1-sec-current}). We sum the hard-line labels independently. If several permutations leave a representative invariant, the sum counts it once for each of them, and its $c_{\rm rep}$ is correspondingly smaller. The seeds give one representation of the form \eqref{orbit-form}, with one monomial per orbit. The minimal compact forms of \S\,\ref{sec-C6} provide others. In the second derivation of $\bW_4$ the coefficients of the representatives are read off by exact linear algebra (\S\,\ref{C5-sec-subtraction}, appendix~\ref{C-app-readout}).

\vskip 5pt
{\bf The class of compact forms.} The Jacobi relations can further reduce the number of orbit sums. To make the question of minimality precise we specify the allowed monomials and symmetries for four gluons.
\begin{itemize}[leftmargin=2.2em, itemsep=0.15em, topsep=0.2em]
\item A {\it side} is a set partition of $\{1,2,3,4\}$ with an arbitrary word and a hard line assigned to each block. The line is drawn from the labels of the operator ($i,k$ for $\bD_{ik}$; $i,k,l,m$ for $\bQ_{iklm}$ and $\bC_{iklm}$) or from $\{B,C\}$ for the two-parton functions. A word and its reverse are identified, with the sign of the reversal relation.
\item A {\it candidate monomial} is the full contraction of two sides, each containing every gluon once. Such monomials arise from pairs of terms in the current when we lift the fixed-first restriction on the words. For the operator functions every label of the operator must occur among the lines of the monomial.
\item We count {\it orbit sums} of candidate monomials under $\mathfrak{S}_4$ acting on the gluons, combined with the symmetry of the line labels: $i\leftrightarrow k$ for $\mathcal{S}^{\rm D}_4$, all permutations of $i,k,l,m$ for $\mathcal{S}^{\rm C}_4$, the signed group of order eight generated by the symmetries of the quadrupole (\noteeq{eq-quadrupole-symmetries}{2.12} in~\cite{SoftGluons:II}) for $\mathcal{S}^{\rm Q}_4$, and $B\leftrightarrow C$ for the two-parton functions. For the operator functions the sum over the lines in~\eqref{eq-W4-note} carries out the line symmetrization, so only the sum over $\mathfrak{S}_4$ is written out. For the two-parton functions, the image under $B\leftrightarrow C$ is part of the orbit sum and is written explicitly as `$+(B\leftrightarrow C)$'. Orbit sums that vanish identically because the monomial is mapped to minus itself are discarded.
\item A {\it representation} of a function is a rational linear combination of such orbit sums that has the same operator content as the function (for the two-parton functions, the same value). Its length is the number of orbit sums with nonzero coefficient.
\end{itemize}
For both three and four gluons we count orbit sums. Each representative stands for up to $m!$ monomials (up to $2\cdot4!$ for the two-parton functions). The counts therefore depend on the orbit group, and every minimal length is stated together with the class in which it is minimal.

\section{One, two and three soft gluons}\label{sec-C3}

To extract $\bW_4$ as an operator, we must perform the lower-order subtractions on the same color space. This distinction already matters at two gluons, where an expression valid on hard color singlets can omit terms proportional to the total color charge. At three gluons we show how the compact representation in orbit sums reproduces the known correlation on the full color space.

\subsection{One and two soft gluons}
\label{sec-W12}

The partitions $(r)(s)$ and $(rs)$ on the two sides of the square give the four terms of~\eqref{eq-double-sum} displayed in~\eqref{Jsq-2-operator}. Subtracting $\Sym(\bW(r),\bW(s))$, with the single-gluon squares in~\eqref{w1-W1}, leaves a sum of dipoles with one power of $C_A$,
\begin{align}
\bW_2(rs)\,=\;&C_A\sum_{i,k}\bD_{ik}\,\widetilde{\mathcal S}^{\rm D}_{2,ik}(rs)\,=\,C_A\sum_{i,k}\bD_{ik}\,\mathcal S^{\rm D}_{2,ik}(rs)\,,
\label{W2}\\
\widetilde{\mathcal S}^{\rm D}_{2,ik}(rs)\,=\;&\!\!\sum_{\sigma\in\mathfrak S_{\{r,s\}}}\!\!\sigma\Big[\,\mathcal S_i(q_1)\,\mathcal S_k(q_2)\;\widehat\Gamma_i(12) -\tfrac{1}{2}\,\mathcal S_i(q_1)\,\mathcal S_k(q_2)\;\mathcal S_i(q_1)\,\mathcal S_i(q_2)
\nonumber\\&\hspace{6.5em}+\tfrac{1}{4}\,\mathcal S_i(q_1)\,\mathcal S_k(q_2)\;\mathcal S_i(q_2)\,\mathcal S_k(q_1) +\tfrac{1}{2}\,\widehat\Gamma_k(12)\;\widehat\Gamma_i(12)
\nonumber\\&\hspace{6.5em}+\tfrac{1}{8}\,\mathcal S_k(q_1)\,\mathcal S_k(q_2)\;\mathcal S_i(q_1)\,\mathcal S_i(q_2)\,\Big]\,.
\label{w2-W2}
\end{align}
The monomials are written as in \eqref{w1-monomial}, with the eikonal vector $\mathcal S_i(q_r)$ and the two-gluon chain coefficient $\widehat\Gamma_i(12)$ in~\eqref{w1-kernels12}, where we read $1,2$ as $r,s$. The same function arises in the three-gluon square, where the terms $C_A\{\bD,\bD\}$ add up to the symmetrized products of this $\bW_2$ with $\bW_1$,~\eqref{w2-DD}.

The two-gluon chain coefficient \eqref{w1-kernels12} is
\begin{align}\label{w2-gamma12-abc}
&\widehat\Gamma_i^{\mu_1\mu_2}(12)\,=\,a_i\,p_i^{\mu_1}p_i^{\mu_2}+b_i\big(p_i^{\mu_1}q_1^{\mu_2}-q_2^{\mu_1}p_i^{\mu_2}\big)+c_i\,g^{\mu_1\mu_2}\,,
\nonumber\\*
&a_i=\frac{x_{i2}-x_{i1}}{2\,x_{i1}x_{i2}x_{i,12}}\,,\quad b_i=\frac{2}{x_{i,12}\,s_{12}}\,,\quad c_i=\frac{x_{i2}-x_{i1}}{x_{i,12}\,s_{12}}\,,
\end{align}
and the scalar representative of $\bW_2$ is
\begin{align}\label{w2-W2-scalar}
\bW_2(12)\,=\;&C_A\sum_{i,k}\bD_{ik}\,\mathcal S^{\rm D}_{2,ik}(12)\,,\qquad \mathcal S^{\rm D}_{2,ik}(12)\,=\,R_{ik}+F_{ik;i}-F_{ik;k}+G_{ik}\,,
\nonumber\\
R_{ik}\,=\;&\tfrac34\,s_{ik}(1)s_{ik}(2)-\tfrac14\big[s_{ii}(1)+s_{kk}(1)\big]s_{ik}(2)-\tfrac14\big[s_{ii}(2)+s_{kk}(2)\big]s_{ik}(1)\,,
\nonumber\\
F_{ik;l}\,=\;&\frac{a_l\,(p_i\newcdot p_l)(p_k\newcdot p_l)+b_l\big[(p_i\newcdot p_l)\,x_{k1}-x_{i2}\,(p_k\newcdot p_l)\big]+c_l\,p_i\newcdot p_k}{x_{i1}\,x_{k2}}\,,
\nonumber\\
G_{ik}\,=\;&a_ia_k\,(p_i\newcdot p_k)^2+(p_i\newcdot p_k)\big[a_ib_k(x_{i1}-x_{i2})+b_ia_k(x_{k1}-x_{k2})\big]+a_ic_k\,m_i^2+c_ia_k\,m_k^2
\nonumber\\
&-b_ib_k\,(x_{i2}x_{k1}+x_{i1}x_{k2})+b_ic_k\,(x_{i1}-x_{i2})+c_ib_k\,(x_{k1}-x_{k2})+D\,c_ic_k\,.
\end{align}
Its three parts are the contracted monomials with four eikonal vectors ($R$), with one two-gluon chain coefficient ($F$) and with two ($G$). In the notation introduced in \eqref{w1-monomial}, $F_{ik;l}=\mathcal S_i(q_1)\,\mathcal S_k(q_2)\;\widehat\Gamma_l(12)$ and $G_{ik}=\widehat\Gamma_i(12)\;\widehat\Gamma_k(12)$. Contracting the five monomials in \eqref{w2-W2} instead gives the function $\widetilde{\mathcal S}^{\rm D}_{2,ik}(12)$, which differs from $\mathcal S^{\rm D}_{2,ik}(12)$ by
\begin{align}\label{C3-W2-reps}
\widetilde{\mathcal S}^{\rm D}_{2,ik}(12)-\mathcal S^{\rm D}_{2,ik}(12)\,=\,F_{ik;k}-F_{ki;i}+\frac14\sum_{(r,s)=(1,2),(2,1)}\big[s_{kk}(r)-s_{ii}(r)\big]\,s_{ik}(s)\,;
\end{align}
the term $-F_{ki;i}$ is the image under $1\leftrightarrow2$ of the first monomial of \eqref{w2-W2}, by $\widehat\Gamma_i(21)=-\widehat\Gamma_i(12)$ with exchanged slots. Because $\bD_{ik}$ is symmetric, only $\mathcal S^{\rm D}_{2,(ik)}=\tfrac12(\mathcal S^{\rm D}_{2,ik}+\mathcal S^{\rm D}_{2,ki})$ contributes to $\bW_2$. The two representatives have the same symmetric part, including at $i=k$. We use~\eqref{w2-W2-scalar} with $1,2$ replaced by $r,s$ for $r<s$. Exchanging the gluons changes only the antisymmetric part in $i,k$.

On color singlets $\bW_2$ is the two-gluon correlation of Catani and Grazzini~\cite{Catani:1999ss} with the mass terms in~\cite{Czakon:2011ve}, written in~\cite{Catani:2019nqv} as $\bW_2^{\rm CCT}=-C_A\sum_{i,k}\bT_i\cdot\bT_k\,\mathcal S^{\rm CCT}_{ik}(q_1,q_2)$, \ccteq{S2}{4.12}--\ccteq{S2m}{4.14} there. Unlike the change of representative in~\eqref{C3-W2-reps}, this comparison leaves a contribution on the full color space for generic kinematics. For any hard lines $i,k$, including coincident lines, the following relations hold identically in the scalar products, the masses and $D$ for $q_r^2=0$,
\begin{align}
&\mathcal S^{\rm D}_{2,(ik)}(12)+\mathcal S^{\rm CCT}_{ik}(q_1,q_2)\,=\,g_i+g_k\,,
\qquad
g_i\,=\,\frac{m_i^2}{4\,q_1\newcdot q_2\;x_{i1}\,x_{i2}}+\frac{D-4}{8\,(q_1\newcdot q_2)^2}\,,
\label{cctcmp:double-kernel}\\*
&\bW_2-\bW_2^{\rm CCT}\,=\,2C_A\Big(\sum_ig_i\,\bT_i\Big)\newcdot\Big(\sum_k\bT_k\Big)\,,
\label{w2-W2-diff}
\end{align}
where the second line follows from the first through $\sum_{i,k}\bD_{ik}\,(g_i+g_k)=2\big(\sum_ig_i\,\bT_i\big)\cdot\big(\sum_k\bT_k\big)$. The difference is a multiple of the total color charge and vanishes on color singlets. The mass term in $g_i$, omitted below (4.14) in~\cite{Catani:2019nqv}, is the first term of~(B.9) in~\cite{Czakon:2011ve}. The term of order $\epsilon$ is also present for massless hard partons, for which $\bW_2$ and the operator of Catani and Grazzini, (4.13) in~\cite{Catani:2019nqv}, coincide on the full color space only in $D=4$.

\subsection{Three soft gluons}
\label{sec-W3}

The connected correlation of three soft gluons, derived in \S\,\ref{w2-sec-regroup}, is
\begin{align}\label{eq-W3-note}
\bW_3\,=\,C_A^2\sum_{i,k}\bD_{ik}\,\mathcal S^{\rm D}_{3,ik}(123)+\sum_{i,k,l,m}\bQ_{iklm}\,\mathcal S^{\rm Q}_{3,iklm}(123)\,.
\end{align}
In the operator basis of \S\,\ref{w1-sec-conventions} it contains the maximally non-abelian dipole and the ordered quadrupole \eqref{w1-Qnote}, with no tripole and no product of lower correlations.

\vskip 5pt
\phantomsection{\bf The compact form of $\bW_3$.}\label{w2-sec-compact}
Using the orbit sums defined in \S\,\ref{w1-sec-seeds}, we find
\begin{empheq}[box=\fbox]{align}\label{eq-W3-compact}
\mathcal S^{\rm D}_{3,ik}(123)\,=\!\sum_{\sigma\in\mathfrak{S}_3}\!\sigma\Big[\;
&\quad -\tfrac{1}{4}\,\widehat\Gamma_i(123)\,\widehat\Gamma_k(123) \nonumber\\
&\quad +\tfrac{1}{2}\,\widehat\Gamma_i(12)\,\mathcal S_k(q_3)\,\big(\widehat\Gamma_k(123) -\widehat\Gamma_i(123)\big) \nonumber\\
&\quad +\tfrac{1}{4}\,\widehat\Gamma_i(123)\,\mathcal S_i(q_1)\,\big(\mathcal S_k(q_2) -\mathcal S_i(q_2)\big)\,\mathcal S_k(q_3) \nonumber\\
&\quad +\tfrac{1}{4}\,\widehat\Gamma_i(12)\,\mathcal S_i(q_1)\,\widehat\Gamma_k(23)\,\big(\mathcal S_k(q_3) -\mathcal S_i(q_3)\big) \nonumber\\
&\quad +\tfrac{1}{4}\,\widehat\Gamma_i(12)\,\widehat\Gamma_i(13)\,\mathcal S_i(q_2)\,\mathcal S_k(q_3) \nonumber\\
&\quad -\tfrac{1}{8}\,\widehat\Gamma_i(12)\,\mathcal S_i(q_3)\,\widehat\Gamma_k(13)\,\mathcal S_k(q_2) \nonumber\\
&\quad +\widehat\Gamma_i(12)\,\widehat\Gamma_k(12)\,\big(\tfrac{1}{4}\,s_{ii}(3) -\tfrac{3}{8}\,s_{ik}(3)\big) \nonumber\\
&\quad +\tfrac{1}{4}\,\widehat\Gamma_i(12)\,\widehat\Gamma_i(12)\,s_{ik}(3) \nonumber\\
&\quad +\widehat\Gamma_i(12)\,\mathcal S_i(q_1)\,\mathcal S_k(q_2)\,\big(\tfrac{3}{8}\,s_{ii}(3) -\tfrac{7}{8}\,s_{ik}(3) +\tfrac{1}{4}\,s_{kk}(3)\big) \nonumber\\
&\quad +s_{ik}(3)\,\big(-\tfrac{1}{6}\,s_{ii}(1)\,s_{ii}(2) +\tfrac{5}{12}\,s_{ii}(1)\,s_{ik}(2)\big) \nonumber\\
&\quad -\tfrac{31}{144}\,s_{ik}(1)\,s_{ik}(2)\,s_{ik}(3) \nonumber\\
&\quad -\tfrac{1}{16}\,s_{ii}(1)\,s_{ik}(2)\,s_{kk}(3)
\;\Big]\,,
\\[0.9em]
\label{w2-SQ}
\mathcal S^{\rm Q}_{3,iklm}(123)\,=\!\sum_{\sigma\in\mathfrak{S}_3}\!\sigma\Big[\;
&\quad \big(\tfrac{1}{3}\,\widehat\Gamma_i(123) -\tfrac{1}{2}\,\widehat\Gamma_i(12)\,\mathcal S_i(q_3)\big)\,\mathcal S_k(q_1)\,\mathcal S_l(q_2)\,\mathcal S_m(q_3) \nonumber\\
&\quad +\tfrac{1}{2}\,\widehat\Gamma_i(12)\,\mathcal S_k(q_1)\,\big(\widehat\Gamma_l(23) -\mathcal S_l(q_2)\,\mathcal S_l(q_3)\big)\,\mathcal S_m(q_3) \nonumber\\
&\quad -\tfrac{7}{24}\,s_{ik}(1)\,s_{il}(2)\,s_{lm}(3)
\;\Big]\,.
\end{empheq}
The dipole and quadrupole functions contain $19$ and $5$ orbit sums, respectively. Each sum runs over all six permutations of the soft labels. We use~\eqref{w1-gamma-rel} to return to the fixed-first basis and contract the Lorentz indices separately in each term. In $\tfrac12\,\widehat\Gamma_i(12)\,\mathcal S_k(q_1)\big(\widehat\Gamma_l(23)-\mathcal S_l(q_2)\,\mathcal S_l(q_3)\big)\,\mathcal S_m(q_3)$, for instance, the gluon 2 index in $\widehat\Gamma_l(23)$ or $\mathcal S_l(q_2)$ is contracted with $\widehat\Gamma_i(12)$, and that of gluon 3 with $\mathcal S_m(q_3)$. For massless hard partons the six terms with a mass factor $s_{xx}(r)$ vanish. The hard-line sums project the two functions onto the symmetries of their respective color operators. With the fully symmetrized quadrupole $\bQsym_{iklm}$ in place of $\bQ_{iklm}$, only the dipole function changes, as in~\eqref{w3-SD-relation} (\S\,\ref{w1-sec-exp}).

\vskip 5pt
{\bf Minimality.} The forms \eqref{eq-W3-compact}--\eqref{w2-SQ} are minimal in the three-gluon version of the class defined in \S\,\ref{w1-sec-seeds}. This class consists of orbit sums of candidate monomials in the chain coefficients $\widehat\Gamma_i(w)$. Each side of the square is a set partition of $\{1,2,3\}$ with arbitrary words. The class contains $27$ orbit sums for the dipole and $20$ for the quadrupole. Their operator contents (\S\,\ref{w1-sec-seeds}), with the color operators taken modulo $\bD_{ik}=\bD_{ki}$ and the symmetries and the Jacobi relation of $\bQ$, \noteeq{eq-quadrupole-symmetries}{2.12}--\noteeq{eq-quadrupole-jacobi}{2.13} in~\cite{SoftGluons:II}, span spaces of dimension $23$ and $15$. Collecting the contributions to $\bW_3$ from the nine classes of color graphs (\S\,\ref{w2-sec-regroup}) gives $22$ nonvanishing dipole orbit sums under $\mathfrak S_3$.

All four dipole relations follow from~\eqref{w1-gamma-rel}. On each hard line the three chain coefficients, one per middle letter, sum to zero. One relation makes $\sum_\sigma\sigma[\widehat\Gamma_i(213)\,\mathcal S_k(q_1)\,\mathcal S_k(q_2)\,\mathcal S_k(q_3)]$ vanish. Each of the other three relations eliminates one of two orbits that differ only in the middle letter of a three-gluon chain coefficient. Hence $\mathcal S^{\rm D}_3$ requires at least $19$ orbit sums. Eight choices of support attain this minimum. For the quadrupole, two representations achieve the minimum of five orbit sums. The second follows from~\eqref{w2-SQ} by replacing $-\tfrac12\,\widehat\Gamma_i(12)\,\mathcal S_i(q_3)\,\mathcal S_k(q_1)\,\mathcal S_l(q_2)\,\mathcal S_m(q_3)$ with $+\tfrac14\,\widehat\Gamma_i(12)\,s_{ik}(3)\,\mathcal S_l(q_1)\,\mathcal S_m(q_2)$ using the Jacobi relation for $\bQ$. Appendix~\ref{v2minimal:three} gives the ranks and minimal supports obtained by exact linear algebra over the rationals.

Minimality depends on the class and in particular on the basis $\widehat\Gamma_i(w)$. Adding the monomials $\widehat\Gamma_x(12)\,\widehat\Gamma_y(23)\,\widehat\Gamma_z(13)$, which cannot be split into two set partitions, leaves the result unchanged because all their orbit sums vanish by a sign symmetry. Appendix~\ref{v2minimal:three} gives the corresponding bounds when the CCT three-gluon function replaces the chain coefficients.

\vskip 5pt
\phantomsection{\bf Equality on the full color space.}\label{w2-sec-cct}
We can compare the connected three-gluon correlations before projection onto a singlet. The triple current in equations~\ccteq{J123}{3.1}--\ccteq{gamma123}{3.7} in~\cite{Catani:2019nqv} has the reduced form used here. We denote its kinematic function $\gamma^{\rm CCT}_i(q_r,q_s;q_u)$ by $G^{\rm CCT}_i(rs|u)$. Appendix~\ref{w2-app-kernels} gives the change of basis to our chain coefficients. With the same index order for the quadrupole~\eqref{w1-Qnote}, we obtain
\begin{align}\label{w2-cct}
&C_A^2\sum_{i,k}\bD_{ik}\,\mathcal S^{\rm D}_{3,ik}(123)+\sum_{i,k,l,m}\bQ_{iklm}\,\mathcal S^{\rm Q}_{3,iklm}(123)
\nonumber\\*
&\qquad=\,-C_A^2\sum_{i,k}\bT_i\newcdot\bT_k\,\mathcal S^{\rm CCT}_{ik}(q_1,q_2,q_3)+\sum_{i,m,k,l}\bQ_{imkl}\,\mathcal S^{\rm CCT}_{imkl}(q_1,q_2,q_3)
\end{align}
as an operator identity on the full color space for massive or massless hard partons in $D$ dimensions. The right-hand side uses the CCT decomposition~\ccteq{3cordq}{5.4}--\ccteq{3corquad}{5.6} and functions~\ccteq{osik3g}{5.7} and~\ccteq{simkl}{5.20} in~\cite{Catani:2019nqv}. To prove equality, it suffices to compare the $30$ formal coefficients on four lines. Indeed, each operator involves at most four lines, and only their momenta enter its coefficient. Reducing the quadrupoles by their symmetries and the Jacobi identity leaves $20$ such operators alongside $4$ Casimirs and $6$ dipoles. All $30$ coefficients agree symbolically as rational functions of the scalar products, the masses and $D$. This agreement holds both for the compact form~\eqref{eq-W3-compact}--\eqref{w2-SQ} and for the functions derived with the master identity~\eqref{C2-master} (\S\,\ref{sec-W4}), including the sums of their seeds over all six permutations (\S\,\ref{w2-sec-ddim}).

The equality of the connected correlations does not imply equality of the complete three-gluon squares on the full color space. By the partition formula, the difference from the CCT square, equation~\ccteq{J3sq}{5.1}, is a sum of symmetrized products of~\eqref{w2-W2-diff} with $\bW_1$. The two-gluon difference annihilates singlets and $\bW_1$ preserves the singlet subspace. Both orderings therefore vanish on singlets.

\subsection{Contracted functions}
\label{sec-W3-functions}

\vskip 5pt
\label{w2-sec-ddim}
We keep $D$ symbolic (\S\,\ref{w1-sec-lorentz}) and treat $p_i\cdot p_k$ for $i\ne k$, $m_i^2=p_i^2$, $p_i\cdot q_r$ and $q_r\cdot q_s$ for $r\ne s$ as independent variables, with $q_r^2=0$.

We evaluate~\eqref{eq-W3-compact}--\eqref{w2-SQ} with all six permutations and compare the result with a contraction based on the master identity~\eqref{C2-master}. Before Bose symmetrization and expansion in scalar products, the PBW reduction gives $105$ dipole and $37$ quadrupole monomials in the chain coefficients. Combining terms in the same $\mathfrak S_3$ orbit reduces these numbers to $56$ and $23$ in the seeds (\S\,\ref{w1-sec-seeds}). The contracted functions are rational in the scalar products, with denominators built from products of $x_{ir}$, $x_{i,rs}$, $x_{i,123}$, $q_r\cdot q_s$ and $s_{123}$. Every term is homogeneous of degree $-3$ in the scalar products. In both representations the dipole functions are linear in $D$ and the quadrupole functions do not depend on $D$ (\S\,\ref{w1-sec-lorentz}, appendix~\ref{app-degree-D}). The masses $m_i^2$ enter polynomially, through the mass factors $s_{xx}(r)$ and through same-line contractions of chain coefficients. Setting $m_i^2=0$ gives the functions for massless hard partons.

\vskip 5pt
{\bf The coefficient functions in scalar products.}\label{w2-sec-scalar}
The following contractions suffice to evaluate every term of~\eqref{eq-W3-compact}--\eqref{w2-SQ} directly in scalar products and $D$. We use $s_{ik}(r)$ in~\eqref{w1-W1} for the contraction of two eikonal vectors with the same soft label.

Every term on one side of the three-gluon square is a linear combination of two types of rank-three tensors. For $\{r,s,u\}=\{1,2,3\}$ and vectors $v_1,v_2,v_3$, let
\begin{align}\label{w2-VM}
\mathsf V_{rsu}(v_1,v_2,v_3)\,=\,v_1^{\mu_r}v_2^{\mu_s}v_3^{\mu_u}\,,
\qquad
\mathsf M_u(v)\,=\,v^{\mu_u}\,g^{\mu_r\mu_s}\,,
\end{align}
where the subscripts on $\mathsf V$ and $\mathsf M$ indicate which gluon indices the vectors carry. The complete contractions of these tensors in $D$ dimensions are
\begin{align}\label{w2-B-table}
\big\langle\mathsf V_{123}(v_1,v_2,v_3)\big|\mathsf V_{123}(w_1,w_2,w_3)\big\rangle\,&=\,(v_1\newcdot w_1)(v_2\newcdot w_2)(v_3\newcdot w_3)\,,
\nonumber\\*
\big\langle\mathsf V_{123}(v_1,v_2,v_3)\big|\mathsf M_u(w)\big\rangle\,&=\,(v_r\newcdot v_s)(v_u\newcdot w)\,,
\nonumber\\*[0.2em]
\big\langle\mathsf M_u(v)\big|\mathsf M_{u'}(w)\big\rangle\,&=\,\big[1+(D-1)\,\delta_{uu'}\big]\,v\newcdot w\,,
\end{align}
with $\langle\cdot|\cdot\rangle$ the symmetric bilinear form in~\eqref{w1-monomial} and, in the second line, $\{r,s\}=\{1,2,3\}\setminus\{u\}$. For a tensor on the line $i$ we write $p=p_i$ and suppress the line in $x_B$ (\S\,\ref{w1-sec-conventions}). For an ordering $(r,s,u)$ of the gluons, the products that occur on one side of the square are
\begin{align}\label{w2-records}
\mathsf P^{rs|u}_{ijk}\,&=\,\mathsf V_{rsu}\big(\mathcal S_i(q_r),\mathcal S_j(q_s),\mathcal S_k(q_u)\big)\;=\;\mathcal S_i(q_r)\,\mathcal S_j(q_s)\,\mathcal S_k(q_u)\,,
\nonumber\\
\mathsf H^{rs|u}_{ij}\,&=\,a_i\,\mathsf V_{rsu}\big(p_i,p_i,\mathcal S_j(q_u)\big)+b_i\big[\mathsf V_{rsu}\big(p_i,q_r,\mathcal S_j(q_u)\big)-\mathsf V_{rsu}\big(q_s,p_i,\mathcal S_j(q_u)\big)\big]\nonumber\\&\quad+c_i\,\mathsf M_u\big(\mathcal S_j(q_u)\big)\;=\;\widehat\Gamma_i(rs)\,\mathcal S_j(q_u)\,,
\nonumber\\
\mathsf K^{rs|u}_i\,&=\,-G^{\rm CCT}_i(rs|u)-G^{\rm CCT}_i(us|r)\;=\;\widehat\Gamma_i(rsu)\,,
\qquad
G^{\rm CCT}_i(rs|u)\,=\,\mathsf R^{rs|u}_i-\mathsf R^{sr|u}_i\,,
\end{align}
where $a_i$, $b_i$ and $c_i$ are given by \eqref{w2-gamma12-abc} for gluons $r$ and $s$, and
\begin{align}\label{w2-R-table}
\mathsf R^{rs|u}_i\,=\;&\frac{3x_u-x_{rs}}{12\,x_{123}\,x_sx_ux_{rs}}\,\mathsf V_{rsu}(p,p,p)
+\frac{x_u-x_{rs}}{x_{123}\,x_ux_{rs}s_{rs}}\Big[\tfrac12\,x_r\,\mathsf M_u(p)+\mathsf V_{rsu}(q_s,p,p)\Big]
\nonumber\\
&+\frac{1}{x_{123}\,s_{123}s_{rs}}\Big[s_{rs}\,\mathsf M_r(p)+2(x_u-x_{rs})\,\mathsf M_r(q_s)+4\,\mathsf V_{rsu}(q_u,q_r,p)+4\,\mathsf V_{rsu}(q_s,p,q_r+q_s)
\nonumber\\
&\hspace{6.2em}+s_{su}\,\mathsf M_u(p)+(x_r+x_u-3x_s)\,\mathsf M_u(q_r)\Big]\,.
\end{align}
$\mathsf R^{rs|u}_i$ is the expression~\ccteq{gamma123}{3.7} in~\cite{Catani:2019nqv} before its antisymmetrization in $(q_r,\mu_r)\leftrightarrow(q_s,\mu_s)$. The last line of~\eqref{w2-records} expresses the chain coefficient in terms of $G^{\rm CCT}_i$ by~\eqref{w2-app-dict3}. For a fixed ordering $(r,s,u)$ we suppress the superscript $rs|u$ and write $\mathsf H'_{ij}=\mathsf H^{ru|s}_{ij}$, $\mathsf H''_{ij}=\mathsf H^{su|r}_{ij}$. The term in \eqref{eq-W3-compact} with $\sigma:(1,2,3)\mapsto(r,s,u)$ is then
\begin{align}\label{w2-FD-scalar}
F^{\rm D}_{ik}\,=\;&-\tfrac14\,\langle\mathsf K_i|\mathsf K_k\rangle+\tfrac12\,\langle\mathsf H_{ik}|\mathsf K_k-\mathsf K_i\rangle+\tfrac14\,\langle\mathsf K_i|\mathsf P_{ikk}-\mathsf P_{iik}\rangle
\nonumber\\
&+\tfrac14\,\langle\mathsf H_{ik}-\mathsf H_{ii}|\mathsf H''_{ki}\rangle+\tfrac14\,\langle\mathsf H_{ik}|\mathsf H'_{ii}\rangle-\tfrac18\,\langle\mathsf H_{ii}|\mathsf H'_{kk}\rangle
\nonumber\\
&+\big\langle\mathsf H_{ii}\big|\tfrac14\mathsf H_{ki}-\tfrac38\mathsf H_{kk}\big\rangle+\tfrac14\,\langle\mathsf H_{ii}|\mathsf H_{ik}\rangle
\nonumber\\
&+\big\langle\mathsf H_{ii}\big|\tfrac38\mathsf P_{iki}-\tfrac78\mathsf P_{ikk}\big\rangle+\tfrac14\,\langle\mathsf H_{ik}|\mathsf P_{ikk}\rangle
\nonumber\\
&+\big\langle\mathsf P_{iii}\big|-\tfrac16\mathsf P_{iik}+\tfrac5{12}\mathsf P_{ikk}\big\rangle-\tfrac{31}{144}\,\langle\mathsf P_{iii}|\mathsf P_{kkk}\rangle-\tfrac1{16}\,\langle\mathsf P_{iik}|\mathsf P_{ikk}\rangle\,,
\end{align}
term by term in the order of \eqref{eq-W3-compact}, and that of \eqref{w2-SQ} is
\begin{align}\label{w2-FQ-scalar}
F^{\rm Q}_{iklm}\,=\;\big\langle\tfrac13\mathsf K_i-\tfrac12\mathsf H_{ii}\big|\mathsf P_{klm}\big\rangle+\tfrac12\,\langle\mathsf H_{im}|\mathsf H''_{lk}\rangle-\tfrac12\,\langle\mathsf H_{im}|\mathsf P_{kll}\rangle-\tfrac7{24}\,\langle\mathsf P_{iil}|\mathsf P_{klm}\rangle\,.
\end{align}
Summing these expressions over the six orderings $(r,s,u)$ gives $\mathcal S^{\rm D}_{3,ik}(123)$ and $\mathcal S^{\rm Q}_{3,iklm}(123)$. Inserting \eqref{w2-records} and \eqref{w2-R-table} and contracting with \eqref{w2-B-table} gives every term as an explicit rational function of the scalar products and of $D$. A factor $D$ arises only from $\langle\mathsf M_u|\mathsf M_u\rangle$, the closed loop of two metrics of \S\,\ref{w1-sec-lorentz}. It occurs in the terms of \eqref{eq-W3-compact} with a chain coefficient on each side of the square, both carrying a metric for the same pair of gluon indices. A three-gluon chain coefficient has such terms for every pair.

\subsection{Singlet projections and collinear behavior}
\label{sec-W3-projections}

The projections onto color singlets are written with the color-conservation invariants of the dipole functions,
\begin{align}\label{w2-w-ours}
w^{(m)}_{ik}\big|_{\rm ours}\,=\,\mathcal S^{\rm D}_{m,ii}+\mathcal S^{\rm D}_{m,kk}-\mathcal S^{\rm D}_{m,ik}-\mathcal S^{\rm D}_{m,ki}\,,
\qquad m=2,3\,,
\end{align}
with $\mathcal S^{\rm D}_{2,ik}=\mathcal S^{\rm D}_{2,ik}(12)$ in \eqref{w2-W2-scalar} and $\mathcal S^{\rm D}_{3,ik}=\mathcal S^{\rm D}_{3,ik}(123)$. On a singlet $\sum_k\bD_{ik}=0$, so $\sum_{i,k}\bD_{ik}\mathcal S^{\rm D}_{m,ik}=-\sum_{i<k}\bD_{ik}w^{(m)}_{ik}$. This fixes the sign in~\eqref{w2-w-ours} and removes any shift $g_i+g_k$ of the dipole function. In the conventions of \S\,\ref{w1-sec-exp} these invariants correspond to \ccteq{wikdef}{4.17} and \ccteq{wikdef3}{5.9} in~\cite{Catani:2019nqv}. For $m=2$ equality follows immediately from~\eqref{cctcmp:double-kernel}. The function $\widetilde{\mathcal S}^{\rm D}_{2,ik}$ in \eqref{w2-W2} gives the same $w^{(2)}_{ik}$, since by \eqref{C3-W2-reps} the two functions agree in their symmetric parts and at $i=k$.

\vskip 5pt
{\bf Three hard partons.} On the three-parton singlet subspace all dipoles act as scalars, whereas a quadrupole can distinguish different singlet channels. Let $A$ be a gluon and let $B$ and $C$ form a conjugate pair in the representations $R$ and $\bar R$ (a quark and an antiquark, or two gluons). Define $w^{(m)}_{ABC}=\tfrac12\big(w^{(m)}_{AB}+w^{(m)}_{AC}-w^{(m)}_{BC}\big)$. Color conservation gives $\bT_A\cdot\bT_B=\bT_A\cdot\bT_C=-\tfrac12C_A$ and $\bT_B\cdot\bT_C=\tfrac12C_A-C_R$, and reduces every quadrupole to a multiple of $\bQ_{BCBC}$. Hence, on a normalized singlet $\ket{\psi}$, with $\braket{\mathcal O}=\braket{\psi|\mathcal O|\psi}$,
\begin{align}\label{w2-three-parton}
{\braket{\bW_1}}\,&=\,C_R\,w^{(1)}_{BC}+C_A\,w^{(1)}_{ABC}\,,
\nonumber\\
{\braket{\bW_2}}\,&=\,C_RC_A\,w^{(2)}_{BC}+C_A^2\,w^{(2)}_{ABC}\,,
\nonumber\\
{\braket{\bW_3}}\,&=\,C_RC_A^2\,w^{(3)}_{BC}+C_A^3\,w^{(3)}_{ABC}+\braket{\bQ_{BCBC}}\,w^{(3)\rm quad}_{ABC}\,,
\end{align}
where $w^{(1)}_{ik}=2s_{ik}(r)-s_{ii}(r)-s_{kk}(r)$ for the gluon $r$ is the combination \eqref{w2-w-ours} formed with the dipole function $-s_{ik}(r)$ of $\bW_1$,~\eqref{w1-W1}. For $m=2,3$ the functions are the invariants in \eqref{w2-w-ours}. The quadrupole projection is
\begin{align}\label{w2-wquad}
w^{(3)\rm quad}_{ABC}\,=\!\sum_{\varsigma\in\mathfrak S_{\{A,B,C\}}}\!\varsigma\Big[\mathcal S^{\rm Q}_{3,ABAB}-\mathcal S^{\rm Q}_{3,ABBA}+\mathcal S^{\rm Q}_{3,ABCA}-\mathcal S^{\rm Q}_{3,ABAC}+\mathcal S^{\rm Q}_{3,BAAC}-\mathcal S^{\rm Q}_{3,BACA}\Big]\,,
\end{align}
where $\varsigma$ permutes the three hard partons and the soft momenta $(1,2,3)$ are suppressed. The projection follows from the values of the quadrupole operators on the three-parton singlets, so it holds for any quadrupole functions that define the same operator. The CCT functions reproduce equation~\ccteq{w3abcquad}{6.14} in~\cite{Catani:2019nqv}. Adding the expectation values of $\bW(1)\bW(2)\bW(3)$ and the three products $\bW(rs)\bW(u)$ recovers the full singlet projection in equations~(6.10)--(6.12) there. In their appendix~C, CCT omit terms that annihilate singlets, so the expressions there apply after projection. At the points tested we find exact agreement for $w^{(3)}_{ik}$ with~\ccteq{cwbar}{C.5} and for $w^{(3)\rm quad}_{ABC}$ with (6.14).

\vskip 3pt
{\it Casimir scaling.} The dipole terms in \eqref{w2-three-parton} depend on the hard partons only through $C_R$ and the functions $w^{(m)}$. At fixed momenta the replacement $C_F\to C_A$ maps the dipole contribution for $gq\bar q$ to that for $ggg$. The quadrupole term can break this correspondence for three hard partons~\cite{Catani:2019nqv}. Its factor $\braket{\bQ_{BCBC}}$ is $\tfrac12N_c$ for $gq\bar q$, $3N_c$ for the antisymmetric three-gluon singlet and zero for the symmetric one ($N_c\ge3$). Every polynomial in the dipoles takes the same value on these two singlets (section~\noteref{app-c4-coincident-quadrupole}{6.2.1} in~\cite{SoftGluons:II}). The two $ggg$ singlets therefore give different three-gluon correlations whenever the quadrupole contribution is nonzero.

On the singlet of two hard partons the quadrupole vanishes,~\eqref{w3-Q-BC}. Through three soft gluons the substitution $C_F\to C_A$ therefore relates the connected correlations for $q\bar q$ and $gg$ singlets. At four soft gluons the quartic Casimir term in $\bW_4$ breaks this scaling (\S\,\ref{w4-sec-physics}).

\vskip 5pt
{\bf Energy-ordered region and strongly ordered limit.} We tested the leading terms of $w^{(3)}_{ik}$ in $D=4$ and $5$ for massive and massless hard partons. For $E_1,E_2\ll E_3$ we found exact agreement at the tested points with~\ccteq{w312}{5.10} in~\cite{Catani:2019nqv}, keeping the full $w^{(2)}_{ik}$. For $E_1\ll E_2\ll E_3$ the corresponding checks used~\ccteq{w3som}{5.11} and, for massless partons,~\ccteq{w3som0}{5.12} there. We tested the quadrupole numerically. The relative difference between~\eqref{w2-wquad} and the strongly ordered expression in CCT equation~\ccteq{wquadso}{6.15} decreased linearly with the ordering parameter at the points evaluated. For an independent exact check at selected points, we used CCT equation~(7.22), with the hardest of four soft gluons acting as the third hard parton (\S\,\ref{sec-two-partons}).

\vskip 5pt
{\bf Collinear behavior.}
To estimate the collinear powers in table~\ref{w2-tab-collinear}, we scaled the relative angles within each cluster by $\delta$. We used three configurations with generic directions and energies, evaluating the functions exactly at $\delta=10^{-3},10^{-4},10^{-5}$. On the color singlet $\ket{gq\bar q}$ of $\mathrm{SU}(3)$, with massless hard partons in $D=4$, the values of the dipole part, $C_A^2\sum_{i,k}\braket{\bD_{ik}}\mathcal S^{\rm D}_{3,ik}$, and of the quadrupole part, $\braket{\bQ_{BCBC}}\,w^{(3)\rm quad}_{ABC}$ in \eqref{w2-three-parton}, are consistent with the indicated powers $\delta^v$. For a cluster with $\ell$ relative directions and fixed angular ratios the radial measure in four dimensions is proportional to $\delta^{2\ell-1}d\delta$. A power $v\le-2\ell$ is then non-integrable. The estimated dipole powers reach this threshold in three of the five clusters, $q_1\parallel q_2$, $q_1\parallel q_2\parallel q_3$ and $q_1\parallel q_2\parallel q_3\parallel p_C$, the configurations with non-integrable singularities (section~5.4 in~\cite{Catani:2019nqv}). The quadrupole powers lie above the divergence threshold in all five cases. For two collinear soft gluons with opening angle $\theta$, the observed $1/\theta$ behavior is integrable. When the two gluons have equal energies, the quadrupole part is consistent with $v=0$ in the configurations tested.

\begin{table}[t]
\centering
\begin{tabular}{l c c c}
\toprule
cluster & non-integrable for $v\le$ & $v$, dipole part & $v$, quadrupole part \\
\midrule
$q_1\parallel p_C$ & $-2$ & $-1$ & $-1$ \\
$q_1\parallel q_2$ & $-2$ & $-2$ & $-1$ \\
$q_1\parallel q_2\parallel q_3$ & $-4$ & $-4$ & $-2$ \\
$q_1\parallel q_2\parallel p_C$ & $-4$ & $-3$ & $-2$ \\
$q_1\parallel q_2\parallel q_3\parallel p_C$ & $-6$ & $-6$ & $-4$ \\
\bottomrule
\end{tabular}
\caption{The last two columns show numerical estimates of the collinear powers $v$ for the dipole and quadrupole parts of $\bW_3$ on the $\mathrm{SU}(3)$ singlet $\ket{gq\bar q}$ (\S\,\ref{sec-W3-projections}). The hard partons are massless and the energies are generic. The second column gives the threshold for a divergent angular integral in $D=4$.}
\label{w2-tab-collinear}
\end{table}

\section{Four soft gluons}\label{sec-W4-results}
\label{sec-C6}

\subsection{Color structure}
\label{w3-sec-W4}

In $D$ dimensions, the subtraction~\eqref{W-recursion} leaves three color structures in the four-gluon correlation for any number of massive or massless hard partons and arbitrary relative soft energies. In the full-trace basis of \S\,\ref{w1-sec-conventions} we obtain
\begin{empheq}[box=\fbox]{align}\label{eq-W4-note}
\bW_4 \,=\;& C_A^3\sum_{i,k}\bD_{ik}\,\mathcal{S}^{\rm D}_{4,ik}(1234)
\;+\;C_A\!\sum_{i,k,l,m}\bQ_{iklm}\,\mathcal{S}^{\rm Q}_{4,iklm}(1234)
\nonumber\\*
&+\sum_{i,k,l,m}\bC_{iklm}\,\mathcal{S}^{\rm C}_{4,iklm}(1234)\,,
\end{empheq}
where $\bQ_{iklm}$ is the ordered quadrupole~\eqref{w1-Qnote} and $\bC_{iklm}$ is the quartic operator~\eqref{w1-basis-C} built with the full adjoint trace. Each coefficient is a rational linear combination of monomials~\eqref{w1-monomial} involving only the indicated hard lines. The two derivations in \S\,\ref{sec-C5} agree once we use~\eqref{w3-SD-relation} to express the fully symmetrized quadrupole of the first derivation in the ordered basis.

\vskip 5pt
{\bf The three color structures.} Only the displayed color factors depend on the gauge group. The subtraction removes the separate products of dipoles and the anticommutators $\{\bQ,\bD\}$. Pairs of tripoles already cancel in the complete square (\S\S\,\ref{sec-W4} and~\ref{C5-sec-subtraction}).
\begin{itemize}[leftmargin=2.2em, itemsep=0.15em, topsep=0.2em]
\item Like the dipole terms in $\bW_2$ and $\bW_3$, the dipole term is maximally non-abelian. Its purely eikonal monomials are full contractions of eight eikonal vectors $\mathcal{S}_x(q_r)$.
\item Every color factor of $\bW_4$ has degree eight in the charges and the structure constants (\S\,\ref{sec-W4}), compared with six in $\bW_3$. The dipole and the quadrupole therefore each carry one more power of $C_A$ than in $\bW_3$.
\item The quartic term first appears in $\bW_4$. Its operator $\bC_{iklm}$ is totally symmetric in the four lines. No linear combination of the open $ff$ chains of the quadrupoles can reproduce $d_A$, since those chains vanish under total symmetrization (equation~\noteeq{box-dA}{3.25} in~\cite{SoftGluons:II}). On a two-parton singlet, $\bC_{iklm}$ reduces to the quartic Casimir $\pm d_R^{abcd}d_A^{abcd}/N_R$~\eqref{w3-C-BC}. Thus the same coefficient function that couples up to four lines determines the two-parton color monster through~\eqref{w3-w-def}.
\end{itemize}

\vskip 5pt
{\bf The quartic operator and the primitive quartic tensor.} For $N_c\ge4$ the primitive quartic tensor $\widehat d_A$ in $\bC_{iklm}$,~\eqref{C2-C-contact}, is nonzero. It is orthogonal to both the trace tensors $\delta\delta$ and the quadrupole tensors $ff$, \noteeq{eq-quartic-primitive-orthogonality}{B.13} in~\cite{SoftGluons:II}. For four distinct lines in nontrivial representations, $\bC_{iklm}$ is therefore independent of dipole products and quadrupoles at degree four in the charges. Higher-degree dipole polynomials in a fixed representation require a separate analysis (section~\noteref{app-integrated-fixed-representation-duality}{6.4} in~\cite{SoftGluons:II}). The physical projection uses the full trace $d_A$. In particular, the quartic term survives in $\mathrm{SU}(3)$ even though $\widehat d_A=0$~\eqref{phys:monster-color-counting}. The conversion for a singlet pair is given by equations~\noteeq{eq-literature-full-versus-primitive}{2.21}--\noteeq{eq-lit-monster-primitive}{2.22} in Paper~II.

\subsection{Minimal compact forms}
\label{w3-sec-compact}

For the class defined in \S\,\ref{w1-sec-seeds}, the minimum lengths at generic $D$ and arbitrary hard masses are listed in table~\ref{w3-tab-compact}. The dipole, quadrupole and quartic functions in~\eqref{eq-W4-note} require $100$, $95$ and $30$ orbit sums, respectively. The two-parton functions $w^{(4)[2]}_{BC}$ and $w^{(4)[4]}_{BC}$ of \S\,\ref{sec-two-partons}, whose orbits include the exchange $B\leftrightarrow C$, require $110$ and $62$, respectively. For every monomial in these minimal forms, some relabeling of the gluons makes all words fixed-first up to reversal. Restricting the class to such monomials therefore leaves the minima unchanged. We give the minimal forms in appendix~\ref{app-compact4}, with the conventions of appendix~\ref{C-app-forms}: \eqref{w3-SD}, \eqref{w3-SQ} and~\eqref{w3-SC} for the dipole, quadrupole and quartic functions, \eqref{w3-w42} and~\eqref{w3-w44} for the two-parton functions. In the quartic function~\eqref{w3-SC} only the first of the $30$ orbit sums has a representative with an explicit mass factor, $\mathcal{S}_i(q_1)\,\mathcal{S}_i(q_1)=s_{ii}(1)$, the mass term in~\eqref{w1-W1}. Two orbit sums contain four-gluon chain coefficients. All four lines of $\bC_{iklm}$ occur in every monomial, as the class requires.

\vskip 5pt
{\bf Seeds.} The $\mathfrak{S}_4$ seeds~\eqref{w1-seed} of the three functions (\S\,\ref{w1-sec-seeds}) contain one monomial per orbit (table~\ref{w3-tab-compact}). With explicit gluon labels and fixed-first words, the original dipole, quadrupole and quartic functions have $3021$, $4310$ and $988$ monomials. The seeds are not normalized with respect to the reversal relation: both $\widehat\Gamma_x(34)$ and $\widehat\Gamma_x(43)$ occur. For all three functions $\sum_\sigma\sigma[\mathcal{S}_{\rm seed}]$ equals the average $\frac1{4!}\sum_\sigma\sigma[\mathcal{S}]$ exactly as a formal sum of relabeled monomials.

\vskip 5pt
{\bf Minimality.} Appendix~\ref{C-app-certificate} establishes the minimum in exact rational arithmetic. We first find the shortest formal representation. A nonzero minor at selected kinematic points rules out further linear relations among the candidate functions. Finally, we verify that each proposed expression represents the target operator or scalar function. The result holds for generic $D$ and arbitrary hard masses. Specializing to massless partons, fixing the dimension or representation, or restricting to color singlets can introduce further relations among the candidates. The proof does not cover these cases. Appendices~\ref{v2minimal:three} and~\ref{v2:sec-exact-minimality} give the component sizes and ranks and explain how we choose among equally short representations.

\begin{table}[htbp]
\centering
\footnotesize
\renewcommand{\arraystretch}{1.2}
\setlength{\tabcolsep}{6pt}
\begin{tabular}{l r r}
\toprule
function & \begin{tabular}[b]{@{}r@{}}minimal form\\(orbit sums)\end{tabular} & \begin{tabular}[b]{@{}r@{}}$\mathfrak{S}_4$ seed\\(monomials)\end{tabular} \\
\midrule
$\mathcal{S}^{\rm D}_{4,ik}$ & 100 & 637 \\
$\mathcal{S}^{\rm Q}_{4,iklm}$ & 95 & 1297 \\
$\mathcal{S}^{\rm C}_{4,iklm}$ & 30 & 416 \\
$w^{(4)[2]}_{BC}$ & 110 & 873 \\
$w^{(4)[4]}_{BC}$ & 62 & 479 \\
\bottomrule
\end{tabular}
\caption{For each function in~\eqref{eq-W4-note} and~\eqref{eq-twoparton}, the table compares the minimum number of orbit sums in the class of \S\,\ref{w1-sec-seeds} with the number of monomials in its $\mathfrak{S}_4$ seed. Appendix~\ref{v2:sec-exact-minimality} gives the candidates, ranks and proof of minimality.}
\label{w3-tab-compact}
\end{table}

\subsection{Contracted functions}
\label{w3-sec-ddim}

After Lorentz contraction (\S\,\ref{w1-sec-lorentz}), each seed monomial in \S\,\ref{w3-sec-compact} is a rational function of $p_x\cdot p_y$, $p_x\cdot q_r$, $q_r\cdot q_s$ and $m_x^2$, and a polynomial in $D$. Expanded in these variables, the dipole, quadrupole and quartic seed functions have $404433$, $164217$ and $49765$ terms, respectively. The two-parton seeds of $w^{(4)[2]}_{BC}$ and $w^{(4)[4]}_{BC}$ (\S\,\ref{sec-two-partons}) have $651941$ and $94123$ terms, respectively. Contracting the minimal forms before the permutation sum reduces these term counts by factors ranging from $3.0$ to $6.6$. Summing the seeds over the $24$ gluon permutations gives the Bose-symmetrized functions. The two-parton seeds already include the exchange $B\leftrightarrow C$. For example, the first two orbit sums of the quartic function~\eqref{w3-SC} in appendix~\ref{app-compact4} give the following contribution for the identity permutation,
\begin{align}\label{w3-SC-example}
\Big(-\frac{p_i^2}{8\,x_{i1}^2}+\frac{5\,p_i\newcdot p_k}{16\,x_{i1}x_{k1}}\Big)\,\frac{(p_i\newcdot p_k)(p_i\newcdot p_l)(p_i\newcdot p_m)}{x_{i2}x_{k2}\,x_{i3}x_{l3}\,x_{i4}x_{m4}}\,.
\end{align}
The explicit dependence on $D$ arises from the polarization sums (\S\,\ref{w1-sec-lorentz}). Appendix~\ref{app-degree-D} derives the bounds on the polynomial degrees in $D$.

\subsection{The complete squared current}
\label{sec-W4-square}

Displaying all set partitions explicitly, we can write~\eqref{w1-Jsq-v2-exp} as
\begin{align}
\lvert\bJ_4\rvert^2={}&\Sym(\bW(1),\bW(2),\bW(3),\bW(4))\nonumber\\
&+\sum_{\substack{\{r,s\}\subset\{1,2,3,4\}\\
\{u,v\}=\{1,2,3,4\}\setminus\{r,s\}}}
\Sym(\bW(rs),\bW(u),\bW(v))\nonumber\\
&+\sum_{rs|uv\in\{12|34,13|24,14|23\}}
\Sym(\bW(rs),\bW(uv))\nonumber\\
&+\sum_{v=1}^4\Sym(\bW(\{1,2,3,4\}\setminus\{v\}),\bW(v))
+\bW(1234).
\label{new:S4}
\end{align}
We denote the sum of the $1+6+3+4=14$ products of lower correlations by $\mathbf P_4$, so $|\bJ_4|^2=\mathbf P_4+\bW(1234)$. In the second line the order of $u,v$ is immaterial, and each term is counted once. The lower correlations $\bW(rs)$ and $\bW(rsu)$ in~\eqref{W2} and~\eqref{eq-W3-note} include all contact terms. In the basis~\eqref{w1-Qnote}--\eqref{w1-basis-C} we must use the three-gluon dipole function corresponding to the ordered quadrupole. Together with the lower correlations and the coefficient functions of $\bW_4$,~\eqref{new:S4} specifies the complete squared current at arbitrary relative soft energies. For a process with hard color density matrix $\rho_{\rm H}$, the radiation factor for four soft gluons is $\Tr_{\rm H}(\rho_{\rm H}\,|\bJ_4|^2)$,~\eqref{phys:hard-density}.

\section{Two hard partons and the generating functional}\label{sec-W4-two-partons}
The simplest hard state that probes the quartic term is a color-singlet pair. Comparing different representations of the pair separates the two Casimir coefficients. After deriving the strongly ordered limit for an adjoint pair, we return to general hard states to examine how the correlations enter the exponent of the generating functional.

\subsection{Two hard partons}
\label{sec-two-partons}

Two hard partons $B$ and $C$ in conjugate irreducible representations $R$ and $\bar R$ admit a unique singlet $\ket{BC}$. Each color operator in~\eqref{eq-W4-note} acts as a scalar on this state. We evaluate these scalars to extract the coefficients of $C_RC_A^3$ and $2d_R^{abcd}d_A^{abcd}/N_R$ for arbitrary hard masses and relative soft energies in $D$ dimensions.

\vskip 5pt
{\bf The color operators on a two-parton singlet.} Color conservation, $(\bT_B^a+\bT_C^a)\ket{BC}=0$, and the commutativity of charges on different lines give $\bT_C^{c_1}\cdots\bT_C^{c_\ell}\ket{BC}=(-1)^\ell\,\bT_B^{c_\ell}\cdots\bT_B^{c_1}\ket{BC}$. Expressing the charges on $C$ in terms of those on $B$ thus reverses their order and introduces one minus sign per charge. We apply this rule to each color operator.
\begin{itemize}[leftmargin=2.2em, itemsep=0.15em, topsep=0.2em]
\item {\it Dipoles.} $\bD_{BB}=\bD_{CC}=C_R$ (conjugate representations have the same Casimir), and $\bD_{BC}\ket{BC}=\bD_{CB}\ket{BC}=-C_R\ket{BC}$.
\item {\it Quadrupoles.} By the symmetries of the quadrupole, \noteeq{eq-quadrupole-symmetries}{2.12} in~\cite{SoftGluons:II}, $\bQ_{iklm}$ vanishes when either ordered pair has equal labels. On two lines the only remaining quadrupoles are $\bQ_{BCBC}=-\bQ_{BCCB}=-\bQ_{CBBC}=\bQ_{CBCB}$. The color-conservation relation $\sum_i\bQ_{iklm}\ket{\mathcal{M}}=0$, (5.18) in~\cite{Catani:2019nqv}, gives $\bQ_{BCBC}\ket{BC}=-\bQ_{CCBC}\ket{BC}=0$:
\begin{align}\label{w3-Q-BC}
\bQ_{I}\ket{BC} \,=\, 0\,,\qquad I=i_1i_2i_3i_4\in\{B,C\}^4\,.
\end{align}
\item {\it Quartic operators.} Since $d_A^{abcd}$ is totally symmetric, reversing the order has no effect, and $\bC_{I}\ket{BC}=(-1)^{\sharp_C(I)}\,d_A^{abcd}\,\bT_B^a\bT_B^b\bT_B^c\bT_B^d\ket{BC}$, with $\sharp_C(I)$ the number of entries of $I$ equal to $C$. The operator $d_A^{abcd}\bT_B^a\bT_B^b\bT_B^c\bT_B^d$ is a Casimir operator on line $B$ and acts as a scalar in the irreducible representation $R$. Taking its trace gives
\begin{align}\label{w3-C-BC}
\bC_{I}\ket{BC} \,=\, (-1)^{\sharp_C(I)}\,\frac{d_R^{abcd}d_A^{abcd}}{N_R}\,\ket{BC}\,,
\qquad
d_R^{abcd}\,=\,\operatorname{Tr}_R\big(T_R^{(a}T_R^{b}T_R^{c}T_R^{d)}\big)\,,
\end{align}
where $T_R^a$ are the generators in the representation $R$ of parton $B$. The parentheses denote the average over the $4!$ orderings, as in~\eqref{w1-basis-C}. This is the quartic Casimir with the normalization used in~\cite{Moch:2018wjh}. Equation~(7.25) in~\cite{Catani:2019nqv} writes it as $d^{(4)\,{\rm CCT}}_{AB}/N_B$, with $d^{(4)\,{\rm CCT}}_{AB}=d_A^{abcd}d_R^{abcd}$ and $N_B=N_R$.
\end{itemize}

\vskip 5pt
{\bf The reduction.} Inserting these values into~\eqref{eq-W4-note}, where the line labels range over $\{B,C\}$, gives
\begin{align}\label{eq-twoparton}
\bW_4\ket{BC} \,=\, \ket{BC}\Big[\,C_RC_A^3\,w^{(4)[2]}_{BC}(1234)\;+\;2\,\frac{d_R^{abcd}d_A^{abcd}}{N_R}\,w^{(4)[4]}_{BC}(1234)\Big]\,,
\end{align}
with the two color-free functions
\begin{align}\label{w3-w-def}
w^{(4)[2]}_{BC} \,=\, \mathcal{S}^{\rm D}_{4,BB}+\mathcal{S}^{\rm D}_{4,CC}-\mathcal{S}^{\rm D}_{4,BC}-\mathcal{S}^{\rm D}_{4,CB}\,,
\qquad
w^{(4)[4]}_{BC} \,=\, \frac12\sum_{I\in\{B,C\}^4}(-1)^{\sharp_C(I)}\,\mathcal{S}^{\rm C}_{4,I}\,,
\end{align}
where all functions are taken at $(1234)$ and the line labels are $B$ or $C$. The superscripts $[2]$ and $[4]$ indicate the quadratic Casimir $C_R$ and the quartic Casimir that the two functions multiply in~\eqref{eq-twoparton}. The factor $\tfrac12$ in $w^{(4)[4]}_{BC}$ makes its coefficient $2\,d_R^{abcd}d_A^{abcd}/N_R$, the normalization of the color-monster term in~\cite{Catani:2019nqv}. Both functions are manifestly symmetric under $B\leftrightarrow C$ in~\eqref{w3-w-def}. The sign pattern of $w^{(4)[2]}_{BC}$ is that of~\eqref{w2-w-ours} (\S\,\ref{sec-W3-projections}).

The separation in~\eqref{w3-w-def} follows directly from our color basis (\S\,\ref{w1-sec-conventions}). The ordered quadrupole annihilates the singlet by~\eqref{w3-Q-BC}, so only the dipole contributes to $w^{(4)[2]}_{BC}$. A fully symmetrized quadrupole would also contribute through dipole contact terms when its two index pairs contain the same two distinct lines, as in~\noteeq{Q-relation}{2.14} in~\cite{SoftGluons:II}. The two functions in~\eqref{w3-w-def} can also be extracted from the singlet projections in two representations, as follows.

\vskip 5pt
{\bf The quartic Casimir for general $N_c$.} For $\mathrm{SU}(N_c)$ the quartic Casimirs of the fundamental and adjoint representations~\cite{vanRitbergen:1998pn}, normalized by $N_R$, and the quadrupole coefficients $\lambda^{\rm CCT}_F$ and $\lambda^{\rm CCT}_A$ of (6.13) in~\cite{Catani:2019nqv} are
\begin{equation}
 \frac{d_F^{abcd}d_A^{abcd}}{N_F}
 =\frac{(N_c^2-1)(N_c^2+6)}{48},\qquad
 \frac{d_A^{abcd}d_A^{abcd}}{N_A}
 =\frac{N_c^2(N_c^2+36)}{24},
 \qquad \lambda^{\rm CCT}_F=\frac12,\quad\lambda^{\rm CCT}_A=3.
 \label{w3-dAB-general}
\end{equation}
The determinant of the matrix formed by the color coefficients $C_RC_A^3$ and $2d_R^{abcd}d_A^{abcd}/N_R$ in~\eqref{eq-twoparton} for the fundamental and adjoint representations is $5N_c^4(N_c^2-1)/4$, which is nonzero for every $N_c\geq2$. Thus the two projections determine both functions uniquely, even though their expansions in chain coefficients need not be unique. In $\mathrm{SU}(2)$ and $\mathrm{SU}(3)$ the primitive tensor $\widehat d_A$ vanishes, and $d_A^{abcd}$ is $c_A$ times the sum of the three products $\delta\delta$ (\S\,\ref{w1-sec-exp}). The quartic Casimir of a representation $R$ is then fixed by its quadratic Casimir $C_R$: $d_R^{abcd}d_A^{abcd}/N_R=3c_A\big(C_R^2-\tfrac16C_RC_A\big)$. This gives $2C_R^2-\tfrac23C_R$ for $\mathrm{SU}(2)$ and $\tfrac94C_R^2-\tfrac98C_R$ for $\mathrm{SU}(3)$. For example, the quartic Casimir is $\tfrac{85}{4}$ for the sextet of $\mathrm{SU}(3)$, with $C_{\mathbf 6}=\tfrac{10}{3}$. The relation is quadratic in $C_R$, so the quartic Casimir is not proportional to $C_R$ even in $\mathrm{SU}(3)$. The consequences for Casimir scaling are discussed in \S\,\ref{w4-sec-physics}.

\vskip 5pt
The lower correlations act on $\ket{BC}$ as $\bW_m\ket{BC}=C_RC_A^{m-1}w^{(m)}_{BC}\ket{BC}$, $m=1,2,3$, with the two-parton functions $w^{(m)}_{BC}$ of \S\,\ref{sec-W3-projections}. On the one-dimensional singlet space the symmetrized products in~\eqref{eq-exponentiation} become ordinary products. The complete square on $\ket{BC}$ is therefore a number,
\begin{align}
|\bJ_4|^2\ket{BC}\,=\,\ket{BC}\,\Big\{\,&C_R^4\,w^{(1)}_{BC}(1)\,w^{(1)}_{BC}(2)\,w^{(1)}_{BC}(3)\,w^{(1)}_{BC}(4)
\nonumber\\
&+C_R^3C_A\!\!\sum_{(rs|u|v)}\!\!w^{(2)}_{BC}(rs)\,w^{(1)}_{BC}(u)\,w^{(1)}_{BC}(v)
\nonumber\\
&+C_R^2C_A^2\Big[\sum_{(rs|uv)}w^{(2)}_{BC}(rs)\,w^{(2)}_{BC}(uv)\,+\!\sum_{(rsu|v)}\!w^{(3)}_{BC}(rsu)\,w^{(1)}_{BC}(v)\Big]
\nonumber\\
&+C_RC_A^3\,w^{(4)[2]}_{BC}(1234)\,+\,2\,\frac{d_R^{abcd}d_A^{abcd}}{N_R}\,w^{(4)[4]}_{BC}(1234)\Big\}\,,
\label{C1-twoparton-S}
\end{align}
where the sums run over the $6$, $3$ and $4$ set partitions of the indicated shapes. Let $B$ and $C$ be the two incoming gluons in Higgs boson production by gluon fusion. With adjoint color factors, \eqref{C1-twoparton-S} then gives the integrand of the tree-level four-gluon contribution to the threshold soft function up to the couplings and the phase-space measure (\S\,\ref{sec-C1}). In $\mathrm{SU}(3)$ the color factors are $C_F=\tfrac43$ and $d_F^{abcd}d_A^{abcd}/N_F=\tfrac52$ for a quark--antiquark pair, and $C_A=3$ and $d_A^{abcd}d_A^{abcd}/N_A=\tfrac{135}{8}$ for a gluon pair, by~\eqref{w3-dAB-general}. These factors allow us to isolate the violation of Casimir scaling in the connected correlation at fixed momenta.

\vskip 5pt
{\bf Leading and subleading color.} For fundamental or adjoint hard partons in $\mathrm{SU}(N_c)$, we can separate the part of the quartic term that scales as $C_RC_A^3$. The identity $C_R\lambda^{\rm CCT}_BN_c=2d_R^{abcd}d_A^{abcd}/N_R-\tfrac1{12}C_RC_A^3$ converts~\eqref{eq-twoparton} to the form $\bW_4^{\rm CCT}\ket{BC}=\ket{BC}\,C_R\big[C_A^3\,w^{(4)(L)\,{\rm CCT}}_{BC}+\lambda^{\rm CCT}_BN_c\,w^{(4)(S)\,{\rm CCT}}_{BC}\big]$ (equations~(7.15) and~(7.26)--(7.30) in~\cite{Catani:2019nqv}). Here $\lambda^{\rm CCT}_B$ is fixed by the quadrupole on a three-parton singlet. In terms of the two functions calculated above,
\begin{align}\label{w3-LS}
w^{(4)(S)\,{\rm CCT}}_{BC} \,=\, w^{(4)[4]}_{BC}\,,
\qquad
w^{(4)(L)\,{\rm CCT}}_{BC} \,=\, w^{(4)[2]}_{BC}+\tfrac1{12}\,w^{(4)[4]}_{BC}\,,
\end{align}
in agreement with the change of basis in CCT equation~(7.28). For the complete square, the $24$ permutations in the CCT expression~\ccteq{j4bc}{7.16} count each partition of type $2+1+1$, $3+1$ and $2+2$ once after multiplication by $\tfrac14$, $\tfrac16$ and $\tfrac18$, respectively. The three multiplicities are therefore $6$, $4$ and $3$, as in~\eqref{C1-twoparton-S}.

Both color factors in the full-trace basis contain terms of order $N_c^4$. By~\eqref{w3-LS}, the coefficient of $w^{(4)(S)\,{\rm CCT}}_{BC}$ is the combination
\begin{equation}
 2\frac{d_R^{abcd}d_A^{abcd}}{N_R}-\frac{C_RC_A^3}{12}
 =C_R\lambda^{\rm CCT}_BN_c
 =\begin{cases}
 (N_c^2-1)/4,&R=F,\\
 3N_c^2,&R=A.
 \end{cases}
 \label{phys:monster-color-counting}
\end{equation}
The $N_c^4$ terms cancel, leaving $2$ and $27$ in $\mathrm{SU}(3)$. The relative $1/N_c^2$ suppression applies to the residual term in this basis. The full symmetric-trace term in~\eqref{eq-twoparton} also contributes at leading color.

\vskip 5pt
{\bf Casimir scaling at fixed momenta.} Denote the eigenvalues of $\bW_4$ on $q\bar q$ and $gg$ color singlets by $W_4^{q\bar q}$ and $W_4^{gg}$, respectively. Dividing each eigenvalue by the corresponding quadratic Casimir cancels the common leading-color term in their difference. Equations~\eqref{w3-dAB-general} and~\eqref{phys:monster-color-counting} give
\[
{
\frac{W_4^{gg}}{C_A}-\frac{W_4^{q\bar q}}{C_F}
= (\lambda_A^{\rm CCT}-\lambda_F^{\rm CCT})N_c\,w^{(4)[4]}_{BC}
= \frac52\,C_A\,w^{(4)[4]}_{BC}\,.}
\]
Thus $w^{(4)[4]}_{BC}$ measures the violation of Casimir scaling in the connected correlation at arbitrary relative soft energies. In the complete square~\eqref{C1-twoparton-S}, products of lower correlations carry additional powers of $C_R$.
\vskip 5pt
{\bf Checks in ordered limits.} In finite-field tests, the complete square~\eqref{C1-twoparton-S} agreed with direct squaring on singlets of $\mathrm{SU}(2)$, $\mathrm{SU}(3)$ and $\mathrm{SU}(4)$ at the points tested. We also checked the limits of~\eqref{w3-LS} against the energy-ordered results in~\cite{Catani:2019nqv}. For $E_{1,2,3}\ll E_4$ the leading terms of the two functions agreed with equations~(7.17) and~(7.18) at the sampled points. For $E_1\ll E_2\ll E_3\ll E_4$ the quartic coefficient agreed with equations~(7.22) and~(7.23) for massive and massless hard partons, respectively. For subsets of the four gluons we checked the lower correlations against CCT equations~(4.20) and~(5.11) and, for massless hard partons, the forms~(5.13) and~(5.14) derived in~\cite{Bassetto:1983mvz}.

\vskip 5pt
{\bf Compact forms at arbitrary relative energies.} The minimal expression for $w^{(4)[4]}_{BC}$ contains $62$ orbit sums (table~\ref{w3-tab-compact} and equation~\eqref{w3-w44} in appendix~\ref{app-compact4}). The representatives of $17$ orbit sums contain an explicit mass factor $\mathcal{S}_x(q_r)\,\mathcal{S}_x(q_r)$, so these sums vanish for massless $B$ and $C$. The maximally non-abelian function $w^{(4)[2]}_{BC}$ has the minimal form~\eqref{w3-w42} with $110$ orbit sums. Inserting the minimal forms of $\mathcal{S}^{\rm D}_4$ and $\mathcal{S}^{\rm C}_4$ in~\eqref{w3-w-def} gives functions equal to~\eqref{w3-w42} and~\eqref{w3-w44} as formal combinations of monomials (appendix~\ref{C-app-certificate}).

\begin{figure}[t]
\centering
\includegraphics[trim=1pt 1pt 1pt 1pt]{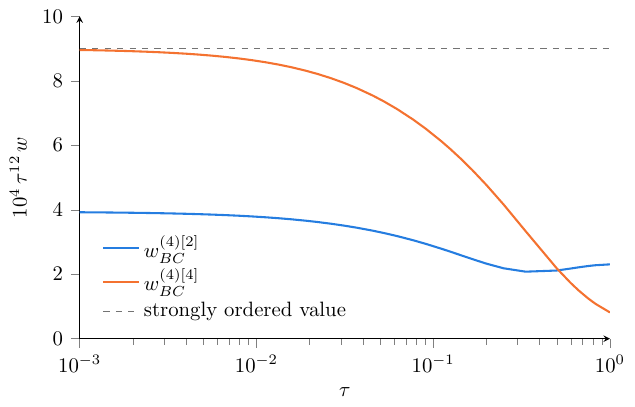}
\caption{The curves show the rescaled functions~\eqref{w3-w-def} for massless $B,C$ in $D=4$ along the trajectory defined in \S\,\ref{sec-two-partons} and sampled in table~\ref{w4-tab-ray}, with $q_1\propto\tau^3$, $q_2\propto\tau^2$ and $q_3\propto\tau$. The dashed line gives the strongly ordered limit of $10^4\tau^{12}w^{(4)[4]}_{BC}$ from equation~(7.23) in~\cite{Catani:2019nqv}.}
\label{w4-fig-ray}
\end{figure}

\vskip 5pt
{\bf Dependence on the relative energies.} We factor out the common soft scale by~\eqref{C2-scaling} and vary the relative energies at fixed directions and fixed $q_4$. Here $\tau$ parametrizes only the energy hierarchy. Table~\ref{w4-tab-ray} and figure~\ref{w4-fig-ray} show the rescaled functions for massless $B,C$ in $D=4$. We take $p_B=(13,12,3,4)$, $p_C=(13,-12,-3,-4)$, $q_1=\tau^3(5,3,0,4)$, $q_2=\tau^2(5,0,4,-3)$, $q_3=\tau\,(3,2,2,1)$ and $q_4=(7,-6,3,-2)$.

In the strongly ordered limit $\tau\to0$, both functions scale as $\prod_{r=1}^4 E_r^{-2}\propto\tau^{-12}$. The rescaled quartic coefficient $10^4\tau^{12}w^{(4)[4]}_{BC}$ tends to $10^4\times6171728/6860403125\mathrel\simeq8.996$ (dashed line in figure~\ref{w4-fig-ray}). At $\tau=1$ the soft energies are comparable. For this configuration in $\mathrm{SU}(3)$, $W_4^{gg}/C_A$ exceeds $W_4^{q\bar q}/C_F$ by $9.35\%$. The exact $w^{(4)[4]}_{BC}$ is about $0.091$ times the value obtained by extrapolating the strongly ordered result to the same momenta. The rescaled dipole function $\tau^{12}w^{(4)[2]}_{BC}$ varies by less than a factor of two over the points shown in figure~\ref{w4-fig-ray}.
\begin{table}[ht]
\centering
\renewcommand{\arraystretch}{1.2}
\begin{tabular}{@{}ccc@{}}
\toprule
$\tau$ & $10^4\,\tau^{12}\,w^{(4)[2]}_{BC}$ & $10^4\,\tau^{12}\,w^{(4)[4]}_{BC}$\\
\midrule
$1/8$ & $2.699613$ & $5.882887$\\
$1/2$ & $2.114561$ & $2.183126$\\
$1$ & $2.305706$ & $0.814200$\\
\bottomrule
\end{tabular}
\caption{The two-parton functions in~\eqref{w3-w-def} are rescaled by $10^4\tau^{12}$ for the massless singlet pair $B,C$ in $D=4$ (\S\,\ref{sec-two-partons}). As $\tau$ varies, $q_4$ and all directions remain fixed.}
\label{w4-tab-ray}
\end{table}

\subsection{The strongly ordered limit}
\label{sec-massive-so}

For a color-singlet pair of hard partons in the adjoint representation of $\mathrm{SU}(N_c)$, a planar dipole cascade gives the leading-color term in the strongly ordered limit. The gluons are emitted from the hardest to the softest, $q_m,q_{m-1},\ldots,q_1$, starting from the two dipoles $(B,C)$ and $(C,B)$. Emission of $q_r$ from a dipole $(u,v)$ replaces it by $(u,r)$ and $(r,v)$ and contributes the factor $w^{(1)}_{uv}(q_r)$ of \S\,\ref{sec-W3-projections}, which equals $-\big(\mathcal{S}_u(q_r)-\mathcal{S}_v(q_r)\big)^2$. This factor follows from summing over physical polarizations for the conserved eikonal current $\mathcal{S}_u^\mu(q_r)-\mathcal{S}_v^\mu(q_r)$. Here $p_u$ is a hard momentum or the momentum of a harder gluon. Let $K_m(p_B,p_C;q_1,\ldots,q_m)$ be $2^{-m}$ times the sum over all $(m+1)!$ histories, each weighted by the product of these factors. For arbitrary masses of $B$ and $C$, the squared current of four strongly ordered soft gluons is
\begin{align}\label{w3-massive-so}
|\bJ(q_1,\ldots,q_4)|^{2\,({\rm s.o.})}_{g(B)g(C)} \,=\, C_A^4\,K_4(p_B,p_C;q_1,\ldots,q_4)\;+\;3N_c^2\,w^{(4)(S)\,({\rm s.o.})}_{BC}\Big|_{\rm CCT\,(7.22)}\,,
\end{align}
where $g(B)g(C)$ denotes the adjoint singlet for any masses. The leading-color term is the planar cascade~\cite{Bassetto:1983mvz,Dokshitzer:1991wu} with the masses retained in the dipole factors. The second term uses the strongly ordered quartic coefficient in equation~(7.22) in~\cite{Catani:2019nqv}.

\vskip 5pt
To derive~\eqref{w3-massive-so}, first take $E_1,E_2,E_3\ll E_4$ with arbitrary ratios among the lower energies. The leading-power factorization in CCT equations~(7.19)--(7.20) also holds for massive hard partons. With $p_A=q_4$, $C_R=C_A=N_c$ and $\lambda_B^{\rm CCT}=\lambda_A^{\rm CCT}=3$ by~\eqref{w3-dAB-general}, it gives
\begin{align}\label{w3-so-factorization}
|\bJ(q_1,\ldots,q_4)|^2_{g(B)g(C)}\,=\,C_A\,w^{(1)}_{BC}(q_4)\Big[\,|\bJ(q_1,q_2,q_3)|^{2\,({\rm dip.})}_{4BC}+3N_c\,w^{(3)\,{\rm quad.}}_{4BC}(q_1,q_2,q_3)\Big]\,.
\end{align}
The emission of $q_4$ from the adjoint singlet produces the antisymmetric three-adjoint singlet, since the adjoint generator is proportional to $f^{abc}$. This selects the quadrupole eigenvalue $3N_c$ in \S\,\ref{sec-W3-projections}. Including the prefactor in~\eqref{w3-so-factorization}, the quadrupole term is $3N_c^2\,w^{(4)(S)\,{\rm CCT}}_{BC}$ by (7.18) in~\cite{Catani:2019nqv}. In the strongly ordered limit, (6.15) of that work gives (7.22).

To evaluate the dipole term, take $E_1\ll E_2\ll E_3\ll E_4$. For a single initial dipole $(x,y)$, let $S$ be a set of gluons softer than both endpoints. Each insertion splits one dipole into two, so inserting the gluons from hardest to softest gives $|S|!$ histories. Denote by $c_{xy}(S)$ the sum of their weights, with a factor $w^{(1)}_{uv}(q_r)/2$ for each insertion. Reversing the orientation of every dipole preserves the weight, so $c_{xy}=c_{yx}$ for the series $c_{xy}=1+\sum_{S\ne\emptyset}c_{xy}(S)\,\xi_S$ formed with the markers of \S\,\ref{w1-sec-exp}. Through three emissions we find
\begin{align}\label{w3-cascade-lemma}
\exp\Big(\sum_{0<|S|\le3}w^{(|S|)\,({\rm s.o.})}_{xy}(S)\,\xi_S\Big)\,=\,c_{xy}^{\,2}\qquad\text{(coefficients of }\xi_S\text{, }|S|\le3\text{)}\,,
\end{align}
where $w^{(|S|)\,({\rm s.o.})}_{xy}(S)$ are the two-parton functions (4.18), (4.20) and (5.11) in~\cite{Catani:2019nqv}, valid for massive and massless partons. We verified~\eqref{w3-cascade-lemma} symbolically as a polynomial identity in the contractions $\mathcal S_u(q_r)\cdot\mathcal S_v(q_r)$, treating them as independent variables and retaining the diagonal mass terms.

By~\eqref{w2-three-parton} and (6.9)--(6.10) in~\cite{Catani:2019nqv}, each block $S$ in the dipole part of the three-gluon square at $C_R=C_A$ contributes $\tfrac12 C_A^{|S|}(w^{(|S|)}_{AB}+w^{(|S|)}_{AC}+w^{(|S|)}_{BC})(S)$. The partition sum therefore gives $C_A^3$ times the coefficient of $\xi_1\xi_2\xi_3$ in the product of three exponentials, one per dipole, each with half the exponent in~\eqref{w3-cascade-lemma}. Choosing the square root with constant term one, we obtain $c_{AB}\,c_{AC}\,c_{BC}$ for this product.

The two initial dipoles evolve independently, so $K_m$ is the coefficient of $\xi_1\cdots\xi_m$ in $c_{BC}c_{CB}=c_{BC}^2$. For $m=4$, either dipole can emit $q_4$, giving a total weight $2\times w^{(1)}_{BC}(q_4)/2$. Up to orientation, the resulting dipoles are $(B,4)$, $(4,C)$ and $(C,B)$. Their product $c_{B4}c_{4C}c_{CB}$ is precisely the one above with $p_A=q_4$. The dipole term in~\eqref{w3-so-factorization} therefore equals $C_A^4 K_4$, completing the derivation of~\eqref{w3-massive-so}. We also verified~\eqref{w3-massive-so} exactly at four kinematic points with massive hard partons.

\vskip 5pt
For massless $B$ and $C$ we recover the multi-eikonal function~\cite{Bassetto:1983mvz} through $m=4$, $K_m=2(p_B\cdot p_C)^2F^{(m+2)}_{\rm eik}$ with $F^{(m+2)}_{\rm eik}$ defined in equation~(6.23) in~\cite{Catani:2019nqv}. Equation~\eqref{w3-massive-so} then reduces to CCT equation~(7.21),
\begin{align}\label{w3-721}
|\bJ(q_1,\ldots,q_4)|^{2\,({\rm s.o.})}_{g(B)g(C)} \,=\;& 2\,C_A^4\,(p_B\newcdot p_C)^2\,F^{(6)}_{\rm eik}(p_B,p_C,q_1,\ldots,q_4)
\nonumber\\
&+3N_c^2\,w^{(4)(S)\,({\rm s.o.})}_{BC}(q_1,\ldots,q_4)\Big|_{\rm CCT\,(7.23)}\,,
\end{align}
where the color-monster function is given by (7.23) in~\cite{Catani:2019nqv}. We reconstructed the complete square from~\eqref{eq-twoparton} and the lower-order correlations. At the massless points tested, its strongly ordered limit reproduces the two terms in~\eqref{w3-721} separately and exactly. For massive hard partons both terms change. In particular, the diagonal mass terms in the dipole weights must be retained in $K_4$, as in~\eqref{w3-massive-so}.
\Needspace{8\baselineskip}
\subsection{The exponent of the generating functional}
\label{w4-sec-physics}

The general four-gluon correlation fixes the fourth-order term in the exponent. To see this, assign a weight $\eta(q)$ to each emitted gluon and collect the tree-level squares in the generating functional~\cite{Catani:2019nqv}
\begin{align}\label{w4-gf}
\mathcal Z[\eta]\,=\,\mathbf 1+\sum_{m\ge1}\frac1{m!}\int\prod_{r=1}^m[dq_r]\,\eta(q_r)\;|\bJ_m(q_1,\ldots,q_m)|^2\,,
\qquad
[dq]\,=\,\frac{d^Dq}{(2\pi)^{D-1}}\,\delta_+(q^2)\,,
\end{align}
which is a formal power series with coefficients acting on the hard color space. The partition formula~\eqref{eq-exponentiation} gives
\begin{align}\label{w4-gf-exp}
\mathcal Z[\eta]\,=\,\exp\mathcal W[\eta]\,,
\qquad
\mathcal W[\eta]\,=\,\sum_{m\ge1}\frac1{m!}\int\prod_{r=1}^m[dq_r]\,\eta(q_r)\;\bW_m(q_1,\ldots,q_m){\,.}
\end{align}
Indeed, by expanding the exponential and symmetrizing the integration variables, we obtain one normalized operator product per set partition. The integrand of the connected $m$-gluon contribution to the exponent is therefore $\bW_m$. The related exponentiation of eikonal cross sections and Wilson-line correlators is organized in terms of webs~\cite{Sterman:1981jc,Gatheral:1983cz,Frenkel:1984pz,Gardi:2010rn,Mitov:2010rp,Gardi:2011wa,Gardi:2011yz,Dukes:2013wa,Gardi:2013ita,Dukes:2013gea,Vladimirov:2015fea,Agarwal:2020nyc,Agarwal:2021him,Gardi:2021gzz,Agarwal:2022wyk,Agarwal:2022xec,Mishra:2023acr,Agarwal:2023yos,Agarwal:2024srg,Danish:2025xyy}. On hard color singlets, the results of \S\,\ref{sec-C3} reproduce the exponent through ${\cal O}(\eta^3)$. It contains a dipole part $-\tfrac12\sum_{i,k}\bT_i\cdot\bT_k\,W^{\rm CCT}_{(p_i,p_k)}[\eta]$, whose term of order $\eta^m$ carries $C_A^{m-1}$, and a quadrupole part that starts at ${\cal O}(\eta^3)$, (8.7)--(8.9) in~\cite{Catani:2019nqv}. The singlet restriction matters for this comparison because of~\eqref{w2-W2-diff}. On the full color space the fourth-order term follows from~\eqref{eq-W4-note},
\begin{align}\label{w4-exponent-u4}
&\mathcal W[\eta]\Big|_{\eta^4}\,=\,\frac1{4!}\int\prod_{r=1}^4[dq_r]\,\eta(q_r)
\nonumber\\*[0.2em]
&\qquad\times\Big[\,C_A^3\sum_{i,k}\bD_{ik}\,\mathcal S^{\rm D}_{4,ik}+C_A\!\sum_{i,k,l,m}\bQ_{iklm}\,\mathcal S^{\rm Q}_{4,iklm}+\!\sum_{i,k,l,m}\bC_{iklm}\,\mathcal S^{\rm C}_{4,iklm}\Big](1234)\,.
\end{align}
Restoring the couplings in~\eqref{w4-gf} amounts to replacing $\eta(q)$ by $(\mu^\epsilon g_s)^2\eta(q)$. Equation~\eqref{w4-exponent-u4} therefore gives the four-real-gluon contribution to the exponent at order $\alpha_s^4$.

\vskip 5pt
{\bf The exponent and the hard color state.} The exponentiation is a statement about operators on the color space of the hard partons. A hard process probes $\mathcal Z$ through its expectation value $\langle\mathcal Z\rangle_{\rm H}=\Tr_{\rm H}(\rho_{\rm H}\mathcal Z)$ in the hard color density matrix introduced in~\eqref{phys:hard-density}. Taking the color expectation value does not generally commute with taking the logarithm. In the notation of~\eqref{W-exponentiation}, the second-order coefficient of $\xi_1\xi_2$ in $\log\langle\mathcal Z(\xi)\rangle_{\rm H}$ is $\langle\bW(12)\rangle_{\rm H}+\langle\Sym(\bW(1),\bW(2))\rangle_{\rm H}-\langle\bW(1)\rangle_{\rm H}\langle\bW(2)\rangle_{\rm H}$. It differs from the coefficient $\langle\bW(12)\rangle_{\rm H}$ in $\langle\log\mathcal Z(\xi)\rangle_{\rm H}=\langle\mathcal W(\xi)\rangle_{\rm H}$ by the color covariance of the one-gluon correlations in the hard state. This covariance vanishes when the color-singlet space is one-dimensional, as for two hard partons in conjugate irreducible representations. In that case every correlation acts as a scalar and $\log\langle\mathcal Z\rangle_{\rm H}=\langle\mathcal W\rangle_{\rm H}$. For three hard partons, the covariance also vanishes, even with several singlet channels, because all dipoles act as scalars (\S\,\ref{sec-W3-projections}). It can be nonzero for four hard partons. Consequently, the connected radiation factors of a specified hard process are generated by $\log\langle\mathcal Z\rangle_{\rm H}$ and can differ from the projections $\langle\bW_m\rangle_{\rm H}$ of the connected operators.

\vskip 5pt
{\bf Four hard lines.} For four hard lines in the representations $F$, $\bar F$, $F$, $\bar F$ of $\mathrm{SU}(2)$, the singlet space is two-dimensional. Let $\ket{u}$ and $\ket{v}$ denote the singlets $\tfrac12\delta_{c_1c_2}\delta_{c_3c_4}$ and $\tfrac12\delta_{c_1c_4}\delta_{c_3c_2}$ in the color indices $c_1,\ldots,c_4$ of the lines. Then $\ket{s_1}=\ket{u}$ and $\ket{s_2}=(2\ket{v}-\ket{u})/\sqrt3$ form an orthonormal basis. Take $D=4$, $p_1=(5,3,4,0)$, $p_2=(3,-2,-1,0)$, $p_3=(4,-2,0,1)$, $p_4=(7,-2,6,3)$ and soft gluons of unit energy, $q_r=(1,\vec n_r)$ with $3\vec n_1=(-2,-1,2)$, $3\vec n_2=(1,-2,-2)$, $3\vec n_3=(-1,-2,2)$ and $3\vec n_4=(2,2,1)$. For $\rho_{\rm H}=\ket{s_1}\bra{s_1}$ the covariance above is the product of the off-diagonal entries $\braket{s_1|\bW(r)|s_2}$ for $r=1,2$. Using $\braket{s_1|\bD_{13}|s_2}=\sqrt3/4$ and color conservation within each pair of $\ket{s_1}$, we obtain from~\eqref{w1-W1} the matrix element $-\tfrac{\sqrt3}{2}(s_{13}-s_{14}-s_{23}+s_{24})(r)$, nonzero for both gluons. In the same basis the quadrupole term of~\eqref{eq-W4-note} is
\begin{align}\label{w4-four-line-Q}
C_A\!\sum_{i,k,l,m}\bQ_{iklm}\,\mathcal{S}^{\rm Q}_{4,iklm}(1234){\,\approx\,}\begin{pmatrix}\phantom{-}29.825&-49.643\\-49.643&\phantom{-}49.823\end{pmatrix}.
\end{align}
On this singlet subspace $|\bJ_4|^2$ has eigenvalues $640.755$ and $2582.131$, whereas $\bW_4$ has eigenvalues $-62.902$ and $83.880$. The complete square is positive in this example, while its connected part takes both signs. The two matrices do not share an eigenbasis. Hence, the eigenvalues $633.645$ and $2568.264$ of $\mathbf P_4=|\bJ_4|^2-\bW_4$ cannot be obtained by subtracting the two spectra pairwise.

For the same momenta and pattern of fundamental and antifundamental lines in $\mathrm{SU}(3)$ we obtain the eigenvalues $4989.325$ and $16143.571$ of $|\bJ_4|^2$ and $-458.839$ and $261.799$ of $\bW_4$. In $\mathrm{SU}(4)$, the smallest $\mathrm{SU}(N_c)$ with $\widehat d_A\neq0$, the eigenvalues are $18085.456$ and $54746.234$ for $|\bJ_4|^2$ and $-1637.023$ and $678.624$ for $\bW_4$. In $\mathrm{SU}(4)$ the quartic term in~\eqref{eq-W4-note} has the eigenvalues $17.287$ and $34.538$. Replacing $\bC_{iklm}$ by its primitive part $\widehat d_A^{\,abcd}\operatorname{Sym}(\bT_i^a,\bT_k^b,\bT_l^c,\bT_m^d)$ gives eigenvalues $3.213$ and $11.199$.

\vskip 5pt
{\bf Dipole scaling and its violation.} Through $\mathcal{O}(\eta^2)$ the exponent contains only dipoles $\bT_i\cdot\bT_k$ with representation-independent coefficients. This is the exponentiated color-dipole scaling of $\mathcal Z[\eta]$~\cite{Catani:2019nqv}. For three or more hard partons the quadrupole can break dipole scaling at $\mathcal{O}(\eta^3)$.

On a two-parton singlet the quadrupole vanishes by~\eqref{w3-Q-BC}. Each connected correlation through three gluons is then proportional to $C_RC_A^{m-1}$ with a kinematic factor common to all representations. Thus $\mathcal Z[\eta]\ket{BC}=\exp\{C_R\,W^{\rm CCT}_{(p_B,p_C)}[\eta]+{\cal O}(\eta^4)\}\ket{BC}$ with the same functional $W^{\rm CCT}_{(p_B,p_C)}[\eta]$ for quarks and gluons. Casimir scaling applies to the exponent. The complete square already contains higher powers of $C_R$ from products of lower correlations.

At $\mathcal{O}(\eta^4)$ the dipole term in~\eqref{w4-exponent-u4} carries $C_A^3$ and the quadrupole still vanishes on the singlet. The quartic operator $\bC_{iklm}$ acts as $\pm d_R^{abcd}d_A^{abcd}/N_R$ by~\eqref{w3-C-BC}, giving the term $2\,(d_R^{abcd}d_A^{abcd}/N_R)\,w^{(4)[4]}_{BC}$ in~\eqref{eq-twoparton}. For $\mathrm{SU}(3)$ the ratio of quartic invariants for $gg$ and $q\bar q$ singlets is $\tfrac{27}{4}$, whereas $C_A/C_F=\tfrac94$ by~\eqref{w3-dAB-general}. The quartic contribution thus breaks quadratic Casimir scaling. The generalized scaling in~\eqref{eq-twoparton} holds for any irreducible representation provided that both $C_R$ and $d_R^{abcd}d_A^{abcd}/N_R$ are replaced at fixed momenta~\cite{Catani:2019nqv}. In $\mathrm{SU}(3)$ the quartic invariant is quadratic in $C_R$ (\S\,\ref{sec-two-partons}), even though $\widehat d_A$ vanishes.

\vskip 5pt
{\bf The quartic operator for three or more hard partons.} The operator $\bC_{iklm}$ correlates the colors of up to four hard partons. Its structure depends on the gauge group. For $\mathrm{SU}(N_c)$ with $N_c\ge4$ its primitive part $\widehat d_A^{\,abcd}\operatorname{Sym}(\bT_i^a,\bT_k^b,\bT_l^c,\bT_m^d)$ is itself a color operator. On four distinct lines in nontrivial representations this operator is independent of dipole pairs and quadrupoles at degree four in the charges (\S\,\ref{w3-sec-W4}). In $\mathrm{SU}(2)$ and $\mathrm{SU}(3)$ the primitive tensor vanishes, and $\bC_{iklm}$ is $c_A$ times its $\delta\delta$ terms, the four completely symmetrized charges contracted in pairs (\S\,\ref{w1-sec-exp}). When all four hard labels are distinct, charges on different lines commute, giving the exact identity
\begin{equation}
 \bC_{iklm}=\frac34
 \bigl(\bD_{ik}\bD_{lm}+\bD_{il}\bD_{km}+\bD_{im}\bD_{kl}\bigr),
 \qquad i,k,l,m\ \hbox{all distinct},\quad \hbox{$\mathrm{SU}(3)$}.
 \label{phys:su3-trace-dipoles}
\end{equation}
For $\mathrm{SU}(2)$ the coefficient is $c_A=\tfrac23$ instead of $\tfrac34$. When the four labels refer to at most two distinct lines, the full symmetrization in~\eqref{C2-dAhat-contact} generates contact terms that would be missed by identifying labels directly in~\eqref{phys:su3-trace-dipoles}. For $\mathrm{SU}(2)$ and $\mathrm{SU}(3)$, \eqref{C2-dAhat-contact} with $\widehat d_A=0$ gives the following results for two coincident pairs and for three or four coincident labels,
\begin{align}\label{C6-coincident}
\bC_{iikk}\,&=\,c_A\big(C_iC_k+2\bD_{ik}^{\,2}+\tfrac12C_A\bD_{ik}\big)\,,
\qquad
\bC_{iiik}\,=\,c_A\big(3C_i-\tfrac12C_A\big)\bD_{ik}\,,
\qquad i\neq k\,,
\nonumber\\*
\bC_{iiii}\,&=\,c_A\big(3C_i^2-\tfrac12C_AC_i\big)\,,
\end{align}
where the terms with $C_A$ are the contact terms. $\bC_{iiii}$ is the quartic Casimir of line $i$, in agreement with the relation for $d_R^{abcd}d_A^{abcd}/N_R$ in \S\,\ref{sec-two-partons}. For a single coincident pair we first use the symmetry of $\bC$ to put the pair in the first two slots. For $\bC_{iikl}$ with $i,k,l$ distinct, identifying the first two labels in~\eqref{phys:su3-trace-dipoles} then gives the required dipole anticommutator.

Connectedness refers to the subtraction $|\bJ_4|^2-\mathbf P_4$. Although $\widehat d_A$ vanishes in $\mathrm{SU}(3)$, the coefficient $\mathcal S^{\rm C}_{4,iklm}$ survives this subtraction. It depends jointly on the four soft momenta and multiplies the dipole products in~\eqref{phys:su3-trace-dipoles}, together with their contact terms. Thus in QCD the exponent first contains products of dipoles at order $\eta^4$ in this basis.

\section{Reduction by color identities}\label{sec-C4}

\label{sec-method}

Some color identities reduce a sum of pairings related by endpoint exchanges, whereas $|\bJ_m|^2$ contains individual pairings. To use these identities under the hard-label sums, we must choose exchanges that preserve the kinematic weight. We establish this symmetry and reduce the graphs class by class using the identities and equation numbers of Paper~II~\cite{SoftGluons:II}. This {\it identity route} gives $\bW_3$ and the complete four-gluon square from which we extract $\bW_4$ in \S\,\ref{C5-sec-subtraction}. The complementary {\it PBW route} uses the Poincar\'e--Birkhoff--Witt symmetrization~\cite{Poincare:1900,Birkhoff:1937,Witt:1937} in the master identity~\eqref{C2-master} to reduce the square directly (\S\,\ref{sec-W4}).

\subsection{Matching pairs of terms with identities}
\label{sec-matching}
\label{w1-sec-assembly}

{\bf Kinematic weights.}\label{C4-sec-pairings} In~\eqref{w1-hermitian} each pair $(t,t')$ contributes a color tensor $\varphi_t^{c}\varphi_{t'}^{c'}$ contracted with the symmetrized charge products $\mathcal T_t$ and $\mathcal T'_{t'}$. Its kinematic weight $H_{tt'}$ is the contraction of the chain coefficients in~\eqref{w1-monomial}. As in section~\noteref{w1-sec-match}{5.3} in~\cite{SoftGluons:II}, we keep the polarization and interference signs separate from $H_{tt'}$ and include them in~\eqref{w1-assembly-factor}. Each block with word $w$ contributes one charge and a tensor $\widehat\Gamma_l(w)$ on the same hard line $l$, the {\it hard line of the block} in~\eqref{w1-K-words}. We sum over these lines independently, even for blocks common to both terms.

\vskip 5pt
{\bf Color graphs.} The color content of a pair is its {\it color graph}: its structure constants and charges, joined by the contracted adjoint indices. We denote it by the words of the two terms, $t\times t'$, with the blocks of a term separated by vertical bars (section~\noteref{sec-quartic-networks}{3.5} in~\cite{SoftGluons:II}). Pairs belong to the same class if their color graphs are isomorphic with the factor labels preserved or exchanged as a whole. The same identity reduces all pairs in a class up to a relabeling of the charges and a sign. The bubbles and triangles of a color graph, closed loops of two and of three structure constants, are contracted with $f^{acd}f^{bcd}=C_A\delta^{ab}$ and $f^{axy}f^{byz}f^{czx}=\tfrac{C_A}{2}f^{abc}$, \noteeq{eq-f-contraction-2}{2.3} and \noteeq{eq-f-contraction-3}{2.4} in Paper~II. The {\it residual color graph} has fewer structure constants and the same charges. It matches a color identity, reduces to a dipole or vanishes by lemma~\noteref{lem-k33}{3.4} in Paper~II. By that lemma, the two color graphs obtained from the complete bipartite graph $K_{3,3}$ by cutting one edge or by removing one vertex vanish for every Lie algebra with an invariant nondegenerate bilinear form. Each graph admits an automorphism that fixes the free indices but reverses the cyclic order at an odd number of structure constants. It therefore equals its own negative.

\vskip 5pt
{\bf Matching.} A match between the residual graph and a color identity specifies a bijection $\varpi$ from the charges of the pair to the parton-label slots of the identity. The proportionality factor in the matching is $\kappa=\pm C_A^{n_{\rm bub}+n_{\rm tri}}/2^{n_{\rm tri}}$ (equation~\noteeq{w1-kappa}{5.3} in~\cite{SoftGluons:II}), where $n_{\rm bub}$ and $n_{\rm tri}$ count bubbles and triangles. The sign follows from the orientation of the structure constants and can change under a different choice of $\varpi$. Listing the hard lines in the order of the parton labels gives the {\it line assignment}. It determines which Kronecker deltas contribute and which hard labels are exchanged at the endpoints.

\vskip 5pt
{\bf Symmetrized identities in the weighted square.}\label{w1-sec-closure} The square contains bare pairings, whereas some identities reduce the {\it closure} of a pairing, the sum of the pairing and its images under endpoint exchanges (section~\noteref{sec-physical-endpoint-closures}{3.6} in~\cite{SoftGluons:II}). The two charges exchanged, one in each factor, carry the same adjoint index. This can be a soft color index or the index left by contracting a bubble between identical chains. We use all the closure identities except~\noteeq{eq-quartic-ff-fTTT-triangle}{4.20}. We select exchanges that preserve the kinematic weight, as required by the endpoint condition (section~\noteref{w1-sec-match}{5.3} and theorem~\noteref{B5-prop-closure}{5.1} in Paper~II).

\vskip 5pt
Suppose that the charges $\bT_i^{b}$ and $\bT_{i'}^{b}$ are the endpoints of a common block with the same word $w$ in $t$ and $t'$. Each gluon in $w$ occurs only in $\widehat\Gamma_i(w)$ on the left and $\widehat\Gamma_{i'}(w)$ on the right. Contracting their Lorentz indices gives
\begin{align}\label{w1-closure-factor}
H_{tt'}\,=\,\big\langle\widehat\Gamma_i(w)\,\big|\,\widehat\Gamma_{i'}(w)\big\rangle\times\big(\text{a factor independent of }i\text{ and }i'\big)\,,
\end{align}
where the first factor is symmetric under $i\leftrightarrow i'$ because the metric is symmetric. At fixed values of all other hard labels, write the weight~\eqref{w1-closure-factor} as $H(i,i')$ and the color operator as $\mathcal{O}(i,i')$. Since the two charges carry the same adjoint index, exchanging them gives $\mathcal{O}(i',i)$. Averaging over the two assignments gives
\begin{align}\label{w1-closure-display}
\sum_{i,i'}\mathcal{O}(i,i')\,H(i,i')\,=\,\frac12\sum_{i,i'}\big[\mathcal{O}(i,i')+\mathcal{O}(i',i)\big]\,H(i,i')
\qquad\text{if}\quad H(i,i')=H(i',i)\,,
\end{align}
where the second term follows by interchanging the dummy labels $i,i'$. For $n_{\rm ex}$ independent commuting exchanges that preserve the weight, the same argument gives the closure multiplied by $2^{-n_{\rm ex}}$. The exchange average is independent of the factor $\tfrac12$ that avoids double counting a diagonal pair in~\eqref{w1-hermitian}. The exchange criterion~\noteeq{eq-lit-closure-general}{3.22}--\noteeq{eq-lit-common-block-closure}{3.23} in~\cite{SoftGluons:II} applies equally to physical polarization projectors and to $-g^{\mu\nu}$. Table~\noteref{tab-quartic-networks}{3} in Paper~II identifies the common blocks for the four-gluon closures.

\vskip 5pt
Two different words on the same block can give a contraction that changes under $i\leftrightarrow i'$, as illustrated by $\widehat\Gamma_i(234)$ and $\widehat\Gamma_{i'}(243)$ in \S\,\ref{C4-sec-example}. We therefore choose the line assignment $\varpi$ so that the exchanges we use to generate the closure pair charges carrying identical words. A different exchange generating the same closure need not preserve the weight. This prescription suffices for all three classes at $m=3$ and all eleven at $m=4$ that use closures (\S\S\,\ref{sec-three} and~\ref{sec-four}). The bare form of Czakon's second identity, \noteeq{Czakon-id-2-bare}{4.3}, is not needed.

\vskip 5pt
{\bf Example.} For the diagonal pair $(\bJ[12|3],\bJ[12|3])$, $-\bJ[12|3]^\dagger\star\bJ[12|3]=\bJ[12|3]\star\bJ[12|3]$. The bubble of the two structure constants leaves $-\tfrac{C_A}{4}\,\{\bT_i^x,\bT_l^{a_3}\}\{\bT_k^x,\bT_m^{a_3}\}$, with the monomial $\widehat\Gamma_i(12)\,\widehat\Gamma_k(12)\,\mathcal{S}_l(q_3)\,\mathcal{S}_m(q_3)$. The monomial is symmetric under the exchange of the two sides, $(i,l)\leftrightarrow(k,m)$, so the ordered product may be replaced by one half of the anticommutator of the two braces. This is the bare pairing~\noteeq{Czakon-id-2-bare}{4.3}, whose closure is \noteeq{Czakon-id-2}{4.2}. The two charges $\bT_l^{a_3}$ and $\bT_m^{a_3}$ carry the word $3$ on both sides. Since the monomial is also symmetric under $l\leftrightarrow m$, the bare pairing can be replaced by half its closure under the weighted sum. Thus in this sum the ordered product can be replaced by one quarter of the closure $\{\{\bT_i^x,\bT_l^{b}\},\{\bT_k^x,\bT_m^{b}\}\}+\{\{\bT_i^x,\bT_m^{b}\},\{\bT_k^x,\bT_l^{b}\}\}$, the left-hand side of \noteeq{Czakon-id-2}{4.2} with its labels $(i,j,k,l)$ on the lines $(i,l,k,m)$:
\begin{align}
-\bJ[12|3]^\dagger\star\bJ[12|3]
\,=\,&-\frac{C_A}{16}\sum_{i,k,l,m}\Big[\big\{\{\bT_i^x,\bT_l^{b}\},\{\bT_k^x,\bT_m^{b}\}\big\}+\big\{\{\bT_i^x,\bT_m^{b}\},\{\bT_k^x,\bT_l^{b}\}\big\}\Big]
\nonumber\\*
&\times\widehat\Gamma_i(12)\,\mathcal{S}_l(q_3)\,\widehat\Gamma_k(12)\,\mathcal{S}_m(q_3)\,.
\label{w1-example-closure}
\end{align}
The right-hand side of \noteeq{Czakon-id-2}{4.2} then gives $\{\bD,\bD\}$ terms and $C_A\bD$ terms. Appendix~\ref{w2-sec-classes} gives the reduction for all nine classes. In \S\,\ref{C4-sec-example} we treat a four-gluon pairing for which either of two exchanges generates the same closure but only one preserves the weight.

\vskip 5pt
{\bf Assembly.} For each unordered pair $\{t,t'\}$ we apply $\varpi^{-1}$ to express the right-hand side of the identity in the line labels of the pair. We then multiply by $H_{tt'}$ and by the factor
\begin{align}\label{w1-assembly-factor}
(-1)^m\,(-1)^{\lfloor(|\pi|-|\pi'|)/2\rfloor}\;\Big(\frac12\Big)^{\delta_{tt'}}\;\frac{1}{|\pi|!\,|\pi'|!}\;\kappa\;\frac{s_{\rm id}}{c_{\rm id}}\;\frac{1}{2^{n_{\rm ex}}}\,,
\end{align}
where the signs follow from~\eqref{w1-hermitian}. For $t=t'$ we take half the anticommutator because the diagonal pair occurs only once. The two factorials convert the normalized products in the current to the braces in~\noteeq{def-symmetrization}{2.6} in~\cite{SoftGluons:II}. Matching gives $\kappa$. The prefactor on the left-hand side of the identity is $c_{\rm id}$, and the closure average contributes $2^{-n_{\rm ex}}$. For a commutator $s_{\rm id}=+1$ if its factors occur in the order of the identity and $-1$ if reversed. For an anticommutator $s_{\rm id}=1$ unless the identity uses the ordered product of two single charges contracted with a symmetric tensor. In that case the anticommutator doubles the product, giving $s_{\rm id}=2$. Here this occurs for the dipole definition~\noteeq{def-dipole}{2.7} in Paper~II. We reduce the graph of~\noteeq{eq-triple-ff-ff}{4.4} there by contracting its triangle first (table~\ref{w2-tab-networks}). The factors $\kappa\,2^{-n_{\rm ex}}/(|\pi|!\,|\pi'|!)$, with the sign determined by the order of the two factors in a commutator, give the unweighted right-hand side for the class (section~\noteref{w1-sec-match}{5.3} in Paper~II).

\vskip 5pt
The Kronecker deltas identify blocks that attach to the same hard line. We call each set of blocks linked in this way a {\it line group} and assign it a single hard label. We collect terms with the same color operator and, for each group, the same words on each side of the square. This gives
\begin{align}\label{w1-idroute-output}
|\bJ_m|^2\,=\,\sum_{\rm terms}c\;\sum_{\rm lines}\mathcal{O}\;H\,,
\end{align}
where $\mathcal{O}$ is a reduced color operator and $H$ is a monomial in the chain coefficients. The factor $c$ is a polynomial in $C_A$ with coefficients of the form $a+b/(N_A+2)$ for rational $a,b$. The denominator $N_A+2$ comes from the traceless projection. We sum independently over the hard label of each group, allowing different groups to share a line. To count {\it canonical terms} (table~\ref{w2-tab-networks}), we first use the Jacobi relations~\eqref{w1-gamma-rel} to expand each word in fixed-first words. We then identify monomials related by a relabeling of the summed lines or by operator symmetries. The coefficient functions of $\bW_m$ are counted in {\it monomials} with fixed line slots and in their $\mathfrak{S}_m$ {\it seeds} (\S\,\ref{w1-sec-seeds}), and the compact forms in {\it orbit sums} (\S\S\,\ref{w2-sec-compact} and~\ref{w3-sec-compact}).

\vskip 5pt
Theorem~\noteref{B5-prop-closure}{5.1} in~\cite{SoftGluons:II} restricts $\mathcal O$ to three basic operators and their allowed products, together with tripole pairs. The basic operators are the dipole $\bD_{ik}$ (including $\bD_{ii}=C_i$), the ordered quadrupole $\bQ_{iklm}$ in~\eqref{w1-Qnote} and the contraction of four charges with the primitive quartic tensor $\widehat d_A$ (equations~\noteeq{def-dipole}{2.7}, \noteeq{def-quadrupole}{2.11} and~\noteeq{eq-quartic-primitive-adjoint}{2.19} in Paper~II). The products are unnormalized symmetrized products of two, three or four dipoles and anticommutators of a quadrupole with a dipole. In the tripole pairs $\{\bF_{ikl},\bF_{i^\prime k^\prime l^\prime}\}$ each tripole of \S\,\ref{C2-sec-master} satisfies $\bF_{ikl}=i[\bD_{ik},\bD_{kl}]$ by~\noteeq{eq-tripole-dipoles}{2.9} in Paper~II and vanishes if two of its labels coincide. These pairs are allowed by the even-charge rule (theorem~\noteref{B3-parity}{3.3} in Paper~II) but cancel in the complete square (\S\,\ref{w3-sec-networks}).

\subsection{Three soft gluons}
\label{sec-three}

The three-gluon square illustrates how the color reduction separates products of lower correlations from $\bW_3$. The $36$ ordered pairs of the six terms of the current (\S\,\ref{w2-sec-current}) fall into nine classes of color graphs, each reduced by a single color identity or by the definition of the dipole.

\vskip 5pt
{\bf Conventions.} In the displays, the factor $s_{ik}(r)$ in~\eqref{w1-W1}, which carries both occurrences of the label $r$, replaces the two eikonal vectors $\mathcal S_i(q_r)$ and $\mathcal S_k(q_r)$ of gluon $r$ whenever they are adjacent. A wider space separates the two sides of a monomial where both are shown, as in \eqref{w2-C7}, and every factor stays on its side. We write $\Lnote{n}$ and $\Rnote{n}$ for the left- and right-hand sides of $(n)$ in~\cite{SoftGluons:II}, as functions of its parton labels in the order listed there. The expression $\Rnote{n}$ is valid for all coincidences of the labels.

\subsubsection{The square by color graphs}
\label{w2-sec-networks}

Inserting the current~\eqref{w1-J3} into the $-g$ form \eqref{eq-Jsq-g} of the squared current gives
\begin{align}\label{w2-square}
|\bJ_3|^2\,=\,-\,\bJ_3^\dagger\star\bJ_3\,=\,-\sum_{t,t'}\bJ[t]^\dagger\star\bJ[t']\,=\,\sum_{n=1}^{9}\mathcal{C}_n\,,
\qquad
\mathcal{C}_n\,=\,-\!\!\sum_{(t,t')\in n}\bJ[t]^\dagger\star\bJ[t']\,,
\end{align}
where $t,t'$ run over the six terms in \eqref{w1-J3} and the sign $(-1)^3$ in \eqref{eq-Jsq-g} is written out. The nine classes of table~\ref{w2-tab-networks} refine a coarser grouping by the three color factors of the current: $\bJ^{(3)}=\bJ[1|2|3]$, $\bJ^{(2)}=\sum_{rs|u}\bJ[rs|u]$ and $\bJ^{(1)}=\bJ[123]+\bJ[132]$. These contributions carry three charges, two charges and one charge, respectively, and obey $\bJ^{(3)\dagger}=\bJ^{(3)}$, $\bJ^{(2)\dagger}=-\bJ^{(2)}$ and $\bJ^{(1)\dagger}=\bJ^{(1)}$. With $[A_1,A_2]_\star=A_1\star A_2-A_2\star A_1$ and $\{A_1,A_2\}_\star=A_1\star A_2+A_2\star A_1$, the square is $-\bJ^{(3)}\star\bJ^{(3)}-[\bJ^{(3)},\bJ^{(2)}]_\star-\{\bJ^{(3)},\bJ^{(1)}\}_\star+\bJ^{(2)}\star\bJ^{(2)}+[\bJ^{(2)},\bJ^{(1)}]_\star-\bJ^{(1)}\star\bJ^{(1)}$. Its six parts contain $1$, $6$, $4$, $9$, $12$ and $4$ ordered pairs, respectively. Classes $1$ and $3$ make up ${-}\bJ^{(1)}\star\bJ^{(1)}$. Classes $2$ and $4$ contain the pairings of $\bJ^{(2)}$ with $\bJ^{(1)}$, and class $5$ contains those of $\bJ^{(3)}$ with $\bJ^{(1)}$. Classes $6$ and $7$ make up $\bJ^{(2)}\star\bJ^{(2)}$. Class $8$ contains the pairings of $\bJ^{(3)}$ with $\bJ^{(2)}$, and class $9$ is ${-}\bJ^{(3)}\star\bJ^{(3)}$. A single interference term in this decomposition can therefore involve several color identities.

\vskip 5pt
{\bf Reading table~\ref{w2-tab-networks}.} Color graphs and pairs are written in the word notation of section~\noteref{sec-quartic-networks}{3.5} in~\cite{SoftGluons:II}. Thus $1|23$ is the product of the one-gluon block $\{1\}$ with the chain $\varphi^c_{23}\bT^c=f^{a_2a_3c}\bT^c$, while $123$ is the three-gluon chain. We denote a term $\bJ[t]$ in \eqref{w1-J3} by its word $t$ ($w\in\{123,132\}$, $rs|u$ or $1|2|3$). In the two classes whose structure constants contract completely to a multiple of $\delta^{ee'}$, the pairing reduces to a single dipole, $\bT_i^a\bT_j^a=\bD_{ij}$, by~\noteeq{def-dipole}{2.7}. A dagger marks the two color graphs that also appear on the left-hand sides of alternative triple identities, $123\times1|23$ and $123\times132$, \noteeq{eq-triple-ff-fTT}{4.5} and \noteeq{eq-triple-ff-ff}{4.4}, respectively. The identity route contracts the triangle in each graph first. The last column gives the color operators of $\mathcal{C}_n$ after applying all Kronecker deltas. The numbers in parentheses count distinct canonical terms (\S\,\ref{w1-sec-assembly}) for each operator. The braces $\{\bD,\bD\}$ and $\{\bD,\bD,\bD\}$ are unnormalized symmetric products. For each operator the power of $C_A$ is the same in every row. Six color graphs are left-hand sides of the triple identities, and three reduce by bubble contractions alone to the Czakon identities or to $C_A^2\bD_{ij}$. In all, the definition of the dipole reduces $4$ ordered pairs (classes $1$ and $3$) and Czakon's first identity $12$ (classes $2$ and $4$). Appendix~\ref{w2-sec-classes} reduces the nine classes one by one.

\begin{table}[t]
\centering
\linespread{1}\footnotesize
\setlength{\tabcolsep}{3pt}
\renewcommand{\arraystretch}{1.25}
\begin{tabular}{@{}c l p{4.6cm} r l p{4.4cm}@{}}
\toprule
$n$ & color graph & \raggedright pairs $(t,t')$ & $\sharp$ & identity & \raggedright operators in $\mathcal{C}_n$ (terms) \tabularnewline
\midrule
1 & $123\times123$ & \raggedright $123{\times}123$, $132{\times}132$ & 2 & \noteeq{def-dipole}{2.7} & \raggedright $C_A^2\bD$\,(2) \tabularnewline
2 & $123\times12|3$ & \raggedright $123{\times}12|3$, $132{\times}13|2$, and reversed & 4 & \noteeq{Czakon-id-1}{4.1} & \raggedright $C_A^2\bD$\,(4) \tabularnewline
3 & $123\times132$ & \raggedright $123{\times}132$, and reversed & 2 & \noteeq{def-dipole}{2.7}$^{\dagger}$ & \raggedright $C_A^2\bD$\,(1) \tabularnewline
4 & $123\times1|23$ & \raggedright $123{\times}13|2$, $123{\times}23|1$; $132{\times}12|3$, $132{\times}23|1$; and reversed & 8 & \noteeq{Czakon-id-1}{4.1}$^{\dagger}$ & \raggedright $C_A^2\bD$\,(8) \tabularnewline
5 & $123\times1|2|3$ & \raggedright $w{\times}1|2|3$, and reversed & 4 & \noteeq{eq-triple-ff-TTT}{4.6} & \raggedright $\bQ$\,(2), $C_A^2\bD$\,(8) \tabularnewline
6 & $1|23\times12|3$ & \raggedright $rs|u{\times}r's'|u'$, $rs\ne r's'$ & 6 & \noteeq{eq-triple-fTT-fTT}{4.7} & \raggedright $\bQ$\,(3), $C_A^2\bD$\,(18) \tabularnewline
7 & $1|23\times1|23$ & \raggedright $rs|u{\times}rs|u$ & 3 & \noteeq{Czakon-id-2}{4.2} & \raggedright $C_A\{\bD,\bD\}$\,(3), $C_A^2\bD$\,(9) \tabularnewline
8 & $1|23\times1|2|3$ & \raggedright $rs|u{\times}1|2|3$, and reversed & 6 & \noteeq{eq-triple-fifth}{4.8} & \raggedright $C_A\{\bD,\bD\}$\,(6), $\bQ$\,(9), $C_A^2\bD$\,(18) \tabularnewline
9 & $1|2|3\times1|2|3$ & \raggedright $1|2|3{\times}1|2|3$ & 1 & \noteeq{eq:triple-sixth-result}{4.10} & \raggedright $\{\bD,\bD,\bD\}$\,(1), $C_A\{\bD,\bD\}$\,(9), $\bQ$\,(3), $C_A^2\bD$\,(10) \tabularnewline
\midrule
 & total & & 36 & & \raggedright $\{\bD,\bD,\bD\}$\,(1), $C_A\{\bD,\bD\}$\,(18), $\bQ$\,(17), $C_A^2\bD$\,(78) \tabularnewline
\bottomrule
\end{tabular}
\caption{For each of the nine classes of three-gluon color graphs, the table lists a representative, the ordered pairs and their count, the reduction identity in~\cite{SoftGluons:II} and the number of canonical terms for each resulting operator. A dagger marks cases where a triangle is contracted first.}
\label{w2-tab-networks}
\label{w2-tab-identities}
\end{table}

\vskip 5pt
{\bf Closures.} Classes $7$, $8$ and $9$ are reduced by identities stated for a closure, \noteeq{Czakon-id-2}{4.2}, \noteeq{eq-triple-fifth}{4.8} and \noteeq{eq:triple-sixth-result}{4.10}, which may be used in the weighted square (\S\,\ref{w1-sec-closure}). In appendix~\ref{w2-sec-classes} we exchange the charges of common singleton blocks $r$. Each exchange preserves $s_{xy}(r)=s_{yx}(r)$, so the sum over the lines gives a factor $2^{-n_{\rm ex}}$ for $n_{\rm ex}$ independent exchanges. For $1|23\times1|23$ in class~7 the same closure can be generated by exchanging the two chain charges instead. The identity route uses this equivalent choice because $\langle\widehat\Gamma_x(23)|\widehat\Gamma_y(23)\rangle$ is also symmetric in $x,y$.

\subsubsection{Regrouping into connected correlations}
\label{w2-sec-regroup}

The square of the three-gluon current separates into symmetrized products of $\bW_1$ and $\bW_2$ and the connected correlation $\bW_3$. After the Kronecker deltas identify the corresponding hard lines, the nine classes contain four kinds of color operators, $\{\bD,\bD,\bD\}$, $C_A\{\bD,\bD\}$, $\bQ$ and $C_A^2\bD$ (table~\ref{w2-tab-networks}). The first two are the iterations of the lower correlations in the exponentiation \eqref{eq-exponentiation}.

\vskip 5pt
{\bf Three dipoles.} In $\mathcal{C}_9$, which the triple identity~\noteeq{eq:triple-sixth-result}{4.10} reduces, the term $48\{\bD,\bD,\bD\}$ of $\Rnote{\noteref{eq:triple-sixth-result}{4.10}}$ gives
\begin{align}\label{w2-DDD}
-\frac16\sum_{i_1\ldots j_3}\big\{\bD_{i_1j_1},\bD_{i_2j_2},\bD_{i_3j_3}\big\}\prod_{r=1}^3s_{i_rj_r}(r)
\,=\,\operatorname{Sym}\big(\bW(1),\bW(2),\bW(3)\big)\,,
\end{align}
with $\bW(r)=\bW_1(r)=-\sum_{i,k}\bD_{ik}\,s_{ik}(r)$,~\eqref{w1-W1}, the square of the single-gluon current.

\vskip 5pt
{\bf Two dipoles.} The $C_A\{\bD,\bD\}$ terms come from $\mathcal{C}_7$, $\mathcal{C}_8$ and $\mathcal{C}_9$. Applying the Kronecker deltas gives
\begin{align}\label{w2-DD-classes}
\mathcal{C}_7\big|_{\{\bD,\bD\}}\,=\;&-\frac{C_A}{2}\sum_{(rs|u)}\sum_{i,k,l,m}\{\bD_{ik},\bD_{lm}\}\;\widehat\Gamma_i(rs)\,\widehat\Gamma_k(rs)\;s_{lm}(u)\,,
\nonumber\\
\mathcal{C}_8\big|_{\{\bD,\bD\}}\,=\;&-\frac{C_A}{2}\sum_{(rs|u)}\sum_{i,k,l,m}\{\bD_{ik},\bD_{lm}\}\;\big[\widehat\Gamma_i(rs)-\widehat\Gamma_k(rs)\big]\,\mathcal S_i(q_r)\,\mathcal S_k(q_s)\;s_{lm}(u)\,,
\nonumber\\
\mathcal{C}_9\big|_{\{\bD,\bD\}}\,=\;&-\frac{C_A}{2}\sum_{(rs|u)}\sum_{i,k,l,m}\{\bD_{ik},\bD_{lm}\}\;\Big[-\tfrac12\,s_{ii}(r)\,s_{ik}(s)-\tfrac12\,s_{ii}(s)\,s_{ik}(r)
\nonumber\\&\hspace{14em}
+\tfrac34\,s_{ik}(r)\,s_{ik}(s)\Big]\,s_{lm}(u)\,.
\end{align}
Since $\{\bD_{ik},\bD_{lm}\}$ is symmetric under $i\leftrightarrow k$, the three contributions in \eqref{w2-DD-classes} combine under the sum over $i,k$ to give the two-gluon function $\widetilde{\mathcal S}^{\rm D}_{2,ik}(rs)$ in \eqref{w2-W2}. The relation $\widehat\Gamma_i(sr)=-\widehat\Gamma_i(rs)$ turns the image under $r\leftrightarrow s$ of the first representative of \eqref{w2-W2} into $-\widehat\Gamma_i(rs)\,\mathcal S_i(q_s)\,\mathcal S_k(q_r)$. This becomes $-\widehat\Gamma_k(rs)\,\mathcal S_k(q_s)\,\mathcal S_i(q_r)$ after $i\leftrightarrow k$, giving the second term in the bracket for $\mathcal C_8$. Hence
\begin{align}\label{w2-DD}
\big(\mathcal{C}_7+\mathcal{C}_8+\mathcal{C}_9\big)\big|_{\{\bD,\bD\}}
\,=\;&-\frac{C_A}{2}\sum_{(rs|u)}\sum_{i,k,l,m}\{\bD_{ik},\bD_{lm}\}\,\widetilde{\mathcal S}^{\rm D}_{2,ik}(rs)\,s_{lm}(u)
\nonumber\\*
=\;&\sum_{(rs|u)}\operatorname{Sym}\big(\bW(rs),\bW(u)\big)\,,
\end{align}
since the symmetrized product of two operators is half their anticommutator. The three brackets identify the pairings that contribute to $\bW_2$ (\S\,\ref{w1-sec-structures}). Diagonal pairs with color factor $f\bT\bT$ give the $\widehat\Gamma\widehat\Gamma$ term. Interference between $f\bT\bT$ and $\bT\bT\bT$ gives the $\mathcal S\mathcal S\widehat\Gamma$ term. Pairing two $\bT\bT\bT$ terms gives the eikonal and mass terms.

\vskip 5pt
{\bf The three-gluon correlation.} By \eqref{eq-exponentiation}, the remaining $C_A^2\bD$ and $\bQ$ terms of the nine classes are $\bW_3$:
\begin{align}\label{w2-W3-def}
\sum_{n=1}^9\mathcal{C}_n-\operatorname{Sym}\big(\bW(1),\bW(2),\bW(3)\big)-\sum_{(rs|u)}\operatorname{Sym}\big(\bW(rs),\bW(u)\big)
\,=\,\bW_3\,,
\end{align}
with $\bW_3$ given by~\eqref{eq-W3-note} of \S\,\ref{sec-W3}.
Summing the contributions to $\bW_3$ over all classes gives $78$ dipole and $17$ quadrupole canonical terms, the column sums of table~\ref{w2-tab-networks}. Each term uses the line labels of its operator, two distinct symbols for $\bD_{ik}$ and four for $\bQ_{iklm}$. All these symbols occur in the monomial. At this stage the deltas impose no further identifications within an operator. Its remaining dummy labels can still coincide in the hard-line sums. Since $\bW_3$ is symmetric under relabelings of the gluons, each monomial may be replaced by its average over $\mathfrak{S}_3$. Of the $78$ dipole terms, $74$ fall into $22$ $\mathfrak S_3$ orbits with nonvanishing orbit sums. The orbit sums of the remaining four,
\begin{align}\label{w2-vanishing-orbits}
&-\tfrac12\,\widehat\Gamma_i(123)\,\widehat\Gamma_i(13)\,\mathcal S_k(q_2)\,,\qquad
+\tfrac12\,\widehat\Gamma_i(123)\,\mathcal S_i(q_2)\,\widehat\Gamma_k(13)\,,
\nonumber\\*
&-\tfrac12\,\widehat\Gamma_i(12)\,\widehat\Gamma_i(132)\,\mathcal S_k(q_3)\,,\qquad
+\tfrac12\,\widehat\Gamma_i(12)\,\widehat\Gamma_k(132)\,\mathcal S_k(q_3)\,,
\end{align}
vanish identically, because a relabeling maps each of them to minus itself (for the first, $\sigma=(13)$ does, by \eqref{w1-gamma-rel}); they drop out of $\bW_3$. The $17$ quadrupole terms fall into $5$ orbits.

\vskip 5pt
{\bf Origin of the terms.} Only class $8$ produces monomials with one two-gluon chain coefficient and four eikonal vectors. Purely eikonal monomials all come from class $9$. Both contributions survive in the compact form. Accordingly, the dipole terms with $\widehat\Gamma_i(12)\,\mathcal S_i(q_1)\,\mathcal S_k(q_2)$ in \eqref{eq-W3-compact} form the dipole part of \eqref{w2-C8-orbit}, and the purely eikonal terms in \eqref{eq-W3-compact} and \eqref{w2-SQ} are \eqref{w2-C9-end}. The quadrupole terms $-\tfrac12\,\widehat\Gamma_i(12)\,\mathcal S_k(q_1)\,\mathcal S_l(q_2)\,s_{lm}(3)$ and $-\tfrac12\,\widehat\Gamma_i(12)\,\mathcal S_i(q_3)\,\mathcal S_k(q_1)\,\mathcal S_l(q_2)\,\mathcal S_m(q_3)$ in \eqref{w2-SQ} form the quadrupole part of \eqref{w2-C8-orbit}, where the second term follows from the Jacobi relation for $\bQ$, \noteeq{eq-quadrupole-jacobi}{2.13} in~\cite{SoftGluons:II}. Before this transformation, the second term reads $+\tfrac14\,\widehat\Gamma_i(12)\,s_{ik}(3)\,\mathcal S_l(q_1)\,\mathcal S_m(q_2)$ (the symmetries of $\bQ$ bring the last term of \eqref{w2-C8-orbit} to this form). Classes $5$ and $6$ give the terms with $\widehat\Gamma_i(123)$ and $\widehat\Gamma_i(12)\,\widehat\Gamma_l(23)$, respectively. The remaining dipole terms come from classes $1$--$7$.

\subsection{Four soft gluons}
\label{sec-four}

At four gluons we reduce the complete square by the same method. The subsequent subtraction for general $N_c$ is given in \S\,\ref{C5-sec-subtraction}. The $24$ terms of the current (table~\ref{w1-tab-J4}) give $24^2=576$ ordered pairs, or $300$ unordered ones, each entering through its Hermitian combination~\eqref{w1-hermitian}.

\label{w3-sec-networks}

\vskip 5pt
{\bf Classes of ordered pairs.} The $576$ ordered pairs fall into $37$ classes of color graphs (\S\,\ref{C4-sec-pairings}). In the word notation, $1|234\times2|143$, for instance, is the pairing of $\delta^{a_1c_1}\bT^{c_1}\cdot f^{a_2a_3x}f^{xa_4c_2}\bT^{c_2}$ with $\delta^{a_2c'_1}\bT^{c'_1}\cdot f^{a_1a_4y}f^{ya_3c'_2}\bT^{c'_2}$. The $13$ one-step cyclic classes account for $323$ ordered pairs. Bubble and triangle contractions reduce another $18$ classes ($173$ pairs). Four further identities reduce $4$ classes ($54$ pairs), and $2$ classes ($26$ pairs) vanish. Table~\noteref{tab-quartic-networks}{3} in~\cite{SoftGluons:II} (\S\,\noteref{sec-pairing-classification}{5.2}) lists the contractions, the identity for each residual graph and any required endpoint symmetrization.
\begin{itemize}[leftmargin=2.2em, itemsep=0.15em, topsep=0.2em]
\item {\it One-step cyclic color graphs.} These are the left-hand sides of the identities of sections~\noteref{sec-quartic-fff-fff}{4.5.1}--\noteref{sec-quartic-T4-T4}{4.6.4} in~\cite{SoftGluons:II}, which treat the relative permutation $(a,b,c,d)\otimes(b,c,d,a)$ of the soft indices of the two factors. Eight classes reduce directly by \noteeq{eq-quartic-fff-T4}{4.17}, \noteeq{eq-quartic-ff-split-split}{4.19}, \noteeq{eq-quartic-ff-fTTT-split}{4.21}, \noteeq{eq-quartic-ff-T4-chain}{4.23}, \noteeq{eq-quartic-ff-T4-split}{4.24}, \noteeq{eq-quartic-fTTT-fTTT}{4.26}, \noteeq{eq-quartic-fTTT-T4}{4.28} and \noteeq{eq-quartic-T4-T4}{4.30}. The other five contain triangles. The identity route first contracts the triangles and any bubbles, then reduces the residual graph using a lower identity: $1|234\times1|2|34$ with \noteeq{eq-triple-fifth}{4.8}, $1342\times1|2|34$ with \noteeq{eq-triple-ff-TTT}{4.6}, $1|234\times12|34$ with \noteeq{eq-triple-fTT-fTT}{4.7}, $1234\times1|234$ with Czakon's identity~\noteeq{Czakon-id-1}{4.1}, and $1234\times1342$ with the definition of the dipole, \noteeq{def-dipole}{2.7} in Paper~II. The same contractions give the corresponding one-step identities, \noteeq{eq-quartic-ff-fTTT-triangle}{4.20}, \noteeq{eq-quartic-fff-fTTT}{4.16}, \noteeq{eq-quartic-ff-ff-triangle}{4.18}, \noteeq{eq-quartic-fff-ff-chain}{4.14}$=$\noteeq{eq-quartic-fff-ff-split}{4.15} and \noteeq{eq-quartic-fff-fff}{4.13} (appendix~\noteref{app-quartic-D3}{C.2} in Paper~II).
\item {\it Vanishing color graphs.} The pairing $1234\times1432$ of two $fff\bT$ chains ($6$ pairs) and the pairing $1234\times1|243$ ($20$ pairs) vanish identically by lemma~\noteref{lem-k33}{3.4} in~\cite{SoftGluons:II}, for any Lie algebra with an invariant nondegenerate bilinear form and any kinematics.
\end{itemize}
After contraction of the bubbles and triangles, the remaining graphs match the left-hand sides of Czakon's identities, \noteeq{Czakon-id-1}{4.1} and \noteeq{Czakon-id-2}{4.2} or of the triple identities, \noteeq{eq-triple-ff-TTT}{4.6}--\noteeq{eq:triple-sixth-result}{4.10}, or they collapse to $C_A^3\bD_{ik}$ times a number. Four classes have no bubbles or triangles and are neither one-step cyclic nor vanishing. They match the left-hand sides of the four identities in sections~\noteref{sec-quartic-f3-f3-disc}{4.7.1}--\noteref{sec-quartic-ff-ff-adjacent}{4.7.4} in~\cite{SoftGluons:II}: \noteeq{eq-quartic-f3-f3-disconnected}{4.34} for the disconnected pairing $1|2|34\times12|3|4$ of two $f\bT\bT\bT$ factors ($6$ pairs, worked out in appendix~\ref{app-tripole-graph}), \noteeq{eq-quartic-ff-fTTT-lastleg}{4.35} for $1|243\times2|13|4$ ($16$ pairs), \noteeq{eq-quartic-fff-fTTT-box}{4.36} for $1324\times1|2|34$ ($24$ pairs) and \noteeq{eq-quartic-ff-ff-adjacent-box}{4.37} for $1|234\times2|143$ ($8$ pairs). With these four identities, the one-step cyclic, Czakon and triple identities and lemma~\noteref{lem-k33}{3.4} in Paper~II, every pair of terms of the square is reduced or vanishes.

\vskip 5pt
{\bf Identities used.} The dipole definition~\noteeq{def-dipole}{2.7} in~\cite{SoftGluons:II} suffices for $4$ classes ($30$ pairs). Czakon's identities~\noteeq{Czakon-id-1}{4.1} and~\noteeq{Czakon-id-2}{4.2} reduce $9$ classes, accounting for $112$ and $19$ pairs, respectively. The three-gluon identities~\noteeq{eq-triple-ff-TTT}{4.6}, \noteeq{eq-triple-fTT-fTT}{4.7}, \noteeq{eq-triple-fifth}{4.8} and~\noteeq{eq:triple-sixth-result}{4.10} reduce $10$ classes, accounting for $48$, $74$, $60$ and $6$ pairs, respectively. The one-step quartic identities reduce $8$ classes directly ($147$ pairs) and the four identities of sections~\noteref{sec-quartic-f3-f3-disc}{4.7.1}--\noteref{sec-quartic-ff-ff-adjacent}{4.7.4} in Paper~II reduce $4$ classes ($54$ pairs). The remaining $2$ classes ($26$ pairs) vanish by lemma~\noteref{lem-k33}{3.4} in Paper~II. For the five one-step classes with triangles we count the identity applied after the triangle contraction.

\vskip 5pt
{\bf Closures.} For each of eleven classes, we use one of the closure identities in section~\noteref{sec-physical-endpoint-closures}{3.6} in~\cite{SoftGluons:II}. With~\noteeq{eq-quartic-ff-fTTT-triangle}{4.20} excluded, the possible choices are \noteeq{Czakon-id-2}{4.2}, \noteeq{eq-triple-fifth}{4.8}, \noteeq{eq:triple-sixth-result}{4.10}, \noteeq{eq-quartic-ff-T4-chain}{4.23}, \noteeq{eq-quartic-fTTT-fTTT}{4.26}, \noteeq{eq-quartic-fTTT-T4}{4.28} and \noteeq{eq-quartic-T4-T4}{4.30}. For each pair we choose generators of the closure that exchange charges carrying the same word in both factors. This ensures the weight symmetry required in \S\,\ref{w1-sec-closure}. The exchanged charges belong either to a common one-gluon block or to two identical chains linked directly by a bubble and carrying the word $34$ or $234$ (section~\noteref{sec-physical-endpoint-closures}{3.6} in Paper~II). In the one class whose linked chains carry different words, $1|234\times1|243$, the closure of \noteeq{Czakon-id-2}{4.2} is generated by exchanging the charges of gluon~$1$. Exchanging the chain charges generates the same closure but changes the weight (\S\,\ref{C4-sec-example}).

\vskip 5pt
{\bf Result of the reduction.} The coefficients of the reduced square are rational numbers times a power of $C_A$, possibly divided by $N_A+2$. Its color operators are $C_A^3\bD_{ik}$, $C_A\bQ_{iklm}$, the primitive quartic operator $\widehat{d}_A^{\,abcd}\{\bT_i^a,\bT_k^b,\bT_l^c,\bT_m^d\}$, $C_A^2\{\bD,\bD\}$, $C_A\{\bD,\bD,\bD\}$, $\{\bD,\bD,\bD,\bD\}$, $\{\bQ,\bD\}$ and the tripole pairs $\{\bF,\bF\}$, and no others. Coefficients proportional to $1/(N_A+2)$ occur in exactly the twelve classes that produce $\widehat{d}_A$, and there only on dipole and dipole-pair terms; the $\widehat{d}_A$ terms have rational coefficients. After the tripole pairs cancel, the rational parts of the dipole-pair terms and the remaining products reproduce the lower correlations in~\eqref{eq-exponentiation}. The parts proportional to $1/(N_A+2)$ combine with the $\widehat{d}_A$ terms into $\bC_{iklm}$,~\eqref{w1-dAhat}, with the contact terms in~\eqref{C2-dAhat-contact} (\S\,\ref{C5-sec-subtraction}).

\vskip 5pt
{\bf Tripole pairs.} Only two classes produce tripole pairs: $12|34\times1|2|3|4$, reduced by \noteeq{eq-quartic-ff-T4-split}{4.24}, and $1|2|34\times12|3|4$, reduced by \noteeq{eq-quartic-f3-f3-disconnected}{4.34}. Their six tripole terms cancel in three pairs, one for each split of the gluons into two pairs (appendix~\ref{app-tripole-graph}). The terms in each pair carry the same operator with opposite coefficients. Their kinematic monomials differ by an exchange of the two sides of the square for one connected component of the Lorentz contractions. Exchanging the entire component preserves the contraction (section~\paperref{sec-reduction}{3.4} in~\cite{SoftGluons:II}). The tripole pairs $\{\bF,\bF\}$ therefore cancel in $|\bJ_4|^2$ for arbitrary kinematics and hard color representations.

\subsection{A worked example}
\label{C4-sec-example}

The pairing $1|234\times1|243$ of the two $ff\bT\bT$ chain terms $\bJ[234|1]$ and $\bJ[243|1]$ of table~\ref{w1-tab-J4} shows every step in which the kinematic weight enters. Gluon~$1$ forms a one-gluon block in both terms, and the gluons $2,3,4$ form one block, with the word $234$ on the left and $243$ on the right. This is the only four-gluon class in which a closure identity applies to linked chains carrying different words (\S\,\ref{w3-sec-networks}). We use the two current terms derived in section~\paperref{sec-sev-4}{5.2} in~\cite{SoftGluons:I} and the line labels and color operator $\mathbf Z$ from section~\noteref{B5-sec-example}{5.4.2} in~\cite{SoftGluons:II}.

\vskip 5pt
{\bf The weight.} By~\eqref{w1-J4}, $\bJ[234|1]$ carries the chain $\varphi_{234}^{c}=f^{a_2a_3x}f^{xa_4c}$, which ends on the charge $\bT_i^{c}$ on the hard line $i$ of the block $\{2,3,4\}$ and is multiplied by $\widehat\Gamma_i(234)$. It also carries the charge $\bT_k^{a_1}$ on the hard line $k$ of gluon~$1$, multiplied by $\mathcal{S}_k(q_1)$. Likewise $\bJ[243|1]$ carries $\varphi_{243}^{d}=f^{a_2a_4y}f^{ya_3d}$ on $\bT_j^{d}$ with $\widehat\Gamma_j(243)$, and $\bT_l^{a_1}$ with $\mathcal{S}_l(q_1)$. Both terms have two blocks and thus carry the phase $i^{\,m-2}=-1$. Both are Hermitian. The weight of the pair, the monomial~\eqref{w1-monomial}, factorizes into the contraction of the two eikonal vectors of gluon~$1$ and that of the two three-gluon chain coefficients,
\begin{align}\label{C4-example-weight}
H_{ij;kl}\,=\,s_{kl}(1)\;\big\langle\widehat\Gamma_i(234)\,\big|\,\widehat\Gamma_j(243)\big\rangle\,,
\end{align}
with $s_{kl}(1)$ in~\eqref{w1-W1}. The weight is real and symmetric under $k\leftrightarrow l$, the exchange of the two hard lines of the common one-gluon block. It is not symmetric under $i\leftrightarrow j$: the two chain coefficients carry different words, and at a generic kinematic point $\langle\widehat\Gamma_i(234)|\widehat\Gamma_j(243)\rangle\neq\langle\widehat\Gamma_j(234)|\widehat\Gamma_i(243)\rangle$.

\vskip 5pt
{\bf Phase and merging of the two orders.} As in \S\,\ref{C4-sec-pairings}, the reversed pair $(\bJ[243|1],\bJ[234|1])$ carries the same weight once the summed hard lines are renamed. Since the number of structure constants (four) is even, the two orders combine by~\eqref{w1-hermitian} into the anticommutator of the two symmetrized products, with the sign $+1$. For two terms with the same number of blocks the sign on the right of~\eqref{w1-hermitian} is the factor $(-1)^m$ on its left.

\vskip 5pt
{\bf Color factor and line assignment.} Summed over the soft colors $a_2,a_3,a_4$, the two chains contain one triangle and one bubble, \noteeq{eq-f-contraction-3}{2.4} and \noteeq{eq-f-contraction-2}{2.3} in~\cite{SoftGluons:II}, and $\varphi_{234}^{c}\varphi_{243}^{d}=\tfrac{C_A^2}{2}\,\delta^{cd}$. The residual color graph is the bare pairing of Czakon's second identity, the left-hand side of \noteeq{Czakon-id-2-bare}{4.3}. It carries the index $a=a_1$ on the two charges of gluon~$1$ and the index $b=c=d$ on the two chain charges (\noteeq{B5-example-chain}{5.6} and \noteeq{B5-example-bare}{5.7} in Paper~II). In the matching of \S\,\ref{C4-sec-pairings}, $\kappa=+C_A^2/2$, with $n_{\rm bub}=n_{\rm tri}=1$. The line assignment is $(k,i,l,j)$: the labels $(i,j,k,l)$ of the identity correspond, in order, to the hard lines of gluon~$1$ and the chain on the left, followed by those of gluon~$1$ and the chain on the right. With the weight attached,
\begin{align}\label{C4-example-pair}
\bJ[234|1]^\dagger\star\bJ[243|1]+\bJ[243|1]^\dagger\star\bJ[234|1]
\,=\,\frac{C_A^2}{8}\sum_{i,j,k,l}\big\{\{\bT_k^a,\bT_i^b\},\{\bT_l^a,\bT_j^b\}\big\}\;H_{ij;kl}\,,
\end{align}
where the coefficient $C_A^2/8$ is $\kappa$ times the factor $\tfrac1{2!\,2!}$ that converts the two normalized symmetrizations into braces.

\vskip 5pt
{\bf The closure in the weighted square.} Czakon's second identity~\noteeq{Czakon-id-2}{4.2} applies to the closure of this pairing. We can generate this closure by either the exchange $i\leftrightarrow j$ of the two chain lines or the exchange $k\leftrightarrow l$ of the two lines of gluon~$1$, \noteeq{B5-Z}{5.8} in~\cite{SoftGluons:II}. Only the second preserves the weight~\eqref{C4-example-weight}. By~\eqref{w1-closure-display}, applied to the two charges of gluon~$1$ on the lines $k$ and $l$, the weighted sum of the bare pairing equals half the weighted sum of its closure:
\begin{align}\label{C4-example-average}
\sum_{i,j,k,l}\big\{\{\bT_k^a,\bT_i^b\},\{\bT_l^a,\bT_j^b\}\big\}\,H_{ij;kl}
\,=\,\frac12\sum_{i,j,k,l}\mathbf{Z}\,H_{ij;kl}\,,
\end{align}
where $\mathbf{Z}=\{\{\bT_k^a,\bT_i^b\},\{\bT_l^a,\bT_j^b\}\}+\{\{\bT_l^a,\bT_i^b\},\{\bT_k^a,\bT_j^b\}\}=\Lnote{\noteref{Czakon-id-2}{4.2}}(k,i,l,j)$, in the notation~\eqref{w2-L} for the left-hand side of \noteeq{Czakon-id-2}{4.2}, is the closure, the operator $\mathbf{Z}$ of section~\noteref{B5-sec-example}{5.4.2} in~\cite{SoftGluons:II} with the same line names.

\vskip 5pt
{\bf The operator.} By \noteeq{Czakon-id-2}{4.2}, valid for every coincidence of the labels, $\mathbf{Z}$ is the anticommutator $8\{\bD_{ij},\bD_{kl}\}$ of two dipoles plus contact terms. The contact terms are $2C_A$ times single dipoles supported on coincidences of the four lines, as detailed in section~\noteref{B5-sec-example}{5.4.2} in~\cite{SoftGluons:II}. Combining these terms gives
\begin{align}\label{C4-example-result}
\bJ[234|1]^\dagger\star\bJ[243|1]+\bJ[243|1]^\dagger\star\bJ[234|1]
\,=\,\frac{C_A^2}{16}\sum_{i,j,k,l}\mathbf{Z}\;s_{kl}(1)\,\big\langle\widehat\Gamma_i(234)\,\big|\,\widehat\Gamma_j(243)\big\rangle\,,
\end{align}
which includes the kinematic weight of the pairing. In~\eqref{w1-assembly-factor} both signs are $+1$ and $\delta_{tt'}=0$. The conversion factor is $\tfrac1{2!\,2!}$, with $\kappa=\tfrac{C_A^2}{2}$, $s_{\rm id}=c_{\rm id}=1$ and $2^{-n_{\rm ex}}=\tfrac12$.

\vskip 5pt
{\bf The Kronecker deltas.} In the contact terms of $\mathbf{Z}$ the deltas identify the hard lines of the blocks, and each chain coefficient follows the line of its block. For instance, $\delta_{ik}\delta_{jl}$ puts the chain $234$ on the line of the left eikonal vector of gluon~$1$ and the chain $243$ on that of the right one. The product $\delta_{ik}\delta_{il}$ identifies three of these lines, producing the mass term $s_{kk}(1)$ in~\eqref{w1-W1}. Applying all the deltas and relabeling the summed lines gives
\begin{align}\label{C4-example-contacts}
\frac{C_A^2}{16}\sum_{i,j,k,l}\mathbf{Z}\,H_{ij;kl}
\,=\;&\frac{C_A^2}{2}\sum_{i,j,k,l}\{\bD_{ij},\bD_{kl}\}\,s_{kl}(1)\,\big\langle\widehat\Gamma_i(234)\big|\widehat\Gamma_j(243)\big\rangle
\nonumber\\
&+\frac{C_A^3}{8}\sum_{i,j}\bD_{ij}\Big[3\,s_{ij}(1)\Big(\big\langle\widehat\Gamma_i(234)\big|\widehat\Gamma_j(243)\big\rangle+\big\langle\widehat\Gamma_j(234)\big|\widehat\Gamma_i(243)\big\rangle\Big)
\nonumber\\
&\hspace{6em}
-2\big(s_{ii}(1)+s_{jj}(1)\big)\big\langle\widehat\Gamma_i(234)\big|\widehat\Gamma_j(243)\big\rangle
\nonumber\\
&\hspace{6em}
-2\,s_{ij}(1)\Big(\big\langle\widehat\Gamma_i(234)\big|\widehat\Gamma_i(243)\big\rangle+\big\langle\widehat\Gamma_j(234)\big|\widehat\Gamma_j(243)\big\rangle\Big)\Big]\,.
\end{align}
The first line is the part of $\Sym\big(\bW(234),\bW(1)\big)$ formed by $\bW(1)$,~\eqref{w1-W1}, and the class-3 terms of $\bW(234)$,~\eqref{w2-C3} with the gluons $1,2,3$ renamed $2,3,4$. This line contributes to the products of lower correlations. The remaining lines contain contact terms, each a single dipole obtained by identifying hard lines of the blocks. These terms are absent from all products of lower correlations and contribute to the $C_A^3\bD$ part of $\bW_4$. Relabeling the gluons gives the other three pairs in this class, with singleton $2$, $3$ or $4$.

\section{Two derivations of the four-gluon correlation}\label{sec-C5}

We now isolate $\bW_4=|\bJ_4|^2-\mathbf P_4$ by two color reductions. The master identity constrains the allowed color tensors directly. The individual graph identities of \S\,\ref{sec-four} show how their coefficients arise and where the contact terms enter. Both calculations give the three structures in~\eqref{eq-W4-note} with identical coefficients (\S\,\ref{C5-sec-compare}).

\subsection{Reduction by the master identity}
\label{sec-W4}

The PBW calculation brings both $|\bJ_4|^2$ and $\mathbf P_4$ to the same fully symmetrized form. For the square we apply~\eqref{C2-master} to each ordered pair in~\eqref{eq-double-sum}. Writing $\bW_3$ in terms of $\bQsym$ and dipoles as in \S\,\ref{w1-sec-exp}, we express each lower correlation as a sum of symmetrized products of charges multiplied by invariant tensors and kinematic monomials. For each ordering in $\Sym(\bW(B_1),\ldots,\bW(B_k))$ we therefore use the same identity with $k$ groups of charges. The gluon sets of the factors are disjoint, so the product of their monomials is a monomial of the union, and the color tensors are re-contracted through the merged blocks. Each term then consists of a fully symmetrized product of $n_T$ charges contracted with an invariant tensor carrying $n_T$ open indices and multiplied by a monomial.

We reduce each connected component of the invariant tensor in the basis~\noteeq{tensor-bases}{3.24} in~\cite{SoftGluons:II}, which uses the full trace $d_A$. In the kinematic monomial, exchanging the two sides of the square independently for each set of blocks linked by shared gluons preserves the contraction (\S\,\paperref{sec-reduction}{3.4} in Paper~II). Collecting equal tensors and monomials then puts $\bW_4$ and $|\bJ_4|^2$ in common coordinates. Applied to two and three gluons, the same procedure gives $\bW_2$ and $\bW_3$. The permutation sum of the three-gluon seeds and the compact form in \S\,\ref{sec-C3} both satisfy~\eqref{w2-cct} symbolically (\S\,\ref{w2-sec-cct}).

\vskip 5pt
{\bf Restriction to three color structures.} Three properties of the reduced terms restrict their color factors (table~\ref{C5-tab-candidates}).
\begin{enumerate}[leftmargin=2.2em, itemsep=0.15em, topsep=0.2em, label=(\alph*)]
\item {\it Even charge.} By the even-charge rule (\S\,\ref{C2-sec-master}; \noteeq{parity}{3.21} in~\cite{SoftGluons:II}), only even numbers $n_T$ of charges occur in $|\bJ_4|^2$. The same holds in $\mathbf P_4$: its factors carry even numbers of charges, and reversing their order within the symmetrization gives the same term with the sign $(-1)^{n_T}$.
\item {\it Degree.} A common rescaling of all charges and structure constants multiplies $C_A$ by the square of the scale factor and $d_A$ by its fourth power. Under this rescaling, every term of the current $\bJ_4$ has degree four, and every term of $|\bJ_4|^2$ and of $\mathbf P_4$ has degree eight. Merging $s$ charges into one charge and a chain of $s-1$ structure constants preserves the degree, and so does the reduction of the tensors to the basis. A term with $n_T$ charges therefore carries a tensor of degree $8-n_T$.
\item {\it Connectivity.} Each soft color sum joins the two blocks containing that gluon. Within each merged block a chain of structure constants joins its charges. We classify the resulting graphs by the connected components of these color contractions. The associated kinematic functions can factorize further. For instance, a connected dipole tensor can multiply a product of four eikonal scalar products. Every connected two-index tensor that occurs here has degree at most six and is proportional to a power of $C_A$ times $\delta$. A connected tensor with four open indices has degree at least two. At degree two it is a chain $ff=f^{abe}f^{ecd}$. At degree four it is a one-loop tensor, which reduces to $C_A$ times chains when it contains a bubble or a triangle, and to $d_A$ plus $C_A$ times chains when it is a box, \noteeq{box-dA}{3.25} in~\cite{SoftGluons:II} with no separate $\delta\delta$ term in this full-trace basis. Counting edge ends shows that a connected trivalent graph with $n$ open legs and $L$ loops has $n-2+2L$ vertices. Hence six or more open indices require degree at least four.
\end{enumerate}
The connected candidates are therefore $C_A^3\delta$ at $n_T=2$, which gives the dipole $C_A^3\bD_{ik}$, and $C_A\,ff$ and $d_A$ at $n_T=4$, which give the fully symmetrized quadrupole with one power of $C_A$ and the quartic operator $\bC_{iklm}$. No connected tensor of the required degree exists for $n_T\ge6$. Every other term has two or more connected components, and its tensor is the product of their tensors, taken on disjoint sets of indices: $C_A^2\delta\delta$ at $n_T=4$, $ff\delta$, $C_A\delta\delta\delta$ and the tripole pairs $f\cdot f$ at $n_T=6$, and $\delta\delta\delta\delta$ at $n_T=8$. Table~\ref{C5-tab-candidates} lists these tensors without their rational factors. 

The componentwise exchanges are essential to the subtraction. Allowing only an exchange of the two sides of the entire square would leave spurious tripole pairs and dipole products in the formal comparison (section~\paperref{sec-reduction}{3.4} in~\cite{SoftGluons:II}). With all equivalent contractions identified, the tripole pairs cancel in $|\bJ_4|^2$ itself (\S\,\ref{w3-sec-networks}), and the remaining factorized terms cancel against $\mathbf P_4$. The cancellation of the factorized terms has been established up to four gluons.

One cancellation extends to every $m\ge2$. The terms with $2m$ charges require singleton blocks on both sides and no merging. Their fully symmetrized contribution is precisely the unmerged part of $\Sym(\bW(1),\ldots,\bW(m))$. By induction from $m=2$, every other subtracted product contains a lower correlation of size $s\ge2$ with fewer than $2s$ charges, so only this one product contributes at degree $2m$ in the charges. At two and three gluons, after subtraction of the factorized terms, the degree counting above leaves $C_A\bD_{ik}$ for $\bW_2$, and $C_A^2\bD_{ik}$ and a quadrupole for $\bW_3$.

\begin{table}[htbp]
\centering
\small
\renewcommand{\arraystretch}{1.15}
\begin{tabular}{@{}cclll@{}}
\toprule
$n_T$ & degree & connected tensor & two or more components & in $\bW_4$\\
\midrule
$2$ & $6$ & $C_A^3\,\delta$ & --- & $C_A^3\bD$\\
$4$ & $4$ & $C_A\,ff$,\; $d_A$ & --- & $C_A\bQsym$,\; $\bC$\\
$4$ & $4$ & --- & $C_A^2\,\delta\delta$ & cancel against $\mathbf P_4$\\
$6$ & $2$ & --- & $ff\,\delta$,\; $C_A\,\delta\delta\delta$ & cancel against $\mathbf P_4$\\
$6$ & $2$ & --- & $f\cdot f$ & cancel in $|\bJ_4|^2$\\
$8$ & $0$ & --- & $\delta\delta\delta\delta$ & cancel against $\mathbf P_4$\\
odd & --- & --- & --- & absent (even-charge rule)\\
\bottomrule
\end{tabular}
\caption{The master identity groups the color factors of $|\bJ_4|^2$ by the number $n_T$ of symmetrized charges. For each $n_T$ we list the degree $8-n_T$ of the invariant tensor, the possible connected and disconnected tensors and the contributions that survive in $\bW_4=|\bJ_4|^2-\mathbf P_4$.}
\label{C5-tab-candidates}
\end{table}

The master identity produces the fully symmetrized quadrupole $\bQsym_{iklm}$ of \S\,\ref{w1-sec-exp}. In terms of this operator, the result is
\begin{align}\label{W4-structure}
\bW_4 \,=\;& C_A^3\sum_{i,k}\bD_{ik}\,\mathcal{S}^{\rm D,sym}_{4,ik}(1234)
\;+\;C_A\sum_{i,k,l,m}\bQsym_{iklm}\,\mathcal{S}^{\rm Q}_{4,iklm}(1234)
\nonumber\\*
&+\sum_{i,k,l,m}\bC_{iklm}\,\mathcal{S}^{\rm C}_{4,iklm}(1234)\,.
\end{align}
By the relation~\eqref{w3-SD-relation} of \S\,\ref{w1-sec-exp},~\eqref{W4-structure} becomes~\eqref{eq-W4-note}, with the same quadrupole and quartic functions. On the color singlet of two hard partons $B$ and $C$ the ordered quadrupole vanishes, whereas the fully symmetrized one does not, $\bQsym_{BCBC}=-\bQsym_{BCCB}=\tfrac14C_A^2C_R$; the contact term in~\eqref{w3-SD-relation} carries this part into the dipole function (\S\,\ref{sec-two-partons}).

\subsection{Subtraction for general \texorpdfstring{$N_c$}{Nc}}
\label{C5-sec-subtraction}

The graph calculation gives the square~\eqref{w1-idroute-output} including all coincident-line contributions. We convert the primitive quartic tensor to the full trace and subtract the $14$ products of lower correlations for general $N_c$. Table~\ref{C5-tab-stages} tracks each type of operator through these steps.

\vskip 5pt
{\bf Kronecker deltas.} Every pair enters with the entire right-hand side of its identity, including the terms supported on coincidences of the hard labels. A product of Kronecker deltas identifies the hard labels it connects, in the color operator and in the chain coefficients alike. The remaining summed labels can still coincide.

\vskip 5pt
{\bf Conversion to the full trace.} The identities in~\cite{SoftGluons:II} yield terms $\widehat d_A^{\,abcd}\{\bT_i^a,\bT_k^b,\bT_l^c,\bT_m^d\}$ with rational coefficients, together with contributions proportional to $1/(N_A+2)$ in the coefficients of $C_A^3\bD$ and $C_A^2\{\bD,\bD\}$ (\S\,\ref{w3-sec-networks}). Equation~\eqref{C2-dAhat-contact} expresses each primitive quartic operator in terms of $24\,\bC$, three dipole anticommutators and a contact term involving $C_A\Xi$. The anticommutators enter for every line assignment, while the contact term contributes only when at most two lines are distinct. After carrying out the Kronecker deltas and collecting terms (appendix~\ref{C-app-readout}), the contributions proportional to $1/(N_A+2)$ cancel between the original coefficients and the conversion terms. The resulting full-trace square has rational coefficients multiplying the indicated powers of $C_A$.

\subsubsection{The lower-correlation subtraction}

The subtraction can be performed before any momentum formula is inserted. Expanding the lower correlations in $\mathbf P_4$, with $\bW_1$ in~\eqref{w1-W1}, the dipole function $\mathcal{S}^{\rm D}_{2,ik}(rs)$ in~\eqref{W2}, the functions $\mathcal{S}^{\rm D}_{3,ik}(rsu)$ and $\mathcal{S}^{\rm Q}_{3,iklm}(rsu)$ in~\eqref{eq-W3-note} and the ordered quadrupole~\eqref{w1-Qnote}, gives all its color structures:
\begin{align}
\mathbf P_4={}&\frac1{24}
 \sum_{i_1j_1\cdots i_4j_4}
 \{\mathbf D_{i_1j_1},\mathbf D_{i_2j_2},
   \mathbf D_{i_3j_3},\mathbf D_{i_4j_4}\}
 \prod_{r=1}^4s_{i_rj_r}(r)\nonumber\\
&+\frac{C_A}{6}\sum_{rs|u|v}\sum_{iklm\,i'k'}
 \{\mathbf D_{ik},\mathbf D_{lm},\mathbf D_{i'k'}\}
 \cS^{\rm D}_{2,ik}(rs)s_{lm}(u)s_{i'k'}(v)\nonumber\\
&+\frac{C_A^2}{2}\sum_{rs|uv}\sum_{iklm}
 \{\mathbf D_{ik},\mathbf D_{lm}\}\cS^{\rm D}_{2,ik}(rs)\cS^{\rm D}_{2,lm}(uv)\nonumber\\
&-\frac{C_A^2}{2}\sum_{rsu|v}\sum_{iklm}
 \{\mathbf D_{ik},\mathbf D_{lm}\}
 \mathcal S^{\rm D}_{3,ik}(rsu)s_{lm}(v)\nonumber\\
&-\frac12\sum_{rsu|v}\sum_{iklm\,i'k'}
 \{\mathbf Q_{iklm},\mathbf D_{i'k'}\}
 \mathcal S^{\rm Q}_{3,iklm}(rsu)s_{i'k'}(v).
\label{exp4:lower-expanded}
\end{align}
The partition sums run over the six unordered $2+1+1$ partitions, the three unordered $2+2$ partitions and the four $3+1$ partitions. All hard indices are summed independently and may coincide. The braces are unnormalized, hence the divisors $24$, $6$ and $2$. The minus signs in the last two lines come from $\mathbf W(v)=-\sum_{i'k'}\mathbf D_{i'k'}s_{i'k'}(v)$. The products to be removed are thus those of four, three and two dipoles and of a dipole and a quadrupole. No lower product contains $\mathbf C$. Each product in~\eqref{exp4:lower-expanded} is the complete operator product and already contains its own contact terms at coincident lines. Either form of $\mathcal{S}^{\rm D}_{2,ik}(rs)$, \eqref{w2-W2} or~\eqref{w2-W2-scalar}, gives the same coordinates, since their difference drops out against the symmetric $\mathbf D_{ik}$,~\eqref{C3-W2-reps}.

Converting to the full trace and collecting equivalent monomials are linear operations (appendix~\ref{C-app-readout}). Denote the coefficient of an operator and monomial labeled by $\alpha$ in any expression $X$ by $(X)_\alpha$. The subtraction then reads
\begin{equation}
{\big(\mathbf W(1234)\big)_\alpha}
{{}=\sum_{t\leq t'}\big(\mathbf I_{tt'}\big)_\alpha}
{{}-\big(\mathbf P_4\big)_\alpha,}
\label{exp4:coefficient-subtraction}
\end{equation}
where $\mathbf I_{tt'}$ is the contribution of the unordered pair $\{t,t'\}$ to the square obtained by the identity route. It includes the phase, the symmetrization factors and the closure factor $2^{-n_{\rm ex}}$ in~\eqref{w1-assembly-factor}. We convert this contribution as above and collect terms as in appendix~\ref{C-app-readout}. The sum runs over the $300$ unordered pairs of the $24$ terms of the current (\S\,\ref{w3-sec-networks}). Pairs in the two vanishing classes contribute zero. This equation, the reductions of the color graphs in \S\,\ref{sec-four} and~\eqref{exp4:lower-expanded} determine every coefficient of $\bW_4$ without specifying a hard representation or a kinematic point.

For each coefficient of the four product structures we obtain
\begin{align}
{\big(\lvert\bJ_4\rvert^2\big)_{\alpha}^{\{{\rm D},{\rm D},{\rm D},{\rm D}\}}}
&{{}=\big(\mathbf P_4\big)_\alpha^{\{{\rm D},{\rm D},{\rm D},{\rm D}\}},}
& {\big(\lvert\bJ_4\rvert^2\big)_\alpha^{C_A\{{\rm D},{\rm D},{\rm D}\}}}
&{{}=\big(\mathbf P_4\big)_\alpha^{C_A\{{\rm D},{\rm D},{\rm D}\}},}\nonumber\\*
{\big(\lvert\bJ_4\rvert^2\big)_\alpha^{C_A^2\{{\rm D},{\rm D}\}}}
&{{}=\big(\mathbf P_4\big)_\alpha^{C_A^2\{{\rm D},{\rm D}\}},}
& {\big(\lvert\bJ_4\rvert^2\big)_\alpha^{\{{\rm Q},{\rm D}\}}}
&{{}=\big(\mathbf P_4\big)_\alpha^{\{{\rm Q},{\rm D}\}}.}
\label{exp4:product-cancellations}
\end{align}
The superscripts identify the color structure. These equalities hold before taking a matrix element in any hard state. The single-dipole contact terms generated by the identities and the conversion, such as those in~\eqref{C4-example-contacts}, are not products of lower correlations. They survive the cancellations as part of the connected $C_A^3\mathbf D$ coefficient (\S\,\ref{C5-sec-example}). The connected remainder after the subtraction is thus expressed through the three operator types in~\eqref{eq-W4-note}.

\begin{table}[htbp]
\centering
\small
\renewcommand{\arraystretch}{1.15}
\begin{tabular}{@{}lcccc@{}}
\toprule
color structure & identity-route square & full-trace square & $\mathbf P_4$ & $\bW_4$\\
\midrule
$\{\bD,\bD,\bD,\bD\}$ & present & present & equal & ---\\
$C_A\{\bD,\bD,\bD\}$ & present & present & equal & ---\\
$C_A^2\{\bD,\bD\}$ & present$^{\,a}$ & present & equal & ---\\
$\{\bQ,\bD\}$ & present & present & equal & ---\\
$C_A^3\bD$ & present$^{\,a}$ & present & --- & present\\
$C_A\bQ$ & present & present & --- & present\\
$\widehat d_A\{\bT,\bT,\bT,\bT\}$ & present & converted$^{\,b}$ & --- & ---\\
$\bC$ & --- & present & --- & present\\
$\{\bF,\bF\}$ & present$^{\,c}$ & --- & --- & ---\\
\bottomrule
\end{tabular}
\caption{The graph reduction gives~\eqref{w1-idroute-output}. After conversion to the full-trace basis, subtracting $\mathbf P_4$ in~\eqref{exp4:lower-expanded} leaves $\bW_4$. The entry \emph{equal} means that $\mathbf P_4$ and the full-trace square have identical coefficients for that structure, as in~\eqref{exp4:product-cancellations}. $^a$~Terms proportional to $1/(N_A+2)$ cancel in the conversion. $^b$~The conversion produces $\bC$, $\{\bD,\bD\}$ and dipole contact terms. $^c$~The six terms cancel in three pairs.}
\label{C5-tab-stages}
\end{table}

\subsubsection{Reading off the compact forms}

To recover the coefficients of the compact forms, we express the remainder $b^\Omega$ in the columns of $\mathsf E_\Omega$, one column per orbit sum in the chosen representation~\eqref{exp4:orbit-matrix}. For the dipole, quadrupole and quartic structures these matrices have full column rank $100$, $95$ and $30$, respectively. Selecting the first linearly independent rows gives a square system invertible over $\mathbb Q$. Its solution~\eqref{exp4:exact-readout} reproduces every row of $\mathsf E_\Omega c^\Omega=b^\Omega$, including those omitted in the inversion. The full column ranks fix all $225$ coefficients uniquely for the chosen orbit sums. Other sets of orbit sums can represent the same result. Appendix~\ref{C-app-readout} gives three examples.

By linearity, each coefficient can be reconstructed by summing the contributions of the $37$ graph classes and subtracting the products of lower correlations. An individual class need not lie in the span of the chosen orbit sums, so its contribution depends on the choice of coordinates. The reconstruction uses the full operator at generic kinematics. The two-parton functions in \S\,\ref{sec-two-partons} follow by projection.

\subsection{The worked example continued}
\label{C5-sec-example}

Combined with the other pairs of its family, the pairing $1|234\times1|243$ of \S\,\ref{C4-sec-example} contributes both to a product of lower correlations and to contact terms. The subtraction removes the product but leaves the contact terms in the dipole part of $\bW_4$. Let the one-gluon block be $\{1\}$. The families with the one-gluon block $\{2\}$, $\{3\}$ or $\{4\}$ follow by renaming the gluons. The two $ff\bT\bT$ chain terms $\bJ[234|1]$ and $\bJ[243|1]$ of table~\ref{w1-tab-J4}, with the one-gluon block $1$ and the two fixed-first words of the block $\{2,3,4\}$, give four ordered pairs: each term paired with itself, and the two orders of the pairing $1|234\times1|243$. For equal words the two chains contain two bubbles, $\varphi^{c}_{234}\varphi^{c'}_{234}=\varphi^{c}_{243}\varphi^{c'}_{243}=C_A^2\,\delta^{cc'}$, compared with $\tfrac{C_A^2}{2}\,\delta^{cc'}$ for different words. With
\begin{align}\label{C5-example-V}
V_{ij}(234)\,=\;&\big\langle\widehat\Gamma_i(234)\big|\widehat\Gamma_j(234)\big\rangle+\big\langle\widehat\Gamma_i(243)\big|\widehat\Gamma_j(243)\big\rangle
\nonumber\\*
&+\tfrac12\big\langle\widehat\Gamma_i(234)\big|\widehat\Gamma_j(243)\big\rangle+\tfrac12\big\langle\widehat\Gamma_i(243)\big|\widehat\Gamma_j(234)\big\rangle\,,
\end{align}
which is symmetric in $i$ and $j$, the four pairs add up to
\begin{align}\label{C5-example-family}
\sum_{t,t'\in\{234|1,\,243|1\}}\!\!(-1)^m\,\bJ[t]^\dagger\star\bJ[t']
\,=\;&\frac{C_A^2}{16}\sum_{i,j,k,l}\mathbf{Z}\;s_{kl}(1)\,V_{ij}(234)
\nonumber\\
=\;&\Sym\Big(-C_A^2\sum_{i,j}\bD_{ij}\,V_{ij}(234)\,,\;\bW(1)\Big)
\nonumber\\
&+\frac{C_A^3}{4}\sum_{i,j}\bD_{ij}\Big[\big(3\,s_{ij}(1)-s_{ii}(1)-s_{jj}(1)\big)V_{ij}(234)
\nonumber\\
&\hspace{7.5em}-s_{ij}(1)\big(V_{ii}(234)+V_{jj}(234)\big)\Big]\,,
\end{align}
with $m=4$, the closure $\mathbf{Z}$ in~\eqref{C4-example-average} and $s_{kl}(1)$ in~\eqref{w1-W1}. For the pair with different words the first equality is~\eqref{C4-example-result}, since $\mathbf{Z}$ is symmetric under $i\leftrightarrow j$. For a term paired with itself the weight $s_{kl}(1)\,\langle\widehat\Gamma_i(w)|\widehat\Gamma_j(w)\rangle$ is symmetric under the exchange of the two sides of the square, $(i,k)\leftrightarrow(j,l)$, and under $k\leftrightarrow l$. The pair is therefore $\tfrac{C_A^2}{8}$ times the weighted sum of $\{\{\bT_k^a,\bT_i^b\},\{\bT_l^a,\bT_j^b\}\}$, which is $\tfrac{C_A^2}{16}$ times that of $\mathbf{Z}$. The second equality follows from Czakon's second identity, \noteeq{Czakon-id-2}{4.2} in~\cite{SoftGluons:II}, with the contact terms evaluated as in~\eqref{C4-example-contacts}. For the pair with different words alone, the result is~\eqref{C4-example-contacts}.

\vskip 5pt
{\bf The product of lower correlations.} The first term after the second equality in~\eqref{C5-example-family} is the symmetrized product of $\bW(1)=-\sum_{k,l}\bD_{kl}\,s_{kl}(1)$,~\eqref{w1-W1}, with
\begin{align}\label{C5-example-W3}
-C_A^2\sum_{i,j}\bD_{ij}\,V_{ij}(234)\,=\,\mathcal{C}_1+\mathcal{C}_3\,=\,C_A^2\sum_{i,j}\bD_{ij}\!\sum_{\sigma\in\mathfrak{S}_3}\!\sigma\big[-\tfrac14\,\widehat\Gamma_i(234)\,\widehat\Gamma_j(234)\big]\,,
\end{align}
the contributions from classes 1 and 3 to $\bW(234)$,~\eqref{w2-C1} and~\eqref{w2-C3} with the gluons $1,2,3$ renamed $2,3,4$. They form the first orbit sum of the compact form~\eqref{eq-W3-compact}, since the relations~\eqref{w1-gamma-rel} give $\sum_{\sigma\in\mathfrak{S}_3}\langle\widehat\Gamma_i(\sigma(234))|\widehat\Gamma_j(\sigma(234))\rangle=4\,V_{ij}(234)$. The first term is therefore part of the product $\Sym(\bW(234),\bW(1))$ in~\eqref{new:S4}, and the subtraction removes it: on the monomials of this family the coefficients of $C_A^2\{\bD,\bD\}$ in the full-trace square and in $\mathbf P_4$ both equal those of this term.

\vskip 5pt
{\bf The contact terms.} The remaining term in~\eqref{C5-example-family} consists of single dipoles arising from coincident hard labels. Its monomials contain a chain coefficient for gluons $2,3,4$ on each side of the square and the two eikonal vectors of gluon $1$. No other pair of current terms produces these monomials, since each monomial retains the words of the two terms that generate it. No product in~\eqref{exp4:lower-expanded} contributes a single dipole, since each is a complete operator product. The contact terms in~\eqref{C5-example-family} are therefore the complete coefficient of $C_A^3\bD_{ij}$ in $\bW_4$ on these monomials.

\subsection{The two derivations compared}
\label{C5-sec-compare}

Both derivations start from the reduced current~\eqref{w1-J-exp} with the chain coefficients in~\eqref{w1-K-words}, as derived in~\paperIeq{full-current-master}{3.17} in~\cite{SoftGluons:I}, and isolate $\bW_4$ by~\eqref{eq-exponentiation}. They differ in how they organize the subtraction. The master identity symmetrizes the charges in the lower products and generates their contact terms through merged blocks. The graph calculation keeps these products intact and gives the contact terms as separate dipoles (\S\,\ref{C5-sec-example}).

To compare the connected remainders, we convert~\eqref{W4-structure} to~\eqref{eq-W4-note} with~\noteeq{Q-relation}{2.14} in~\cite{SoftGluons:II}. The graph calculation gives~\eqref{exp4:coefficient-subtraction} directly in the basis~\eqref{w1-Qnote}--\eqref{w1-basis-C}. Collecting both results as in appendix~\ref{C-app-readout}, we find exact agreement in all three sets of coefficients for general $N_c$ on the full color space. Without the contact term in~\eqref{w3-SD-relation} the quadrupole and quartic coefficients would still agree, but the dipole coefficients would differ. The compact forms provide a second comparison. They reproduce every coordinate of the graph result (\S\,\ref{C5-sec-subtraction}) and agree as formal sums of monomials with the PBW result (step~3 in appendix~\ref{C-app-certificate}, \S\,\ref{w3-sec-compact}).

This comparison tests the color reduction for a common current and uses only rational arithmetic. The graph identities share the block decomposition of the master identity, and both derivations use Jacobi, bubble and triangle contractions and lemma~\noteref{lem-k33}{3.4} in~\cite{SoftGluons:II}. The graph calculation also requires the conversion~\eqref{C2-dAhat-contact}.

\vskip 5pt
\label{w4-sec-routes}{The graph calculation identifies which classes produce each color structure. Twelve classes generate $\widehat d_A$ before conversion to $d_A$, while only two produce the tripole pairs that cancel in the complete square (\S\,\ref{w3-sec-networks}). For each closure we verified that the exchanges preserve the kinematic weight by matching the words on the exchanged charges (\S\,\ref{w1-sec-closure}).}

The link between the two methods is the Eulerian idempotent. It gives the exponent of the current in theorem~\paperref{A3-thm-exponentiation}{3.1} in~\cite{SoftGluons:I} and acts here on the symmetrized charge products in its square. In particular, the master identity generates the two identities in~\cite{Czakon:2011ve} and the three-gluon identities in \S\,\noteref{sec-identities}{4.3} of Paper~II~\cite{SoftGluons:II}.

\vskip 5pt
{\bf Checks.} In finite-field tests with transverse polarizations, the current agreed with a Berends--Giele construction from the Feynman rules~\cite{Berends:1987me}. At rational kinematic points, both reductions of $|\bJ_3|^2$ and $|\bJ_4|^2$ agreed with direct squaring in $42$ cases modulo each of the primes $67108777$ and $33554137$. The tests covered massive and massless hard partons in $D=4,5,6$ and every coincidence pattern of the four hard labels across color spaces of $\mathrm{SU}(2)$, $\mathrm{SU}(3)$, $\mathrm{SU}(4)$ and $\mathrm{SO}(5)$. On four color spaces the checks also passed with random tensors in place of the chain coefficients.

For fixed representations and a fixed dimension, each matrix-element difference in the random-tensor tests is a polynomial of degree at most $2m$ in the independent tensor entries. If it is a nonzero polynomial modulo $p$, the probability of missing it when the entries are drawn independently and uniformly from $\mathbb F_p$ is at most $2m/p$ by the Schwartz--Zippel lemma~\cite{Schwartz:1980,Zippel:1979}, or $(2m+2)/p$ with a bra and ket also sampled independently and uniformly.

\section{Conclusions}\label{sec-C8}

\label{sec-discussion}

\subsection{Connected color correlations}
\label{w4-sec-summary}

We have obtained the tree-level squares for three and four soft gluons at arbitrary relative energies and for any number of massive or massless hard partons. Both the master identity and the graph reduction retain all contact terms from coincident hard labels. Subtracting symmetrized products of lower correlations isolates $\bW_4$. In addition to the dipole and quadrupole structures present at three gluons, $\bW_4$ contains a symmetrized adjoint trace coupling up to four hard lines.

For a two-parton singlet this trace introduces a quartic Casimir in addition to the quadratic one (\S\,\ref{w4-sec-physics}). Even in $\mathrm{SU}(3)$, where the primitive quartic tensor vanishes, the full trace gives products of dipoles and, for at most two distinct labels, contact terms (equations~\eqref{phys:su3-trace-dipoles} and~\eqref{C6-coincident}). The dipole products thus enter the exponent of the generating functional at fourth order.

\vskip 3pt
For the massless configuration in figure~\ref{w4-fig-ray} at $\tau=1$, $W_4^{gg}/C_A$ exceeds $W_4^{q\bar q}/C_F$ by $9.35\%$ in $\mathrm{SU}(3)$. At the same point, $w^{(4)[4]}_{BC}$ is about $0.091$ times the value extrapolated from the strongly ordered limit. The full radiation factor $\Tr_{\rm H}(\rho_{\rm H}\,|\bJ_4|^2)$ also includes products of lower correlations and depends on the hard color density matrix $\rho_{\rm H}$.

\subsection{Range of validity and checks}
\label{w4-sec-limits}
\label{w4-sec-disc-limits}

Our results describe the leading power in the simultaneous soft limit of on-shell gluons. We use $D$ for the dimension of their polarization vectors (\S\,\ref{w1-sec-lorentz}). Physical projectors give the same matrix elements for both forms of the current (\S\,\ref{w1-sec-square}). For the reduced current, the strong Ward identity permits us to replace the projectors by $-g^{\mu\nu}$ between hard color singlets. The metric contraction defines our extension to the full color space. Our connected three-gluon correlation and that of CCT agree on that space by~\eqref{w2-cct}, whereas the corresponding two-gluon difference~\eqref{w2-W2-diff} vanishes on singlets and can survive on other states. The color reduction extends from $\mathrm{SU}(N_c)$ to simple gauge groups under the conditions of \S\,\ref{w1-sec-conventions}.

For general $N_c$, the two reductions of the same current give identical coefficients of $\bW_4$ in a common color basis. For selected representations and dimensions, we checked the complete squares against direct calculations with explicit color matrices at rational kinematic points modulo two primes (\S\,\ref{C5-sec-compare}). The $\mathrm{SU}(4)$ and $\mathrm{SO}(5)$ cases also test the contribution of a nonzero $\widehat d_A$.

\vskip 3pt

The minimality proofs in appendix~\ref{app-C-minimal} use exact rational arithmetic within the class in \S\,\ref{w1-sec-seeds}. For two hard partons each orbit includes $B\leftrightarrow C$. If this exchange is omitted, the lower bounds of $204$ and $115$ for $w^{(4)[2]}_{BC}$ and $w^{(4)[4]}_{BC}$ depend on the integrality assumption in appendix~\ref{C-app-certificate}. Appendix~\ref{C-app-certificate} uses the same assumption for four-gluon forms built with the CCT three-gluon function. For three gluons the comparison with the CCT kinematic basis in appendix~\ref{v2minimal:three} is at the level of formal orbit sums.

For an adjoint singlet pair, the analytic cascade relation~\eqref{w3-cascade-lemma} gives the leading-color term in~\eqref{w3-massive-so} for arbitrary masses. The factorization and strongly ordered quartic function used in this derivation are specified in \S\,\ref{sec-massive-so}. At three gluons, the collinear powers in table~\ref{w2-tab-collinear} and the comparison of~\eqref{w2-wquad} with the strongly ordered quadrupole function~\ccteq{wquadso}{6.15} in~\cite{Catani:2019nqv} rest on numerical tests.

\subsection{Applications and extensions}
\label{w4-sec-outlook}

The fully contracted functions provide integrands for the four-gluon contribution to soft functions and allow a study of collinear limits at arbitrary relative energies. For two massless hard partons and strongly ordered energies, the multi-eikonal term can yield collinear poles up to $1/\epsilon^4$. The color monster gives at most a single pole, since its only non-integrable collinear limit occurs when all four gluons become collinear to the same hard parton (equation~(7.21) and section~7.3 in~\cite{Catani:2019nqv}). It remains to classify the collinear limits of the quadrupole and quartic terms in $\bW_4$ away from strong ordering for three or more hard partons.

\vskip 5pt
Quartic Casimir invariants also break quadratic Casimir scaling in the four-loop cusp anomalous dimension~\cite{Moch:2017uml,Moch:2018wjh}. Section~7.3 in~\cite{Catani:2019nqv} relates this effect to the inclusive contribution of the color monster together with loop corrections to lower-multiplicity radiation. Our generating functional retains the four real gluon momenta. Comparing its tree-level contribution with the integrated virtual exponent~\cite{Aybat:2006mz,Becher:2009qa-doi,Gardi:2009qi,Almelid:2015jia} requires both phase-space integration and the loop corrections.

\vskip 5pt
The master identity extends to five gluons. For real chain coefficients and a real symmetric polarization sum, the even-charge rule (theorem~\noteref{B3-parity}{3.3} in~\cite{SoftGluons:II}) allows connected six-charge tensors in both the square and $\bW_5$. Determining which survive requires a basis of independent invariants and their coefficients, and may require further color identities (\S\,\noteref{sec-B8}{8} in Paper~II).

\phantomsection
\section*{Data availability}
\addcontentsline{toc}{section}{Data availability}
The complete squared currents for three and four soft gluons, the coefficients of the connected correlations in compact and fully contracted forms, and the two-parton singlet projections for four soft gluons are archived in machine-readable form on Zenodo~\cite{SoftGluons:Zenodo}.

\phantomsection
\section*{Acknowledgments}
\addcontentsline{toc}{section}{Acknowledgments}
ZL thanks Xinguang Chen, Vittorio Del Duca, Claude Duhr, Einan Gardi and Rayan Haindl for fruitful collaborations on this topic and is especially grateful to Claude for introducing him to the subject and sharing many ideas. This work was supported in part by the Start-up Research Fund of Southeast University (No.\,RF1028624160). Large language models (primarily \mbox{GPT-5.5} and Kimi~K3) were used under the authors' direction to help formulate Lie algebra identities, develop and check their proofs, write verification code, search the literature, and edit the manuscript. The authors take full responsibility for the results and the final manuscript.

\appendix

\section{Compact four-gluon functions}\label{app-C-compact}

\label{app-compact4}

We give the minimal forms of the five four-gluon coefficient functions: the dipole, quadrupole and quartic functions of $\bW_4$,~\eqref{eq-W4-note}, and the maximally non-abelian and color-monster two-parton functions $w^{(4)[2]}_{BC}$ and $w^{(4)[4]}_{BC}$,~\eqref{eq-twoparton}. Within the class of \S\,\ref{w1-sec-seeds}, these forms attain the minimum lengths listed in table~\ref{w3-tab-compact} and proved in appendix~\ref{app-C-minimal}.

\subsection{Minimal forms}
\label{C-app-forms}

To evaluate the five functions, we use the following conventions.
\begin{itemize}[leftmargin=2.2em, itemsep=0.15em, topsep=0.2em]
 \item {\it Orbit sums.} Each sum in~\eqref{orbit-form} includes all $24$ soft permutations with unit weight, even if some produce identical terms. We count one orbit sum per representative (\S\,\ref{w1-sec-seeds}). For the two-parton functions we include the image under $B\leftrightarrow C$ in the same sum. The proof of the minimum lengths $110$ and $62$ relies on this convention (appendix~\ref{C-app-certificate}). The line labels $i,k$ of $\mathcal{S}^{\rm D}_{4,ik}$ and $i,k,l,m$ of $\mathcal{S}^{\rm Q}_{4,iklm}$ and $\mathcal{S}^{\rm C}_{4,iklm}$ are summed over all hard lines, coincident labels included, as in~\eqref{eq-W4-note}.
\item {\it Monomials.} The monomials~\eqref{w1-monomial} are written as products of chain coefficients $\mathcal{S}_x(q_r)=\widehat\Gamma_x(r)$ and $\widehat\Gamma_x(w)$, in which every gluon label occurs twice and its two Lorentz indices are contracted with the metric. Exchanging the two sides of any connected component of the contraction leaves its value unchanged. A word that is not fixed-first denotes the canonical chain coefficient of its length with the momenta and Lorentz indices relabeled. By Bose symmetry of the current, this equals the combination of fixed-first chain coefficients given by the Jacobi relations of \S\,\ref{w1-sec-current} (\eqref{w1-gamma-rel} for three gluons), for instance $\widehat\Gamma_k(324)=-\widehat\Gamma_k(234)-\widehat\Gamma_k(243)$. The formulas hold with either interpretation. Five words in the displays are not fixed-first: $\widehat\Gamma_k(324)$ in~\eqref{w3-SD}, $\widehat\Gamma_i(324)$, $\widehat\Gamma_k(214)$ and $\widehat\Gamma_m(2314)$ in~\eqref{w3-SQ}, and $\widehat\Gamma_C(324)$ in~\eqref{w3-w42}. In each of these monomials, the gluons can be relabeled so that all words are fixed-first. A bracket such as $\big(-\tfrac{13}{216}\,\mathcal{S}_i(q_1)+\tfrac{91}{432}\,\mathcal{S}_k(q_1)\big)$ in the first line of~\eqref{w3-SD} combines two monomials that differ in a single factor.
\item {\it Equivalence of representations.} For the two-parton functions~\eqref{w3-w42} and~\eqref{w3-w44} we require equality at fixed momenta. For the other three, we require equality after summing against the corresponding color operators. The dipole function $\mathcal{S}^{\rm D}_{4,ik}$ is fixed up to terms odd under $i\leftrightarrow k$, which vanish against the symmetric $\bD_{ik}$. For $\mathcal{S}^{\rm Q}_{4,iklm}$ we use the quadrupole symmetries and the Jacobi relation, equations~\noteeq{eq-quadrupole-symmetries}{2.12} and~\noteeq{eq-quadrupole-jacobi}{2.13} in~\cite{SoftGluons:II}. The coefficients of the $20$ independent quadrupoles on four lines must agree for every pattern of coincident labels. The quartic function $\mathcal{S}^{\rm C}_{4,iklm}$ is fixed up to terms that vanish when summed over $i,k,l,m$ against the totally symmetric $\bC_{iklm}$. The expressions below and the seeds in \S\,\ref{w3-sec-compact} thus give the same operator even when individual terms differ.
\item {\it Verification.} Expanding the formulas below and collecting their monomials reproduces the coefficients obtained by direct subtraction (step~3 in appendix~\ref{C-app-certificate}).
\end{itemize}

\vskip 5pt
{\bf Dipole function, coefficient of $C_A^3\bD_{ik}$ in~\eqref{eq-W4-note}} ($100$ orbit sums):
{\footnotesize
\begin{align}\label{w3-SD}
\mathcal{S}^{\rm D}_{4,ik}(1234)\,=\!\sum_{\sigma\in\mathfrak{S}_4}\!\sigma\Big[\;
&\quad \big(-\tfrac{13}{216}\,\mathcal{S}_{i}(q_1) +\tfrac{91}{432}\,\mathcal{S}_{k}(q_1)\big)\,\mathcal{S}_{i}(q_2)\,\mathcal{S}_{i}(q_3)\,\mathcal{S}_{i}(q_4)\;\mathcal{S}_{i}(q_1)\,\mathcal{S}_{i}(q_2)\,\mathcal{S}_{i}(q_3)\,\mathcal{S}_{k}(q_4) \nonumber\\
&\quad +\big(-\tfrac{41}{108}\,\mathcal{S}_{i}(q_1) +\tfrac{1027}{6912}\,\mathcal{S}_{k}(q_1)\big)\,\mathcal{S}_{i}(q_2)\,\mathcal{S}_{i}(q_3)\,\mathcal{S}_{i}(q_4)\;\mathcal{S}_{i}(q_1)\,\mathcal{S}_{k}(q_2)\,\mathcal{S}_{k}(q_3)\,\mathcal{S}_{k}(q_4) \nonumber\\
&\quad +\big(-\tfrac{1}{24}\,\mathcal{S}_{i}(q_1) +\tfrac{793}{6912}\,\mathcal{S}_{k}(q_1)\big)\,\mathcal{S}_{i}(q_2)\,\mathcal{S}_{i}(q_3)\,\mathcal{S}_{k}(q_4)\;\mathcal{S}_{i}(q_1)\,\mathcal{S}_{i}(q_2)\,\mathcal{S}_{k}(q_3)\,\mathcal{S}_{k}(q_4) \nonumber\\
&\quad +\big(\tfrac{5}{36}\,\mathcal{S}_{i}(q_1) -\tfrac{11}{18}\,\mathcal{S}_{k}(q_1)\big)\,\mathcal{S}_{i}(q_2)\,\mathcal{S}_{i}(q_3)\,\mathcal{S}_{k}(q_4)\;\mathcal{S}_{i}(q_1)\,\mathcal{S}_{i}(q_2)\,\widehat{\Gamma}_{i}(34) \nonumber\\
&\quad +\big(-\tfrac{1}{12}\,\mathcal{S}_{i}(q_1) +\tfrac{139}{288}\,\mathcal{S}_{k}(q_1)\big)\,\mathcal{S}_{i}(q_2)\,\mathcal{S}_{i}(q_3)\,\mathcal{S}_{k}(q_4)\;\mathcal{S}_{i}(q_1)\,\mathcal{S}_{i}(q_2)\,\widehat{\Gamma}_{k}(34) \nonumber\\
&\quad +\tfrac{13}{16}\,\mathcal{S}_{i}(q_1)\,\mathcal{S}_{i}(q_2)\,\mathcal{S}_{i}(q_3)\,\mathcal{S}_{k}(q_4)\;\mathcal{S}_{k}(q_1)\,\mathcal{S}_{k}(q_2)\,\widehat{\Gamma}_{i}(34) \nonumber\\
&\quad +\tfrac{3}{32}\,\mathcal{S}_{i}(q_1)\,\mathcal{S}_{i}(q_2)\,\mathcal{S}_{k}(q_3)\,\mathcal{S}_{k}(q_4)\;\mathcal{S}_{i}(q_1)\,\widehat{\Gamma}_{i}(23)\,\mathcal{S}_{k}(q_4) \nonumber\\
&\quad +\mathcal{S}_{i}(q_1)\,\mathcal{S}_{i}(q_2)\,\mathcal{S}_{k}(q_3)\,\mathcal{S}_{k}(q_4)\;\big(\tfrac{13}{48}\,\widehat{\Gamma}_{i}(13) -\tfrac{23}{96}\,\widehat{\Gamma}_{k}(13)\big)\,\widehat{\Gamma}_{i}(24) \nonumber\\
&\quad +\big(-\tfrac{1}{9}\,\mathcal{S}_{i}(q_1) +\tfrac{65}{288}\,\mathcal{S}_{k}(q_1)\big)\,\mathcal{S}_{i}(q_2)\,\mathcal{S}_{i}(q_3)\,\mathcal{S}_{k}(q_4)\;\mathcal{S}_{i}(q_1)\,\widehat{\Gamma}_{i}(234) \nonumber\\
&\quad +\big(\tfrac{1}{9}\,\mathcal{S}_{i}(q_1) -\tfrac{5}{18}\,\mathcal{S}_{k}(q_1)\big)\,\mathcal{S}_{i}(q_2)\,\mathcal{S}_{i}(q_3)\,\mathcal{S}_{k}(q_4)\;\mathcal{S}_{i}(q_1)\,\widehat{\Gamma}_{k}(234) \nonumber\\
&\quad +\mathcal{S}_{i}(q_1)\,\mathcal{S}_{i}(q_2)\,\mathcal{S}_{k}(q_3)\,\mathcal{S}_{k}(q_4)\;\mathcal{S}_{i}(q_1)\,\big(\tfrac{11}{96}\,\widehat{\Gamma}_{i}(234) -\tfrac{1}{16}\,\widehat{\Gamma}_{k}(234)\big) \nonumber\\
&\quad -\tfrac{5}{48}\,\mathcal{S}_{i}(q_1)\,\mathcal{S}_{i}(q_2)\,\mathcal{S}_{k}(q_3)\,\mathcal{S}_{k}(q_4)\;\widehat{\Gamma}_{i}(1234) \nonumber\\
&\quad +\big(\tfrac{1}{12}\,\mathcal{S}_{i}(q_1) -\tfrac{5}{12}\,\mathcal{S}_{k}(q_1)\big)\,\mathcal{S}_{i}(q_2)\,\widehat{\Gamma}_{i}(34)\;\mathcal{S}_{i}(q_1)\,\mathcal{S}_{i}(q_2)\,\widehat{\Gamma}_{k}(34) \nonumber\\
&\quad +\big(-\tfrac{1}{9}\,\mathcal{S}_{i}(q_1) +\tfrac{5}{18}\,\mathcal{S}_{k}(q_1)\big)\,\mathcal{S}_{i}(q_2)\,\widehat{\Gamma}_{i}(34)\;\mathcal{S}_{i}(q_1)\,\widehat{\Gamma}_{i}(23)\,\mathcal{S}_{k}(q_4) \nonumber\\
&\quad +\big(\tfrac{1}{9}\,\mathcal{S}_{i}(q_1) -\tfrac{23}{144}\,\mathcal{S}_{k}(q_1)\big)\,\mathcal{S}_{i}(q_2)\,\widehat{\Gamma}_{i}(34)\;\mathcal{S}_{i}(q_1)\,\widehat{\Gamma}_{k}(23)\,\mathcal{S}_{k}(q_4) \nonumber\\
&\quad +\mathcal{S}_{i}(q_1)\,\mathcal{S}_{i}(q_2)\,\big(\tfrac{31}{96}\,\widehat{\Gamma}_{i}(34) -\tfrac{5}{24}\,\widehat{\Gamma}_{k}(34)\big)\;\mathcal{S}_{k}(q_1)\,\mathcal{S}_{k}(q_2)\,\widehat{\Gamma}_{k}(34) \nonumber\\
&\quad +\big(\tfrac{3}{16}\,\mathcal{S}_{i}(q_1) -\tfrac{13}{48}\,\mathcal{S}_{k}(q_1)\big)\,\mathcal{S}_{i}(q_2)\,\widehat{\Gamma}_{k}(34)\;\mathcal{S}_{i}(q_1)\,\widehat{\Gamma}_{i}(23)\,\mathcal{S}_{k}(q_4) \nonumber\\
&\quad +\tfrac{1}{16}\,\mathcal{S}_{i}(q_1)\,\mathcal{S}_{i}(q_2)\,\widehat{\Gamma}_{k}(34)\;\mathcal{S}_{i}(q_1)\,\mathcal{S}_{k}(q_2)\,\widehat{\Gamma}_{k}(34) \nonumber\\
&\quad +\mathcal{S}_{i}(q_1)\,\big(-\tfrac{1}{96}\,\mathcal{S}_{i}(q_2) -\tfrac{1}{16}\,\mathcal{S}_{k}(q_2)\big)\,\widehat{\Gamma}_{k}(34)\;\mathcal{S}_{i}(q_1)\,\widehat{\Gamma}_{k}(23)\,\mathcal{S}_{i}(q_4) \nonumber\\
&\quad +\big(-\tfrac{1}{9}\,\mathcal{S}_{i}(q_1) +\tfrac{5}{18}\,\mathcal{S}_{k}(q_1)\big)\,\widehat{\Gamma}_{i}(23)\,\mathcal{S}_{i}(q_4)\;\mathcal{S}_{i}(q_1)\,\mathcal{S}_{i}(q_2)\,\widehat{\Gamma}_{k}(34) \nonumber\\
&\quad +\tfrac{1}{6}\,\mathcal{S}_{i}(q_1)\,\widehat{\Gamma}_{i}(23)\,\mathcal{S}_{i}(q_4)\;\mathcal{S}_{i}(q_1)\,\widehat{\Gamma}_{i}(23)\,\mathcal{S}_{k}(q_4) \nonumber\\
&\quad -\tfrac{1}{9}\,\mathcal{S}_{i}(q_1)\,\widehat{\Gamma}_{i}(23)\,\mathcal{S}_{i}(q_4)\;\widehat{\Gamma}_{i}(12)\,\mathcal{S}_{i}(q_3)\,\mathcal{S}_{k}(q_4) \nonumber\\
&\quad +\mathcal{S}_{i}(q_1)\,\big(-\tfrac{1}{96}\,\widehat{\Gamma}_{i}(23) -\tfrac{1}{16}\,\widehat{\Gamma}_{k}(23)\big)\,\mathcal{S}_{k}(q_4)\;\mathcal{S}_{i}(q_1)\,\mathcal{S}_{k}(q_2)\,\widehat{\Gamma}_{i}(34) \nonumber\\
&\quad +\tfrac{1}{32}\,\mathcal{S}_{i}(q_1)\,\widehat{\Gamma}_{i}(23)\,\mathcal{S}_{k}(q_4)\;\mathcal{S}_{i}(q_1)\,\widehat{\Gamma}_{k}(23)\,\mathcal{S}_{k}(q_4) \nonumber\\
&\quad +\big(-\tfrac{1}{24}\,\mathcal{S}_{i}(q_1) +\tfrac{1}{12}\,\mathcal{S}_{k}(q_1)\big)\,\mathcal{S}_{i}(q_2)\,\widehat{\Gamma}_{k}(34)\;\widehat{\Gamma}_{i}(13)\,\widehat{\Gamma}_{k}(24) \nonumber\\
&\quad +\tfrac{5}{48}\,\mathcal{S}_{i}(q_1)\,\big(\widehat{\Gamma}_{i}(23) -\widehat{\Gamma}_{k}(23)\big)\,\mathcal{S}_{k}(q_4)\;\widehat{\Gamma}_{i}(12)\,\widehat{\Gamma}_{i}(34) \nonumber\\
&\quad -\tfrac{1}{8}\,\mathcal{S}_{i}(q_1)\,\widehat{\Gamma}_{i}(23)\,\mathcal{S}_{k}(q_4)\;\widehat{\Gamma}_{i}(12)\,\widehat{\Gamma}_{k}(34) \nonumber\\
&\quad +\big(-\tfrac{3}{16}\,\widehat{\Gamma}_{i}(12) +\tfrac{7}{16}\,\widehat{\Gamma}_{k}(12)\big)\,\mathcal{S}_{i}(q_3)\,\mathcal{S}_{k}(q_4)\;\widehat{\Gamma}_{i}(12)\,\widehat{\Gamma}_{i}(34) \nonumber\\
&\quad +\tfrac{1}{8}\,\widehat{\Gamma}_{i}(12)\,\mathcal{S}_{i}(q_3)\,\mathcal{S}_{k}(q_4)\;\widehat{\Gamma}_{i}(12)\,\widehat{\Gamma}_{k}(34) \nonumber\\
&\quad +\big(-\tfrac{3}{16}\,\mathcal{S}_{i}(q_1) +\tfrac{7}{16}\,\mathcal{S}_{k}(q_1)\big)\,\mathcal{S}_{i}(q_2)\,\widehat{\Gamma}_{k}(34)\;\mathcal{S}_{i}(q_1)\,\widehat{\Gamma}_{i}(234) \nonumber\\
&\quad +\big(\tfrac{1}{8}\,\mathcal{S}_{i}(q_1) -\tfrac{7}{16}\,\mathcal{S}_{k}(q_1)\big)\,\mathcal{S}_{i}(q_2)\,\widehat{\Gamma}_{k}(34)\;\mathcal{S}_{i}(q_1)\,\widehat{\Gamma}_{k}(234) \nonumber\\
&\quad +\tfrac{5}{48}\,\mathcal{S}_{i}(q_1)\,\big(\mathcal{S}_{i}(q_2) -\mathcal{S}_{k}(q_2)\big)\,\widehat{\Gamma}_{k}(34)\;\widehat{\Gamma}_{i}(123)\,\mathcal{S}_{i}(q_4) \nonumber\\
&\quad +\big(-\tfrac{1}{8}\,\mathcal{S}_{i}(q_1) -\tfrac{1}{6}\,\mathcal{S}_{k}(q_1)\big)\,\mathcal{S}_{i}(q_2)\,\widehat{\Gamma}_{k}(34)\;\widehat{\Gamma}_{i}(123)\,\mathcal{S}_{k}(q_4) \nonumber\\
&\quad +\big(-\tfrac{1}{12}\,\mathcal{S}_{i}(q_1) -\tfrac{1}{24}\,\mathcal{S}_{k}(q_1)\big)\,\mathcal{S}_{i}(q_2)\,\widehat{\Gamma}_{k}(34)\;\widehat{\Gamma}_{k}(123)\,\mathcal{S}_{i}(q_4) \nonumber\\
&\quad +\tfrac{5}{48}\,\mathcal{S}_{i}(q_1)\,\big(\mathcal{S}_{i}(q_2) -\mathcal{S}_{k}(q_2)\big)\,\widehat{\Gamma}_{k}(34)\;\widehat{\Gamma}_{k}(123)\,\mathcal{S}_{k}(q_4) \nonumber\\
&\quad +\mathcal{S}_{i}(q_1)\,\widehat{\Gamma}_{i}(23)\,\mathcal{S}_{k}(q_4)\;\mathcal{S}_{i}(q_1)\,\big(-\tfrac{3}{16}\,\widehat{\Gamma}_{i}(234) +\tfrac{1}{8}\,\widehat{\Gamma}_{k}(234)\big) \nonumber\\
&\quad +\mathcal{S}_{i}(q_1)\,\big(-\tfrac{1}{12}\,\widehat{\Gamma}_{i}(23) -\tfrac{1}{8}\,\widehat{\Gamma}_{k}(23)\big)\,\mathcal{S}_{k}(q_4)\;\widehat{\Gamma}_{i}(124)\,\mathcal{S}_{k}(q_3) \nonumber\\
&\quad +\mathcal{S}_{i}(q_1)\,\mathcal{S}_{i}(q_2)\,\widehat{\Gamma}_{k}(34)\;\big(\tfrac{1}{8}\,\widehat{\Gamma}_{i}(1234) +\tfrac{1}{24}\,\widehat{\Gamma}_{i}(1324) -\tfrac{1}{8}\,\widehat{\Gamma}_{k}(1234) -\tfrac{1}{24}\,\widehat{\Gamma}_{k}(1324)\big) \nonumber\\
&\quad +\mathcal{S}_{i}(q_1)\,\widehat{\Gamma}_{i}(23)\,\mathcal{S}_{k}(q_4)\;\big(-\tfrac{1}{24}\,\widehat{\Gamma}_{i}(1243) +\tfrac{1}{24}\,\widehat{\Gamma}_{k}(1243) -\tfrac{1}{8}\,\widehat{\Gamma}_{i}(1423) +\tfrac{1}{8}\,\widehat{\Gamma}_{k}(1423)\big) \nonumber\\
&\quad +\big(-\tfrac{1}{8}\,\widehat{\Gamma}_{i}(12) +\tfrac{3}{32}\,\widehat{\Gamma}_{k}(12)\big)\,\widehat{\Gamma}_{i}(34)\;\widehat{\Gamma}_{i}(12)\,\widehat{\Gamma}_{k}(34) \nonumber\\
&\quad +\big(-\tfrac{1}{24}\,\widehat{\Gamma}_{i}(12) +\tfrac{1}{48}\,\widehat{\Gamma}_{k}(12)\big)\,\widehat{\Gamma}_{i}(34)\;\widehat{\Gamma}_{i}(13)\,\widehat{\Gamma}_{k}(24) \nonumber\\
&\quad +\tfrac{1}{96}\,\widehat{\Gamma}_{i}(12)\,\widehat{\Gamma}_{i}(34)\;\widehat{\Gamma}_{k}(13)\,\widehat{\Gamma}_{k}(24) \nonumber\\
&\quad +\mathcal{S}_{i}(q_1)\,\big(\tfrac{1}{8}\,\widehat{\Gamma}_{i}(234) -\tfrac{1}{4}\,\widehat{\Gamma}_{k}(234)\big)\;\widehat{\Gamma}_{i}(12)\,\widehat{\Gamma}_{k}(34) \nonumber\\
&\quad -\tfrac{1}{8}\,\big(\mathcal{S}_{i}(q_1) -\mathcal{S}_{k}(q_1)\big)\,\widehat{\Gamma}_{i}(234)\;\widehat{\Gamma}_{k}(12)\,\widehat{\Gamma}_{k}(34) \nonumber\\
&\quad +\tfrac{1}{8}\,\widehat{\Gamma}_{i}(12)\,\widehat{\Gamma}_{i}(34)\;\widehat{\Gamma}_{i}(123)\,\mathcal{S}_{k}(q_4) +\tfrac{1}{8}\,\widehat{\Gamma}_{i}(123)\,\mathcal{S}_{i}(q_4)\;\widehat{\Gamma}_{i}(12)\,\widehat{\Gamma}_{k}(34) \nonumber\\
&\quad +\tfrac{1}{4}\,\widehat{\Gamma}_{i}(12)\,\widehat{\Gamma}_{k}(34)\;\widehat{\Gamma}_{i}(1234) \nonumber\\
&\quad +\big(\tfrac{1}{4}\,\mathcal{S}_{i}(q_1) -\tfrac{3}{8}\,\mathcal{S}_{k}(q_1)\big)\,\widehat{\Gamma}_{i}(234)\;\mathcal{S}_{i}(q_1)\,\widehat{\Gamma}_{k}(243) \nonumber\\
&\quad +\mathcal{S}_{i}(q_1)\,\big(\tfrac{1}{8}\,\widehat{\Gamma}_{i}(234) +\tfrac{1}{12}\,\widehat{\Gamma}_{i}(243) +\tfrac{1}{12}\,\widehat{\Gamma}_{k}(243) +\tfrac{1}{8}\,\widehat{\Gamma}_{k}(324)\big)\;\widehat{\Gamma}_{i}(123)\,\mathcal{S}_{k}(q_4) \nonumber\\
&\quad +\tfrac{1}{4}\,\mathcal{S}_{i}(q_1)\,\widehat{\Gamma}_{i}(234)\;\mathcal{S}_{k}(q_1)\,\widehat{\Gamma}_{i}(243) \nonumber\\
&\quad +\big(-\tfrac{1}{16}\,\mathcal{S}_{i}(q_1) +\tfrac{1}{8}\,\mathcal{S}_{k}(q_1)\big)\,\widehat{\Gamma}_{i}(234)\;\widehat{\Gamma}_{k}(123)\,\mathcal{S}_{k}(q_4) \nonumber\\
&\quad +\big(-\tfrac{1}{24}\,\mathcal{S}_{i}(q_1) +\tfrac{1}{12}\,\mathcal{S}_{k}(q_1)\big)\,\widehat{\Gamma}_{i}(234)\;\widehat{\Gamma}_{k}(124)\,\mathcal{S}_{k}(q_3) \nonumber\\
&\quad -\tfrac{1}{24}\,\mathcal{S}_{i}(q_1)\,\widehat{\Gamma}_{k}(234)\;\widehat{\Gamma}_{k}(124)\,\mathcal{S}_{i}(q_3) \nonumber\\
&\quad +\tfrac{1}{4}\,\mathcal{S}_{i}(q_1)\,\widehat{\Gamma}_{k}(234)\;\big(\widehat{\Gamma}_{i}(1234) -\widehat{\Gamma}_{k}(1234)\big) +\tfrac{1}{8}\,\widehat{\Gamma}_{i}(1234)\;\widehat{\Gamma}_{k}(1234)
\;\Big]
\end{align}
}%

\vskip 5pt
{\bf Quadrupole function, coefficient of $C_A\bQ_{iklm}$ in~\eqref{eq-W4-note}} ($95$ orbit sums; $\bQ_{iklm}$ is the ordered quadrupole~\eqref{w1-Qnote}):
{\footnotesize
\begin{align}\label{w3-SQ}
\mathcal{S}^{\rm Q}_{4,iklm}(1234)\,=\!\sum_{\sigma\in\mathfrak{S}_4}\!\sigma\Big[\;
&\quad \mathcal{S}_{i}(q_1)\,\big(-\tfrac{5}{96}\,\mathcal{S}_{i}(q_2) +\tfrac{17}{288}\,\mathcal{S}_{k}(q_2)\big)\,\mathcal{S}_{i}(q_3)\,\mathcal{S}_{i}(q_4)\;\mathcal{S}_{k}(q_1)\,\mathcal{S}_{l}(q_2)\,\mathcal{S}_{l}(q_3)\,\mathcal{S}_{m}(q_4) \nonumber\\
&\quad +\mathcal{S}_{i}(q_1)\,\mathcal{S}_{i}(q_2)\,\big(\tfrac{19}{864}\,\mathcal{S}_{i}(q_3) +\tfrac{7}{32}\,\mathcal{S}_{m}(q_3)\big)\,\mathcal{S}_{k}(q_4)\;\mathcal{S}_{k}(q_1)\,\mathcal{S}_{k}(q_2)\,\mathcal{S}_{l}(q_3)\,\mathcal{S}_{m}(q_4) \nonumber\\
&\quad +\big(-\tfrac{25}{96}\,\mathcal{S}_{i}(q_1) +\tfrac{29}{432}\,\mathcal{S}_{l}(q_1)\big)\,\mathcal{S}_{i}(q_2)\,\mathcal{S}_{i}(q_3)\,\mathcal{S}_{l}(q_4)\;\mathcal{S}_{i}(q_1)\,\mathcal{S}_{k}(q_2)\,\mathcal{S}_{l}(q_3)\,\mathcal{S}_{m}(q_4) \nonumber\\
&\quad +\big(\tfrac{7}{48}\,\mathcal{S}_{i}(q_1) -\tfrac{17}{384}\,\mathcal{S}_{m}(q_1)\big)\,\mathcal{S}_{i}(q_2)\,\mathcal{S}_{k}(q_3)\,\mathcal{S}_{l}(q_4)\;\mathcal{S}_{i}(q_1)\,\mathcal{S}_{k}(q_2)\,\mathcal{S}_{l}(q_3)\,\mathcal{S}_{m}(q_4) \nonumber\\
&\quad +\mathcal{S}_{i}(q_1)\,\mathcal{S}_{i}(q_2)\,\mathcal{S}_{i}(q_3)\,\big(\tfrac{1}{36}\,\mathcal{S}_{k}(q_4) +\tfrac{7}{144}\,\mathcal{S}_{l}(q_4)\big)\;\mathcal{S}_{k}(q_1)\,\mathcal{S}_{l}(q_2)\,\widehat{\Gamma}_{m}(34) \nonumber\\
&\quad +\big(-\tfrac{3}{16}\,\mathcal{S}_{i}(q_1) +\tfrac{3}{16}\,\mathcal{S}_{k}(q_1) +\tfrac{1}{48}\,\mathcal{S}_{m}(q_1)\big)\,\mathcal{S}_{i}(q_2)\,\mathcal{S}_{i}(q_3)\,\mathcal{S}_{l}(q_4)\;\mathcal{S}_{i}(q_1)\,\mathcal{S}_{k}(q_2)\,\widehat{\Gamma}_{m}(34) \nonumber\\
&\quad +\mathcal{S}_{i}(q_1)\,\mathcal{S}_{i}(q_2)\,\big(-\tfrac{7}{72}\,\mathcal{S}_{i}(q_3) +\tfrac{1}{48}\,\mathcal{S}_{m}(q_3) +\tfrac{1}{12}\,\mathcal{S}_{k}(q_3)\big)\,\mathcal{S}_{l}(q_4)\;\mathcal{S}_{k}(q_1)\,\mathcal{S}_{m}(q_2)\,\widehat{\Gamma}_{i}(34) \nonumber\\
&\quad +\big(\tfrac{1}{12}\,\mathcal{S}_{i}(q_1) -\tfrac{5}{48}\,\mathcal{S}_{m}(q_1)\big)\,\mathcal{S}_{i}(q_2)\,\mathcal{S}_{i}(q_3)\,\mathcal{S}_{l}(q_4)\;\mathcal{S}_{k}(q_1)\,\mathcal{S}_{m}(q_2)\,\widehat{\Gamma}_{k}(34) \nonumber\\
&\quad +\big(\tfrac{1}{8}\,\mathcal{S}_{i}(q_1) -\tfrac{5}{24}\,\mathcal{S}_{m}(q_1)\big)\,\mathcal{S}_{i}(q_2)\,\mathcal{S}_{k}(q_3)\,\mathcal{S}_{l}(q_4)\;\mathcal{S}_{i}(q_1)\,\mathcal{S}_{k}(q_2)\,\widehat{\Gamma}_{m}(34) \nonumber\\
&\quad +\tfrac{1}{8}\,\mathcal{S}_{i}(q_1)\,\mathcal{S}_{i}(q_2)\,\mathcal{S}_{k}(q_3)\,\mathcal{S}_{l}(q_4)\;\mathcal{S}_{i}(q_1)\,\widehat{\Gamma}_{l}(23)\,\mathcal{S}_{m}(q_4) \nonumber\\
&\quad +\big(\tfrac{1}{8}\,\mathcal{S}_{i}(q_1) -\tfrac{3}{16}\,\mathcal{S}_{m}(q_1)\big)\,\mathcal{S}_{i}(q_2)\,\mathcal{S}_{k}(q_3)\,\mathcal{S}_{l}(q_4)\;\mathcal{S}_{i}(q_1)\,\mathcal{S}_{m}(q_2)\,\widehat{\Gamma}_{m}(34) \nonumber\\
&\quad +\tfrac{7}{24}\,\big(\mathcal{S}_{i}(q_1) -\mathcal{S}_{k}(q_1)\big)\,\mathcal{S}_{i}(q_2)\,\mathcal{S}_{k}(q_3)\,\mathcal{S}_{l}(q_4)\;\mathcal{S}_{l}(q_1)\,\widehat{\Gamma}_{i}(23)\,\mathcal{S}_{m}(q_4) \nonumber\\
&\quad -\tfrac{1}{8}\,\mathcal{S}_{i}(q_1)\,\mathcal{S}_{i}(q_2)\,\mathcal{S}_{k}(q_3)\,\mathcal{S}_{l}(q_4)\;\mathcal{S}_{l}(q_1)\,\widehat{\Gamma}_{k}(24)\,\mathcal{S}_{m}(q_3) \nonumber\\
&\quad +\big(\tfrac{1}{8}\,\mathcal{S}_{i}(q_1) -\tfrac{3}{16}\,\mathcal{S}_{k}(q_1)\big)\,\mathcal{S}_{i}(q_2)\,\mathcal{S}_{l}(q_3)\,\mathcal{S}_{l}(q_4)\;\mathcal{S}_{i}(q_1)\,\widehat{\Gamma}_{k}(23)\,\mathcal{S}_{m}(q_4) \nonumber\\
&\quad +\tfrac{1}{6}\,\mathcal{S}_{i}(q_1)\,\mathcal{S}_{i}(q_2)\,\mathcal{S}_{l}(q_3)\,\mathcal{S}_{l}(q_4)\;\mathcal{S}_{k}(q_1)\,\widehat{\Gamma}_{i}(23)\,\mathcal{S}_{m}(q_4) \nonumber\\
&\quad +\big(-\tfrac{1}{8}\,\mathcal{S}_{i}(q_1) -\tfrac{3}{16}\,\mathcal{S}_{m}(q_1)\big)\,\mathcal{S}_{i}(q_2)\,\mathcal{S}_{l}(q_3)\,\mathcal{S}_{m}(q_4)\;\mathcal{S}_{k}(q_1)\,\widehat{\Gamma}_{m}(23)\,\mathcal{S}_{m}(q_4) \nonumber\\
&\quad +\mathcal{S}_{i}(q_1)\,\mathcal{S}_{i}(q_2)\,\mathcal{S}_{k}(q_3)\,\mathcal{S}_{l}(q_4)\;\big(\tfrac{1}{4}\,\widehat{\Gamma}_{i}(13) -\tfrac{1}{4}\,\widehat{\Gamma}_{k}(13) +\tfrac{1}{24}\,\widehat{\Gamma}_{m}(13)\big)\,\widehat{\Gamma}_{m}(24) \nonumber\\
&\quad +\tfrac{1}{48}\,\mathcal{S}_{i}(q_1)\,\mathcal{S}_{i}(q_2)\,\mathcal{S}_{l}(q_3)\,\mathcal{S}_{l}(q_4)\;\widehat{\Gamma}_{k}(13)\,\widehat{\Gamma}_{m}(24) \nonumber\\
&\quad +\mathcal{S}_{i}(q_1)\,\mathcal{S}_{i}(q_2)\,\big(-\tfrac{1}{36}\,\mathcal{S}_{i}(q_3) -\tfrac{1}{4}\,\mathcal{S}_{l}(q_3)\big)\,\mathcal{S}_{k}(q_4)\;\mathcal{S}_{l}(q_1)\,\widehat{\Gamma}_{m}(234) \nonumber\\
&\quad +\mathcal{S}_{i}(q_1)\,\mathcal{S}_{i}(q_2)\,\big(\tfrac{1}{72}\,\mathcal{S}_{i}(q_3) -\tfrac{1}{8}\,\mathcal{S}_{m}(q_3)\big)\,\mathcal{S}_{l}(q_4)\;\mathcal{S}_{k}(q_1)\,\widehat{\Gamma}_{m}(234) \nonumber\\
&\quad +\big(\tfrac{1}{4}\,\mathcal{S}_{i}(q_1) -\tfrac{1}{6}\,\mathcal{S}_{l}(q_1) -\tfrac{1}{4}\,\mathcal{S}_{m}(q_1)\big)\,\mathcal{S}_{i}(q_2)\,\mathcal{S}_{k}(q_3)\,\mathcal{S}_{l}(q_4)\;\mathcal{S}_{i}(q_1)\,\widehat{\Gamma}_{m}(234) \nonumber\\
&\quad +\mathcal{S}_{i}(q_1)\,\mathcal{S}_{i}(q_2)\,\mathcal{S}_{k}(q_3)\,\mathcal{S}_{l}(q_4)\;\mathcal{S}_{m}(q_1)\,\big(\tfrac{1}{8}\,\widehat{\Gamma}_{m}(243) -\tfrac{1}{24}\,\widehat{\Gamma}_{i}(324)\big) \nonumber\\
&\quad -\tfrac{1}{4}\,\mathcal{S}_{i}(q_1)\,\mathcal{S}_{i}(q_2)\,\mathcal{S}_{l}(q_3)\,\mathcal{S}_{m}(q_4)\;\mathcal{S}_{k}(q_1)\,\widehat{\Gamma}_{m}(234) \nonumber\\
&\quad +\tfrac{1}{12}\,\mathcal{S}_{i}(q_1)\,\mathcal{S}_{k}(q_2)\,\mathcal{S}_{l}(q_3)\,\mathcal{S}_{m}(q_4)\;\mathcal{S}_{i}(q_1)\,\widehat{\Gamma}_{i}(234) \nonumber\\
&\quad +\mathcal{S}_{i}(q_1)\,\mathcal{S}_{k}(q_2)\,\mathcal{S}_{l}(q_3)\,\mathcal{S}_{m}(q_4)\;\big(-\tfrac{1}{6}\,\widehat{\Gamma}_{i}(1234) +\tfrac{1}{12}\,\widehat{\Gamma}_{i}(1324)\big) \nonumber\\
&\quad +\mathcal{S}_{i}(q_1)\,\big(\tfrac{1}{72}\,\mathcal{S}_{i}(q_2) -\tfrac{1}{6}\,\mathcal{S}_{k}(q_2) +\tfrac{1}{8}\,\mathcal{S}_{m}(q_2) -\tfrac{1}{4}\,\mathcal{S}_{l}(q_2)\big)\,\widehat{\Gamma}_{i}(34)\;\mathcal{S}_{k}(q_1)\,\widehat{\Gamma}_{l}(23)\,\mathcal{S}_{m}(q_4) \nonumber\\
&\quad +\mathcal{S}_{i}(q_1)\,\mathcal{S}_{i}(q_2)\,\widehat{\Gamma}_{k}(34)\;\mathcal{S}_{l}(q_1)\,\widehat{\Gamma}_{m}(23)\,\big(\tfrac{1}{24}\,\mathcal{S}_{i}(q_4) -\tfrac{1}{16}\,\mathcal{S}_{l}(q_4)\big) \nonumber\\
&\quad +\big(-\tfrac{1}{4}\,\mathcal{S}_{i}(q_1) +\tfrac{3}{8}\,\mathcal{S}_{k}(q_1)\big)\,\mathcal{S}_{i}(q_2)\,\widehat{\Gamma}_{l}(34)\;\mathcal{S}_{i}(q_1)\,\widehat{\Gamma}_{k}(23)\,\mathcal{S}_{m}(q_4) \nonumber\\
&\quad +\tfrac{7}{24}\,\mathcal{S}_{i}(q_1)\,\mathcal{S}_{i}(q_2)\,\widehat{\Gamma}_{l}(34)\;\mathcal{S}_{k}(q_1)\,\mathcal{S}_{l}(q_2)\,\widehat{\Gamma}_{m}(34) \nonumber\\
&\quad +\big(-\tfrac{1}{8}\,\mathcal{S}_{i}(q_1) -\tfrac{1}{24}\,\mathcal{S}_{l}(q_1)\big)\,\mathcal{S}_{i}(q_2)\,\widehat{\Gamma}_{l}(34)\;\mathcal{S}_{k}(q_1)\,\widehat{\Gamma}_{l}(23)\,\mathcal{S}_{m}(q_4) \nonumber\\
&\quad +\big(\tfrac{1}{8}\,\mathcal{S}_{i}(q_1) +\tfrac{1}{12}\,\mathcal{S}_{m}(q_1)\big)\,\mathcal{S}_{i}(q_2)\,\widehat{\Gamma}_{l}(34)\;\mathcal{S}_{k}(q_1)\,\widehat{\Gamma}_{m}(23)\,\mathcal{S}_{k}(q_4) \nonumber\\
&\quad -\tfrac{1}{4}\,\mathcal{S}_{i}(q_1)\,\mathcal{S}_{i}(q_2)\,\widehat{\Gamma}_{l}(34)\;\mathcal{S}_{k}(q_1)\,\widehat{\Gamma}_{m}(23)\,\mathcal{S}_{l}(q_4) \nonumber\\
&\quad +\tfrac{1}{36}\,\mathcal{S}_{i}(q_1)\,\widehat{\Gamma}_{i}(23)\,\mathcal{S}_{i}(q_4)\;\widehat{\Gamma}_{k}(12)\,\mathcal{S}_{l}(q_3)\,\mathcal{S}_{m}(q_4) \nonumber\\
&\quad -\tfrac{1}{16}\,\mathcal{S}_{i}(q_1)\,\widehat{\Gamma}_{i}(23)\,\mathcal{S}_{k}(q_4)\;\mathcal{S}_{l}(q_1)\,\mathcal{S}_{m}(q_2)\,\widehat{\Gamma}_{l}(34) \nonumber\\
&\quad -\tfrac{1}{4}\,\mathcal{S}_{i}(q_1)\,\widehat{\Gamma}_{i}(23)\,\mathcal{S}_{l}(q_4)\;\mathcal{S}_{i}(q_1)\,\mathcal{S}_{k}(q_2)\,\widehat{\Gamma}_{m}(34) \nonumber\\
&\quad +\tfrac{7}{48}\,\mathcal{S}_{i}(q_1)\,\widehat{\Gamma}_{i}(23)\,\mathcal{S}_{l}(q_4)\;\mathcal{S}_{k}(q_1)\,\widehat{\Gamma}_{l}(23)\,\mathcal{S}_{m}(q_4) \nonumber\\
&\quad +\tfrac{1}{8}\,\mathcal{S}_{i}(q_1)\,\widehat{\Gamma}_{i}(23)\,\mathcal{S}_{l}(q_4)\;\mathcal{S}_{k}(q_1)\,\mathcal{S}_{m}(q_2)\,\widehat{\Gamma}_{k}(34) \nonumber\\
&\quad -\tfrac{1}{24}\,\widehat{\Gamma}_{i}(12)\,\mathcal{S}_{i}(q_3)\,\mathcal{S}_{k}(q_4)\;\mathcal{S}_{l}(q_1)\,\mathcal{S}_{m}(q_2)\,\widehat{\Gamma}_{l}(34) \nonumber\\
&\quad +\widehat{\Gamma}_{i}(12)\,\mathcal{S}_{i}(q_3)\,\mathcal{S}_{l}(q_4)\;\mathcal{S}_{k}(q_1)\,\mathcal{S}_{m}(q_2)\,\big(-\tfrac{1}{4}\,\widehat{\Gamma}_{i}(34) +\tfrac{1}{48}\,\widehat{\Gamma}_{k}(34) +\tfrac{1}{4}\,\widehat{\Gamma}_{l}(34)\big) \nonumber\\
&\quad +\mathcal{S}_{i}(q_1)\,\big(-\tfrac{1}{6}\,\mathcal{S}_{k}(q_2) +\tfrac{1}{2}\,\mathcal{S}_{m}(q_2)\big)\,\widehat{\Gamma}_{l}(34)\;\widehat{\Gamma}_{k}(13)\,\widehat{\Gamma}_{m}(24) \nonumber\\
&\quad +\tfrac{1}{4}\,\mathcal{S}_{i}(q_1)\,\widehat{\Gamma}_{k}(23)\,\mathcal{S}_{l}(q_4)\;\widehat{\Gamma}_{k}(12)\,\widehat{\Gamma}_{m}(34) \nonumber\\
&\quad -\tfrac{1}{12}\,\mathcal{S}_{i}(q_1)\,\widehat{\Gamma}_{k}(23)\,\mathcal{S}_{l}(q_4)\;\widehat{\Gamma}_{m}(12)\,\widehat{\Gamma}_{i}(34) \nonumber\\
&\quad +\tfrac{1}{4}\,\big(\widehat{\Gamma}_{i}(12) +\widehat{\Gamma}_{m}(12)\big)\,\mathcal{S}_{i}(q_3)\,\mathcal{S}_{l}(q_4)\;\widehat{\Gamma}_{k}(12)\,\widehat{\Gamma}_{m}(34) \nonumber\\
&\quad +\tfrac{1}{4}\,\mathcal{S}_{i}(q_1)\,\mathcal{S}_{i}(q_2)\,\widehat{\Gamma}_{l}(34)\;\mathcal{S}_{k}(q_1)\,\widehat{\Gamma}_{m}(234) \nonumber\\
&\quad +\tfrac{1}{4}\,\mathcal{S}_{i}(q_1)\,\widehat{\Gamma}_{i}(23)\,\mathcal{S}_{l}(q_4)\;\mathcal{S}_{k}(q_1)\,\widehat{\Gamma}_{m}(234) \nonumber\\
&\quad +\mathcal{S}_{i}(q_1)\,\mathcal{S}_{k}(q_2)\,\widehat{\Gamma}_{l}(34)\;\big(-\tfrac{1}{2}\,\widehat{\Gamma}_{i}(123) +\tfrac{1}{4}\,\widehat{\Gamma}_{k}(123)\big)\,\mathcal{S}_{m}(q_4) \nonumber\\
&\quad -\tfrac{1}{6}\,\mathcal{S}_{i}(q_1)\,\mathcal{S}_{k}(q_2)\,\widehat{\Gamma}_{l}(34)\;\widehat{\Gamma}_{m}(123)\,\mathcal{S}_{i}(q_4) \nonumber\\
&\quad +\mathcal{S}_{i}(q_1)\,\widehat{\Gamma}_{k}(23)\,\mathcal{S}_{l}(q_4)\;\big(-\tfrac{1}{6}\,\widehat{\Gamma}_{k}(124) -\tfrac{1}{4}\,\widehat{\Gamma}_{k}(214)\big)\,\mathcal{S}_{m}(q_3) \nonumber\\
&\quad +\tfrac{1}{4}\,\mathcal{S}_{i}(q_1)\,\widehat{\Gamma}_{k}(23)\,\mathcal{S}_{l}(q_4)\;\widehat{\Gamma}_{m}(123)\,\mathcal{S}_{m}(q_4) \nonumber\\
&\quad -\tfrac{1}{4}\,\mathcal{S}_{i}(q_1)\,\widehat{\Gamma}_{k}(23)\,\mathcal{S}_{l}(q_4)\;\widehat{\Gamma}_{m}(124)\,\mathcal{S}_{i}(q_3) \nonumber\\
&\quad +\widehat{\Gamma}_{i}(12)\,\mathcal{S}_{k}(q_3)\,\mathcal{S}_{l}(q_4)\;\big(-\tfrac{1}{2}\,\mathcal{S}_{i}(q_1) -\tfrac{1}{12}\,\mathcal{S}_{l}(q_1)\big)\,\widehat{\Gamma}_{m}(234) \nonumber\\
&\quad +\mathcal{S}_{i}(q_1)\,\widehat{\Gamma}_{k}(23)\,\mathcal{S}_{l}(q_4)\;\big(\tfrac{1}{6}\,\widehat{\Gamma}_{m}(1243) +\tfrac{1}{2}\,\widehat{\Gamma}_{m}(2314)\big) \nonumber\\
&\quad -\tfrac{1}{24}\,\widehat{\Gamma}_{i}(12)\,\widehat{\Gamma}_{l}(34)\;\widehat{\Gamma}_{k}(13)\,\widehat{\Gamma}_{m}(24) +\tfrac{1}{2}\,\mathcal{S}_{i}(q_1)\,\widehat{\Gamma}_{l}(234)\;\widehat{\Gamma}_{k}(12)\,\widehat{\Gamma}_{m}(34) \nonumber\\
&\quad -\tfrac{1}{12}\,\mathcal{S}_{i}(q_1)\,\widehat{\Gamma}_{k}(234)\;\widehat{\Gamma}_{l}(124)\,\mathcal{S}_{m}(q_3) \nonumber\\
&\quad +\mathcal{S}_{i}(q_1)\,\big(\tfrac{1}{4}\,\widehat{\Gamma}_{l}(234) +\tfrac{1}{6}\,\widehat{\Gamma}_{l}(243)\big)\;\widehat{\Gamma}_{k}(123)\,\mathcal{S}_{m}(q_4)
\;\Big]
\end{align}
}%

\vskip 5pt
{\bf Quartic function, coefficient of $\bC_{iklm}$ in~\eqref{eq-W4-note}} ($30$ orbit sums):
{\small
\begin{align}\label{w3-SC}
\mathcal{S}^{\rm C}_{4,iklm}(1234)\,=\!\sum_{\sigma\in\mathfrak{S}_4}\!\sigma\Big[\;
&\quad \big(-\tfrac{1}{8}\,\mathcal{S}_{i}(q_1) +\tfrac{5}{16}\,\mathcal{S}_{k}(q_1)\big)\,\mathcal{S}_{i}(q_2)\,\mathcal{S}_{i}(q_3)\,\mathcal{S}_{i}(q_4)\;\mathcal{S}_{i}(q_1)\,\mathcal{S}_{k}(q_2)\,\mathcal{S}_{l}(q_3)\,\mathcal{S}_{m}(q_4) \nonumber\\
&\quad +\big(\tfrac{19}{72}\,\mathcal{S}_{i}(q_1) -\tfrac{17}{24}\,\mathcal{S}_{l}(q_1)\big)\,\mathcal{S}_{i}(q_2)\,\mathcal{S}_{i}(q_3)\,\mathcal{S}_{k}(q_4)\;\mathcal{S}_{k}(q_1)\,\mathcal{S}_{k}(q_2)\,\mathcal{S}_{l}(q_3)\,\mathcal{S}_{m}(q_4) \nonumber\\
&\quad +\tfrac{17}{64}\,\mathcal{S}_{i}(q_1)\,\mathcal{S}_{i}(q_2)\,\mathcal{S}_{k}(q_3)\,\mathcal{S}_{k}(q_4)\;\mathcal{S}_{l}(q_1)\,\mathcal{S}_{m}(q_2)\,\mathcal{S}_{l}(q_3)\,\mathcal{S}_{m}(q_4) \nonumber\\
&\quad +\mathcal{S}_{i}(q_1)\,\mathcal{S}_{i}(q_2)\,\mathcal{S}_{i}(q_3)\,\mathcal{S}_{k}(q_4)\;\big(\tfrac{1}{3}\,\mathcal{S}_{k}(q_1) -\mathcal{S}_{m}(q_1)\big)\,\mathcal{S}_{l}(q_2)\,\widehat{\Gamma}_{m}(34) \nonumber\\
&\quad +\mathcal{S}_{i}(q_1)\,\mathcal{S}_{i}(q_2)\,\big(\tfrac{7}{12}\,\mathcal{S}_{i}(q_3) -\mathcal{S}_{l}(q_3)\big)\,\mathcal{S}_{k}(q_4)\;\mathcal{S}_{l}(q_1)\,\mathcal{S}_{m}(q_2)\,\widehat{\Gamma}_{i}(34) \nonumber\\
&\quad +\tfrac{5}{4}\,\mathcal{S}_{i}(q_1)\,\mathcal{S}_{i}(q_2)\,\mathcal{S}_{k}(q_3)\,\mathcal{S}_{l}(q_4)\;\mathcal{S}_{k}(q_1)\,\mathcal{S}_{m}(q_2)\,\widehat{\Gamma}_{m}(34) \nonumber\\
&\quad -\tfrac{1}{8}\,\mathcal{S}_{i}(q_1)\,\mathcal{S}_{i}(q_2)\,\mathcal{S}_{k}(q_3)\,\mathcal{S}_{k}(q_4)\;\widehat{\Gamma}_{l}(13)\,\widehat{\Gamma}_{m}(24) \nonumber\\
&\quad +\tfrac{1}{4}\,\mathcal{S}_{i}(q_1)\,\mathcal{S}_{i}(q_2)\,\mathcal{S}_{k}(q_3)\,\mathcal{S}_{l}(q_4)\;\widehat{\Gamma}_{m}(13)\,\widehat{\Gamma}_{m}(24) \nonumber\\
&\quad +\mathcal{S}_{i}(q_1)\,\big(-\tfrac{1}{3}\,\mathcal{S}_{i}(q_2) +\mathcal{S}_{l}(q_2)\big)\,\mathcal{S}_{i}(q_3)\,\mathcal{S}_{k}(q_4)\;\mathcal{S}_{l}(q_1)\,\widehat{\Gamma}_{m}(234) \nonumber\\
&\quad +\mathcal{S}_{i}(q_1)\,\big(-\mathcal{S}_{i}(q_2) +\tfrac{3}{2}\,\mathcal{S}_{m}(q_2)\big)\,\mathcal{S}_{k}(q_3)\,\mathcal{S}_{l}(q_4)\;\mathcal{S}_{m}(q_1)\,\widehat{\Gamma}_{i}(234) \nonumber\\
&\quad +\mathcal{S}_{i}(q_1)\,\mathcal{S}_{k}(q_2)\,\mathcal{S}_{l}(q_3)\,\mathcal{S}_{m}(q_4)\;\widehat{\Gamma}_{i}(1234) \nonumber\\
&\quad +\mathcal{S}_{i}(q_1)\,\big(-\tfrac{1}{3}\,\mathcal{S}_{i}(q_2) +\mathcal{S}_{k}(q_2)\big)\,\widehat{\Gamma}_{i}(34)\;\mathcal{S}_{k}(q_1)\,\widehat{\Gamma}_{l}(23)\,\mathcal{S}_{m}(q_4) \nonumber\\
&\quad +\mathcal{S}_{i}(q_1)\,\big(\tfrac{1}{2}\,\mathcal{S}_{i}(q_2) -\tfrac{3}{4}\,\mathcal{S}_{l}(q_2)\big)\,\widehat{\Gamma}_{k}(34)\;\mathcal{S}_{l}(q_1)\,\widehat{\Gamma}_{m}(23)\,\mathcal{S}_{i}(q_4) \nonumber\\
&\quad +\mathcal{S}_{i}(q_1)\,\big(\tfrac{1}{2}\,\widehat{\Gamma}_{i}(23) -\tfrac{3}{4}\,\widehat{\Gamma}_{l}(23)\big)\,\mathcal{S}_{k}(q_4)\;\mathcal{S}_{l}(q_1)\,\mathcal{S}_{m}(q_2)\,\widehat{\Gamma}_{i}(34) \nonumber\\
&\quad +\tfrac{1}{4}\,\widehat{\Gamma}_{i}(12)\,\mathcal{S}_{i}(q_3)\,\mathcal{S}_{k}(q_4)\;\mathcal{S}_{l}(q_1)\,\mathcal{S}_{m}(q_2)\,\widehat{\Gamma}_{l}(34) \nonumber\\
&\quad +\mathcal{S}_{i}(q_1)\,\widehat{\Gamma}_{k}(23)\,\mathcal{S}_{l}(q_4)\;\widehat{\Gamma}_{l}(12)\,\widehat{\Gamma}_{m}(34) \nonumber\\
&\quad +\mathcal{S}_{i}(q_1)\,\mathcal{S}_{k}(q_2)\,\widehat{\Gamma}_{l}(34)\;\widehat{\Gamma}_{l}(123)\,\mathcal{S}_{m}(q_4) \nonumber\\
&\quad +\widehat{\Gamma}_{i}(12)\,\mathcal{S}_{k}(q_3)\,\mathcal{S}_{l}(q_4)\;\mathcal{S}_{l}(q_1)\,\widehat{\Gamma}_{m}(234) -\mathcal{S}_{i}(q_1)\,\widehat{\Gamma}_{k}(23)\,\mathcal{S}_{l}(q_4)\;\widehat{\Gamma}_{m}(1243) \nonumber\\
&\quad +\tfrac{1}{4}\,\widehat{\Gamma}_{i}(12)\,\widehat{\Gamma}_{k}(34)\;\widehat{\Gamma}_{l}(13)\,\widehat{\Gamma}_{m}(24) -\mathcal{S}_{i}(q_1)\,\widehat{\Gamma}_{k}(234)\;\widehat{\Gamma}_{l}(124)\,\mathcal{S}_{m}(q_3)
\;\Big]
\end{align}
}%

\vskip 5pt
{\bf Maximally non-abelian two-parton function} ($110$ orbit sums under $\mathfrak{S}_4\times(B\leftrightarrow C)$), the coefficient of $C_RC_A^3$ in~\eqref{eq-twoparton}, with $w^{(4)(L)\,{\rm CCT}}_{BC}=w^{(4)[2]}_{BC}+\tfrac1{12}w^{(4)[4]}_{BC}$ by~\eqref{w3-LS}:
{\footnotesize
\begin{align}\label{w3-w42}
w^{(4)[2]}_{BC}(1234)\,=\!\sum_{\sigma\in\mathfrak{S}_4}\!\sigma\Big[\;
&\quad \big(-\tfrac{13}{1728}\,\mathcal{S}_{B}(q_1) +\tfrac{13}{216}\,\mathcal{S}_{C}(q_1)\big)\,\mathcal{S}_{B}(q_2)\,\mathcal{S}_{B}(q_3)\,\mathcal{S}_{B}(q_4)\;\mathcal{S}_{B}(q_1)\,\mathcal{S}_{B}(q_2)\,\mathcal{S}_{B}(q_3)\,\mathcal{S}_{B}(q_4) \nonumber\\
&\quad +\big(-\tfrac{91}{432}\,\mathcal{S}_{B}(q_1) +\tfrac{41}{108}\,\mathcal{S}_{C}(q_1)\big)\,\mathcal{S}_{B}(q_2)\,\mathcal{S}_{B}(q_3)\,\mathcal{S}_{B}(q_4)\;\mathcal{S}_{B}(q_1)\,\mathcal{S}_{B}(q_2)\,\mathcal{S}_{C}(q_3)\,\mathcal{S}_{C}(q_4) \nonumber\\
&\quad -\tfrac{1027}{6912}\,\mathcal{S}_{B}(q_1)\,\mathcal{S}_{B}(q_2)\,\mathcal{S}_{B}(q_3)\,\mathcal{S}_{B}(q_4)\;\mathcal{S}_{C}(q_1)\,\mathcal{S}_{C}(q_2)\,\mathcal{S}_{C}(q_3)\,\mathcal{S}_{C}(q_4) \nonumber\\
&\quad +\big(\tfrac{1}{24}\,\mathcal{S}_{B}(q_1) -\tfrac{793}{6912}\,\mathcal{S}_{C}(q_1)\big)\,\mathcal{S}_{B}(q_2)\,\mathcal{S}_{B}(q_3)\,\mathcal{S}_{C}(q_4)\;\mathcal{S}_{B}(q_1)\,\mathcal{S}_{B}(q_2)\,\mathcal{S}_{C}(q_3)\,\mathcal{S}_{C}(q_4) \nonumber\\
&\quad +\big(-\tfrac{5}{36}\,\mathcal{S}_{B}(q_1) +\tfrac{11}{18}\,\mathcal{S}_{C}(q_1)\big)\,\mathcal{S}_{B}(q_2)\,\mathcal{S}_{B}(q_3)\,\mathcal{S}_{C}(q_4)\;\mathcal{S}_{B}(q_1)\,\mathcal{S}_{B}(q_2)\,\widehat{\Gamma}_{B}(34) \nonumber\\
&\quad +\big(\tfrac{1}{12}\,\mathcal{S}_{B}(q_1) -\tfrac{139}{288}\,\mathcal{S}_{C}(q_1)\big)\,\mathcal{S}_{B}(q_2)\,\mathcal{S}_{B}(q_3)\,\mathcal{S}_{C}(q_4)\;\mathcal{S}_{B}(q_1)\,\mathcal{S}_{B}(q_2)\,\widehat{\Gamma}_{C}(34) \nonumber\\
&\quad -\tfrac{13}{16}\,\mathcal{S}_{B}(q_1)\,\mathcal{S}_{B}(q_2)\,\mathcal{S}_{B}(q_3)\,\mathcal{S}_{C}(q_4)\;\mathcal{S}_{C}(q_1)\,\mathcal{S}_{C}(q_2)\,\widehat{\Gamma}_{B}(34) \nonumber\\
&\quad -\tfrac{3}{32}\,\mathcal{S}_{B}(q_1)\,\mathcal{S}_{B}(q_2)\,\mathcal{S}_{C}(q_3)\,\mathcal{S}_{C}(q_4)\;\mathcal{S}_{B}(q_1)\,\widehat{\Gamma}_{B}(23)\,\mathcal{S}_{C}(q_4) \nonumber\\
&\quad +\mathcal{S}_{B}(q_1)\,\mathcal{S}_{B}(q_2)\,\mathcal{S}_{C}(q_3)\,\mathcal{S}_{C}(q_4)\;\big(-\tfrac{13}{48}\,\widehat{\Gamma}_{B}(13) +\tfrac{23}{96}\,\widehat{\Gamma}_{C}(13)\big)\,\widehat{\Gamma}_{B}(24) \nonumber\\
&\quad +\big(\tfrac{1}{9}\,\mathcal{S}_{B}(q_1) -\tfrac{65}{288}\,\mathcal{S}_{C}(q_1)\big)\,\mathcal{S}_{B}(q_2)\,\mathcal{S}_{B}(q_3)\,\mathcal{S}_{C}(q_4)\;\mathcal{S}_{B}(q_1)\,\widehat{\Gamma}_{B}(234) \nonumber\\
&\quad +\big(-\tfrac{1}{9}\,\mathcal{S}_{B}(q_1) +\tfrac{5}{18}\,\mathcal{S}_{C}(q_1)\big)\,\mathcal{S}_{B}(q_2)\,\mathcal{S}_{B}(q_3)\,\mathcal{S}_{C}(q_4)\;\mathcal{S}_{B}(q_1)\,\widehat{\Gamma}_{C}(234) \nonumber\\
&\quad +\mathcal{S}_{B}(q_1)\,\mathcal{S}_{B}(q_2)\,\mathcal{S}_{C}(q_3)\,\mathcal{S}_{C}(q_4)\;\mathcal{S}_{B}(q_1)\,\big(-\tfrac{11}{96}\,\widehat{\Gamma}_{B}(234) +\tfrac{1}{16}\,\widehat{\Gamma}_{C}(234)\big) \nonumber\\
&\quad +\tfrac{5}{48}\,\mathcal{S}_{B}(q_1)\,\mathcal{S}_{B}(q_2)\,\mathcal{S}_{C}(q_3)\,\mathcal{S}_{C}(q_4)\;\widehat{\Gamma}_{B}(1234) \nonumber\\
&\quad +\big(\tfrac{1}{24}\,\mathcal{S}_{B}(q_1) -\tfrac{1}{6}\,\mathcal{S}_{C}(q_1)\big)\,\mathcal{S}_{B}(q_2)\,\widehat{\Gamma}_{B}(34)\;\mathcal{S}_{B}(q_1)\,\mathcal{S}_{B}(q_2)\,\widehat{\Gamma}_{B}(34) \nonumber\\
&\quad +\big(-\tfrac{1}{12}\,\mathcal{S}_{B}(q_1) +\tfrac{5}{12}\,\mathcal{S}_{C}(q_1)\big)\,\mathcal{S}_{B}(q_2)\,\widehat{\Gamma}_{B}(34)\;\mathcal{S}_{B}(q_1)\,\mathcal{S}_{B}(q_2)\,\widehat{\Gamma}_{C}(34) \nonumber\\
&\quad +\big(-\tfrac{1}{18}\,\mathcal{S}_{B}(q_1) +\tfrac{1}{9}\,\mathcal{S}_{C}(q_1)\big)\,\mathcal{S}_{B}(q_2)\,\widehat{\Gamma}_{B}(34)\;\mathcal{S}_{B}(q_1)\,\widehat{\Gamma}_{B}(23)\,\mathcal{S}_{B}(q_4) \nonumber\\
&\quad +\big(\tfrac{1}{9}\,\mathcal{S}_{B}(q_1) -\tfrac{5}{18}\,\mathcal{S}_{C}(q_1)\big)\,\mathcal{S}_{B}(q_2)\,\widehat{\Gamma}_{B}(34)\;\mathcal{S}_{B}(q_1)\,\widehat{\Gamma}_{B}(23)\,\mathcal{S}_{C}(q_4) \nonumber\\
&\quad +\big(-\tfrac{1}{9}\,\mathcal{S}_{B}(q_1) +\tfrac{23}{144}\,\mathcal{S}_{C}(q_1)\big)\,\mathcal{S}_{B}(q_2)\,\widehat{\Gamma}_{B}(34)\;\mathcal{S}_{B}(q_1)\,\widehat{\Gamma}_{C}(23)\,\mathcal{S}_{C}(q_4) \nonumber\\
&\quad +\mathcal{S}_{B}(q_1)\,\mathcal{S}_{B}(q_2)\,\big(-\tfrac{31}{96}\,\widehat{\Gamma}_{B}(34) +\tfrac{5}{24}\,\widehat{\Gamma}_{C}(34)\big)\;\mathcal{S}_{C}(q_1)\,\mathcal{S}_{C}(q_2)\,\widehat{\Gamma}_{C}(34) \nonumber\\
&\quad +\big(-\tfrac{3}{16}\,\mathcal{S}_{B}(q_1) +\tfrac{13}{48}\,\mathcal{S}_{C}(q_1)\big)\,\mathcal{S}_{B}(q_2)\,\widehat{\Gamma}_{C}(34)\;\mathcal{S}_{B}(q_1)\,\widehat{\Gamma}_{B}(23)\,\mathcal{S}_{C}(q_4) \nonumber\\
&\quad -\tfrac{1}{16}\,\mathcal{S}_{B}(q_1)\,\mathcal{S}_{B}(q_2)\,\widehat{\Gamma}_{C}(34)\;\mathcal{S}_{B}(q_1)\,\mathcal{S}_{C}(q_2)\,\widehat{\Gamma}_{C}(34) \nonumber\\
&\quad +\mathcal{S}_{B}(q_1)\,\big(\tfrac{1}{96}\,\mathcal{S}_{B}(q_2) +\tfrac{1}{16}\,\mathcal{S}_{C}(q_2)\big)\,\widehat{\Gamma}_{C}(34)\;\mathcal{S}_{B}(q_1)\,\widehat{\Gamma}_{C}(23)\,\mathcal{S}_{B}(q_4) \nonumber\\
&\quad +\big(\tfrac{1}{9}\,\mathcal{S}_{B}(q_1) -\tfrac{5}{18}\,\mathcal{S}_{C}(q_1)\big)\,\widehat{\Gamma}_{B}(23)\,\mathcal{S}_{B}(q_4)\;\mathcal{S}_{B}(q_1)\,\mathcal{S}_{B}(q_2)\,\widehat{\Gamma}_{C}(34) \nonumber\\
&\quad +\mathcal{S}_{B}(q_1)\,\big(\tfrac{1}{96}\,\widehat{\Gamma}_{B}(23) +\tfrac{1}{16}\,\widehat{\Gamma}_{C}(23)\big)\,\mathcal{S}_{C}(q_4)\;\mathcal{S}_{B}(q_1)\,\mathcal{S}_{C}(q_2)\,\widehat{\Gamma}_{B}(34) \nonumber\\
&\quad -\tfrac{1}{32}\,\mathcal{S}_{B}(q_1)\,\widehat{\Gamma}_{B}(23)\,\mathcal{S}_{C}(q_4)\;\mathcal{S}_{B}(q_1)\,\widehat{\Gamma}_{C}(23)\,\mathcal{S}_{C}(q_4) \nonumber\\
&\quad +\big(\tfrac{1}{24}\,\mathcal{S}_{B}(q_1) -\tfrac{1}{12}\,\mathcal{S}_{C}(q_1)\big)\,\mathcal{S}_{B}(q_2)\,\widehat{\Gamma}_{C}(34)\;\widehat{\Gamma}_{B}(13)\,\widehat{\Gamma}_{C}(24) \nonumber\\
&\quad -\tfrac{5}{48}\,\mathcal{S}_{B}(q_1)\,\big(\widehat{\Gamma}_{B}(23) -\widehat{\Gamma}_{C}(23)\big)\,\mathcal{S}_{C}(q_4)\;\widehat{\Gamma}_{B}(12)\,\widehat{\Gamma}_{B}(34) \nonumber\\
&\quad +\tfrac{1}{8}\,\mathcal{S}_{B}(q_1)\,\widehat{\Gamma}_{B}(23)\,\mathcal{S}_{C}(q_4)\;\widehat{\Gamma}_{B}(12)\,\widehat{\Gamma}_{C}(34) \nonumber\\
&\quad +\big(\tfrac{3}{16}\,\widehat{\Gamma}_{B}(12) -\tfrac{7}{16}\,\widehat{\Gamma}_{C}(12)\big)\,\mathcal{S}_{B}(q_3)\,\mathcal{S}_{C}(q_4)\;\widehat{\Gamma}_{B}(12)\,\widehat{\Gamma}_{B}(34) \nonumber\\
&\quad -\tfrac{1}{8}\,\widehat{\Gamma}_{B}(12)\,\mathcal{S}_{B}(q_3)\,\mathcal{S}_{C}(q_4)\;\widehat{\Gamma}_{B}(12)\,\widehat{\Gamma}_{C}(34) \nonumber\\
&\quad +\big(\tfrac{3}{16}\,\mathcal{S}_{B}(q_1) -\tfrac{7}{16}\,\mathcal{S}_{C}(q_1)\big)\,\mathcal{S}_{B}(q_2)\,\widehat{\Gamma}_{C}(34)\;\mathcal{S}_{B}(q_1)\,\widehat{\Gamma}_{B}(234) \nonumber\\
&\quad +\big(-\tfrac{1}{8}\,\mathcal{S}_{B}(q_1) +\tfrac{7}{16}\,\mathcal{S}_{C}(q_1)\big)\,\mathcal{S}_{B}(q_2)\,\widehat{\Gamma}_{C}(34)\;\mathcal{S}_{B}(q_1)\,\widehat{\Gamma}_{C}(234) \nonumber\\
&\quad -\tfrac{5}{48}\,\mathcal{S}_{B}(q_1)\,\big(\mathcal{S}_{B}(q_2) -\mathcal{S}_{C}(q_2)\big)\,\widehat{\Gamma}_{C}(34)\;\widehat{\Gamma}_{B}(123)\,\mathcal{S}_{B}(q_4) \nonumber\\
&\quad +\big(\tfrac{1}{8}\,\mathcal{S}_{B}(q_1) +\tfrac{1}{6}\,\mathcal{S}_{C}(q_1)\big)\,\mathcal{S}_{B}(q_2)\,\widehat{\Gamma}_{C}(34)\;\widehat{\Gamma}_{B}(123)\,\mathcal{S}_{C}(q_4) \nonumber\\
&\quad +\big(\tfrac{1}{12}\,\mathcal{S}_{B}(q_1) +\tfrac{1}{24}\,\mathcal{S}_{C}(q_1)\big)\,\mathcal{S}_{B}(q_2)\,\widehat{\Gamma}_{C}(34)\;\widehat{\Gamma}_{C}(123)\,\mathcal{S}_{B}(q_4) \nonumber\\
&\quad -\tfrac{5}{48}\,\mathcal{S}_{B}(q_1)\,\big(\mathcal{S}_{B}(q_2) -\mathcal{S}_{C}(q_2)\big)\,\widehat{\Gamma}_{C}(34)\;\widehat{\Gamma}_{C}(123)\,\mathcal{S}_{C}(q_4) \nonumber\\
&\quad +\mathcal{S}_{B}(q_1)\,\widehat{\Gamma}_{B}(23)\,\mathcal{S}_{C}(q_4)\;\mathcal{S}_{B}(q_1)\,\big(\tfrac{3}{16}\,\widehat{\Gamma}_{B}(234) -\tfrac{1}{8}\,\widehat{\Gamma}_{C}(234)\big) \nonumber\\
&\quad +\mathcal{S}_{B}(q_1)\,\big(\tfrac{1}{12}\,\widehat{\Gamma}_{B}(23) +\tfrac{1}{8}\,\widehat{\Gamma}_{C}(23)\big)\,\mathcal{S}_{C}(q_4)\;\widehat{\Gamma}_{B}(124)\,\mathcal{S}_{C}(q_3) \nonumber\\
&\quad +\mathcal{S}_{B}(q_1)\,\mathcal{S}_{B}(q_2)\,\widehat{\Gamma}_{C}(34)\;\big(-\tfrac{1}{8}\,\widehat{\Gamma}_{B}(1234) -\tfrac{1}{24}\,\widehat{\Gamma}_{B}(1324) +\tfrac{1}{8}\,\widehat{\Gamma}_{C}(1234) +\tfrac{1}{24}\,\widehat{\Gamma}_{C}(1324)\big) \nonumber\\
&\quad +\mathcal{S}_{B}(q_1)\,\widehat{\Gamma}_{B}(23)\,\mathcal{S}_{C}(q_4)\;\big(\tfrac{1}{24}\,\widehat{\Gamma}_{B}(1243) -\tfrac{1}{24}\,\widehat{\Gamma}_{C}(1243) +\tfrac{1}{8}\,\widehat{\Gamma}_{B}(1423) -\tfrac{1}{8}\,\widehat{\Gamma}_{C}(1423)\big) \nonumber\\
&\quad +\big(-\tfrac{1}{32}\,\widehat{\Gamma}_{B}(12) +\tfrac{1}{8}\,\widehat{\Gamma}_{C}(12)\big)\,\widehat{\Gamma}_{B}(34)\;\widehat{\Gamma}_{B}(12)\,\widehat{\Gamma}_{B}(34) \nonumber\\
&\quad +\big(-\tfrac{1}{96}\,\widehat{\Gamma}_{B}(12) +\tfrac{1}{24}\,\widehat{\Gamma}_{C}(12)\big)\,\widehat{\Gamma}_{B}(34)\;\widehat{\Gamma}_{B}(13)\,\widehat{\Gamma}_{B}(24) \nonumber\\
&\quad -\tfrac{3}{32}\,\widehat{\Gamma}_{B}(12)\,\widehat{\Gamma}_{B}(34)\;\widehat{\Gamma}_{C}(12)\,\widehat{\Gamma}_{C}(34) -\tfrac{1}{96}\,\widehat{\Gamma}_{B}(12)\,\widehat{\Gamma}_{B}(34)\;\widehat{\Gamma}_{C}(13)\,\widehat{\Gamma}_{C}(24) \nonumber\\
&\quad -\tfrac{1}{48}\,\widehat{\Gamma}_{B}(12)\,\widehat{\Gamma}_{C}(34)\;\widehat{\Gamma}_{B}(13)\,\widehat{\Gamma}_{C}(24) +\tfrac{1}{8}\,\big(\mathcal{S}_{B}(q_1) -\mathcal{S}_{C}(q_1)\big)\,\widehat{\Gamma}_{B}(234)\;\widehat{\Gamma}_{B}(12)\,\widehat{\Gamma}_{B}(34) \nonumber\\
&\quad +\mathcal{S}_{B}(q_1)\,\big(-\tfrac{1}{8}\,\widehat{\Gamma}_{B}(234) +\tfrac{1}{4}\,\widehat{\Gamma}_{C}(234)\big)\;\widehat{\Gamma}_{B}(12)\,\widehat{\Gamma}_{C}(34) \nonumber\\
&\quad +\tfrac{1}{8}\,\big(\mathcal{S}_{B}(q_1) -\mathcal{S}_{C}(q_1)\big)\,\widehat{\Gamma}_{B}(234)\;\widehat{\Gamma}_{C}(12)\,\widehat{\Gamma}_{C}(34) \nonumber\\
&\quad -\tfrac{1}{8}\,\widehat{\Gamma}_{B}(123)\,\mathcal{S}_{B}(q_4)\;\widehat{\Gamma}_{B}(12)\,\widehat{\Gamma}_{C}(34) -\tfrac{1}{4}\,\widehat{\Gamma}_{B}(12)\,\widehat{\Gamma}_{C}(34)\;\widehat{\Gamma}_{B}(1234) \nonumber\\
&\quad +\big(\tfrac{1}{8}\,\mathcal{S}_{B}(q_1) -\tfrac{1}{4}\,\mathcal{S}_{C}(q_1)\big)\,\widehat{\Gamma}_{B}(234)\;\mathcal{S}_{B}(q_1)\,\widehat{\Gamma}_{B}(243) \nonumber\\
&\quad +\big(-\tfrac{1}{4}\,\mathcal{S}_{B}(q_1) +\tfrac{3}{8}\,\mathcal{S}_{C}(q_1)\big)\,\widehat{\Gamma}_{B}(234)\;\mathcal{S}_{B}(q_1)\,\widehat{\Gamma}_{C}(243) \nonumber\\
&\quad +\mathcal{S}_{B}(q_1)\,\big(\tfrac{1}{16}\,\widehat{\Gamma}_{B}(234) +\tfrac{1}{24}\,\widehat{\Gamma}_{B}(243) -\tfrac{1}{8}\,\widehat{\Gamma}_{C}(234) -\tfrac{1}{12}\,\widehat{\Gamma}_{C}(243)\big)\;\widehat{\Gamma}_{B}(123)\,\mathcal{S}_{B}(q_4) \nonumber\\
&\quad +\mathcal{S}_{B}(q_1)\,\big(-\tfrac{1}{8}\,\widehat{\Gamma}_{B}(234) -\tfrac{1}{12}\,\widehat{\Gamma}_{B}(243) -\tfrac{1}{12}\,\widehat{\Gamma}_{C}(243) -\tfrac{1}{8}\,\widehat{\Gamma}_{C}(324)\big)\;\widehat{\Gamma}_{B}(123)\,\mathcal{S}_{C}(q_4) \nonumber\\
&\quad +\mathcal{S}_{B}(q_1)\,\big(\tfrac{1}{16}\,\widehat{\Gamma}_{B}(234) +\tfrac{1}{24}\,\widehat{\Gamma}_{B}(243)\big)\;\widehat{\Gamma}_{C}(123)\,\mathcal{S}_{C}(q_4) \nonumber\\
&\quad +\tfrac{1}{24}\,\mathcal{S}_{B}(q_1)\,\widehat{\Gamma}_{C}(234)\;\widehat{\Gamma}_{C}(124)\,\mathcal{S}_{B}(q_3) \nonumber\\
&\quad -\tfrac{1}{4}\,\mathcal{S}_{B}(q_1)\,\widehat{\Gamma}_{C}(234)\;\big(\widehat{\Gamma}_{B}(1234) -\widehat{\Gamma}_{C}(1234)\big) \nonumber\\
&\quad +\tfrac{1}{8}\,\big(\widehat{\Gamma}_{B}(1234) -\widehat{\Gamma}_{C}(1234)\big)\;\widehat{\Gamma}_{B}(1234)
\;\Big]\,+\,(B\leftrightarrow C)
\end{align}
}%

\vskip 5pt
{\bf Color-monster two-parton function} ($62$ orbit sums under $\mathfrak{S}_4\times(B\leftrightarrow C)$), the coefficient of $2\,d_R^{abcd}d_A^{abcd}/N_R$ in~\eqref{eq-twoparton}:
{\footnotesize
\begin{align}\label{w3-w44}
w^{(4)[4]}_{BC}(1234)\,=\!\sum_{\sigma\in\mathfrak{S}_4}\!\sigma\Big[\;
&\quad \big(\tfrac{5}{1152}\,\mathcal{S}_{B}(q_1) -\tfrac{5}{144}\,\mathcal{S}_{C}(q_1)\big)\,\mathcal{S}_{B}(q_2)\,\mathcal{S}_{B}(q_3)\,\mathcal{S}_{B}(q_4)\;\mathcal{S}_{B}(q_1)\,\mathcal{S}_{B}(q_2)\,\mathcal{S}_{B}(q_3)\,\mathcal{S}_{B}(q_4) \nonumber\\
&\quad +\big(\tfrac{35}{288}\,\mathcal{S}_{B}(q_1) -\tfrac{35}{144}\,\mathcal{S}_{C}(q_1)\big)\,\mathcal{S}_{B}(q_2)\,\mathcal{S}_{B}(q_3)\,\mathcal{S}_{B}(q_4)\;\mathcal{S}_{B}(q_1)\,\mathcal{S}_{B}(q_2)\,\mathcal{S}_{C}(q_3)\,\mathcal{S}_{C}(q_4) \nonumber\\
&\quad +\tfrac{125}{1152}\,\mathcal{S}_{B}(q_1)\,\mathcal{S}_{B}(q_2)\,\mathcal{S}_{B}(q_3)\,\mathcal{S}_{B}(q_4)\;\mathcal{S}_{C}(q_1)\,\mathcal{S}_{C}(q_2)\,\mathcal{S}_{C}(q_3)\,\mathcal{S}_{C}(q_4) \nonumber\\
&\quad +\tfrac{25}{576}\,\mathcal{S}_{B}(q_1)\,\mathcal{S}_{B}(q_2)\,\mathcal{S}_{B}(q_3)\,\mathcal{S}_{C}(q_4)\;\mathcal{S}_{B}(q_1)\,\mathcal{S}_{C}(q_2)\,\mathcal{S}_{C}(q_3)\,\mathcal{S}_{C}(q_4) \nonumber\\
&\quad +\big(\tfrac{1}{12}\,\mathcal{S}_{B}(q_1) -\tfrac{11}{24}\,\mathcal{S}_{C}(q_1)\big)\,\mathcal{S}_{B}(q_2)\,\mathcal{S}_{B}(q_3)\,\mathcal{S}_{C}(q_4)\;\mathcal{S}_{B}(q_1)\,\mathcal{S}_{B}(q_2)\,\widehat{\Gamma}_{B}(34) \nonumber\\
&\quad +\big(\tfrac{7}{24}\,\mathcal{S}_{B}(q_1) -\tfrac{2}{3}\,\mathcal{S}_{C}(q_1)\big)\,\mathcal{S}_{B}(q_2)\,\mathcal{S}_{B}(q_3)\,\mathcal{S}_{C}(q_4)\;\mathcal{S}_{B}(q_1)\,\mathcal{S}_{C}(q_2)\,\widehat{\Gamma}_{C}(34) \nonumber\\
&\quad +\tfrac{1}{4}\,\mathcal{S}_{B}(q_1)\,\mathcal{S}_{B}(q_2)\,\mathcal{S}_{C}(q_3)\,\mathcal{S}_{C}(q_4)\;\big(\widehat{\Gamma}_{B}(13) -\widehat{\Gamma}_{C}(13)\big)\,\widehat{\Gamma}_{B}(24) \nonumber\\
&\quad -\tfrac{1}{12}\,\big(\mathcal{S}_{B}(q_1) -\mathcal{S}_{C}(q_1)\big)\,\mathcal{S}_{B}(q_2)\,\mathcal{S}_{B}(q_3)\,\mathcal{S}_{C}(q_4)\;\mathcal{S}_{B}(q_1)\,\widehat{\Gamma}_{B}(234) \nonumber\\
&\quad +\big(\tfrac{1}{3}\,\mathcal{S}_{B}(q_1) -\tfrac{7}{12}\,\mathcal{S}_{C}(q_1)\big)\,\mathcal{S}_{B}(q_2)\,\mathcal{S}_{B}(q_3)\,\mathcal{S}_{C}(q_4)\;\mathcal{S}_{B}(q_1)\,\widehat{\Gamma}_{C}(234) \nonumber\\
&\quad +\tfrac{1}{4}\,\mathcal{S}_{B}(q_1)\,\mathcal{S}_{B}(q_2)\,\mathcal{S}_{C}(q_3)\,\mathcal{S}_{C}(q_4)\;\mathcal{S}_{B}(q_1)\,\widehat{\Gamma}_{B}(234) \nonumber\\
&\quad -\tfrac{1}{2}\,\mathcal{S}_{B}(q_1)\,\mathcal{S}_{B}(q_2)\,\big(\mathcal{S}_{B}(q_3) +\mathcal{S}_{C}(q_3)\big)\,\mathcal{S}_{C}(q_4)\;\widehat{\Gamma}_{B}(1234) \nonumber\\
&\quad +\tfrac{1}{2}\,\mathcal{S}_{B}(q_1)\,\mathcal{S}_{B}(q_2)\,\mathcal{S}_{B}(q_3)\,\mathcal{S}_{C}(q_4)\;\widehat{\Gamma}_{C}(1234) \nonumber\\
&\quad +\big(\tfrac{1}{12}\,\mathcal{S}_{B}(q_1) -\tfrac{1}{3}\,\mathcal{S}_{C}(q_1)\big)\,\mathcal{S}_{B}(q_2)\,\widehat{\Gamma}_{B}(34)\;\mathcal{S}_{B}(q_1)\,\widehat{\Gamma}_{B}(23)\,\mathcal{S}_{B}(q_4) \nonumber\\
&\quad +\big(-\tfrac{1}{12}\,\mathcal{S}_{B}(q_1) +\tfrac{7}{12}\,\mathcal{S}_{C}(q_1)\big)\,\mathcal{S}_{B}(q_2)\,\widehat{\Gamma}_{B}(34)\;\mathcal{S}_{B}(q_1)\,\widehat{\Gamma}_{B}(23)\,\mathcal{S}_{C}(q_4) \nonumber\\
&\quad +\big(\tfrac{1}{3}\,\mathcal{S}_{B}(q_1) -\tfrac{7}{12}\,\mathcal{S}_{C}(q_1)\big)\,\mathcal{S}_{B}(q_2)\,\widehat{\Gamma}_{B}(34)\;\mathcal{S}_{B}(q_1)\,\widehat{\Gamma}_{C}(23)\,\mathcal{S}_{C}(q_4) \nonumber\\
&\quad +\mathcal{S}_{B}(q_1)\,\mathcal{S}_{B}(q_2)\,\big(-\tfrac{1}{8}\,\widehat{\Gamma}_{C}(34) -\tfrac{1}{12}\,\widehat{\Gamma}_{B}(34)\big)\;\mathcal{S}_{B}(q_1)\,\widehat{\Gamma}_{C}(23)\,\mathcal{S}_{B}(q_4) \nonumber\\
&\quad +\mathcal{S}_{B}(q_1)\,\big(-\tfrac{1}{4}\,\mathcal{S}_{B}(q_2) +\tfrac{7}{12}\,\mathcal{S}_{C}(q_2)\big)\,\widehat{\Gamma}_{C}(34)\;\mathcal{S}_{C}(q_1)\,\widehat{\Gamma}_{B}(23)\,\mathcal{S}_{C}(q_4) \nonumber\\
&\quad -\tfrac{1}{8}\,\mathcal{S}_{B}(q_1)\,\widehat{\Gamma}_{B}(23)\,\mathcal{S}_{C}(q_4)\;\mathcal{S}_{B}(q_1)\,\mathcal{S}_{C}(q_2)\,\widehat{\Gamma}_{B}(34) \nonumber\\
&\quad +\big(-\tfrac{1}{2}\,\mathcal{S}_{B}(q_1) +\mathcal{S}_{C}(q_1)\big)\,\mathcal{S}_{B}(q_2)\,\widehat{\Gamma}_{C}(34)\;\widehat{\Gamma}_{B}(13)\,\widehat{\Gamma}_{C}(24) \nonumber\\
&\quad -\tfrac{1}{2}\,\mathcal{S}_{B}(q_1)\,\widehat{\Gamma}_{B}(23)\,\mathcal{S}_{B}(q_4)\;\widehat{\Gamma}_{B}(12)\,\widehat{\Gamma}_{C}(34) \nonumber\\
&\quad +\tfrac{1}{2}\,\mathcal{S}_{B}(q_1)\,\big(\widehat{\Gamma}_{B}(23) -\widehat{\Gamma}_{C}(23)\big)\,\mathcal{S}_{C}(q_4)\;\widehat{\Gamma}_{B}(12)\,\widehat{\Gamma}_{B}(34) \nonumber\\
&\quad -\tfrac{1}{2}\,\mathcal{S}_{B}(q_1)\,\big(\mathcal{S}_{B}(q_2) +\mathcal{S}_{C}(q_2)\big)\,\widehat{\Gamma}_{B}(34)\;\widehat{\Gamma}_{B}(123)\,\mathcal{S}_{C}(q_4) \nonumber\\
&\quad +\tfrac{1}{2}\,\mathcal{S}_{B}(q_1)\,\big(\mathcal{S}_{B}(q_2) -\mathcal{S}_{C}(q_2)\big)\,\widehat{\Gamma}_{C}(34)\;\widehat{\Gamma}_{B}(123)\,\mathcal{S}_{B}(q_4) \nonumber\\
&\quad +\mathcal{S}_{B}(q_1)\,\mathcal{S}_{B}(q_2)\,\big(-\widehat{\Gamma}_{C}(34) +\tfrac{1}{2}\,\widehat{\Gamma}_{B}(34)\big)\;\widehat{\Gamma}_{C}(123)\,\mathcal{S}_{B}(q_4) \nonumber\\
&\quad +\tfrac{1}{2}\,\mathcal{S}_{B}(q_1)\,\big(\mathcal{S}_{B}(q_2) -\mathcal{S}_{C}(q_2)\big)\,\widehat{\Gamma}_{C}(34)\;\widehat{\Gamma}_{C}(123)\,\mathcal{S}_{C}(q_4) \nonumber\\
&\quad -\mathcal{S}_{B}(q_1)\,\widehat{\Gamma}_{B}(23)\,\mathcal{S}_{C}(q_4)\;\widehat{\Gamma}_{B}(124)\,\mathcal{S}_{C}(q_3) \nonumber\\
&\quad +\tfrac{1}{2}\,\widehat{\Gamma}_{B}(12)\,\mathcal{S}_{B}(q_3)\,\mathcal{S}_{C}(q_4)\;\mathcal{S}_{B}(q_1)\,\widehat{\Gamma}_{C}(243) \nonumber\\
&\quad +\big(\tfrac{1}{2}\,\mathcal{S}_{B}(q_1) -\mathcal{S}_{C}(q_1)\big)\,\mathcal{S}_{B}(q_2)\,\widehat{\Gamma}_{C}(34)\;\widehat{\Gamma}_{B}(1324) \nonumber\\
&\quad +\big(-\tfrac{1}{2}\,\mathcal{S}_{B}(q_1) +\mathcal{S}_{C}(q_1)\big)\,\mathcal{S}_{B}(q_2)\,\widehat{\Gamma}_{C}(34)\;\widehat{\Gamma}_{C}(1324) \nonumber\\
&\quad -\tfrac{1}{2}\,\mathcal{S}_{B}(q_1)\,\widehat{\Gamma}_{B}(23)\,\mathcal{S}_{B}(q_4)\;\big(\widehat{\Gamma}_{B}(1243) -\widehat{\Gamma}_{C}(1243)\big) \nonumber\\
&\quad +\big(\tfrac{1}{8}\,\widehat{\Gamma}_{B}(12) -\tfrac{1}{2}\,\widehat{\Gamma}_{C}(12)\big)\,\widehat{\Gamma}_{B}(34)\;\widehat{\Gamma}_{B}(13)\,\widehat{\Gamma}_{B}(24) \nonumber\\
&\quad +\tfrac{1}{8}\,\widehat{\Gamma}_{B}(12)\,\widehat{\Gamma}_{B}(34)\;\widehat{\Gamma}_{C}(13)\,\widehat{\Gamma}_{C}(24) +\tfrac{1}{4}\,\widehat{\Gamma}_{B}(12)\,\widehat{\Gamma}_{C}(34)\;\widehat{\Gamma}_{B}(13)\,\widehat{\Gamma}_{C}(24) \nonumber\\
&\quad +\mathcal{S}_{B}(q_1)\,\big(-\tfrac{1}{2}\,\widehat{\Gamma}_{B}(234) +\widehat{\Gamma}_{C}(234)\big)\;\widehat{\Gamma}_{B}(124)\,\mathcal{S}_{B}(q_3) \nonumber\\
&\quad +\big(\mathcal{S}_{B}(q_1) -\tfrac{1}{2}\,\mathcal{S}_{C}(q_1)\big)\,\widehat{\Gamma}_{B}(234)\;\widehat{\Gamma}_{B}(124)\,\mathcal{S}_{C}(q_3) \nonumber\\
&\quad -\tfrac{1}{2}\,\mathcal{S}_{B}(q_1)\,\widehat{\Gamma}_{B}(234)\;\widehat{\Gamma}_{C}(124)\,\mathcal{S}_{C}(q_3) -\tfrac{1}{2}\,\mathcal{S}_{B}(q_1)\,\widehat{\Gamma}_{C}(234)\;\widehat{\Gamma}_{B}(124)\,\mathcal{S}_{C}(q_3)
\nonumber\\
&\;\Big]\,+\,(B\leftrightarrow C)
\end{align}
}%
\subsection{Weighted pairings and change of basis}
\label{C-app-bases}

\vskip 5pt
{\bf Weighted pairings.} Up to a relabeling of the gluons, each displayed monomial is the kinematic weight $H_{tt'}$,~\eqref{w1-monomial}, of a pair $(t,t')$ of terms of the four-gluon current. The factors on the two sides are the chain coefficients of the blocks of $t$ and $t'$, respectively. Each chain coefficient carries the hard line of the charge in its block. The minimality proof in appendix~\ref{C-app-certificate} allows arbitrary words in each block, even when no common relabeling puts both sides in fixed-first form. Several pairings can contribute to the coefficient of a given orbit sum. We decompose each pairing into basis operators using the identities in~\cite{SoftGluons:II} (\S\,\ref{sec-C4}) and subtract the products of lower correlations (\S\,\ref{sec-C5}). To obtain a minimal form, we combine the contributions of different pairings through the Jacobi relations for the chain coefficients, operator symmetries and orbit sums. The contribution of a single color graph need not lie in the span of the printed orbit sums because the compact basis represents the sum over graphs after the subtraction of lower correlations. The coefficients are unique for the chosen support (\S\,\ref{C5-sec-subtraction}), but minimal forms are not unique (\S\,\ref{w3-sec-compact}).

\vskip 5pt
{\bf Other color bases.} The forms are written in the basis~\eqref{w1-Qnote}--\eqref{w1-basis-C} of the dipole, the ordered quadrupole and the quartic operator $\bC_{iklm}$ with the full trace $d_A$. Replacing $\bQ_{iklm}$ by the fully symmetrized quadrupole leaves the quadrupole and quartic functions unchanged. Only a dipole contact term changes, giving the dipole function $\mathcal{S}^{\rm D,sym}_{4,ik}$ in~\eqref{w3-SD-relation} (\S\,\ref{w1-sec-exp}). A separate change of basis converts the full trace to the primitive quartic tensor $\widehat d_A$ used in the color identities in~\cite{SoftGluons:II}, with the trace terms retained as in~\eqref{w1-dAhat}. By~\eqref{C2-C-contact}, which holds for every assignment of the four lines, coincidences included, the quartic term in~\eqref{eq-W4-note} becomes
\begin{align}
\sum_{i,k,l,m}\bC_{iklm}\,\mathcal{S}^{\rm C}_{4,iklm}
\,=\;&\sum_{i,k,l,m}\widehat d_A^{\,abcd}\operatorname{Sym}\big(\bT_i^a,\bT_k^b,\bT_l^c,\bT_m^d\big)\,\mathcal{S}^{\rm C}_{4,iklm}
\nonumber\\
&+\frac{c_A}{2}\sum_{i,k,l,m}\Big[\{\bD_{ik},\bD_{lm}\}+\{\bD_{il},\bD_{km}\}+\{\bD_{im},\bD_{kl}\}
\nonumber\\
&\hspace{9em}+C_A\,\Xi_{iklm}\Big]\,\mathcal{S}^{\rm C}_{4,iklm}\,.
\nonumber
\end{align}
Changing to the primitive basis leaves the quartic coefficient unchanged. The trace part produces three dipole anticommutators and, through $\Xi_{iklm}$ in~\eqref{C2-dAhat-contact}, additional dipoles. All these terms carry the factor $c_A$ of~\eqref{w1-dAhat}. When relabeling the summed lines to combine the three pairings, we must also permute the arguments of the coefficient function, which need not be symmetric. For $\mathrm{SU}(2)$ and $\mathrm{SU}(3)$, where $\widehat d_A=0$, only the dipole-pair and dipole terms remain, with the values of $c_A$ given in \S\,\ref{w1-sec-exp}.

\vskip 5pt
{\bf Kinematic functions of CCT.} Equations~\eqref{w2-app-dict2} and~\eqref{w2-app-dict3} express the two- and three-gluon chain coefficients in terms of the functions in~\cite{Catani:2019nqv}. Each three-gluon coefficient gives two terms (see appendix~\ref{C-app-certificate} for the resulting length estimates). The substitution cannot be inverted uniquely, because CCT's three-gluon function has a nonzero totally antisymmetric part, which drops out of the current (appendix~\ref{w2-app-kernels}).

\subsection{Degree in \texorpdfstring{$D$}{D}}
\label{app-degree-D}

The general bound $\lfloor m/2\rfloor$ on the degree in $D$ (\S\,\ref{w1-sec-lorentz}) can be sharpened for the four-charge terms. We consider the functions obtained directly by reduction, before exploiting the freedom to change representatives (\S\,\ref{sec-C6}). Two charges give the dipole function and four give the quadrupole and quartic functions.

\vskip 5pt
{\bf Four gluons.} The chain coefficient for a block of $n$ gluons is a tensor of rank $n$ containing at most $\lfloor n/2\rfloor$ metrics. Thus terms of the five shapes in table~\ref{w1-tab-J4}, $1|2|3|4$, $1|2|34$, $12|34$, $1|234$ and $1234$, carry at most $0$, $1$, $2$, $1$ and $2$ metrics, respectively. At $m=4$, a monomial with two closed Lorentz-index loops requires two metrics on each side, joining the same two pairs of gluons on both sides. Either both terms have shape $12|34$ with the same split of the gluons, or at least one has shape $1234$. In the second case the two terms carry at most three charges in total. The reduction of \S\,\ref{C2-sec-master} cannot increase this number, so the even-charge rule leaves only dipoles. In the first case the pair is $t=t'=rs|uv$, with the term $\Sym(\bK(rs),\bK(uv))^\dagger\star\Sym(\bK(rs),\bK(uv))$. Up to the order of the operators, its part quadratic in $D$ is the product of the parts linear in $D$ of $\bK(rs)^\dagger\star\bK(rs)$ and $\bK(uv)^\dagger\star\bK(uv)$, which are the parts linear in $D$ of $\bW(rs)$ and $\bW(uv)$. It therefore differs from the part quadratic in $D$ of $\Sym(\bW(rs),\bW(uv))$, which \eqref{W-recursion} subtracts, only by commutators of charges on coincident lines. These commutators leave fewer than four charges. The other subtracted products have degree at most one. Thus no four-charge term in $\bW_4$ is quadratic in $D$. Here, too, the even-charge rule leaves only dipoles at this order. The degrees of $\mathcal{S}^{\rm D}_{4,ik}$, $\mathcal{S}^{\rm Q}_{4,iklm}$ and $\mathcal{S}^{\rm C}_{4,iklm}$ are bounded by $2$, $1$ and $1$, respectively.

\vskip 5pt
{\bf Three soft gluons.} At $m=3$ all degrees are at most one. A quadrupole requires at least four charges. If either term has the form $1|2|3$, it contains no metric and no metric loop can form. Otherwise both terms must have the form $12|3$, and a loop requires the same two-gluon block on both sides. In this case subtracting $\Sym(\bW(rs),\bW(u))$ leaves only dipoles in the part linear in $D$. The three-gluon quadrupole function is therefore independent of $D$, while the dipole function can be linear.

\vskip 5pt
{\bf Two hard partons.} On a two-parton color singlet every ordered quadrupole vanishes,~\eqref{w3-Q-BC}, and $\bC_{iklm}$ gives the quartic Casimir up to the sign in~\eqref{w3-C-BC}. The two-parton functions $w^{(4)[2]}_{BC}$ and $w^{(4)[4]}_{BC}$ of \S\,\ref{sec-two-partons} are therefore built from the dipole and quartic functions alone,~\eqref{w3-w-def}, and have degrees at most two and one, respectively. For generic hard masses all these bounds are saturated (\S\,\ref{w1-sec-lorentz}). Special choices of masses may lower the degrees.

\section{Reconstruction and proof of minimality}\label{app-C-minimal}

We first extract the coefficients of $\bW_4$ for general $N_c$ from the subtraction in \S\,\ref{C5-sec-subtraction}. We then prove the minimality of the compact forms of \S\S\,\ref{w2-sec-compact} and~\ref{w3-sec-compact} and appendix~\ref{app-C-compact} within the classes specified in \S\,\ref{w1-sec-seeds}.

\subsection{Collection and readout for general \texorpdfstring{$N_c$}{Nc}}
\label{C-app-readout}

{\bf Collection.} To subtract products of lower correlations from the square in the full-trace basis, we must identify terms with the same operator and kinematic monomial. The following four steps preserve the summed expression, including terms with coincident hard labels.
\begin{enumerate}[leftmargin=2.2em, itemsep=0.15em, topsep=0.2em]
\item Every word is written in the fixed-first basis by the Jacobi relations of \S\,\ref{w1-sec-current}, in the explicit form
\begin{equation}
 \widehat\Gamma_i(u)
 =\sum_{\substack{w\text{ permutes the labels of }u\\
                   w_1=\min u}}
   c_{uw}\,\widehat\Gamma_i(w),
\label{exp4:word-readout}
\end{equation}
where $c_{uw}$ is the coefficient of the word $u$ in the expansion of the left-nested commutator $[\cdots[w_1,w_2],\ldots,w_r]$ in noncommuting letters. For a single letter $c_{ww}=1$. The gluon labels fix all Lorentz contractions, so a monomial is specified by the multiset of its words, each paired with its hard slot.
\item We relabel the summed hard slots in both the monomial and the color operator to make this multiset lexicographically minimal. In case of ties, we average the resulting operators. This is a relabeling of dummy summation indices, with no average over hard states.
\item We identify monomials related by exchanging the two sides of a connected component of the Lorentz contractions. Each gluon occurs once on each side and the metric is symmetric.
\item $\bD$ and $\bC$ are symmetric in their slots. We reduce $\bQ$ using its pair antisymmetries, pair-exchange symmetry and Jacobi relation, \noteeq{eq-quadrupole-symmetries}{2.12}--\noteeq{eq-quadrupole-jacobi}{2.13} in~\cite{SoftGluons:II}. Only two pairings remain. For slots $a<b<c<d$, $\bQ_{adbc}=\bQ_{acbd}-\bQ_{abcd}$.
\end{enumerate}
Identical coordinates in the collected form imply identical operators. Further relations among the operators or monomials may allow the same operator to have different coordinates (\S\,\ref{w3-sec-compact}).

\vskip 5pt
{\bf Determining the coefficients.} The subtraction in \S\,\ref{C5-sec-subtraction} gives the coordinates of the three contributions to $\bW_4$. The compact forms of \S\,\ref{w3-sec-compact} and appendix~\ref{app-compact4}, with $100$, $95$ and $30$ orbit sums for $\mathcal{S}^{\rm D}_4$, $\mathcal{S}^{\rm Q}_4$ and $\mathcal{S}^{\rm C}_4$, are related to these contributions by integer Lie-word identities and rational changes of coordinates. Let $b^{\Omega}_\alpha$ be the coordinates of the connected remainder obtained from~\eqref{exp4:coefficient-subtraction}, with the overall factors $C_A^3$, $C_A$ and $1$ divided out for $\Omega={\rm D},{\rm Q},{\rm C}$, and let $M^{\Omega}_j$ be the monomial of the $j$th printed orbit sum. The rational matrix
\begin{equation}
 (\mathsf E_{\Omega})_{\alpha j}
 = {\Big(\sum_{\sigma\in\mathfrak S_4}\sigma M^{\Omega}_j\Big)_{\alpha}}
\label{exp4:orbit-matrix}
\end{equation}
has as its $j$th column the coordinates of the orbit sum of $M^{\Omega}_j$, with $\alpha$ labeling the collected terms in sector $\Omega$. The sum carries no factor $1/24$. Equation~\eqref{exp4:word-readout} and the collection above specify every matrix entry by finite sums. The printed coefficients are determined by
\begin{equation}
 \mathsf E_{\Omega} c^{\Omega}=b^{\Omega},\qquad
 c^{\Omega}=(\mathsf S_{\Omega}\mathsf E_{\Omega})^{-1}\mathsf S_{\Omega} b^{\Omega},
\label{exp4:exact-readout}
\end{equation}
where $\mathsf S_{\Omega}$ selects the first linearly independent rows in lexicographic order, one row per displayed orbit sum.

The solution of the reduced system reproduces every row of the full system (\S\,\ref{C5-sec-subtraction}). In each example below a single row fixes one coefficient. We write $b^\Omega[M]$ for the coordinate associated with the collected monomial $M$.
\begin{align}\label{C-app-samples}
b^{\rm D}\big[\mathcal{S}_{i}(q_1)\,\mathcal{S}_{i}(q_2)\,\mathcal{S}_{i}(q_3)\,\mathcal{S}_{i}(q_4)\;\mathcal{S}_{i}(q_1)\,\mathcal{S}_{i}(q_2)\,\mathcal{S}_{i}(q_3)\,\mathcal{S}_{k}(q_4)\big]
&\,=\,-\tfrac{13}{36}\,=\,6\newcdot\big(-\tfrac{13}{216}\big)\,,
\nonumber\\
b^{\rm C}\big[\mathcal{S}_{i}(q_1)\,\mathcal{S}_{i}(q_2)\,\mathcal{S}_{i}(q_3)\,\mathcal{S}_{i}(q_4)\;\mathcal{S}_{i}(q_1)\,\mathcal{S}_{k}(q_2)\,\mathcal{S}_{l}(q_3)\,\mathcal{S}_{m}(q_4)\big]
&\,=\,-\tfrac34\,=\,6\newcdot\big(-\tfrac18\big)\,,
\nonumber\\
b^{\rm C}\big[\mathcal{S}_{k}(q_1)\,\mathcal{S}_{i}(q_2)\,\mathcal{S}_{i}(q_3)\,\mathcal{S}_{i}(q_4)\;\mathcal{S}_{i}(q_1)\,\mathcal{S}_{k}(q_2)\,\mathcal{S}_{l}(q_3)\,\mathcal{S}_{m}(q_4)\big]
&\,=\,\tfrac54\,=\,4\newcdot\tfrac{5}{16}\,.
\end{align}
The first coordinate belongs to the dipole function and the other two belong to the quartic function. Each receives a contribution from a single printed orbit sum: the one with coefficient $-\tfrac{13}{216}$ in the first line of~\eqref{w3-SD}, and those with coefficients $-\tfrac18$ and $\tfrac5{16}$ in the first line of~\eqref{w3-SC}. Orbit sums that contain a word of two or more gluons cannot contribute, since the expansion~\eqref{exp4:word-readout} preserves the length of a word. The integer multiplying each coefficient counts the gluon permutations that map the displayed monomial to the collected one: the $3!$ permutations that fix gluon~$4$, the $3!$ that fix gluon~$1$, and the four that preserve the pairs $\{1,2\}$ and $\{3,4\}$. The first derivation (\S\,\ref{sec-W4}) gives the same values for these and all other coordinates of the three coefficient functions (\S\,\ref{C5-sec-compare}).

\subsection{Proof of minimality}
\label{C-app-certificate}

{\bf Candidates.} We form orbit sums from the monomials of \S\,\ref{w1-sec-seeds}, identifying reversed words with the original words times $(-1)^{|w|-1}$. In the two-parton case we also allow monomials involving only one hard line.

\vskip 5pt
{\bf Step 1. Formal minimum.} We expand the candidates and the target in fixed-first words, impose the operator symmetries and Jacobi identities, and row-reduce the resulting rational matrix. We choose a basis of candidate columns and expand every other column in this basis. Columns that enter a common relation form a group, and we merge overlapping groups. The groups span independent subspaces because they involve disjoint sets of basis columns. The target therefore decomposes uniquely into components, and the minimum length is the sum of the minima for the individual components. Within each group we compute ranks over $\mathbb Q$ and search exhaustively for a smallest subset whose span contains the corresponding component.

\vskip 5pt
{\bf Step 2. Independence at generic kinematics.} Additional kinematic identities with constant coefficients could lower the formal minimum. To exclude them, we evaluate a formal basis at rational points with massive hard and light-like soft momenta. We choose a prime $p$ for which all denominators at these points are nonzero modulo $p$. Each point involves several hard lines. Each coordinate of the operator content (each pair of hard lines for the two-parton functions) supplies one row of the evaluation matrix. A few points therefore suffice to give more rows than the formal rank. The evaluation matrix has a square submatrix whose order equals the formal rank and whose determinant is nonzero modulo $p$, hence nonzero as a rational number. The basis functions are thus linearly independent over the constants, and their rank equals the formal rank. The formal minimum also holds when we require agreement with the target only as a function of the momenta, the masses and $D$.

\vskip 5pt
{\bf Step 3. Equality with the target.} We expand the compact forms, including the formulas read back from appendix~\ref{C-app-forms}, and compare their collected coefficients with the target over $\mathbb Q$. The comparison is exact. The nonzero minors in step~2 certify independence without a probabilistic argument or an assumption on the denominators of an unknown shortest representation.

\vskip 5pt
{\bf Scope.} The minima hold for coefficient functions in generic dimension with arbitrary hard masses, within the candidate classes defined in \S\,\ref{w1-sec-seeds}. A fixed representation of the gauge group, the restriction to color singlets, a massless specialization or a fixed dimension can introduce further relations. These classes exclude other kinematic bases, such as those using CCT's three-gluon function, and representations written directly in scalar products, such as the scalar forms of \S\,\ref{w2-sec-scalar}. The proof fixes the length, and several forms can attain it. The additional four-gluon classes below use a different argument.

\vskip 5pt
{\bf Additional classes.} We also searched directly for the minimum after evaluating all candidates and the target modulo two primes near $2^{25}$ and $2^{26}$. We used rational points in $D=8$, $9$ and $10$ to probe the dependence on $D$ through quadratic order. The search proceeded separately for each component of the evaluated matrix. A relation that is well defined modulo $p$ remains valid at the evaluation points, where additional relations can arise. The minimum at the evaluation points is therefore a lower bound on the true minimum provided that a shortest exact representation survives reduction modulo $p$. This requires its coefficients and the evaluated operator contents to be integral at the primes used. We call this the {\it integrality assumption}. The proof for the preceding classes does not rely on this assumption. For those classes the evaluated minima coincide with the proven minima.

Under the integrality assumption, we obtain lower bounds for two further classes. First, forms of the two-parton functions summed over $\mathfrak{S}_4$ alone, without the explicit image under $B\leftrightarrow C$ (a class that also contains orbit sums odd under $B\leftrightarrow C$), need at least $115$ orbit sums for $w^{(4)[4]}_{BC}$ and $204$ for $w^{(4)[2]}_{BC}$, compared with $62$ and $110$ in the class with the exchange.

Second, CCT's three-gluon kinematic function $G^{\rm CCT}_x(rs|u)$, related to ours by~\eqref{w2-app-dict3}, can replace our two three-gluon chain coefficients for every three-gluon block. Forms written in this way need at least $132$, $112$ and $32$ orbit sums for $\mathcal{S}^{\rm D}_{4,ik}$, $\mathcal{S}^{\rm Q}_{4,iklm}$ and $\mathcal{S}^{\rm C}_{4,iklm}$, and $146$ and $72$ for $w^{(4)[2]}_{BC}$ and $w^{(4)[4]}_{BC}$, compared with $100$, $95$, $30$, $110$ and $62$ with our chain coefficients. We found representations of these lengths but checked them only at the evaluation points. The lower bounds remain conditional, and we have not established the minima. If both sets of functions are allowed, the conditional lower bounds coincide with the minima proved for our chain coefficients alone. Under the same integrality assumption, adding the CCT function cannot shorten the representations.

\subsection{Three soft gluons}
\label{v2minimal:three}
For the dipole and quadrupole functions of $\bW_3$, \S\,\ref{w2-sec-compact}, the numbers of candidates, the formal ranks and the minimal lengths are
\begin{center}
\begin{tabular}{lrrr}
\toprule
Function & Candidates & Formal rank & Minimal length\\
\midrule
$\mathcal S^{\rm D}_{3}$ &27&23&19\\
$\mathcal S^{\rm Q}_{3}$ &20&15&5\\
\bottomrule
\end{tabular}
\end{center}
Each dipole component contains at most two candidates and each quadrupole component at most three. We evaluated the formal bases at four rational kinematic points with massive hard momenta in dimensions $8$, $8$, $9$ and $9$. At all four points, the denominators are nonzero modulo the prime $p=33554393$. Evaluation minors of orders $23$ and $15$, respectively, give
\begin{equation}
 \det M_{\rm D}=28844597\pmod p,\qquad
 \det M_{\rm Q}=17123905\pmod p.
 \label{v2minimal:three-minors}
\end{equation}
Both are nonzero, so the ranks of the functions equal the formal ranks.

\vskip 5pt
{\bf CCT's kinematic function.} Replacing our three-gluon coefficients by $G^{\rm CCT}_i(rs|u)$ in~\eqref{w2-app-dict3} gives $27$ independent dipole candidates in the formal expansion. The totally antisymmetric part of $G^{\rm CCT}_i$ (appendix~\ref{w2-app-kernels}) prevents its three orderings from satisfying the last relation in~\eqref{w1-gamma-rel}. The formal dipole representation is then unique, with $22$ orbit sums. This count and the five orbit sums in the quadrupole function~\eqref{w2-SQ} match the numbers of terms in equations~\ccteq{osik3g}{5.7} and~\ccteq{simkl}{5.20} in~\cite{Catani:2019nqv}, respectively. For the dipole function the union of both sets of candidates has an $11$-dimensional null space. Equation~\eqref{eq-W3-compact} gives an upper bound of $19$ orbit sums in this class. We have not determined the minimum.

\vskip 5pt
{\bf Counting terms.} The identity route gives $78$ dipole and $17$ quadrupole canonical terms (\S\,\ref{w2-sec-regroup}), whereas the PBW route gives $105$ and $37$ chain-coefficient monomials before Bose symmetrization (\S\,\ref{w2-sec-ddim}). Both descriptions lead to the same compact functions with $19$ and $5$ orbit sums (\S\,\ref{w2-sec-compact}).

\subsection{Four soft gluons}
\label{v2:sec-exact-minimality}
For the coefficient functions of $\bW_4$, \S\,\ref{w3-sec-compact}, and for the two-parton functions of \S\,\ref{sec-two-partons}, the same procedure gives
\begin{center}
\begin{tabular}{lrrrrr}
\toprule
Function & Candidates & Formal rank & Minimal length & Points & $\det\bmod p$\\
\midrule
$\mathcal S^{\rm D}_{4}$ &235&132&100&8&49681323\\
$\mathcal S^{\rm Q}_{4}$ &832&240&95&13&16320933\\
$\mathcal S^{\rm C}_{4}$ &303&141&30&5&20584053\\
$w^{(4)[2]}_{BC}$ &267&149&110&10&20952307\\
$w^{(4)[4]}_{BC}$ &267&149&62&10&20952307\\
\bottomrule
\end{tabular}
\end{center}
Here $p=67108777$ is prime, and `Points' is the number of evaluation points. In counting candidates, we retain the assignment of the factors to the two sides of the square. Exchanging the sides of any connected component preserves the contraction (appendix~\ref{C-app-readout}), so several candidates can give the same orbit sum. The numbers of distinct orbit sums of candidate monomials are $202$, $398$, $169$, $234$ and $234$. The components contain at most six candidates (eighteen for $\mathcal S^{\rm Q}_4$) and have rank at most four. The evaluation points have massive hard momenta and light-like soft momenta. We use dimensions $4$, $5$ and $6$ in turn for the coefficient functions of $\bW_4$ and $8$, $9$ and $10$ for the two-parton functions. Both two-parton functions use the same candidates, formal basis and minor. All minors are nonzero, so the ranks of the functions equal the formal ranks.

\vskip 5pt
{\bf Choice of the printed forms.} Among minimal supports, we first minimize the number of words that are not fixed-first after a common relabeling of the gluons in each monomial. We break ties by choosing the fewest factors and then the smallest coefficients. In appendix~\ref{C-app-forms}, we group orbit sums into a single item when their representatives differ in only one factor. A row may contain two items. The five minimal forms have $55$, $56$, $21$, $58$ and $37$ items, in the order of the table. Deleting the orbit sums whose representative has a mass factor $\mathcal{S}_i(q_r)\,\mathcal{S}_i(q_r)=s_{ii}(r)$ in~\eqref{w1-W1} leaves $68$, $82$, $29$, $74$ and $45$ orbit sums. These counts describe the massless limit of the general formulas. We have not minimized the massless expressions separately.

\section{Color graphs class by class}\label{app-three-classes}

\subsection{The nine three-gluon classes}
\label{w2-sec-classes}

For each of the nine classes, we derive the contribution to the square from its color factor. The numbered color identities throughout this appendix are those in Paper~II~\cite{SoftGluons:II}. For classes 8 and 9 we also carry out the sums fixed by the Kronecker deltas.

\vskip 5pt
With $\Lnote{n}$ and $\Rnote{n}$ as in \S\,\ref{sec-three}, the left-hand sides are
\begin{align}\label{w2-L}
\Lnote{\noteref{Czakon-id-1}{4.1}}(i,j,k)&=if^{abc}\big[\{\bT_i^a,\bT_j^b\},\bT_k^c\big]\,,
\nonumber\\
\Lnote{\noteref{Czakon-id-2}{4.2}}(i,j,k,l)&=\big\{\{\bT_i^a,\bT_j^b\},\{\bT_k^a,\bT_l^b\}\big\}+\big\{\{\bT_i^a,\bT_l^b\},\{\bT_k^a,\bT_j^b\}\big\}\,,
\nonumber\\
\Lnote{\noteref{eq-triple-ff-TTT}{4.6}}(i,k,l,m)&=f^{cde}f^{eab}\big\{\bT_m^b,\{\bT_i^c,\bT_k^d,\bT_l^a\}\big\}\,,
\nonumber\\
\Lnote{\noteref{eq-triple-fTT-fTT}{4.7}}(i,k,l,m)&=f^{cde}f^{eab}\big\{\{\bT_i^c,\bT_l^a\},\{\bT_m^b,\bT_k^d\}\big\}\,,
\nonumber\\
\Lnote{\noteref{eq-triple-fifth}{4.8}}(i,j,k,l,m)&=if^{abd}\big[\{\bT_i^a,\bT_j^b,\bT_k^c\},\{\bT_l^d,\bT_m^c\}\big]+(k\leftrightarrow m)\,,
\nonumber\\
\Lnote{\noteref{eq:triple-sixth-result}{4.10}}(i_1,j_1,i_2,j_2,i_3,j_3)&=\big\{\{\bT_{i_1}^{a_1},\bT_{i_2}^{a_2},\bT_{i_3}^{a_3}\},\{\bT_{j_1}^{a_1},\bT_{j_2}^{a_2},\bT_{j_3}^{a_3}\}\big\}
+(i_2\leftrightarrow j_2)+(i_3\leftrightarrow j_3)\,.
\end{align}
In the last line the exchanges act successively on the whole preceding expression (four terms). Terms with a single three-gluon block need the following structure-constant contractions, in which repeated soft color indices are summed. In the contraction with a single structure constant, $u$ is the gluon outside $\{r,s\}$ and $a_u$ remains free:
\begin{align}\label{w2-contractions}
&\varphi^e_{123}\varphi^{e'}_{123}=\varphi^e_{132}\varphi^{e'}_{132}=C_A^2\,\delta^{ee'}\,,
\qquad
\varphi^e_{123}\varphi^{e'}_{132}=\tfrac12\,C_A^2\,\delta^{ee'}\,,
\qquad
\varphi^e_{w}\,f^{a_ra_sy}=\beta_{w,rs}\,C_A\,f^{y\,a_u\,e}\,,
\nonumber\\*
&\beta_{123,12}=\beta_{132,13}=1\,,\qquad
\beta_{123,13}=\beta_{132,12}=\beta_{132,23}=\tfrac12\,,\qquad
\beta_{123,23}=-\tfrac12\,.
\end{align}
The equal-word contractions each require two applications of the bubble identity, equation~\noteeq{eq-f-contraction-2}{2.3} in~\cite{SoftGluons:II}. A single bubble gives $\beta=1$ when the two-gluon block consists of the first two letters of $w$. The other values of $\beta$ follow from a triangle contraction. For different words we contract a triangle followed by a bubble, using equations~\noteeq{eq-f-contraction-3}{2.4} and~\noteeq{eq-f-contraction-2}{2.3} in Paper~II. Equivalently, one can use~\noteeq{eq-triple-ff-ff}{4.4} and the Jacobi identity~\noteeq{eq-jacobi-id}{2.2} in Paper~II.

\vskip 5pt
{\bf Pairs, factors and closures.} For each class $n$ of table~\ref{w2-tab-networks}, the following table gives the number of ordered pairs of current terms ($36=6^2$ in all). It lists the factors $C_A$ of a bubble and $\tfrac{C_A}{2}$ of a triangle, \noteeq{eq-f-contraction-2}{2.3} and \noteeq{eq-f-contraction-3}{2.4} in~\cite{SoftGluons:II}, in the order of contraction before matching the residual graph. A dash means that the graph itself is the left-hand side of the cited identity. When the identity is stated for a closure (\S\,\ref{w1-sec-closure}), the last column lists the exchanges of parton labels in that identity. The word following each colon is the one carried by the exchanged charges in the displayed graph under the bijection used below.
\begin{center}
\begin{tabular}{crll}
\toprule
$n$ & ordered pairs & factors & closure: word\\
\midrule
1 & 2 & $C_A\times C_A$ & \\
2 & 4 & $C_A$ & \\
3 & 2 & $\tfrac{C_A}{2}\times C_A$ & \\
4 & 8 & $\tfrac{C_A}{2}$ & \\
5 & 4 & -- & \\
6 & 6 & -- & \\
7 & 3 & $C_A$ & $(j\,l)$: $1$\\
8 & 6 & -- & $(k\,m)$: $1$\\
9 & 1 & -- & $(i_2\,j_2)(i_3\,j_3)$: $2,\,3$\\
\midrule
total & 36 & & \\
\bottomrule
\end{tabular}
\end{center}
In class~7 exchanging the two charges carrying either shared adjoint index generates the same closure (see the discussion following~\noteeq{Czakon-id-2-bare}{4.3}). Here we exchange the singleton charges in all three diagonal pairs. For $1|23\times1|23$ this is equivalent to exchanging the chain charges of the common word $23$, the choice made for this pair in \S\,\ref{w2-sec-networks}.

\vskip 5pt
{\bf 1. $ff\bT\otimes ff\bT$, equal words.} With \eqref{w2-contractions},
\begin{align}\label{w2-C1}
\mathcal{C}_1\,=\;&-\!\!\sum_{w\in\{123,132\}}\sum_{i,k}\varphi^e_{w}\varphi^{e'}_{w}\,\bT_i^e\bT_k^{e'}\,\widehat\Gamma_i(w)\,\widehat\Gamma_k(w)
\nonumber\\*[0.2em]
&\,=\,-C_A^2\sum_{i,k}\bD_{ik}\,\big[\widehat\Gamma_i(123)\,\widehat\Gamma_k(123)+\widehat\Gamma_i(132)\,\widehat\Gamma_k(132)\big]\,.
\end{align}

{\bf 3. $ff\bT\otimes ff\bT$, different words.}
\begin{align}\label{w2-C3}
\mathcal{C}_3\,=\;&-\sum_{i,k}\Big[\varphi^e_{123}\varphi^{e'}_{132}\,\bT_i^e\bT_k^{e'}\,\widehat\Gamma_i(123)\,\widehat\Gamma_k(132)+(123\leftrightarrow132)\Big]
\nonumber\\*
=\;&-\tfrac12\,C_A^2\sum_{i,k}\bD_{ik}\,\big[\widehat\Gamma_i(123)\,\widehat\Gamma_k(132)+\widehat\Gamma_i(132)\,\widehat\Gamma_k(123)\big]\,.
\end{align}

{\bf 2 and 4. $ff\bT\otimes f\bT\bT$.} Pairing the single block $\bJ[w]$ with the two blocks in $\bJ[rs|u]$ and adding the Hermitian conjugate gives $i$ times a commutator. Applying \eqref{w2-contractions} yields the left-hand side of Czakon's first identity, \noteeq{Czakon-id-1}{4.1}, with the labels $(i,j,k)\to(j,k,i)$:
\begin{align}\label{w2-C24-pair}
-\big(\bJ[w]^\dagger\star\bJ[rs|u]+\bJ[rs|u]^\dagger\star\bJ[w]\big)
\,=\;&\frac{i}{2}\sum_{i,j,k}\varphi^e_{w}f^{a_ra_sy}\,\big[\bT_i^e,\{\bT_j^y,\bT_k^{a_u}\}\big]\;\widehat\Gamma_i(w)\,\widehat\Gamma_j(rs)\,\mathcal S_k(q_u)
\nonumber\\
=\;&-\frac{\beta_{w,rs}C_A}{2}\sum_{i,j,k}\Lnote{\noteref{Czakon-id-1}{4.1}}(j,k,i)\;\widehat\Gamma_i(w)\,\widehat\Gamma_j(rs)\,\mathcal S_k(q_u)
\nonumber\\
=\;&-\beta_{w,rs}\,C_A^2\sum_{i,j,k}\big(\delta_{ij}-\delta_{ik}\big)\bD_{jk}\;\widehat\Gamma_i(w)\,\widehat\Gamma_j(rs)\,\mathcal S_k(q_u)\,.
\end{align}
We count each pair together with its Hermitian conjugate. The two pairs with $\beta=1$ form class 2, and the four with $\beta=\pm\frac12$ form class 4:
\begin{align}\label{w2-C24}
\mathcal{C}_2\,=\;&-C_A^2\sum_{i,j,k}\big(\delta_{ij}-\delta_{ik}\big)\bD_{jk}\,\big[\widehat\Gamma_i(123)\,\widehat\Gamma_j(12)\,\mathcal S_k(q_3)+\widehat\Gamma_i(132)\,\widehat\Gamma_j(13)\,\mathcal S_k(q_2)\big]\,,
\nonumber\\
\mathcal{C}_4\,=\;&-\tfrac12\,C_A^2\sum_{i,j,k}\big(\delta_{ij}-\delta_{ik}\big)\bD_{jk}\,\big[\widehat\Gamma_i(123)\,\widehat\Gamma_j(13)\,\mathcal S_k(q_2)-\widehat\Gamma_i(123)\,\widehat\Gamma_j(23)\,\mathcal S_k(q_1)
\nonumber\\&\hspace{12.5em}
+\widehat\Gamma_i(132)\,\widehat\Gamma_j(12)\,\mathcal S_k(q_3)+\widehat\Gamma_i(132)\,\widehat\Gamma_j(23)\,\mathcal S_k(q_1)\big]\,.
\end{align}
The difference $\delta_{ij}-\delta_{ik}$ puts the three-gluon chain coefficient on one or the other line of the dipole: in $\mathcal{C}_2$, for instance, the first term is $-C_A^2\sum_{j,k}\bD_{jk}\,[\widehat\Gamma_j(123)-\widehat\Gamma_k(123)]\,\widehat\Gamma_j(12)\,\mathcal S_k(q_3)$.

\vskip 5pt
{\bf 5. $ff\bT\otimes\bT\bT\bT$.} The pairs $(\bJ[w],\bJ[1|2|3])$ and $(\bJ[1|2|3],\bJ[w])$ give the outer anticommutator of \noteeq{eq-triple-ff-TTT}{4.6} directly, with the three charges of $\bJ[1|2|3]$ ordered according to the letters of $w$. No closure is needed:
\begin{align}\label{w2-C5}
\mathcal{C}_5\,=\;&\frac16\sum_{i,k,l,m}\Big[\Lnote{\noteref{eq-triple-ff-TTT}{4.6}}(i,k,l,m)\,\widehat\Gamma_m(123)+\Lnote{\noteref{eq-triple-ff-TTT}{4.6}}(i,l,k,m)\,\widehat\Gamma_m(132)\Big]\,\mathcal S_i(q_1)\,\mathcal S_k(q_2)\,\mathcal S_l(q_3)
\nonumber\\
=\;&\sum_{i,k,l,m}\Big\{\Big[\bQ_{iklm}+\tfrac14C_A^2\big(\delta_{il}+\delta_{kl}\big)\big(\delta_{im}-\delta_{km}\big)\bD_{ik}\Big]\widehat\Gamma_m(123)
\nonumber\\&\qquad\quad
+\Big[\bQ_{ilkm}+\tfrac14C_A^2\big(\delta_{ik}+\delta_{kl}\big)\big(\delta_{im}-\delta_{lm}\big)\bD_{il}\Big]\widehat\Gamma_m(132)\Big\}\,\mathcal S_i(q_1)\,\mathcal S_k(q_2)\,\mathcal S_l(q_3)\,.
\end{align}
Here $\Lnote{\noteref{eq-triple-ff-TTT}{4.6}}(i,k,l,m)$ denotes $\varphi^e_{123}\{\bT_m^e,\allowbreak\{\bT_i^{a_1},\bT_k^{a_2},\bT_l^{a_3}\}\}$. Interchanging $k$ and $l$ in $\Lnote{\noteref{eq-triple-ff-TTT}{4.6}}(i,k,l,m)$ replaces $\varphi^e_{123}$ by $\varphi^e_{132}$ after relabeling the summed soft colors.

\vskip 5pt
{\bf 6. $f\bT\bT\otimes f\bT\bT$, different partitions.} Two different two-gluon blocks share one gluon $r$. Write them as $\{r,s\}$ and $\{r,u\}$, with the words $rs$ and $ru$ (reversing $rs$ changes the sign of both the color chain and $\widehat\Gamma_i(rs)$, leaving $\bK(rs)$ unchanged by~\eqref{w1-gamma-rel}). The three unordered pairs are $(r,s,u)=(1,2,3)$, $(2,3,1)$ and $(3,1,2)$, and each gives the outer anticommutator of \noteeq{eq-triple-fTT-fTT}{4.7}:
\begin{align}\label{w2-C6}
\mathcal{C}_6\,=\;&-\frac14\sum_{(r,s,u)}\sum_{i,k,l,m}f^{a_ra_sx}f^{a_ra_uy}\,\big\{\{\bT_i^x,\bT_l^{a_u}\},\{\bT_k^y,\bT_m^{a_s}\}\big\}\;\widehat\Gamma_i(rs)\,\mathcal S_l(q_u)\;\widehat\Gamma_k(ru)\,\mathcal S_m(q_s)
\nonumber\\
=\;&\frac14\sum_{(r,s,u)}\sum_{i,k,l,m}\Lnote{\noteref{eq-triple-fTT-fTT}{4.7}}(i,m,l,k)\;\widehat\Gamma_i(rs)\,\mathcal S_l(q_u)\;\widehat\Gamma_k(ru)\,\mathcal S_m(q_s)
\nonumber\\
=\;&\sum_{(r,s,u)}\sum_{i,k,l,m}\Big\{\bQ_{imlk}+\tfrac14C_A^2\Big[\big(\delta_{il}\delta_{ik}+\delta_{lm}\delta_{km}-\delta_{il}\delta_{km}\big)\bD_{im}
\nonumber\\&\hspace{9em}
+\delta_{im}\big(\delta_{ik}-2\delta_{kl}\big)\bD_{il}+\delta_{im}\delta_{il}\bD_{ik}\Big]\Big\}\;\widehat\Gamma_i(rs)\,\mathcal S_l(q_u)\;\widehat\Gamma_k(ru)\,\mathcal S_m(q_s)\,.
\end{align}

{\bf 7. $f\bT\bT\otimes f\bT\bT$, same partition.} The two structure constants of a diagonal pair form a bubble, \noteeq{eq-f-contraction-2}{2.3} in~\cite{SoftGluons:II}. The remaining pairing $\{\bT_i^x,\bT_l^{a_u}\}\{\bT_k^x,\bT_m^{a_u}\}$ is an ordered product. Its outer anticommutator is the bare pairing \noteeq{Czakon-id-2-bare}{4.3} with the labels $(i,j,k,l)\to(i,l,k,m)$, and \noteeq{Czakon-id-2}{4.2} is the closure of that bare pairing under the exchange $j\leftrightarrow l$ of the identity, here $l\leftrightarrow m$. The monomial $[\widehat\Gamma_i(rs)\,\widehat\Gamma_k(rs)]\,s_{lm}(u)$ is symmetric under $(i,l)\leftrightarrow(k,m)$, so we may replace the ordered product by half the outer anticommutator. It is also symmetric under $l\leftrightarrow m$, since $l$ and $m$ both carry the word $u$. The bare pairing may therefore be replaced by half its closure:
\begin{align}\label{w2-C7}
\mathcal{C}_7\,=\;&-\frac{C_A}{4}\sum_{(rs|u)}\sum_{i,k,l,m}\{\bT_i^x,\bT_l^{a_u}\}\{\bT_k^x,\bT_m^{a_u}\}\;\widehat\Gamma_i(rs)\,\mathcal S_l(q_u)\;\widehat\Gamma_k(rs)\,\mathcal S_m(q_u)
\nonumber\\
=\;&-\frac{C_A}{16}\sum_{(rs|u)}\sum_{i,k,l,m}\Lnote{\noteref{Czakon-id-2}{4.2}}(i,l,k,m)\;\widehat\Gamma_i(rs)\,\mathcal S_l(q_u)\;\widehat\Gamma_k(rs)\,\mathcal S_m(q_u)
\nonumber\\
=\;&-\frac{C_A}{16}\sum_{(rs|u)}\sum_{i,k,l,m}\Big\{8\{\bD_{ik},\bD_{lm}\}+2C_A\Big[3\delta_{im}\delta_{kl}\bD_{il}+3\delta_{il}\delta_{km}\bD_{ik}-2\delta_{il}\delta_{kl}\bD_{im}-2\delta_{il}\delta_{lm}\bD_{ik}
\nonumber\\&\hspace{12em}
-2\big(\delta_{ik}\delta_{km}+\delta_{kl}\delta_{km}\big)\bD_{il}\Big]\Big\}\;\widehat\Gamma_i(rs)\,\mathcal S_l(q_u)\;\widehat\Gamma_k(rs)\,\mathcal S_m(q_u)\,.
\end{align}

{\bf 8. $f\bT\bT\otimes\bT\bT\bT$.} The Hermitian combination of $(\bJ[rs|u],\bJ[1|2|3])$ is $i$ times a commutator: the bare left-hand side of \noteeq{eq-triple-fifth}{4.8}, with $a\to a_r$, $b\to a_s$, $c\to a_u$ on the lines $i$, $j$ and $k$ of $\bJ[1|2|3]$, $d$ on the line $l$ of the two-gluon block and $c$ on the line $m$ of its single gluon. The charges on $k$ and $m$ both carry the word $u$, and the monomial
\begin{align}\label{w2-M8}
M_8\,=\,s_{km}(u)\,\langle \mathcal S_i(q_r)\,\mathcal S_j(q_s)|\widehat\Gamma_l(rs)\rangle\,=\,\widehat\Gamma_l(rs)\,\mathcal S_m(q_u)\;\mathcal S_i(q_r)\,\mathcal S_j(q_s)\,\mathcal S_k(q_u)
\end{align}
is symmetric under $k\leftrightarrow m$, the exchange generating the closure in \noteeq{eq-triple-fifth}{4.8}:
\begin{align}\label{w2-C8}
\mathcal{C}_8\,=\;&-\frac1{12}\sum_{(rs|u)}\sum_{i,j,k,l,m}if^{a_ra_sd}\big[\{\bT_i^{a_r},\bT_j^{a_s},\bT_k^{a_u}\},\{\bT_l^d,\bT_m^{a_u}\}\big]\;M_8
\nonumber\\*
=\;&-\frac1{24}\sum_{(rs|u)}\sum_{i,j,k,l,m}\Lnote{\noteref{eq-triple-fifth}{4.8}}(i,j,k,l,m)\;M_8
\,=\,-\frac1{24}\sum_{(rs|u)}\sum_{i,j,k,l,m}\Rnote{\noteref{eq-triple-fifth}{4.8}}(i,j,k,l,m)\;M_8\,.
\end{align}
The right-hand side of \noteeq{eq-triple-fifth}{4.8} has three parts: $12C_A(\delta_{il}-\delta_{jl})\{\bD_{ij},\bD_{km}\}$, six quadrupoles and a $C_A^2$ dipole, all multiplied by Kronecker deltas. The first part is displayed in \eqref{w2-DD-classes}. For the other two, the symmetry $k\leftrightarrow m$ of $M_8$ groups the six quadrupole terms into three pairs and equates the two dipole terms with $\delta_{ik}\delta_{jm}$ and $\delta_{im}\delta_{jk}$, so that
\begin{align}\label{w2-C8-deltas}
\mathcal{C}_8\big|_{\bQ,\,C_A^2\bD}\,=\;&-\frac12\sum_{(rs|u)}\sum_{i,j,k,l,m}\Big[\delta_{im}\bQ_{jlmk}+\delta_{jk}\bQ_{likm}+\delta_{lm}\bQ_{ijkm}\Big]\,M_8
\nonumber\\
&-\frac{C_A^2}{16}\sum_{(rs|u)}\sum_{i,j,k,l,m}\Big[14\big(\delta_{il}-\delta_{jl}\big)\delta_{ik}\delta_{jm}-6\big(\delta_{il}\delta_{ik}\delta_{im}-\delta_{jl}\delta_{jk}\delta_{jm}\big)
\nonumber\\&\hspace{12em}
+4\big(\delta_{jl}\delta_{ik}\delta_{im}-\delta_{il}\delta_{jk}\delta_{jm}\big)\Big]\bD_{ij}\,M_8\,.
\end{align}
Applying the deltas and relabeling the summed indices to write the operators as $\bQ_{iklm}$ and $\bD_{ik}$ gives
\begin{align}\label{w2-C8-end}
\mathcal{C}_8\big|_{\bQ,\,C_A^2\bD}\,=\;&-\frac12\sum_{(rs|u)}\sum_{i,k,l,m}\bQ_{iklm}\Big[\widehat\Gamma_i(rs)\big(\mathcal S_k(q_r)\,\mathcal S_l(q_s)-\mathcal S_k(q_s)\,\mathcal S_l(q_r)\big)\,s_{lm}(u)
\nonumber\\&\hspace{11em}
+\mathcal S_i(q_r)\,\mathcal S_k(q_s)\,\mathcal S_l(q_u)\,\widehat\Gamma_m(rs)\,\mathcal S_m(q_u)\Big]
\nonumber\\
&-\frac{C_A^2}{8}\sum_{(rs|u)}\sum_{i,k}\bD_{ik}\,\mathcal S_i(q_r)\,\mathcal S_k(q_s)\,\Big\{7\big[\widehat\Gamma_i(rs)-\widehat\Gamma_k(rs)\big]\,s_{ik}(u)
\nonumber\\&\hspace{11em}
-3\big[\widehat\Gamma_i(rs)\,s_{ii}(u)-\widehat\Gamma_k(rs)\,s_{kk}(u)\big]
\nonumber\\&\hspace{11em}
+2\big[\widehat\Gamma_k(rs)\,s_{ii}(u)-\widehat\Gamma_i(rs)\,s_{kk}(u)\big]\Big\}\,.
\end{align}
In the first term, the index of gluon $r$ in $\widehat\Gamma_i(rs)$ is contracted with $\mathcal S_k(q_r)$ or $\mathcal S_l(q_r)$. Each gluon label occurs twice. The three quadrupole terms in the first two lines of \eqref{w2-C8-end} come in order from $\delta_{jk}\bQ_{likm}$, from $\delta_{im}\bQ_{jlmk}$ (after the renaming $i\leftrightarrow k$ and $\bQ_{kilm}=-\bQ_{iklm}$) and from $\delta_{lm}\bQ_{ijkm}$. Summing over the three partitions gives $9$ quadrupole and $18$ dipole terms, as in table~\ref{w2-tab-networks}. Under $r\leftrightarrow s$ the sign of $\widehat\Gamma_x(rs)$ reverses. In the first quadrupole term the bracket of eikonal vectors also changes sign. In the second one we exchange $i,k$ and use $\bQ_{kilm}=-\bQ_{iklm}$. In the dipole part the same exchange reverses the signs of the three differences and preserves $\bD_{ik}$. Thus the summed expression is symmetric in $r,s$, and we can replace the three partitions by half the sum over all six permutations,
\begin{align}\label{w2-C8-orbit}
\mathcal{C}_8\big|_{\bQ,\,C_A^2\bD}\,=\;&\sum_{i,k,l,m}\bQ_{iklm}\sum_{\sigma\in\mathfrak S_3}\sigma\Big[-\tfrac12\,\widehat\Gamma_i(12)\,\mathcal S_k(q_1)\,\mathcal S_l(q_2)\,s_{lm}(3)\nonumber\\&\hspace{9.6em}-\tfrac14\,\mathcal S_i(q_1)\,\mathcal S_k(q_2)\,\mathcal S_l(q_3)\,\widehat\Gamma_m(12)\,\mathcal S_m(q_3)\Big]
\nonumber\\
&+C_A^2\sum_{i,k}\bD_{ik}\sum_{\sigma\in\mathfrak S_3}\sigma\Big[\widehat\Gamma_i(12)\,\mathcal S_i(q_1)\,\mathcal S_k(q_2)\,\Big(\tfrac38\,s_{ii}(3)-\tfrac78\,s_{ik}(3)+\tfrac14\,s_{kk}(3)\Big)\Big]\,.
\end{align}

{\bf 9. $\bT\bT\bT\otimes\bT\bT\bT$.} The monomial $M_9=\prod_{r=1}^3s_{i_rj_r}(r)$ is symmetric under the exchange of the two sides and under $i_2\leftrightarrow j_2$ and $i_3\leftrightarrow j_3$, the exchanges generating the closure in \noteeq{eq:triple-sixth-result}{4.10}. The factor $\tfrac1{36}$ comes from the two symmetrizations, $\tfrac12$ from the side exchange and $\tfrac14$ from the two endpoint exchanges.
\begin{align}\label{w2-C9}
\mathcal{C}_9\,=\;&-\frac1{36}\sum_{i_1\ldots j_3}\big\{\bT_{i_1}^{a_1},\bT_{i_2}^{a_2},\bT_{i_3}^{a_3}\big\}\big\{\bT_{j_1}^{a_1},\bT_{j_2}^{a_2},\bT_{j_3}^{a_3}\big\}\,M_9
\nonumber\\*
=\;&-\frac1{288}\sum_{i_1\ldots j_3}\Lnote{\noteref{eq:triple-sixth-result}{4.10}}(i_1,j_1,i_2,j_2,i_3,j_3)\,M_9
\,=\,-\frac1{288}\sum_{i_1\ldots j_3}\Rnote{\noteref{eq:triple-sixth-result}{4.10}}(i_1,j_1,i_2,j_2,i_3,j_3)\,M_9\,.
\end{align}
The right-hand side of \noteeq{eq:triple-sixth-result}{4.10} is $48\{\bD_{i_1j_1},\bD_{i_2j_2},\bD_{i_3j_3}\}$ plus half the sum over $24$ relabelings of seven terms containing Kronecker deltas. These combine the $3!$ permutations of the three pairs $(i_r,j_r)$ with endpoint exchanges in either zero or two pairs. $M_9$ is symmetric under every endpoint exchange, and a permutation of the pairs amounts, after renaming the summed labels, to a relabeling of the gluons. The $24$ relabelings therefore give $4\sum_{\sigma\in\mathfrak S_3}\sigma[\,\cdot\,]$, and the prefactor becomes $-\frac1{288}\cdot\frac12\cdot4=-\frac1{144}$. The $\{\bD,\bD,\bD\}$ and $C_A\{\bD,\bD\}$ terms are displayed in \eqref{w2-DDD} and \eqref{w2-DD-classes}. The quadrupole and the $C_A^2$ dipoles are
\begin{align}\label{w2-C9-deltas}
\mathcal{C}_9\big|_{\bQ,\,C_A^2\bD}\,=\;&-\frac1{144}\sum_{i_1\ldots j_3}\sum_{\sigma\in\mathfrak S_3}\sigma\Big[\Big(42\,\delta_{i_1i_2}\delta_{j_1i_3}\bQ_{j_3j_1j_2i_1}
\nonumber\\&\hspace{3em}
+C_A^2\,\delta_{j_1j_2}\delta_{j_1j_3}\big(24\,\delta_{j_1i_2}\delta_{j_1i_3}-60\,\delta_{i_1i_2}\delta_{j_1i_3}+31\,\delta_{i_1i_2}\delta_{i_1i_3}\big)\bD_{i_1j_1}
\nonumber\\&\hspace{3em}
+9\,C_A^2\,\delta_{i_1j_1}\delta_{i_1i_3}\delta_{i_2j_2}\delta_{i_2j_3}\bD_{i_1i_2}\Big)\,M_9\Big]\,,
\end{align}
where $\sigma$ acts on the gluon labels of $M_9$. We apply the deltas and write the quadrupole as $\bQ_{iklm}$ using its symmetries \noteeq{eq-quadrupole-symmetries}{2.12} in~\cite{SoftGluons:II} and a relabeling of the gluons. This gives
\begin{align}\label{w2-C9-end}
\mathcal{C}_9\big|_{\bQ,\,C_A^2\bD}\,=\;&-\frac7{24}\sum_{i,k,l,m}\bQ_{iklm}\sum_{\sigma\in\mathfrak S_3}\sigma\big[s_{ik}(1)\,s_{il}(2)\,s_{lm}(3)\big]
\nonumber\\
&-C_A^2\sum_{i,k}\bD_{ik}\sum_{\sigma\in\mathfrak S_3}\sigma\Big[\tfrac16\,s_{ik}(1)\,s_{kk}(2)\,s_{kk}(3)
\nonumber\\&\hspace{7em}
-\tfrac5{12}\,s_{ik}(1)\,s_{ik}(2)\,s_{kk}(3)
\nonumber\\&\hspace{7em}
+\tfrac{31}{144}\,s_{ik}(1)\,s_{ik}(2)\,s_{ik}(3)
\nonumber\\&\hspace{7em}
+\tfrac1{16}\,s_{ii}(1)\,s_{kk}(2)\,s_{ik}(3)\Big]\,.
\end{align}
After expanding the permutations and combining identical terms, we obtain $3$ quadrupole and $10$ dipole terms (table~\ref{w2-tab-networks}). The term with coefficient $\tfrac{31}{144}$ inside the dipole bracket is invariant under every permutation. Each of the other four sums contains three distinct terms.

\vskip 5pt
No operator with an odd number of charges survives in any class: the right-hand sides of \noteeq{Czakon-id-1}{4.1}, \noteeq{Czakon-id-2}{4.2} and \noteeq{eq-triple-ff-TTT}{4.6}--\noteeq{eq:triple-sixth-result}{4.10} contain none, in accordance with the even-charge rule of \S\,\ref{C2-sec-master} (see \S\,\ref{w1-sec-assembly}).

\subsection{A four-gluon color graph with tripole pairs}
\label{app-tripole-graph}

Equation~\noteeq{B1-six-charge-pairing}{1.1} in~\cite{SoftGluons:II} gives the six-charge color factor of the graph $1|2|34\times12|3|4$. The six ordered pairs in this class correspond to three unordered pairs $\{34|1|2,\,12|3|4\}$, $\{24|1|3,\,13|2|4\}$ and $\{23|1|4,\,14|2|3\}$, one for each split of the four gluons into two pairs. We consider the first. With $\Lnote{n}$ as in \S\,\ref{sec-three}, the left-hand side of \noteeq{eq-quartic-f3-f3-disconnected}{4.34} is
\begin{align}\label{w3-L63}
\Lnote{\noteref{eq-quartic-f3-f3-disconnected}{4.34}}(i_1,i_2,i_3,j_1,j_2,j_3)\,=\,f^{cdc_1}f^{abc_2}\,\Big\{\big\{\bT_{i_1}^a,\bT_{i_2}^b,\bT_{i_3}^{c_1}\big\},\big\{\bT_{j_1}^{c_2},\bT_{j_2}^c,\bT_{j_3}^d\big\}\Big\}\,.
\end{align}
Each side has three blocks and one structure constant. The two orderings therefore combine into an anticommutator with sign $(-1)^4=+1$ by~\eqref{w1-hermitian}. By~\eqref{w1-J4}, $\bJ[34|1|2]$ carries the chain $f^{a_3a_4e}$ ending on the charge $\bT_i^e$ on the same line as $\widehat\Gamma_i(34)$ and the single charges $\bT_k^{a_1}$, $\bT_l^{a_2}$. The term $\bJ[12|3|4]$ carries the chain $f^{a_1a_2e'}$ ending on $\bT_{i'}^{e'}$ and the single charges $\bT_{k'}^{a_3}$, $\bT_{l'}^{a_4}$. The two structure constants share no index, so the color factor of the pair is the left-hand side~\eqref{w3-L63}:
\begin{align}\label{w3-example-pair}
&\bJ[34|1|2]^\dagger\star\bJ[12|3|4]+\bJ[12|3|4]^\dagger\star\bJ[34|1|2]
\nonumber\\*
&\quad=\,\frac{1}{36}\sum_{i,k,l,i',k',l'}\Lnote{\noteref{eq-quartic-f3-f3-disconnected}{4.34}}(k,l,i,i',k',l')\;
\widehat\Gamma_i(34)\,\mathcal{S}_k(q_1)\,\mathcal{S}_l(q_2)\;\;\widehat\Gamma_{i'}(12)\,\mathcal{S}_{k'}(q_3)\,\mathcal{S}_{l'}(q_4)\,,
\end{align}
where the factor $\tfrac1{36}=\tfrac1{3!\,3!}$ converts the normalized symmetrizations of the current into the unnormalized braces defined in~\cite{SoftGluons:II}. The color graph has no bubble and no triangle, and \noteeq{eq-quartic-f3-f3-disconnected}{4.34} is stated for the bare pairing, so no closure is needed.

The right-hand side of \noteeq{eq-quartic-f3-f3-disconnected}{4.34} is
\begin{align}\label{w3-example-63}
\Lnote{\noteref{eq-quartic-f3-f3-disconnected}{4.34}}(k,l,i,i',k',l')\,=\,36\,\big\{\bF_{kli'},\bF_{ik'l'}\big\}\;+\;\big(\text{terms at coincident labels}\big)\,,
\end{align}
with the tripole $\bF_{ikl}$ of \S\,\ref{C2-sec-master} (in the labels of~\eqref{w3-L63} this term is $36\{\bF_{i_1i_2j_1},\bF_{i_3j_2j_3}\}$). Here $\bF_{kli'}$ contracts the structure constant $f^{a_1a_2e'}$ of the second term with the three charges carrying its indices on the lines of $\mathcal{S}_k(q_1)$, $\mathcal{S}_l(q_2)$ and $\widehat\Gamma_{i'}(12)$. The tripole $\bF_{ik'l'}$ is formed analogously from $f^{a_3a_4e}$. The coincidence terms are the $\bT^4$ layer ($40$ supports in seven orbits) and the $\bT^2$ layer (eight supports in two orbits) of tables~\noteref{tab-quartic-f3f3disc-r4}{22} and~\noteref{tab-quartic-f3f3disc-r2}{23} in~\cite{SoftGluons:II}, reduced there to $\widehat{d}_A^{\,abcd}\{\bT^a,\bT^b,\bT^c,\bT^d\}$, $\bQ$, $\{\bD,\bD\}$ and $\bD$. They give the other operators of the class $1|2|34\times12|3|4$: the dipole and dipole-pair coefficients with parts proportional to $1/(N_A+2)$ and the $\widehat{d}_A$ terms with rational coefficients. The monomial in~\eqref{w3-example-pair} splits into the contraction of the gluons $1,2$ and that of the gluons $3,4$. Writing $\vartheta_{xyz}(rs)\equiv\mathcal{S}_x(q_r)\,\mathcal{S}_y(q_s)\,\widehat\Gamma_z(rs)$ for the full contraction of the three chain coefficients of the gluons $r,s$, we obtain the tripole part of the pair
\begin{align}\label{w3-example-tripole}
\sum_{i,k,l,i',k',l'}\big\{\bF_{kli'},\bF_{ik'l'}\big\}\;\vartheta_{kli'}(12)\;\vartheta_{k'l'i}(34)\,,
\end{align}
where each factor $\vartheta$ carries the lines of one tripole.

To see the cancellation of~\eqref{w3-example-tripole}, consider the same gluon pairing in the class $12|34\times1|2|3|4$. For the pair $\{12|34,\,1|2|3|4\}$, with two and four blocks,~\eqref{w1-hermitian} gives the sign $(-1)^{4+(2-4)/2}=-1$, and the pair is $-\tfrac1{2!\,4!}=-\tfrac1{48}$ times $\Lnote{\noteref{eq-quartic-ff-T4-split}{4.24}}(x,y,z_2,z_3,z_4,z_1)$ summed against the monomial $\vartheta_{z_1z_2x}(12)\,\vartheta_{z_3z_4y}(34)$. Here $\Lnote{\noteref{eq-quartic-ff-T4-split}{4.24}}(i_1,i_2,j_1,j_2,j_3,j_4)=f^{abc_1}f^{cdc_2}\{\{\bT_{i_1}^{c_1},\bT_{i_2}^{c_2}\},\allowbreak\{\bT_{j_1}^b,\bT_{j_2}^c,\bT_{j_3}^d,\bT_{j_4}^a\}\}$ is the left-hand side of equation~\noteeq{eq-quartic-ff-T4-split}{4.24}. The labels $x,y$ denote the lines of $\widehat\Gamma_x(12),\widehat\Gamma_y(34)$ and $z_1,\ldots,z_4$ label the lines of $\mathcal{S}_{z_1}(q_1),\ldots,\mathcal{S}_{z_4}(q_4)$.

The six-charge term in \noteeq{eq-quartic-ff-T4-split}{4.24}, $-48\{\bF_{i_1j_1j_4},\bF_{i_2j_2j_3}\}$, gives $+\{\bF_{xz_2z_1},\bF_{yz_3z_4}\}=-\{\bF_{z_1z_2x},\bF_{yz_3z_4}\}$. Under the relabeling $(z_1,z_2,x,z_3,z_4,y)\to(k,l,i',k',l',i)$ of the summed lines, the tripole part of this pair becomes the negative of~\eqref{w3-example-tripole}. The chain coefficient $\widehat\Gamma_x(12)$ now stands on the first side of the square and $\mathcal{S}_{z_1}(q_1)\,\mathcal{S}_{z_2}(q_2)$ stands on the second. The assignments are reversed in~\eqref{w3-example-pair}. This exchange preserves the full Lorentz contraction. The two terms therefore multiply the same monomial with opposite coefficients and cancel for each of the three splits.

\section{Dictionary to earlier formulas}
\label{app-cct}

\subsection{Conventions}
\label{w2-app-conventions}

We give the conversion between our conventions and those of Catani, Colferai and Torrini (CCT)~\cite{Catani:2019nqv}. Unless otherwise indicated, external equation numbers in this appendix refer to that paper. Both conventions use the same color charges. In CCT equation~(2.2) the generators are $(T^a)_{bc}=if^{bac}=-if^{abc}$ for a gluon, $t^a$ for a quark and $-t^{a\,T}$ for an antiquark. The tensor $f^{ab,cd}=f^{abs}f^{scd}$ in equation~(3.5) is our real chain $\varphi^d_{abc}$. CCT denote the dimension by $d=4-2\epsilon$, corresponding to our $D$, and $=_{\rm cs}$ in equation~(2.4) denotes equality on color singlets.

In equations~(5.7), (5.20) and appendix~C, $\mathrm{perms}\{1,2,3\}$ sums the six permutations of the soft gluons with no factor $1/3!$. Each permutation acts simultaneously on momenta, Lorentz indices and colors. Similarly, $\mathrm{perms}\{A,B,C\}$ in equation~(6.14) sums the six permutations of the hard partons. The exchange $(1\leftrightarrow2)$ in equations~(2.13) and~(3.7) interchanges momenta and Lorentz indices. Products in their equation~(3.11) contract Lorentz indices with matching soft labels, as in~\eqref{w1-monomial}.

\vskip 5pt
{\bf Color operators and signs.} CCT's quadrupole, \ccteq{Qbase}{5.3}, is~\eqref{w1-Qnote} with the same index string, since for any four hard labels $i_1i_2i_3i_4$ both are $\tfrac12 f^{abe}f^{ecd}\big(\bT_{i_3}^a\{\bT_{i_1}^c,\bT_{i_2}^d\}\bT_{i_4}^b+{\rm h.c.}\big)$. The irreducible quadrupole (B.5) is the same operator by (5.16). In sums over the four labels, CCT write $\bQ_{imkl}$ where we write $\bQ_{iklm}$. They write every dipole part with a minus sign, $-C_A^{m-1}\sum_{i,k}\bT_i\cdot\bT_k\,\mathcal{S}^{\rm CCT}_{ik}$ for $m=1,2,3$ gluons, with their dipole function $\mathcal{S}^{\rm CCT}_{ik}$ of the $m$ soft momenta, \ccteq{J1sq}{4.7}, \ccteq{corr2}{4.10} and \ccteq{3cordip}{5.5}. Our dipole coefficients for $m=2,3$ carry the opposite overall sign. The comparison holds after summing against the dipoles, on color singlets for $\bW_2$ and on the full color space for $\bW_3$ (\S\S\,\ref{sec-W12} and~\ref{sec-W3}).

\subsection{Kinematic functions and the dictionary}
\label{w2-app-kernels}

In equation~(3.1) CCT write the three-gluon current as
\begin{align}\label{w2-app-J123}
\bJ^{a_1a_2a_3}(q_1,q_2,q_3)\,=\;&\big(\bJ^{a_1}(q_1)\,\bJ^{a_2}(q_2)\,\bJ^{a_3}(q_3)\big)_{\rm sym}
\nonumber\\*
&+\Big[\big(\bJ^{a_1}(q_1)\,\Gamma^{(2)a_2a_3}(q_2,q_3)\big)_{\rm sym}+(1\!\leftrightarrow\!2)+(1\!\leftrightarrow\!3)\Big]
+\Gamma^{(3)a_1a_2a_3}(q_1,q_2,q_3)\,,
\end{align}
with $\Gamma^{(2)a_1a_2}(q_1,q_2)=if^{a_1a_2b}\sum_i\bT_i^b\,\gamma_i(q_1,q_2)$ from equation~(2.12) and the three-gluon term from equation~(3.4),
\begin{align}\label{w2-app-G3}
\Gamma^{(3)a_1a_2a_3}\,=\,\sum_i\bT_i^b\,f^{a_1a_2,a_3b}\,\gamma_i(q_1,q_2;q_3)+(3\leftrightarrow1)+(3\leftrightarrow2)\,,
\end{align}
where $\gamma_i(q_1,q_2;q_3)$ in equation~(3.7) is antisymmetric under $(q_1,\mu_1)\leftrightarrow(q_2,\mu_2)$. Equation~\eqref{w2-app-J123} takes the partition form~\eqref{w2-J3-partitions} with $\bK(r)=\bJ(q_r)$, $\bK(rs)=\Gamma^{(2)}(q_r,q_s)$ and $\bK(123)=\Gamma^{(3)}$. CCT use $\Gamma^{(2)}$ and $\Gamma^{(3)}$ for color operators and $\gamma_i(q_1,q_2)$ and $\gamma_i(q_1,q_2;q_3)$ for their kinematic functions. In our notation $\Gamma_i(w)$ and $\widehat\Gamma_i(w)$ are open chain coefficients and $\gamma_i(w;e)$ is a contracted coefficient. For two gluons the correspondence is
\begin{align}\label{w2-app-dict2}
\widehat\Gamma_i(rs)\,=\,\gamma^{\rm CCT}_i(q_r,q_s)\qquad(r<s)\,.
\end{align}
For the three-gluon term, we write $G^{\rm CCT}_i(rs|u)=\gamma_i(q_r,q_s;q_u)$ (\S\,\ref{w2-sec-cct}). The kernel $\bK(123)$ in~\eqref{w2-K} carries the real chains $\varphi^b_{123}=f^{a_1a_2e}f^{ea_3b}$ and $\varphi^b_{132}=f^{a_1a_3e}f^{ea_2b}$ of our two fixed-first words, which are CCT's $f^{a_1a_2,a_3b}$ and $f^{a_1a_3,a_2b}$. The Jacobi identity $f^{a_3a_2,a_1b}=f^{a_1a_2,a_3b}-f^{a_1a_3,a_2b}$ reduces the three terms in~\eqref{w2-app-G3} to this basis, as discussed below equation~(3.6).
\begin{align}
\Gamma^{(3)a_1a_2a_3}\,=\;&\sum_i\bT_i^b\Big[\varphi^b_{123}\big(G^{\rm CCT}_i(12|3)+G^{\rm CCT}_i(32|1)\big)
\nonumber\\*
&\qquad\quad+\varphi^b_{132}\big(G^{\rm CCT}_i(13|2)-G^{\rm CCT}_i(32|1)\big)\Big]\,.
\nonumber
\end{align}
Comparing the coefficients of the two chains and using the antisymmetry of $G^{\rm CCT}_i$ in its first two gluons, we obtain
\begin{align}\label{w2-app-dict3}
\widehat\Gamma_i(rsu)\,=\;&-G^{\rm CCT}_i(rs|u)-G^{\rm CCT}_i(us|r)\,,
\nonumber\\*
\text{e.g.}\quad
\widehat\Gamma_i(123)\,=\;&-G^{\rm CCT}_i(12|3)-G^{\rm CCT}_i(32|1)\,,\quad
\widehat\Gamma_i(132)\,=\,-G^{\rm CCT}_i(13|2)+G^{\rm CCT}_i(32|1)\,.
\end{align}
The combination $G^{\rm CCT}_i(12|3)+G^{\rm CCT}_i(32|1)$ appears in the color-ordered soft factor in CCT equation~(3.10). CCT's three-gluon function contains a part totally antisymmetric in the three gluons, \paperIeq{CCT-delta}{5.13} in~\cite{SoftGluons:I}, which drops out of the current by the Jacobi identity. Consequently~\eqref{w2-app-dict3} does not determine $G^{\rm CCT}_i$ uniquely. In particular, $G^{\rm CCT}_i(12|3)$ cannot in general be identified with either sign of $\widehat\Gamma_i(123)$.

\subsection[Corrections to the CCT formulas]{Corrections to the CCT formulas}
\label{w2-app-misprints}

Two signs in CCT appendix~B and an index in their equation~(3.13) require correction. None of these corrections affects the comparisons above.

\vskip 5pt
{\bf Equation (B.10).} CCT give the relation
\begin{align}
Q^{(U)}_{klmi}\,=\,-\,Q^{(S)}_{klmi}+\tfrac12\,C_A^2\,\delta_{lm}\big[\delta_{ki}\,\bT_k\newcdot\bT_m-(\delta_{km}+\delta_{mi})\,\bT_k\newcdot\bT_i\big]\,,
\nonumber
\end{align}
and the sign of $Q^{(S)}_{klmi}$ should be $+$. The untwisted and single-twisted quadrupoles, (B.1) and (B.2), are $Q^{(U)}_{klmi}=f^{ab,cd}(\bT_k^a\bT_l^b\bT_m^c\bT_i^d+{\rm h.c.})$ and $Q^{(S)}_{klmi}=f^{ab,cd}(\bT_k^a\bT_m^c\bT_l^b\bT_i^d+{\rm h.c.})$. Moving $\bT_l^b$ past $\bT_m^c$, $\bT_l^b\bT_m^c=\bT_m^c\bT_l^b+i\delta_{lm}f^{bce}\bT_l^e$, gives $Q^{(U)}_{klmi}=+Q^{(S)}_{klmi}$ plus terms proportional to $\delta_{lm}$, whereas the printed relation would give $Q^{(U)}_{klmi}=-Q^{(S)}_{klmi}$ for $l\neq m$. The corrected relation is also the difference of (B.11) and (B.9), and it agrees with (B.13), $Q^{(U)}=Q^{(S)}$ for three or four distinct indices.

\vskip 5pt
{\bf Equation (B.19).} CCT give $Q_{kiki}=_{\rm cs}\sum_{l\ne i,k}Q_{klki}$ ($k\ne i$), and the right-hand side needs a minus sign:
\begin{align}\label{w2-app-B19}
Q_{kiki}\,=_{\rm cs}\,-\sum_{l\ne i,k}Q_{klki}\,.
\end{align}
Color conservation in the second index position, (5.18), gives $0=_{\rm cs}\sum_lQ_{klki}=Q_{kkki}+Q_{kiki}+\sum_{l\ne i,k}Q_{klki}$, and $Q_{kkki}=0$. For three hard partons \eqref{w2-app-B19} is (B.14), $Q_{klki}=_{\rm cs}-Q_{kiki}$. The sign does not affect the argument following (B.19). On singlets, quadrupoles with two pairs of indices remain linearly dependent on those with three distinct indices.

\vskip 5pt
{\bf Equation (3.13).} The single-gluon color-ordered soft factor is printed as $s_{i\underline{1}k}=\varepsilon(1)\cdot\big(j_k(1)-j_i(2)\big)$. Since only gluon $1$ is present, the factor should read $\varepsilon(1)\cdot\big(j_k(1)-j_i(1)\big)$.

\section{Notation}\label{app-notation}

Table~\ref{tab-symbols} collects notation used in several sections or shared with~\cite{SoftGluons:I,SoftGluons:II}. We define symbols specific to a single proof where they first appear.

{\small\renewcommand{\arraystretch}{1.2}\setlength{\tabcolsep}{4pt}
\begin{longtable}{@{}>{\raggedright\arraybackslash}p{0.2\textwidth}>{\raggedright\arraybackslash}p{0.62\textwidth}>{\raggedright\arraybackslash}p{0.13\textwidth}@{}}
\caption{Symbols and their definitions.}\label{tab-symbols}\\
\toprule
Symbol & Meaning & Defined in\\
\midrule
\endfirsthead
\toprule
Symbol & Meaning & Defined in\\
\midrule
\endhead
\bottomrule
\endlastfoot
$n$, $m$ & numbers of hard partons and soft gluons & \S\,\ref{w1-sec-conventions}\\
$p_i$, $m_i$ & momentum and mass of hard parton $i$ & \S\,\ref{w1-sec-conventions}\\
$q_r$, $q_B$ & momentum of soft gluon $r$; $\sum_{r\in B}q_r$ & \S\,\ref{w1-sec-conventions}\\
$s_B$, $s_{rs}$ & $q_B^2$; $2q_r\cdot q_s$ & \S\,\ref{w1-sec-conventions}\\
$x_{iB}$ & eikonal invariant $p_i\cdot q_B$ & \S\,\ref{w1-sec-conventions}\\
$D=4-2\epsilon$ & space-time dimension & \S\,\ref{w1-sec-conventions}\\
$g^{\mu\nu}$ & metric, signature $(+,-,\ldots,-)$ & \S\,\ref{w1-sec-conventions}\\
$\tau$, $\widehat q_r$ & soft scaling, $q_r=\tau\widehat q_r$ & \S\,\ref{w1-sec-conventions}\\
$E_r$ & energy of gluon $r$ in a fixed frame & \S\,\ref{w1-sec-conventions}\\
$e_r$ & test vector in the Lorentz slot of gluon $r$ & \S\,\ref{w1-sec-conventions}\\
$d_r^{\mu\nu}$, $n_r$ & physical polarization sum; its reference vector & \eqref{w1-Jsq-def}\\
$\bT_i^a$ & color charge of hard parton $i$ & \S\,\ref{w1-sec-conventions}\\
$f^{abc}$; $t^a$, $F_A^a$ & structure constants; fundamental and adjoint generators & \S\,\ref{w1-sec-conventions}\\
$N_c$, $N_A$ & number of colors; $N_c^2-1$ & \S\,\ref{w1-sec-conventions}\\
$C_i$, $C_A$, $C_F$ & quadratic Casimirs of parton $i$ and of the adjoint and fundamental representations & \S\,\ref{w1-sec-conventions}\\
$N_R$, $C_R$, $d_R^{abcd}$ & dimension, quadratic Casimir and symmetrized trace of $R$ & \S\,\ref{w1-sec-conventions}, \eqref{w3-C-BC}\\
$\ket{BC}$ & color singlet of the two hard partons $B$ and $C$ & \S\,\ref{sec-two-partons}\\
$\Sym(A_1,\ldots,A_k)$ & symmetrized product, normalized by $1/k!$ & \eqref{w1-Sym}\\
$\{A_1,\ldots,A_k\}$ & sum over the $k!$ orderings & \eqref{w1-Sym}\\
$\mathfrak S_X$ & permutations of the set $X$ & \S\,\ref{w1-sec-conventions}\\
$\Pi(X)$, $\Pi_k(X)$ & set partitions of $X$; those with $k$ blocks & \S\,\ref{w1-sec-conventions}\\
$\bD_{ik}$ & dipole $\bT_i\cdot\bT_k$ & \S\,\ref{w1-sec-conventions}\\
$\bQ_{iklm}$ & ordered quadrupole & \eqref{w1-Qnote}\\
$\bC_{iklm}$ & quartic operator $d_A^{abcd}\Sym(\bT_i^a,\bT_k^b,\bT_l^c,\bT_m^d)$ & \eqref{w1-basis-C}\\
$d_A^{abcd}$, $\widehat d_A^{abcd}$ & fully symmetrized adjoint trace; its primitive part & \eqref{w1-basis-C}, \eqref{w1-dAhat}\\
$\bQsym_{iklm}$ & quadrupole with symmetrized charges & \S\,\ref{w1-sec-exp}\\
$\bF_{ikl}$ & tripole $f^{abc}\Sym(\bT_i^a,\bT_k^b,\bT_l^c)$ & \S\,\ref{C2-sec-master}\\
$w$ & word specifying the order of the labels in a block & \S\,\ref{w1-sec-current}\\
${\rm FF}(B)$ & fixed-first words of the block $B$ & \S\,\ref{w1-sec-current}\\
$\bJ(X)$, $\bJ_m$ & soft current of the gluons in $X$; of $m$ gluons & \eqref{w1-J-exp}, \S\,\ref{w1-sec-current}\\
$\bJ_{\rm F}$, $\bJ_\red$ & Feynman-gauge and reduced forms of the current & \S\,\ref{w1-sec-current}\\
$\bK(B)$, $\bK_i(B)$ & irreducible kernel of block $B$; its part on line $i$ & \eqref{w1-J-exp}, \eqref{w1-K-words}\\
$\mathbf{c}_i(w)$, $\varphi^c_w$ & formal color chain of the word $w$; its structure-constant chain & \eqref{w1-K-words}, \eqref{w1-chain}\\
$\widehat\Gamma_i(w)$, $\Gamma_i(w)$ & reduced and Feynman-gauge open chain coefficients & \eqref{w1-K-words}, \eqref{w1-chain-dict}\\
$\gamma_i(w;e)$ & chain coefficient contracted with the test vectors & \eqref{w1-chain-dict}\\
$\mathcal S_i^\mu(q_r)$ & eikonal vector $p_i^\mu/(p_i\cdot q_r)$ & \eqref{w1-kernels12}\\
$|\bJ_m|^2$ & squared current & \eqref{eq-Jsq-g}\\
$\star$ & contraction of the soft Lorentz and color indices & \eqref{eq-Jsq-g}\\
$\rho_{\rm H}$, $\langle\mathcal O\rangle_{\rm H}$ & hard color density matrix; $\Tr_{\rm H}(\rho_{\rm H}\mathcal O)$ & \S\,\ref{w1-sec-square}\\
$\bW(X)$, $\bW_m$ & connected correlation for a set $X$ of $m$ gluons & \eqref{eq-exponentiation}, \S\,\ref{w1-sec-exp}\\
$\xi_r$, $\mathcal Z(\xi)$, $\mathcal W(\xi)$ & nilpotent markers; generating series; its logarithm & \eqref{W-exponentiation}\\
$s_{ik}(r)$ & $\mathcal S_i(q_r)\cdot\mathcal S_k(q_r)$ & \eqref{w1-W1}\\
$\mathcal S^\Omega_{m,I}$ & coefficient function of the structure $\Omega={\rm D},{\rm Q},{\rm C}$ in $\bW_m$ & \S\,\ref{w1-sec-exp}\\
$t$, $\bJ[t]$, $\varphi_t$ & term label, corresponding current term and color tensor & \eqref{w1-J-terms}\\
$H_{tt'}$, $\langle X|Y\rangle$ & kinematic weight of a pair of terms; full Lorentz contraction & \eqref{w1-monomial}\\
$X^{\rm CCT}$, $X_{\rm CCT}$ & quantity $X$ in~\cite{Catani:2019nqv} & \S\,\ref{w1-sec-conventions}\\
$w^{(m)}_{ik}$ & color-conservation invariant of the $m$-gluon dipole function & \eqref{w2-w-ours}\\
$\mathbf P_4$ & sum of symmetrized products of lower correlations in $|\bJ_4|^2$ & \eqref{new:S4}\\
$w^{(4)[2]}_{BC}$, $w^{(4)[4]}_{BC}$ & two-parton functions for four gluons & \eqref{w3-w-def}\\
$K_m$ & planar dipole-cascade function & \S\,\ref{sec-massive-so}\\
\end{longtable}}

\newpage
\phantomsection
\addcontentsline{toc}{section}{References}

\providecommand{\href}[2]{#2}\begingroup\raggedright\endgroup


\begin{thebibliography}{100}\itemsep=-0.1mm\small

\bibitem{Bassetto:1983mvz}
A.~Bassetto, M.~Ciafaloni and G.~Marchesini, \emph{{Jet Structure and Infrared
  Sensitive Quantities in Perturbative QCD}},
  \href{https://doi.org/10.1016/0370-1573(83)90083-2}{\emph{Phys. Rept.}
  {\bfseries 100} (1983) 201}.

\bibitem{Catani:1996jh}
S.~Catani and M.~H. Seymour, \emph{{The Dipole formalism for the calculation of
  QCD jet cross-sections at next-to-leading order}},
  \href{https://doi.org/10.1016/0370-2693(96)00425-X}{\emph{Phys. Lett. B}
  {\bfseries 378} (1996) 287}
  [\href{https://arxiv.org/abs/hep-ph/9602277}{{\ttfamily hep-ph/9602277}}].

\bibitem{Catani:1996vz}
S.~Catani and M.~H. Seymour, \emph{{A General algorithm for calculating jet
  cross-sections in NLO QCD}},
  \href{https://doi.org/10.1016/S0550-3213(96)00589-5}{\emph{Nucl. Phys. B}
  {\bfseries 485} (1997) 291}
  [\href{https://arxiv.org/abs/hep-ph/9605323}{{\ttfamily hep-ph/9605323}}].

\bibitem{Catani:1999ss}
S.~Catani and M.~Grazzini, \emph{{Infrared factorization of tree level QCD
  amplitudes at the next-to-next-to-leading order and beyond}},
  \href{https://doi.org/10.1016/S0550-3213(99)00778-6}{\emph{Nucl. Phys. B}
  {\bfseries 570} (2000) 287}
  [\href{https://arxiv.org/abs/hep-ph/9908523}{{\ttfamily hep-ph/9908523}}].

\bibitem{Somogyi:2005xz}
G.~Somogyi, Z.~Trocsanyi and V.~Del~Duca, \emph{{Matching of singly- and
  doubly-unresolved limits of tree-level QCD squared matrix elements}},
  \href{https://doi.org/10.1088/1126-6708/2005/06/024}{\emph{JHEP} {\bfseries
  06} (2005) 024} [\href{https://arxiv.org/abs/hep-ph/0502226}{{\ttfamily
  hep-ph/0502226}}].

\bibitem{Gehrmann-DeRidder:2005btv}
A.~Gehrmann-De~Ridder, T.~Gehrmann and E.~W.~N. Glover, \emph{{Antenna
  subtraction at NNLO}},
  \href{https://doi.org/10.1088/1126-6708/2005/09/056}{\emph{JHEP} {\bfseries
  09} (2005) 056} [\href{https://arxiv.org/abs/hep-ph/0505111}{{\ttfamily
  hep-ph/0505111}}].

\bibitem{Somogyi:2006da}
G.~Somogyi, Z.~Trocsanyi and V.~Del~Duca, \emph{{A Subtraction scheme for
  computing QCD jet cross sections at NNLO: Regularization of doubly-real
  emissions}}, \href{https://doi.org/10.1088/1126-6708/2007/01/070}{\emph{JHEP}
  {\bfseries 01} (2007) 070}
  [\href{https://arxiv.org/abs/hep-ph/0609042}{{\ttfamily hep-ph/0609042}}].

\bibitem{Czakon:2010td}
M.~Czakon, \emph{{A novel subtraction scheme for double-real radiation at
  NNLO}}, \href{https://doi.org/10.1016/j.physletb.2010.08.036}{\emph{Phys.
  Lett. B} {\bfseries 693} (2010) 259}
  [\href{https://arxiv.org/abs/1005.0274}{{\ttfamily 1005.0274}}].

\bibitem{DelDuca:2016csb}
V.~Del~Duca, C.~Duhr, A.~Kardos, G.~Somogyi and Z.~Tr{\'o}cs{\'a}nyi,
  \emph{{Three-Jet Production in Electron-Positron Collisions at
  Next-to-Next-to-Leading Order Accuracy}},
  \href{https://doi.org/10.1103/PhysRevLett.117.152004}{\emph{Phys. Rev. Lett.}
  {\bfseries 117} (2016) 152004}
  [\href{https://arxiv.org/abs/1603.08927}{{\ttfamily 1603.08927}}].

\bibitem{Magnea:2018hab}
L.~Magnea, E.~Maina, G.~Pelliccioli, C.~Signorile-Signorile, P.~Torrielli and
  S.~Uccirati, \emph{{Local analytic sector subtraction at NNLO}},
  \href{https://doi.org/10.1007/JHEP12(2018)107}{\emph{JHEP} {\bfseries 12}
  (2018) 107} [\href{https://arxiv.org/abs/1806.09570}{{\ttfamily
  1806.09570}}].

\bibitem{Bertolotti:2022aih}
G.~Bertolotti, L.~Magnea, G.~Pelliccioli, A.~Ratti, C.~Signorile-Signorile,
  P.~Torrielli et~al., \emph{{NNLO subtraction for any massless final state: a
  complete analytic expression}},
  \href{https://doi.org/10.1007/JHEP07(2023)140}{\emph{JHEP} {\bfseries 07}
  (2023) 140} [\href{https://arxiv.org/abs/2212.11190}{{\ttfamily
  2212.11190}}].

\bibitem{Braun-White:2023sgd}
O.~Braun-White, N.~Glover and C.~T. Preuss, \emph{{A general algorithm to build
  real-radiation antenna functions for higher-order calculations}},
  \href{https://doi.org/10.1007/JHEP06(2023)065}{\emph{JHEP} {\bfseries 06}
  (2023) 065} [\href{https://arxiv.org/abs/2302.12787}{{\ttfamily
  2302.12787}}].

\bibitem{Devoto:2023rpv}
F.~Devoto, K.~Melnikov, R.~R{\"o}ntsch, C.~Signorile-Signorile and D.~M.
  Tagliabue, \emph{{A fresh look at the nested soft-collinear subtraction
  scheme: NNLO QCD corrections to N-gluon final states in $ q\overline{q} $
  annihilation}}, \href{https://doi.org/10.1007/JHEP02(2024)016}{\emph{JHEP}
  {\bfseries 02} (2024) 016}
  [\href{https://arxiv.org/abs/2310.17598}{{\ttfamily 2310.17598}}].

\bibitem{Gehrmann:2023dxm}
T.~Gehrmann, E.~W.~N. Glover and M.~Marcoli, \emph{{The colourful antenna
  subtraction method}},
  \href{https://doi.org/10.1007/JHEP03(2024)114}{\emph{JHEP} {\bfseries 03}
  (2024) 114} [\href{https://arxiv.org/abs/2310.19757}{{\ttfamily
  2310.19757}}].

\bibitem{DelDuca:2024ovc}
V.~Del~Duca, C.~Duhr, L.~Fekeshazy, F.~Guadagni, P.~Mukherjee, G.~Somogyi
  et~al., \emph{{NNLOCAL: completely local subtractions for color-singlet
  production in hadron collisions}},
  \href{https://doi.org/10.1007/JHEP05(2025)151}{\emph{JHEP} {\bfseries 05}
  (2025) 151} [\href{https://arxiv.org/abs/2412.21028}{{\ttfamily
  2412.21028}}].

\bibitem{DelDuca:2025yph}
V.~Del~Duca, G.~Somogyi and F.~Tramontano, \emph{{CoLoRFulNNLO for hadron
  collisions: regularizing initial-state double real emissions}},
  \href{https://doi.org/10.1007/JHEP07(2026)207}{\emph{JHEP} {\bfseries 07}
  (2026) 207} [\href{https://arxiv.org/abs/2512.05192}{{\ttfamily
  2512.05192}}].

\bibitem{Boughezal:2015eha}
R.~Boughezal, X.~Liu and F.~Petriello, \emph{{$N$-jettiness soft function at
  next-to-next-to-leading order}},
  \href{https://doi.org/10.1103/PhysRevD.91.094035}{\emph{Phys. Rev. D}
  {\bfseries 91} (2015) 094035}
  [\href{https://arxiv.org/abs/1504.02540}{{\ttfamily 1504.02540}}].

\bibitem{Caola:2017dug}
F.~Caola, K.~Melnikov and R.~R{\"o}ntsch, \emph{{Nested soft-collinear
  subtractions in NNLO QCD computations}},
  \href{https://doi.org/10.1140/epjc/s10052-017-4774-0}{\emph{Eur. Phys. J. C}
  {\bfseries 77} (2017) 248}
  [\href{https://arxiv.org/abs/1702.01352}{{\ttfamily 1702.01352}}].

\bibitem{Caola:2018pxp}
F.~Caola, M.~Delto, H.~Frellesvig and K.~Melnikov, \emph{{The double-soft
  integral for an arbitrary angle between hard radiators}},
  \href{https://doi.org/10.1140/epjc/s10052-018-6180-7}{\emph{Eur. Phys. J. C}
  {\bfseries 78} (2018) 687}
  [\href{https://arxiv.org/abs/1807.05835}{{\ttfamily 1807.05835}}].

\bibitem{Bizon:2020tzr}
W.~Bizo{\'n} and M.~Delto, \emph{{Analytic double-soft integrated subtraction
  terms for two massive emitters in a back-to-back kinematics}},
  \href{https://doi.org/10.1007/JHEP07(2020)011}{\emph{JHEP} {\bfseries 07}
  (2020) 011} [\href{https://arxiv.org/abs/2004.01663}{{\ttfamily
  2004.01663}}].

\bibitem{Horstmann:2025hjp}
D.~Horstmann, K.~Melnikov, M.-M. Long and A.~Pikelner, \emph{{Integral of the
  double-emission eikonal function for a massive and a massless emitter at an
  arbitrary angle}}, \href{https://doi.org/10.1007/JHEP07(2025)138}{\emph{JHEP}
  {\bfseries 07} (2025) 138}
  [\href{https://arxiv.org/abs/2504.20977}{{\ttfamily 2504.20977}}].

\bibitem{Long:2025nvk}
M.-M. Long, K.~Melnikov and A.~Pikelner, \emph{{Integral of the double-emission
  eikonal function for two massive emitters at an arbitrary angle}},
  \href{https://doi.org/10.1007/JHEP03(2026)117}{\emph{JHEP} {\bfseries 03}
  (2026) 117} [\href{https://arxiv.org/abs/2510.04778}{{\ttfamily
  2510.04778}}].

\bibitem{Liu:2024hfa}
Z.~L. Liu and P.~F. Monni, \emph{{The two-loop fully differential soft function
  for $Q\overline{Q }V$ production at lepton colliders}},
  \href{https://doi.org/10.1007/JHEP03(2025)096}{\emph{JHEP} {\bfseries 03}
  (2025) 096} [\href{https://arxiv.org/abs/2411.13466}{{\ttfamily
  2411.13466}}].

\bibitem{Liu:2025ldi}
Z.~L. Liu and P.~F. Monni, \emph{{Analytical Soft Functions for Heavy-Quark
  Final States at Hadron Colliders}},
  \href{https://doi.org/10.1103/2ksm-243x}{\emph{Phys. Rev. Lett.} {\bfseries
  136} (2026) 231902} [\href{https://arxiv.org/abs/2511.23280}{{\ttfamily
  2511.23280}}].

\bibitem{Agarwal:2026dnj}
P.~Agarwal, K.~Melnikov, I.~Pedron and A.~Pikelner, \emph{{NNLO $N$-jettiness
  soft function for processes with massless and massive partons}},
  \href{https://arxiv.org/abs/2610.06040}{{\ttfamily 2610.06040}}.

\bibitem{Caola:2022ayt}
F.~Caola, W.~Chen, C.~Duhr, X.~Liu, B.~Mistlberger, F.~Petriello et~al.,
  \emph{{The Path forward to N$^3$LO}},  in \emph{{Snowmass 2021}}, 3, 2022,
  \href{https://arxiv.org/abs/2203.06730}{{\ttfamily 2203.06730}}.

\bibitem{Anastasiou:2013srw}
C.~Anastasiou, C.~Duhr, F.~Dulat and B.~Mistlberger, \emph{{Soft triple-real
  radiation for Higgs production at N3LO}},
  \href{https://doi.org/10.1007/JHEP07(2013)003}{\emph{JHEP} {\bfseries 07}
  (2013) 003} [\href{https://arxiv.org/abs/1302.4379}{{\ttfamily 1302.4379}}].

\bibitem{Anastasiou:2014vaa}
C.~Anastasiou, C.~Duhr, F.~Dulat, E.~Furlan, T.~Gehrmann, F.~Herzog et~al.,
  \emph{{Higgs Boson Gluon{\textendash}Fusion Production at Threshold in
  N$^3$LO QCD}},
  \href{https://doi.org/10.1016/j.physletb.2014.08.067}{\emph{Phys. Lett. B}
  {\bfseries 737} (2014) 325}
  [\href{https://arxiv.org/abs/1403.4616}{{\ttfamily 1403.4616}}].

\bibitem{Li:2014afw}
Y.~Li, A.~von Manteuffel, R.~M. Schabinger and H.~X. Zhu, \emph{{Soft-virtual
  corrections to Higgs production at N$^3$LO}},
  \href{https://doi.org/10.1103/PhysRevD.91.036008}{\emph{Phys. Rev. D}
  {\bfseries 91} (2015) 036008}
  [\href{https://arxiv.org/abs/1412.2771}{{\ttfamily 1412.2771}}].

\bibitem{Zhu:2014fma}
H.~X. Zhu, \emph{{On the calculation of soft phase space integral}},
  \href{https://doi.org/10.1007/JHEP02(2015)155}{\emph{JHEP} {\bfseries 02}
  (2015) 155} [\href{https://arxiv.org/abs/1501.00236}{{\ttfamily
  1501.00236}}].

\bibitem{Li:2016ctv}
Y.~Li and H.~X. Zhu, \emph{{Bootstrapping Rapidity Anomalous Dimensions for
  Transverse-Momentum Resummation}},
  \href{https://doi.org/10.1103/PhysRevLett.118.022004}{\emph{Phys. Rev. Lett.}
  {\bfseries 118} (2017) 022004}
  [\href{https://arxiv.org/abs/1604.01404}{{\ttfamily 1604.01404}}].

\bibitem{Moult:2018jzp}
I.~Moult and H.~X. Zhu, \emph{{Simplicity from Recoil: The Three-Loop Soft
  Function and Factorization for the Energy-Energy Correlation}},
  \href{https://doi.org/10.1007/JHEP08(2018)160}{\emph{JHEP} {\bfseries 08}
  (2018) 160} [\href{https://arxiv.org/abs/1801.02627}{{\ttfamily
  1801.02627}}].

\bibitem{Baranowski:2022khd}
D.~Baranowski, M.~Delto, K.~Melnikov and C.-Y. Wang, \emph{{Same-hemisphere
  three-gluon-emission contribution to the zero-jettiness soft function at N3LO
  QCD}}, \href{https://doi.org/10.1103/PhysRevD.106.014004}{\emph{Phys. Rev. D}
  {\bfseries 106} (2022) 014004}
  [\href{https://arxiv.org/abs/2204.09459}{{\ttfamily 2204.09459}}].

\bibitem{Moult:2022xzt}
I.~Moult, H.~X. Zhu and Y.~J. Zhu, \emph{{The four loop QCD rapidity anomalous
  dimension}}, \href{https://doi.org/10.1007/JHEP08(2022)280}{\emph{JHEP}
  {\bfseries 08} (2022) 280}
  [\href{https://arxiv.org/abs/2205.02249}{{\ttfamily 2205.02249}}].

\bibitem{Duhr:2022cob}
C.~Duhr, B.~Mistlberger and G.~Vita, \emph{{Soft integrals and soft anomalous
  dimensions at N$^{3}$LO and beyond}},
  \href{https://doi.org/10.1007/JHEP09(2022)155}{\emph{JHEP} {\bfseries 09}
  (2022) 155} [\href{https://arxiv.org/abs/2205.04493}{{\ttfamily
  2205.04493}}].

\bibitem{Baranowski:2024vxg}
D.~Baranowski, M.~Delto, K.~Melnikov, A.~Pikelner and C.-Y. Wang,
  \emph{{Zero-Jettiness Soft Function to Third Order in Perturbative QCD}},
  \href{https://doi.org/10.1103/PhysRevLett.134.191902}{\emph{Phys. Rev. Lett.}
  {\bfseries 134} (2025) 191902}
  [\href{https://arxiv.org/abs/2409.11042}{{\ttfamily 2409.11042}}].

\bibitem{Baranowski:2024ysi}
D.~Baranowski, M.~Delto, K.~Melnikov, A.~Pikelner and C.-Y. Wang, \emph{{Triple
  real-emission contribution to the zero-jettiness soft function at N3LO in
  QCD}}, \href{https://doi.org/10.1007/JHEP04(2025)084}{\emph{JHEP} {\bfseries
  04} (2025) 084} [\href{https://arxiv.org/abs/2412.14001}{{\ttfamily
  2412.14001}}].

\bibitem{Abreu:2026oxj}
S.~Abreu, J.~R. Gaunt, P.~F. Monni, L.~Rottoli and R.~Szafron,
  \emph{{Three-loop rapidity anomalous dimension for jet-veto cross sections}},
   \href{https://arxiv.org/abs/2610.03472}{{\ttfamily 2610.03472}}.

\bibitem{Buonocore:2026tsu}
L.~Buonocore, M.~Delto, K.~Melnikov, P.~F. Monni, A.~Pikelner and G.~Vita,
  \emph{{N$^3$LO $0$-Jettiness soft function with NLO subtractions}},
  \href{https://arxiv.org/abs/2612.13692}{{\ttfamily 2612.13692}}.

\bibitem{Li:2014bfa}
Y.~Li, A.~von Manteuffel, R.~M. Schabinger and H.~X. Zhu, \emph{{N$^3$LO Higgs
  boson and Drell-Yan production at threshold: The one-loop two-emission
  contribution}}, \href{https://doi.org/10.1103/PhysRevD.90.053006}{\emph{Phys.
  Rev. D} {\bfseries 90} (2014) 053006}
  [\href{https://arxiv.org/abs/1404.5839}{{\ttfamily 1404.5839}}].

\bibitem{Chen:2022yre}
W.~Chen, F.~Feng, Y.~Jia and X.~Liu, \emph{{Double-real-virtual and
  double-virtual-real corrections to the three-loop thrust soft function}},
  \href{https://doi.org/10.1007/JHEP12(2022)094}{\emph{JHEP} {\bfseries 12}
  (2022) 094} [\href{https://arxiv.org/abs/2206.12323}{{\ttfamily
  2206.12323}}].

\bibitem{Baranowski:2024ene}
D.~Baranowski, M.~Delto, K.~Melnikov, A.~Pikelner and C.-Y. Wang,
  \emph{{One-loop corrections to the double-real emission contribution to the
  zero-jettiness soft function at N3LO in QCD}},
  \href{https://doi.org/10.1007/JHEP04(2024)114}{\emph{JHEP} {\bfseries 04}
  (2024) 114} [\href{https://arxiv.org/abs/2401.05245}{{\ttfamily
  2401.05245}}].

\bibitem{Liu:2020wmp}
Z.~L. Liu and M.~Stahlhofen, \emph{{Three-loop soft function for energetic
  electroweak boson production at hadron colliders}},
  \href{https://doi.org/10.1007/JHEP02(2021)128}{\emph{JHEP} {\bfseries 02}
  (2021) 128} [\href{https://arxiv.org/abs/2010.05861}{{\ttfamily
  2010.05861}}].

\bibitem{Bruser:2019yjk}
R.~Br{\"u}ser, Z.~L. Liu and M.~Stahlhofen, \emph{{Three-loop soft function for
  heavy-to-light quark decays}},
  \href{https://doi.org/10.1007/JHEP03(2020)071}{\emph{JHEP} {\bfseries 03}
  (2020) 071} [\href{https://arxiv.org/abs/1911.04494}{{\ttfamily
  1911.04494}}].

\bibitem{Banik:2026zsf}
S.~Banik, X.~Guan, B.~Mistlberger, M.~S. Ruf and A.~Suresh, \emph{{A recipe for
  computing soft corrections to Higgs production at N$^4$LO in QCD}},
  \href{https://arxiv.org/abs/2612.02566}{{\ttfamily 2612.02566}}.

\bibitem{Czakon:2011ve}
M.~Czakon, \emph{{Double-real radiation in hadronic top quark pair production
  as a proof of a certain concept}},
  \href{https://doi.org/10.1016/j.nuclphysb.2011.03.020}{\emph{Nucl. Phys. B}
  {\bfseries 849} (2011) 250}
  [\href{https://arxiv.org/abs/1101.0642}{{\ttfamily 1101.0642}}].

\bibitem{Catani:2019nqv}
S.~Catani, D.~Colferai and A.~Torrini, \emph{{Triple (and quadruple) soft-gluon
  radiation in QCD hard scattering}},
  \href{https://doi.org/10.1007/JHEP01(2020)118}{\emph{JHEP} {\bfseries 01}
  (2020) 118} [\href{https://arxiv.org/abs/1908.01616}{{\ttfamily
  1908.01616}}].

\bibitem{Colferai:2022ll}
D.~Colferai, S.~Catani and A.~Torrini, \emph{{Triple (and quadruple) soft-gluon
  radiation in QCD hard scattering}},
  \href{https://doi.org/10.22323/1.416.0064}{\emph{PoS} {\bfseries LL2022}
  (2022) 064} [\href{https://arxiv.org/abs/2207.01717}{{\ttfamily
  2207.01717}}].

\bibitem{Colferai:2025nmg}
D.~Colferai, S.~Catani, F.~Coradeschi and L.~Cieri, \emph{{Triple (and
  Quadruple) Soft-parton Radiation in QCD Hard Scattering}},
  \href{https://doi.org/10.5506/APhysPolBSupp.18.1-A36}{\emph{Acta Phys. Polon.
  Supp.} {\bfseries 18} (2025) 1}.

\bibitem{DelDuca:2022noh}
V.~Del~Duca, C.~Duhr, R.~Haindl and Z.~Liu, \emph{{Tree-level soft emission of
  a quark pair in association with a gluon}},
  \href{https://doi.org/10.1007/JHEP01(2023)040}{\emph{JHEP} {\bfseries 01}
  (2023) 040} [\href{https://arxiv.org/abs/2206.01584}{{\ttfamily
  2206.01584}}].

\bibitem{Catani:2022hkb}
S.~Catani, L.~Cieri, D.~Colferai and F.~Coradeschi, \emph{{Soft
  gluon\textendash{}quark\textendash{}antiquark emission in QCD hard
  scattering}},
  \href{https://doi.org/10.1140/epjc/s10052-022-11141-y}{\emph{Eur. Phys. J. C}
  {\bfseries 83} (2023) 38} [\href{https://arxiv.org/abs/2210.09397}{{\ttfamily
  2210.09397}}].

\bibitem{Chen:2024hvp}
X.~Chen and Z.~Liu, \emph{{Tree-level soft emission for two pairs of quarks}},
  \href{https://doi.org/10.1007/JHEP02(2025)166}{\emph{JHEP} {\bfseries 02}
  (2025) 166} [\href{https://arxiv.org/abs/2411.08795}{{\ttfamily
  2411.08795}}].

\bibitem{Cieri:2026sbo}
L.~Cieri and D.~Colferai, \emph{{Four fermion soft emission in QCD hard
  scattering}},
  \href{https://doi.org/10.1140/epjc/s10052-026-16167-0}{\emph{Eur. Phys. J. C}
  {\bfseries 86} (2026) 966}
  [\href{https://arxiv.org/abs/2602.15589}{{\ttfamily 2602.15589}}].

\bibitem{SoftGluons:II}
A.~Liu, Z.~Liu and J.~Zhang, \emph{Multiple soft-gluon emission in {QCD}:
  Colorful identities and non-abelian color reductions},  2026.

\bibitem{SoftGluons:I}
A.~Liu, Z.~Liu and J.~Zhang, \emph{Multiple soft-gluon emission in {QCD}:
  Non-abelian exponentiation at tree level},  2026.

\bibitem{Dokshitzer:1991wu}
Y.~L. Dokshitzer, V.~A. Khoze, A.~H. Mueller and S.~I. Troyan, \emph{{Basics of
  perturbative QCD}}. Editions Fronti\`eres, Gif-sur-Yvette, 1991.

\bibitem{Bern:1998sc}
Z.~Bern, V.~Del~Duca and C.~R. Schmidt, \emph{{The Infrared behavior of one
  loop gluon amplitudes at next-to-next-to-leading order}},
  \href{https://doi.org/10.1016/S0370-2693(98)01495-6}{\emph{Phys. Lett. B}
  {\bfseries 445} (1998) 168}
  [\href{https://arxiv.org/abs/hep-ph/9810409}{{\ttfamily hep-ph/9810409}}].

\bibitem{Bern:1999ry}
Z.~Bern, V.~Del~Duca, W.~B. Kilgore and C.~R. Schmidt, \emph{{The infrared
  behavior of one loop QCD amplitudes at next-to-next-to leading order}},
  \href{https://doi.org/10.1103/PhysRevD.60.116001}{\emph{Phys. Rev. D}
  {\bfseries 60} (1999) 116001}
  [\href{https://arxiv.org/abs/hep-ph/9903516}{{\ttfamily hep-ph/9903516}}].

\bibitem{Catani:2000pi}
S.~Catani and M.~Grazzini, \emph{{The soft gluon current at one loop order}},
  \href{https://doi.org/10.1016/S0550-3213(00)00572-1}{\emph{Nucl. Phys. B}
  {\bfseries 591} (2000) 435}
  [\href{https://arxiv.org/abs/hep-ph/0007142}{{\ttfamily hep-ph/0007142}}].

\bibitem{Badger:2004uk}
S.~D. Badger and E.~W.~N. Glover, \emph{{Two loop splitting functions in QCD}},
  \href{https://doi.org/10.1088/1126-6708/2004/07/040}{\emph{JHEP} {\bfseries
  07} (2004) 040} [\href{https://arxiv.org/abs/hep-ph/0405236}{{\ttfamily
  hep-ph/0405236}}].

\bibitem{Bierenbaum:2011gg}
I.~Bierenbaum, M.~Czakon and A.~Mitov, \emph{{The singular behavior of one-loop
  massive QCD amplitudes with one external soft gluon}},
  \href{https://doi.org/10.1016/j.nuclphysb.2011.11.002}{\emph{Nucl. Phys. B}
  {\bfseries 856} (2012) 228}
  [\href{https://arxiv.org/abs/1107.4384}{{\ttfamily 1107.4384}}].

\bibitem{Li:2013lsa}
Y.~Li and H.~X. Zhu, \emph{{Single soft gluon emission at two loops}},
  \href{https://doi.org/10.1007/JHEP11(2013)080}{\emph{JHEP} {\bfseries 11}
  (2013) 080} [\href{https://arxiv.org/abs/1309.4391}{{\ttfamily 1309.4391}}].

\bibitem{Duhr:2013msa}
C.~Duhr and T.~Gehrmann, \emph{{The two-loop soft current in dimensional
  regularization}},
  \href{https://doi.org/10.1016/j.physletb.2013.10.063}{\emph{Phys. Lett. B}
  {\bfseries 727} (2013) 452}
  [\href{https://arxiv.org/abs/1309.4393}{{\ttfamily 1309.4393}}].

\bibitem{Dixon:2019lnw}
L.~J. Dixon, E.~Herrmann, K.~Yan and H.~X. Zhu, \emph{{Soft gluon emission at
  two loops in full color}},
  \href{https://doi.org/10.1007/JHEP05(2020)135}{\emph{JHEP} {\bfseries 05}
  (2020) 135} [\href{https://arxiv.org/abs/1912.09370}{{\ttfamily
  1912.09370}}].

\bibitem{Zhu:2020ftr}
Y.~J. Zhu, \emph{{Double soft current at one-loop in QCD}},
  \href{https://doi.org/10.1007/JHEP02(2026)018}{\emph{JHEP} {\bfseries 02}
  (2026) 018} [\href{https://arxiv.org/abs/2009.08919}{{\ttfamily
  2009.08919}}].

\bibitem{Catani:2021kcy}
S.~Catani and L.~Cieri, \emph{{Multiple soft radiation at one-loop order and
  the emission of a soft quark\textendash{}antiquark pair}},
  \href{https://doi.org/10.1140/epjc/s10052-022-10001-z}{\emph{Eur. Phys. J. C}
  {\bfseries 82} (2022) 97} [\href{https://arxiv.org/abs/2108.13309}{{\ttfamily
  2108.13309}}].

\bibitem{Czakon:2022dwk}
M.~Czakon, F.~Eschment and T.~Schellenberger, \emph{{Revisiting the double-soft
  asymptotics of one-loop amplitudes in massless QCD}},
  \href{https://doi.org/10.1007/JHEP04(2023)065}{\emph{JHEP} {\bfseries 04}
  (2023) 065} [\href{https://arxiv.org/abs/2211.06465}{{\ttfamily
  2211.06465}}].

\bibitem{Chen:2023hmk}
W.~Chen, M.-x. Luo, T.-Z. Yang and H.~X. Zhu, \emph{{Soft theorem to three
  loops in QCD and $ \mathcal{N} \!=\! 4$ super Yang-Mills theory}},
  \href{https://doi.org/10.1007/JHEP01(2024)131}{\emph{JHEP} {\bfseries 01}
  (2024) 131} [\href{https://arxiv.org/abs/2309.03832}{{\ttfamily
  2309.03832}}].

\bibitem{Herzog:2023sgb}
F.~Herzog, Y.~Ma, B.~Mistlberger and A.~Suresh, \emph{{Single-soft emissions
  for amplitudes with two colored particles at three loops}},
  \href{https://doi.org/10.1007/JHEP12(2023)023}{\emph{JHEP} {\bfseries 12}
  (2023) 023} [\href{https://arxiv.org/abs/2309.07884}{{\ttfamily
  2309.07884}}].

\bibitem{Schwartz:2014wha}
M.~D. Schwartz and H.~X. Zhu, \emph{{Nonglobal logarithms at three loops, four
  loops, five loops, and beyond}},
  \href{https://doi.org/10.1103/PhysRevD.90.065004}{\emph{Phys. Rev. D}
  {\bfseries 90} (2014) 065004}
  [\href{https://arxiv.org/abs/1403.4949}{{\ttfamily 1403.4949}}].

\bibitem{Delenda:2015tbo}
Y.~Delenda and K.~Khelifa-Kerfa, \emph{{Eikonal gluon bremsstrahlung at finite
  $N_c$ beyond two loops}},
  \href{https://doi.org/10.1103/PhysRevD.93.054027}{\emph{Phys. Rev. D}
  {\bfseries 93} (2016) 054027}
  [\href{https://arxiv.org/abs/1512.05401}{{\ttfamily 1512.05401}}].

\bibitem{AngelesMartinez:2018cfz}
R.~{\'A}ngeles~Mart{\'\i}nez, M.~De~Angelis, J.~R. Forshaw, S.~Pl{\"a}tzer and
  M.~H. Seymour, \emph{{Soft gluon evolution and non-global logarithms}},
  \href{https://doi.org/10.1007/JHEP05(2018)044}{\emph{JHEP} {\bfseries 05}
  (2018) 044} [\href{https://arxiv.org/abs/1802.08531}{{\ttfamily
  1802.08531}}].

\bibitem{Benslama:2020wib}
H.~Benslama, Y.~Delenda, K.~Khelifa-Kerfa and A.~M. Ibrahim, \emph{{Eikonal
  Amplitudes and Nonglobal Logarithms from the BMS Equation}},
  \href{https://doi.org/10.1134/S1547477121010039}{\emph{Phys. Part. Nucl.
  Lett.} {\bfseries 18} (2021) 5}
  [\href{https://arxiv.org/abs/2006.06738}{{\ttfamily 2006.06738}}].

\bibitem{Khelifa-Kerfa:2020nlc}
K.~Khelifa-Kerfa and Y.~Delenda, \emph{{Eikonal amplitudes for three-hard legs
  processes at finite-N$_c$}},
  \href{https://doi.org/10.1016/j.physletb.2020.135768}{\emph{Phys. Lett. B}
  {\bfseries 809} (2020) 135768}
  [\href{https://arxiv.org/abs/2006.08758}{{\ttfamily 2006.08758}}].

\bibitem{Becher:2023mtx}
T.~Becher, M.~Neubert, D.~Y. Shao and M.~Stillger, \emph{{Factorization of
  non-global LHC observables and resummation of super-leading logarithms}},
  \href{https://doi.org/10.1007/JHEP12(2023)116}{\emph{JHEP} {\bfseries 12}
  (2023) 116} [\href{https://arxiv.org/abs/2307.06359}{{\ttfamily
  2307.06359}}].

\bibitem{Moch:2017uml}
S.~Moch, B.~Ruijl, T.~Ueda, J.~A.~M. Vermaseren and A.~Vogt, \emph{{Four-Loop
  Non-Singlet Splitting Functions in the Planar Limit and Beyond}},
  \href{https://doi.org/10.1007/JHEP10(2017)041}{\emph{JHEP} {\bfseries 10}
  (2017) 041} [\href{https://arxiv.org/abs/1707.08315}{{\ttfamily
  1707.08315}}].

\bibitem{Moch:2018wjh}
S.~Moch, B.~Ruijl, T.~Ueda, J.~A.~M. Vermaseren and A.~Vogt, \emph{{On quartic
  colour factors in splitting functions and the gluon cusp anomalous
  dimension}},
  \href{https://doi.org/10.1016/j.physletb.2018.06.017}{\emph{Phys. Lett. B}
  {\bfseries 782} (2018) 627}
  [\href{https://arxiv.org/abs/1805.09638}{{\ttfamily 1805.09638}}].

\bibitem{Lee:2019zop}
R.~N. Lee, A.~V. Smirnov, V.~A. Smirnov and M.~Steinhauser, \emph{{Four-loop
  quark form factor with quartic fundamental colour factor}},
  \href{https://doi.org/10.1007/JHEP02(2019)172}{\emph{JHEP} {\bfseries 02}
  (2019) 172} [\href{https://arxiv.org/abs/1901.02898}{{\ttfamily
  1901.02898}}].

\bibitem{Henn:2019rmi}
J.~M. Henn, T.~Peraro, M.~Stahlhofen and P.~Wasser, \emph{{Matter dependence of
  the four-loop cusp anomalous dimension}},
  \href{https://doi.org/10.1103/PhysRevLett.122.201602}{\emph{Phys. Rev. Lett.}
  {\bfseries 122} (2019) 201602}
  [\href{https://arxiv.org/abs/1901.03693}{{\ttfamily 1901.03693}}].

\bibitem{Becher:2019avh}
T.~Becher and M.~Neubert, \emph{{Infrared singularities of scattering
  amplitudes and $N^3$LL resummation for $n$-jet processes}},
  \href{https://doi.org/10.1007/JHEP01(2020)025}{\emph{JHEP} {\bfseries 01}
  (2020) 025} [\href{https://arxiv.org/abs/1908.11379}{{\ttfamily
  1908.11379}}].

\bibitem{Henn:2019swt}
J.~M. Henn, G.~P. Korchemsky and B.~Mistlberger, \emph{The full four-loop cusp
  anomalous dimension in {$\mathcal{N}=4$} super {Yang--Mills} and {QCD}},
  \href{https://doi.org/10.1007/JHEP04(2020)018}{\emph{JHEP} {\bfseries 04}
  (2020) 018} [\href{https://arxiv.org/abs/1911.10174}{{\ttfamily
  1911.10174}}].

\bibitem{vonManteuffel:2020vjv}
A.~von Manteuffel, E.~Panzer and R.~M. Schabinger, \emph{{Cusp and collinear
  anomalous dimensions in four-loop QCD from form factors}},
  \href{https://doi.org/10.1103/PhysRevLett.124.162001}{\emph{Phys. Rev. Lett.}
  {\bfseries 124} (2020) 162001}
  [\href{https://arxiv.org/abs/2002.04617}{{\ttfamily 2002.04617}}].

\bibitem{Duhr:2022yyp}
C.~Duhr, B.~Mistlberger and G.~Vita, \emph{{Four-Loop Rapidity Anomalous
  Dimension and Event Shapes to Fourth Logarithmic Order}},
  \href{https://doi.org/10.1103/PhysRevLett.129.162001}{\emph{Phys. Rev. Lett.}
  {\bfseries 129} (2022) 162001}
  [\href{https://arxiv.org/abs/2205.02242}{{\ttfamily 2205.02242}}].

\bibitem{Catani:1998bh}
S.~Catani, \emph{{The Singular behavior of QCD amplitudes at two loop order}},
  \href{https://doi.org/10.1016/S0370-2693(98)00332-3}{\emph{Phys. Lett. B}
  {\bfseries 427} (1998) 161}
  [\href{https://arxiv.org/abs/hep-ph/9802439}{{\ttfamily hep-ph/9802439}}].

\bibitem{Aybat:2006mz}
S.~M. Aybat, L.~J. Dixon and G.~F. Sterman, \emph{{The Two-loop soft anomalous
  dimension matrix and resummation at next-to-next-to leading pole}},
  \href{https://doi.org/10.1103/PhysRevD.74.074004}{\emph{Phys. Rev. D}
  {\bfseries 74} (2006) 074004}
  [\href{https://arxiv.org/abs/hep-ph/0607309}{{\ttfamily hep-ph/0607309}}].

\bibitem{Becher:2009cu}
T.~Becher and M.~Neubert, \emph{{Infrared singularities of scattering
  amplitudes in perturbative QCD}},
  \href{https://doi.org/10.1103/PhysRevLett.102.162001}{\emph{Phys. Rev. Lett.}
  {\bfseries 102} (2009) 162001}
  [\href{https://arxiv.org/abs/0901.0722}{{\ttfamily 0901.0722}}].

\bibitem{Gardi:2009qi}
E.~Gardi and L.~Magnea, \emph{{Factorization constraints for soft anomalous
  dimensions in QCD scattering amplitudes}},
  \href{https://doi.org/10.1088/1126-6708/2009/03/079}{\emph{JHEP} {\bfseries
  03} (2009) 079} [\href{https://arxiv.org/abs/0901.1091}{{\ttfamily
  0901.1091}}].

\bibitem{Becher:2009qa-doi}
T.~Becher and M.~Neubert, \emph{{On the Structure of Infrared Singularities of
  Gauge-Theory Amplitudes}},
  \href{https://doi.org/10.1088/1126-6708/2009/06/081}{\emph{JHEP} {\bfseries
  06} (2009) 081} [\href{https://arxiv.org/abs/0903.1126}{{\ttfamily
  0903.1126}}].

\bibitem{Dixon:2009ur}
L.~J. Dixon, E.~Gardi and L.~Magnea, \emph{{On soft singularities at three
  loops and beyond}},
  \href{https://doi.org/10.1007/JHEP02(2010)081}{\emph{JHEP} {\bfseries 02}
  (2010) 081} [\href{https://arxiv.org/abs/0910.3653}{{\ttfamily 0910.3653}}].

\bibitem{Almelid:2015jia}
O.~Almelid, C.~Duhr and E.~Gardi, \emph{{Three-loop corrections to the soft
  anomalous dimension in multileg scattering}},
  \href{https://doi.org/10.1103/PhysRevLett.117.172002}{\emph{Phys. Rev. Lett.}
  {\bfseries 117} (2016) 172002}
  [\href{https://arxiv.org/abs/1507.00047}{{\ttfamily 1507.00047}}].

\bibitem{Almelid:2017qju}
{\O}.~Almelid, C.~Duhr, E.~Gardi, A.~McLeod and C.~D. White,
  \emph{{Bootstrapping the QCD soft anomalous dimension}},
  \href{https://doi.org/10.1007/JHEP09(2017)073}{\emph{JHEP} {\bfseries 09}
  (2017) 073} [\href{https://arxiv.org/abs/1706.10162}{{\ttfamily
  1706.10162}}].

\bibitem{Falcioni:2021buo}
G.~Falcioni, E.~Gardi, N.~Maher, C.~Milloy and L.~Vernazza, \emph{{Scattering
  amplitudes in the Regge limit and the soft anomalous dimension through four
  loops}}, \href{https://doi.org/10.1007/JHEP03(2022)053}{\emph{JHEP}
  {\bfseries 03} (2022) 053}
  [\href{https://arxiv.org/abs/2111.10664}{{\ttfamily 2111.10664}}].

\bibitem{Agarwal:2021ais}
N.~Agarwal, L.~Magnea, C.~Signorile-Signorile and A.~Tripathi, \emph{{The
  infrared structure of perturbative gauge theories}},
  \href{https://doi.org/10.1016/j.physrep.2022.10.001}{\emph{Phys. Rept.}
  {\bfseries 994} (2023) 1} [\href{https://arxiv.org/abs/2112.07099}{{\ttfamily
  2112.07099}}].

\bibitem{Duhr:2025cye}
C.~Duhr, E.~Gardi, S.~Jaskiewicz, J.~L{\"u}bken and L.~Vernazza,
  \emph{{Infrared singularities and the collinear limits of multi-leg
  scattering amplitudes}},
  \href{https://doi.org/10.1007/JHEP02(2026)173}{\emph{JHEP} {\bfseries 02}
  (2026) 173} [\href{https://arxiv.org/abs/2507.21854}{{\ttfamily
  2507.21854}}].

\bibitem{Gardi:2026zxs}
E.~Gardi, L.~Lippstreu, A.~J. McLeod, L.~Walsh, Z.~Zhu and E.~Zunino,
  \emph{{New analytic constraints for the soft anomalous dimension bootstrap at
  three loops}},  \href{https://arxiv.org/abs/2611.31168}{{\ttfamily
  2611.31168}}.

\bibitem{Liu:2022elt}
Z.~L. Liu and N.~Schalch, \emph{{Infrared Singularities of Multileg QCD
  Amplitudes with a Massive Parton at Three Loops}},
  \href{https://doi.org/10.1103/PhysRevLett.129.232001}{\emph{Phys. Rev. Lett.}
  {\bfseries 129} (2022) 232001}
  [\href{https://arxiv.org/abs/2207.02864}{{\ttfamily 2207.02864}}].

\bibitem{Gardi:2025lws}
E.~Gardi and Z.~Zhu, \emph{{Infrared Singularities of Multileg Amplitudes with
  a Massive Particle at Three Loops}},
  \href{https://doi.org/10.1103/6bzh-h122}{\emph{Phys. Rev. Lett.} {\bfseries
  137} (2026) 101901} [\href{https://arxiv.org/abs/2510.27567}{{\ttfamily
  2510.27567}}].

\bibitem{Banfi:2018mcq}
A.~Banfi, B.~K. El-Menoufi and P.~F. Monni, \emph{{The Sudakov radiator for jet
  observables and the soft physical coupling}},
  \href{https://doi.org/10.1007/JHEP01(2019)083}{\emph{JHEP} {\bfseries 01}
  (2019) 083} [\href{https://arxiv.org/abs/1807.11487}{{\ttfamily
  1807.11487}}].

\bibitem{Catani:2019rvy}
S.~Catani, D.~De~Florian and M.~Grazzini, \emph{{Soft-gluon effective coupling
  and cusp anomalous dimension}},
  \href{https://doi.org/10.1140/epjc/s10052-019-7174-9}{\emph{Eur. Phys. J. C}
  {\bfseries 79} (2019) 685}
  [\href{https://arxiv.org/abs/1904.10365}{{\ttfamily 1904.10365}}].

\bibitem{Catani:2023kpw}
S.~Catani, D.~de~Florian, S.~Devoto, M.~Grazzini and J.~Mazzitelli,
  \emph{{Soft-gluon effective coupling: perturbative results and the
  large-n$_{F}$ limit to all orders}},
  \href{https://doi.org/10.1007/JHEP11(2023)217}{\emph{JHEP} {\bfseries 11}
  (2023) 217} [\href{https://arxiv.org/abs/2309.11584}{{\ttfamily
  2309.11584}}].

\bibitem{Bason:2026hnu}
L.~Bason, S.~Devoto, A.~Ghira, S.~Marzani, P.~F. Monni and G.~Ridolfi,
  \emph{{Soft-gluon effective coupling for massive quarks}},
  \href{https://arxiv.org/abs/2611.08573}{{\ttfamily 2611.08573}}.

\bibitem{SoftGluons:L}
A.~Liu, Z.~Liu and J.~Zhang, \emph{All-multiplicity soft-gluon exponentiation
  and connected color correlations in {QCD}},  2026.

\bibitem{Berends:1987me}
F.~A. Berends and W.~T. Giele, \emph{{Recursive Calculations for Processes with
  $n$ Gluons}}, \href{https://doi.org/10.1016/0550-3213(88)90442-7}{\emph{Nucl.
  Phys. B} {\bfseries 306} (1988) 759}.

\bibitem{vanRitbergen:1998pn}
T.~van Ritbergen, A.~N. Schellekens and J.~A.~M. Vermaseren, \emph{{Group
  theory factors for Feynman diagrams}},
  \href{https://doi.org/10.1142/S0217751X99000038}{\emph{Int. J. Mod. Phys. A}
  {\bfseries 14} (1999) 41}
  [\href{https://arxiv.org/abs/hep-ph/9802376}{{\ttfamily hep-ph/9802376}}].

\bibitem{Vermaseren:2000nd}
J.~A.~M. Vermaseren, \emph{{New features of FORM}},
  \href{https://arxiv.org/abs/math-ph/0010025}{{\ttfamily math-ph/0010025}}.

\bibitem{Sterman:1981jc}
G.~F. Sterman, \emph{{Infrared divergences in perturbative QCD}},
  \href{https://doi.org/10.1063/1.33099}{\emph{AIP Conf. Proc.} {\bfseries 74}
  (1981) 22}.

\bibitem{Gatheral:1983cz}
J.~G.~M. Gatheral, \emph{{Exponentiation of eikonal cross-sections in
  non-abelian gauge theories}},
  \href{https://doi.org/10.1016/0370-2693(83)90112-0}{\emph{Phys. Lett. B}
  {\bfseries 133} (1983) 90}.

\bibitem{Frenkel:1984pz}
J.~Frenkel and J.~C. Taylor, \emph{{Non-abelian eikonal exponentiation}},
  \href{https://doi.org/10.1016/0550-3213(84)90294-3}{\emph{Nucl. Phys. B}
  {\bfseries 246} (1984) 231}.

\bibitem{Gardi:2010rn}
E.~Gardi, E.~Laenen, G.~Stavenga and C.~D. White, \emph{{Webs in multiparton
  scattering using the replica trick}},
  \href{https://doi.org/10.1007/JHEP11(2010)155}{\emph{JHEP} {\bfseries 11}
  (2010) 155} [\href{https://arxiv.org/abs/1008.0098}{{\ttfamily 1008.0098}}].

\bibitem{Mitov:2010rp}
A.~Mitov, G.~Sterman and I.~Sung, \emph{{Diagrammatic Exponentiation for
  Products of Wilson Lines}},
  \href{https://doi.org/10.1103/PhysRevD.82.096010}{\emph{Phys. Rev. D}
  {\bfseries 82} (2010) 096010}
  [\href{https://arxiv.org/abs/1008.0099}{{\ttfamily 1008.0099}}].

\bibitem{Gardi:2011wa}
E.~Gardi and C.~D. White, \emph{{General properties of multiparton webs: proofs
  from combinatorics}},
  \href{https://doi.org/10.1007/JHEP03(2011)079}{\emph{JHEP} {\bfseries 03}
  (2011) 079} [\href{https://arxiv.org/abs/1102.0756}{{\ttfamily 1102.0756}}].

\bibitem{Gardi:2011yz}
E.~Gardi, J.~M. Smillie and C.~D. White, \emph{{On the renormalization of
  multiparton webs}},
  \href{https://doi.org/10.1007/JHEP09(2011)114}{\emph{JHEP} {\bfseries 09}
  (2011) 114} [\href{https://arxiv.org/abs/1108.1357}{{\ttfamily 1108.1357}}].

\bibitem{Dukes:2013wa}
M.~Dukes, E.~Gardi, E.~Steingr\'imsson and C.~D. White, \emph{{Web worlds,
  web-colouring matrices, and web-mixing matrices}},
  \href{https://doi.org/10.1016/j.jcta.2013.02.001}{\emph{J. Comb. Theory Ser.
  A} {\bfseries 120} (2013) 1012}
  [\href{https://arxiv.org/abs/1301.6576}{{\ttfamily 1301.6576}}].

\bibitem{Gardi:2013ita}
E.~Gardi, J.~M. Smillie and C.~D. White, \emph{{The Non-Abelian Exponentiation
  theorem for multiple Wilson lines}},
  \href{https://doi.org/10.1007/JHEP06(2013)088}{\emph{JHEP} {\bfseries 06}
  (2013) 088} [\href{https://arxiv.org/abs/1304.7040}{{\ttfamily 1304.7040}}].

\bibitem{Dukes:2013gea}
M.~Dukes, E.~Gardi, H.~McAslan, D.~J. Scott and C.~D. White, \emph{{Webs and
  Posets}}, \href{https://doi.org/10.1007/JHEP01(2014)024}{\emph{JHEP}
  {\bfseries 01} (2014) 024} [\href{https://arxiv.org/abs/1310.3127}{{\ttfamily
  1310.3127}}].

\bibitem{Vladimirov:2015fea}
A.~A. Vladimirov, \emph{{Exponentiation for products of Wilson lines within the
  generating function approach}},
  \href{https://doi.org/10.1007/JHEP06(2015)120}{\emph{JHEP} {\bfseries 06}
  (2015) 120} [\href{https://arxiv.org/abs/1501.03316}{{\ttfamily
  1501.03316}}].

\bibitem{Agarwal:2020nyc}
N.~Agarwal, A.~Danish, L.~Magnea, S.~Pal and A.~Tripathi, \emph{{Multiparton
  webs beyond three loops}},
  \href{https://doi.org/10.1007/JHEP05(2020)128}{\emph{JHEP} {\bfseries 05}
  (2020) 128} [\href{https://arxiv.org/abs/2003.09714}{{\ttfamily
  2003.09714}}].

\bibitem{Agarwal:2021him}
N.~Agarwal, L.~Magnea, S.~Pal and A.~Tripathi, \emph{{Cwebs beyond three loops
  in multiparton amplitudes}},
  \href{https://doi.org/10.1007/JHEP03(2021)188}{\emph{JHEP} {\bfseries 03}
  (2021) 188} [\href{https://arxiv.org/abs/2102.03598}{{\ttfamily
  2102.03598}}].

\bibitem{Gardi:2021gzz}
E.~Gardi, M.~Harley, R.~Lodin, M.~Palusa, J.~M. Smillie, C.~D. White et~al.,
  \emph{{Boomerang webs up to three-loop order}},
  \href{https://doi.org/10.1007/JHEP12(2021)018}{\emph{JHEP} {\bfseries 12}
  (2021) 018} [\href{https://arxiv.org/abs/2110.01685}{{\ttfamily
  2110.01685}}].

\bibitem{Agarwal:2022wyk}
N.~Agarwal, S.~Pal, A.~Srivastav and A.~Tripathi, \emph{{Building blocks of
  Cwebs in multiparton scattering amplitudes}},
  \href{https://doi.org/10.1007/JHEP06(2022)020}{\emph{JHEP} {\bfseries 06}
  (2022) 020} [\href{https://arxiv.org/abs/2204.05936}{{\ttfamily
  2204.05936}}].

\bibitem{Agarwal:2022xec}
N.~Agarwal, S.~Pal, A.~Srivastav and A.~Tripathi, \emph{{Deciphering colour
  building blocks of massive multiparton amplitudes at 4-loops and beyond}},
  \href{https://doi.org/10.1007/JHEP02(2023)258}{\emph{JHEP} {\bfseries 02}
  (2023) 258} [\href{https://arxiv.org/abs/2212.06610}{{\ttfamily
  2212.06610}}].

\bibitem{Mishra:2023acr}
S.~Mishra, S.~Pal, A.~Srivastav and A.~Tripathi, \emph{{Multiparton Cwebs at
  five loops}}, \href{https://doi.org/10.1007/JHEP07(2024)078}{\emph{JHEP}
  {\bfseries 07} (2024) 078}
  [\href{https://arxiv.org/abs/2305.17452}{{\ttfamily 2305.17452}}].

\bibitem{Agarwal:2023yos}
N.~Agarwal, S.~Pal, A.~Srivastav and A.~Tripathi, \emph{{Correlator webs of
  massive multiparton amplitudes at four loops: A study of boomerang webs}},
  \href{https://doi.org/10.1103/PhysRevD.109.094038}{\emph{Phys. Rev. D}
  {\bfseries 109} (2024) 094038}
  [\href{https://arxiv.org/abs/2307.15924}{{\ttfamily 2307.15924}}].

\bibitem{Agarwal:2024srg}
N.~Agarwal, S.~Pal, A.~Srivastav and A.~Tripathi, \emph{{CWebGen: a tool to
  study colour structure of scattering amplitudes in IR limit}},
  \href{https://doi.org/10.1016/j.cpc.2025.109765}{\emph{Comput. Phys. Commun.}
  {\bfseries 316} (2025) 109765}
  [\href{https://arxiv.org/abs/2411.07872}{{\ttfamily 2411.07872}}].

\bibitem{Danish:2025xyy}
A.~Danish, S.~Mishra, S.~Pal, A.~Srivastav and A.~Tripathi, \emph{{Color
  structure of next-to-eikonal correlator webs at three loops}},
  \href{https://doi.org/10.1103/xtft-b5dt}{\emph{Phys. Rev. D} {\bfseries 111}
  (2025) 114022} [\href{https://arxiv.org/abs/2503.22376}{{\ttfamily
  2503.22376}}].

\bibitem{Poincare:1900}
H.~Poincar{\'e}, \emph{{Sur les groupes continus}}, {\emph{Trans. Cambridge
  Philos. Soc.} {\bfseries 18} (1900) 220}.

\bibitem{Birkhoff:1937}
G.~Birkhoff, \emph{{Representability of Lie algebras and Lie groups by
  matrices}}, \href{https://doi.org/10.2307/1968569}{\emph{Ann. Math.}
  {\bfseries 38} (1937) 526}.

\bibitem{Witt:1937}
E.~Witt, \emph{{Treue Darstellung Liescher Ringe}},
  \href{https://doi.org/10.1515/crll.1937.177.152}{\emph{J. Reine Angew. Math.}
  {\bfseries 177} (1937) 152}.

\bibitem{Schwartz:1980}
J.~T. Schwartz, \emph{{Fast probabilistic algorithms for verification of
  polynomial identities}},
  \href{https://doi.org/10.1145/322217.322225}{\emph{J. ACM} {\bfseries 27}
  (1980) 701}.

\bibitem{Zippel:1979}
R.~Zippel, \emph{{Probabilistic algorithms for sparse polynomials}},  in
  \emph{Symbolic and Algebraic Computation}, Lecture Notes in Computer Science,
  pp.~216--226, Springer, Berlin, Heidelberg, (1979),
  \href{https://doi.org/10.1007/3-540-09519-5_73}{10.1007/3-540-09519-5\_73}.

\bibitem{SoftGluons:Zenodo}
A.~Liu, Z.~Liu and J.~Zhang, ``Multiple soft-gluon emission in {QCD}: ancillary
  files.'' Zenodo,
  \href{https://doi.org/10.5281/zenodo.25006963}{doi:10.5281/zenodo.25006963},
  2026.

\end{thebibliography}
\end{document}